\documentclass[preprint,12pt,3p,nopreprintline]{elsarticle}
\usepackage{lineno}
\usepackage{xspace}
\usepackage{times}
\usepackage{enumitem}
\usepackage{amsfonts,amsmath,amssymb,amsthm,amsopn}
\usepackage[dvipsnames]{xcolor}
\usepackage{bm}
\usepackage{bigints}
\usepackage{graphicx,graphics,color}
\usepackage{epsfig}
\usepackage{caption,subcaption}
\usepackage[section]{placeins}
\usepackage{array}
\usepackage{booktabs}
\usepackage{multirow}
\usepackage{longtable}
\usepackage{threeparttable}
\usepackage{dcolumn}
\newcolumntype{d}[1]{D{.}{.}{#1}}
\usepackage{hyperref}
\usepackage{natbib}
\usepackage[capitalise,sort&compress]{cleveref}
\usepackage{xurl}
\usepackage[toc]{appendix}
\usepackage{appendix}
\crefformat{appendix}{#2#1#3}
\Crefformat{appendix}{#2#1#3}

\newcolumntype{M}[1]{>{\centering\arraybackslash}m{#1}}

\crefname{figure}{Fig.}{Figs.}
\crefname{table}{Table}{Tables}
\crefname{equation}{Eq.}{Eqs.}
\crefname{section}{Section}{Sections}
\crefname{subsection}{Subsection}{Subsections}
\crefname{chapter}{Chapter}{Chapters}
\crefname{appendix}{}{}

\newcommand{\CC}{\mathbf{C}}

\newcommand{\sigmabold}{\pmb{\sigma}}
\newcommand{\varepsilonbold}{\pmb{\varepsilon}}

\graphicspath{{./figures/}}
\biboptions{sort&compress}
\usepackage{pdflscape}
\usepackage{fix-cm}

\newcommand{\fncite}[1]{\makebox[2.4em][l]{\citep{#1}}}
\newcommand{\fnindent}{\hspace*{3.4em}}

\begin{document}
\newgeometry{margin=2.54cm}
\setlength{\emergencystretch}{3em}

\begin{frontmatter}
\clearpage

\title{A unified homogenization framework for cubic-symmetric bio-inspired triply periodic minimal surface (TPMS) metamaterials}

\author[cair,ugent]{Kim Q. Tran}
\ead{kim.tq@vinuni.edu.vn}
\author[utd]{Kalyan Nandigama}
\author[cair]{Thoi V. Duong}
\author[utd]{Naheen Ibn Akbar}
\author[cair,haui]{Tien-Dat Hoang}
\author[utd]{Nandika Anne Dsouza} %
\author[utd]{Golden Kumar}
\ead{golden.kumar@utdallas.edu}
\author[cair,vinuni]{H. Nguyen-Xuan\corref{cor}}
\ead{hung.nx2@vinuni.edu.vn}
\cortext[cor]{Corresponding author}
\address[cair]{Center for AI Research, VinUniversity, Ho Chi Minh City, Viet Nam}
\address[ugent]{Soete Laboratory, Department of Electromechanical, Systems and Metal Engineering, Faculty of Engineering and Architecture, Ghent University, Belgium}
\address[utd]{Department of Mechanical Engineering, The University of Texas at Dallas, Richardson, TX, 75080, USA}
\address[haui]{School of Mechanical and Automotive Engineering (SMAE), Hanoi University of Industry, Hanoi, Viet Nam}
\address[vinuni]{College of Engineering and Computer Science, VinUniversity, Hanoi, Viet Nam}

\begin{abstract}
Structural analysis and design with triply periodic minimal surface (TPMS) metamaterials require closed-form effective properties of the unit cell. Published expressions, however, cover only a few types and a single parent material, are assessed by fitting metrics alone, and do not ensure that together they describe a valid cubic material. This work proposes a unified homogenization framework based on finite element analysis (FEA), which consists of geometric pre-processing, homogenization processing, and formulation post-processing, each of which ends with explicit acceptance criteria. Its voxel-based homogenization refines the grid of each case until the relative density, the cubic symmetry, and the grid convergence are verified. Applied to 26 cubic sheet-based TPMS types over the whole density range and for five Poisson's ratios of the parent material, it yields a database of 2,600 homogenized cases. Closed-form formulas of the Young's modulus, shear modulus, and Poisson's ratio are then derived as functions of both the relative density and the Poisson's ratio of the parent material. Their coefficients are obtained by linear and constrained least squares, and their forms are selected automatically, so that every formula reproduces the fully solid limit, remains below the Voigt bound, increases with the density, and keeps the stiffness positive definite. The bulk modulus, the Zener anisotropy index, and the full stiffness matrix follow from the exact cubic relations. The FEA data agree with the most comprehensive published catalog within 1.8\% on average, and the formulas reproduce them with mean errors below 0.7\%, including the derived properties. Finally, the 26 types are compared in terms of stiffness, density scaling, sensitivity to the parent material, and orientational behavior.
\vspace*{3mm}

\end{abstract}
\end{frontmatter}

\section{Introduction}
\label{sec: Intro}
Additive manufacturing has made it possible to fabricate architected cellular materials whose stiffness, strength, and multifunctional performance are governed by the geometry of their unit cell rather than by the parent material alone \citep{Feng22_TriplyPeriodic, Hossain25_OverviewAdditive, Li25_AdditivelyManufactured}. Among these materials, bio-inspired metamaterials based on triply periodic minimal surfaces (TPMS) have attracted particular attention. They are made of smooth surfaces without sharp junctions, which limits stress concentrations. They also combine a high surface-to-volume ratio with a fully interconnected porosity \citep{Al-Ketan19_MultifunctionalMechanical, Felix25_SchwarzitesTriply}. These features have led to their use in bone implants and scaffolds \citep{Li25_BoneImplants, Duong26_LayerwiseNURBSbased}, compact heat exchangers \citep{Wang25_AdvancesTriply, Smet25_NumericalExperimental}, lightweight and energy-absorbing structures \citep{Al-Ketan18_TopologymechanicalProperty, Huffman25_StrainRate}, and even cementitious construction elements \citep{Spencer24_ConcreteGyroid, Che26_MaterialGeometryprocess}. In all these applications, TPMS components are analyzed and designed at the structural scale, where the periodic microstructure is replaced by an equivalent homogeneous material. Their design therefore relies on effective properties of the unit cell that must be both reliable and inexpensive to evaluate.

\begin{figure}[!ht]
    \centering
    \includegraphics[width=\textwidth]{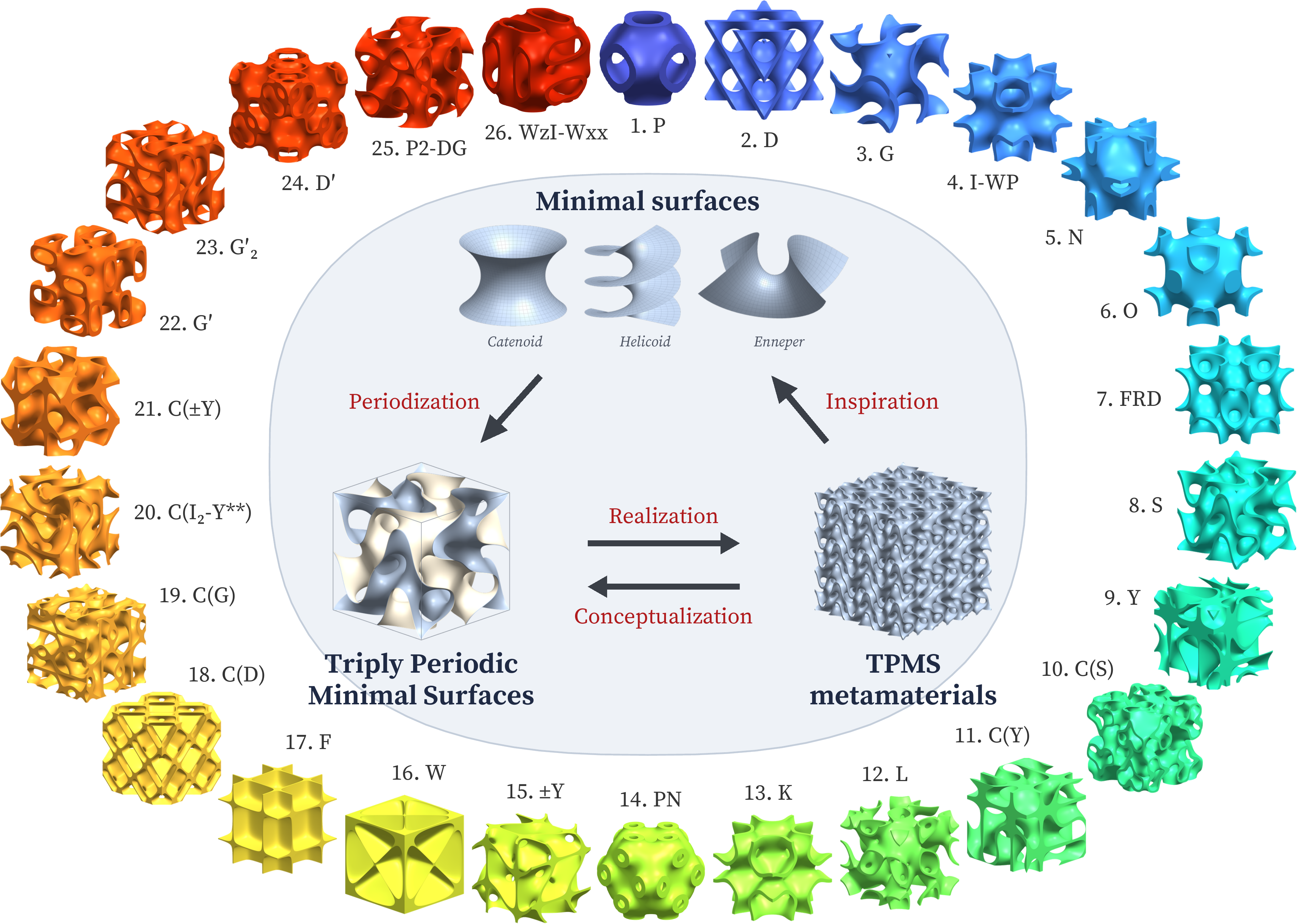}
    \caption{From minimal surfaces in nature to TPMS metamaterials. Minimal surfaces such as the catenoid, the helicoid, and the Enneper surface, which nature forms as soap films and biological membranes, are periodized mathematically into bio-inspired triply periodic minimal surfaces (TPMS). Fabrication, mostly by additive manufacturing, realizes these surfaces as TPMS metamaterials. In turn, the metamaterials feed back to the other stages as their properties guide the conceptualization of new TPMS geometries and inspire the search for further minimal surfaces. The ring shows the sheet-based unit cells of the 26 cubic TPMS types of \cref{tab: TPMS used}, numbered as in that table.}
    \label{fig: TPMS}
\end{figure}

A TPMS is a surface of zero mean curvature that is periodic in three independent directions. The first examples were described by Schwarz, and many more were later identified by Schoen \citep{Schoen70_InfinitePeriodic}. Since exact parameterizations are not available for most of these surfaces, TPMS are usually approximated by the zero level set of trigonometric, or nodal, functions $f(x,y,z)$, which have been compiled for a large number of surfaces \citep{vonSchnering91_NodalSurfaces, vonSchnering91_ThreedimensionalPeriodic, Wohlgemuth01_TriplyPeriodic, Hoffman03_TableSurfaces, Rajagopalan06_SchwarzMeets, Hsieh20_MinisurfMinimal}. The same surface is often approximated by several functions in these compilations, and the functions differ in how closely their level sets follow a minimal surface. In this work, the function of each surface was selected based on the mean curvature computed by \citet{Fisher23_CatalogTriply}. The functions listed in \cref{tab: TPMS used} were chosen as their zero level sets keep the mean curvature close to zero over the whole surface, whereas the alternative functions listed in \cref{tab: TPMS alternative} of \cref{appx: alternative functions} do not ensure a zero mean curvature everywhere on the surface. \Cref{tab: TPMS used} thereby defines the 26 cubic TPMS types considered in this study, which are shown in \cref{fig: TPMS}. A solid is obtained from each surface either as a network, $f \leq t$, or as a sheet, $-t \leq f \leq t$, where the level-set parameter $t$ controls the relative density. In general, sheet-based TPMS are stiffer and stronger than network-based and strut-based lattices of the same density \citep{Al-Ketan18_TopologymechanicalProperty, Mall25_OverviewDesign}, and they are the subject of this work. Although dozens of cubic TPMS are known, most mechanical studies are limited to the P, D, G, and I-WP types, and the Fischer--Koch, Lidinoid, Karcher, and complementary surfaces have rarely been characterized.

\begin{landscape}
\begin{table}[!ht]
    \centering
    \caption{Implicit functions $f(X,Y,Z) = t$ of the 26 cubic TPMS types used in this work, with $X = 2\pi x/a$, $Y = 2\pi y/a$, and $Z = 2\pi z/a$.}
    \label{tab: TPMS used}
    \footnotesize
    {\renewcommand\arraystretch{1.0}
    {\tabcolsep = 1.0mm
    \begin{tabular}{rlll}
        \hline
        No. & Name & Abbr. & Implicit function $f(X,Y,Z) = t$ \\
        \hline
        1 & Primitive & P & \fncite{vonSchnering91_NodalSurfaces}$\cos(X) + \cos(Y) + \cos(Z) = t$ \\[2pt]
        2 & Diamond & D & \fncite{Rajagopalan06_SchwarzMeets}$\sin(X) \sin(Y) \sin(Z) + \sin(X) \cos(Y) \cos(Z) + \cos(X) \sin(Y) \cos(Z) + \cos(X) \cos(Y) \sin(Z) = t$ \\[2pt]
        3 & Gyroid & G or Y** & \fncite{vonSchnering91_NodalSurfaces}$\sin(X) \cos(Y) + \sin(Y) \cos(Z) + \sin(Z) \cos(X) = t$ \\[2pt]
        4 & I-graph wrapped package & I-WP & \fncite{vonSchnering91_NodalSurfaces}$2 \left( \cos(X) \cos(Y) + \cos(Y) \cos(Z) + \cos(Z) \cos(X) \right) - \left( \cos(2X) + \cos(2Y) + \cos(2Z) \right) = t$ \\[2pt]
        5 & Neovius & N or C(P) & \fncite{Hsieh20_MinisurfMinimal}$3 \left( \cos(X) + \cos(Y) + \cos(Z) \right) + 4 \cos(X) \cos(Y) \cos(Z) = t$ \\[2pt]
        6 & OCTO & O or C--TO & \fncite{Hsieh20_MinisurfMinimal}$0.6 \left( \cos(X) \cos(Y) + \cos(Y) \cos(Z) + \cos(Z) \cos(X) \right) - 0.4 \left( \cos(X) + \cos(Y) + \cos(Z) \right) + 0.25 = t$ \\[2pt]
        7 & F-RD & FRD & \fncite{Wohlgemuth01_TriplyPeriodic}$8 \cos(X) \cos(Y) \cos(Z) + \cos(2X) \cos(2Y) \cos(2Z) - \left( \cos(2X) \cos(2Y) + \cos(2Y) \cos(2Z) + \cos(2Z) \cos(2X) \right) = t$ \\[2pt]
        8 & Fischer--Koch S & S or FKS & \fncite{vonSchnering91_NodalSurfaces}$\cos(2X) \sin(Y) \cos(Z) + \cos(X) \cos(2Y) \sin(Z) + \sin(X) \cos(Y) \cos(2Z) = t$ \\[2pt]
        9 & Fischer--Koch Y & Y & \fncite{vonSchnering91_NodalSurfaces}$\cos(X) \cos(Y) \cos(Z) + \sin(X) \sin(Y) \sin(Z) + \sin(2X) \sin(Y) + \sin(2Y) \sin(Z) + \sin(X) \sin(2Z)$ \\
          & & & \fnindent${} + \cos(X) \sin(2Y) + \cos(Y) \sin(2Z) + \sin(2X) \cos(Z) = t$ \\[2pt]
        10 & Fischer--Koch C(S) & C(S) & \fncite{vonSchnering91_NodalSurfaces}$\left( \cos(2X) + \cos(2Y) + \cos(2Z) \right) + 2 \left( \sin(3X) \sin(2Y) \cos(Z) + \cos(X) \sin(3Y) \sin(2Z) + \sin(2X) \cos(Y) \sin(3Z) \right)$ \\
          & & & \fnindent${} + 2 \left( \sin(2X) \cos(3Y) \sin(Z) + \sin(X) \sin(2Y) \cos(3Z) + \cos(3X) \sin(Y) \sin(2Z) \right) = t$ \\[2pt]
        11 & Fischer--Koch C(Y) & C(Y) & \fncite{vonSchnering91_NodalSurfaces}$- \cos(X) \cos(Y) \cos(Z) - \sin(X) \sin(Y) \sin(Z) + \sin(2X) \sin(Y) + \sin(2Y) \sin(Z) + \sin(2Z) \sin(X)$ \\
          & & & \fnindent${} + \cos(X) \sin(2Y) + \cos(Y) \sin(2Z) + \cos(Z) \sin(2X) = t$ \\[2pt]
        12 & Lidinoid & L or HG & \fncite{Wohlgemuth01_TriplyPeriodic}$\sin(2X) \cos(Y) \sin(Z) + \sin(2Y) \cos(Z) \sin(X) + \sin(2Z) \cos(X) \sin(Y)$ \\
          & & & \fnindent${} - \cos(2X) \cos(2Y) - \cos(2Y) \cos(2Z) - \cos(2Z) \cos(2X) + 0.3 = t$ \\[2pt]
        13 & Karcher & K or KP & \fncite{Wohlgemuth01_TriplyPeriodic}$0.3 \left( \cos(X) + \cos(Y) + \cos(Z) \right) + 0.3 \left( \cos(X) \cos(Y) + \cos(Y) \cos(Z) + \cos(Z) \cos(X) \right)$ \\
          & & & \fnindent${} - 0.4 \left( \cos(2X) + \cos(2Y) + \cos(2Z) \right) + 0.2 = t$ \\[2pt]
        14 & Karcher P+C(P) & PN or & \fncite{Hoffman03_TableSurfaces}$0.3 \cos(X) \cos(Y) \cos(Z) + 0.2 \left( \cos(X) + \cos(Y) + \cos(Z) \right) + 0.1 \cos(2X) \cos(2Y) \cos(2Z)$ \\
          & & P+C(P) & \fnindent${} + 0.1 \left( \cos(2X) + \cos(2Y) + \cos(2Z) \right) + 0.05 \left( \cos(3X) + \cos(3Y) + \cos(3Z) \right)$ \\
          & & & \fnindent${} + 0.1 \left( \cos(X) \cos(Y) + \cos(Y) \cos(Z) + \cos(Z) \cos(X) \right) = t$ \\
        \hline
    \end{tabular}}}
\end{table}

\begin{table}[!ht]
    \centering
    \addtocounter{table}{-1}
    \renewcommand{\thetable}{\arabic{table} (continued)}
    \caption{Implicit functions $f(X,Y,Z) = t$ of the 26 cubic TPMS types used in this work, with $X = 2\pi x/a$, $Y = 2\pi y/a$, and $Z = 2\pi z/a$.}
    \footnotesize
    {\renewcommand\arraystretch{1.0}
    {\tabcolsep = 1.0mm
    \begin{tabular}{rlll}
        \hline
        No. & Name & Abbr. & Implicit function $f(X,Y,Z) = t$ \\
        \hline
        15 & PMY & $\pm$Y & \fncite{vonSchnering91_NodalSurfaces}$2 \cos(X) \cos(Y) \cos(Z) + \sin(2X) \sin(Y) + \sin(2Y) \sin(Z) + \sin(X) \sin(2Z) = t$ \\[2pt]
        16 & W & W or W* & \fncite{vonSchnering91_NodalSurfaces}$\cos(2X) \cos(Y) + \cos(2Y) \cos(Z) + \cos(X) \cos(2Z) - \cos(X) \cos(2Y) - \cos(Y) \cos(2Z) - \cos(2X) \cos(Z) = t$ \\[2pt]
        17 & Tripleplane & F & \fncite{vonSchnering91_NodalSurfaces}$\cos(X) \cos(Y) \cos(Z) = t$ \\[2pt]
        18 & Complementary & C(D) & \fncite{vonSchnering91_NodalSurfaces}$\cos(3X+Y) \cos(Z) - \sin(3X-Y) \sin(Z) + \cos(X+3Y) \cos(Z) + \sin(X-3Y) \sin(Z)$ \\
          & Diamond & & \fnindent${} + \cos(X-Y) \cos(3Z) - \sin(X+Y) \sin(3Z) = t$ \\[2pt]
        19 & Complementary & C(G) or & \fncite{vonSchnering91_NodalSurfaces}$3 \left( \sin(X) \cos(Y) + \sin(Y) \cos(Z) + \cos(X) \sin(Z) \right) + 2 \bigl( \sin(3X) \cos(Y) + \sin(3Y) \cos(Z) + \cos(X) \sin(3Z)$ \\
          & Gyroid & C(Y**) & \fnindent${} - \sin(X) \cos(3Y) - \sin(Y) \cos(3Z) - \cos(3X) \sin(Z) \bigr) = t$ \\[2pt]
        20 & Complementary & C(I$_{2}$-Y**) & \fncite{vonSchnering91_NodalSurfaces}$2 \left( \sin(2X) \cos(Y) \sin(Z) + \sin(2Y) \cos(Z) \sin(X) + \sin(2Z) \cos(X) \sin(Y) \right)$ \\
          & I$_{2}$-Y** & & \fnindent${} + \cos(2X) \cos(2Y) + \cos(2Y) \cos(2Z) + \cos(2Z) \cos(2X) = t$ \\[2pt]
        21 & Complementary PMY & C($\pm$Y) & \fncite{vonSchnering91_NodalSurfaces}$- 2 \cos(X) \cos(Y) \cos(Z) + \sin(2X) \sin(Y) + \sin(2Y) \sin(Z) + \sin(X) \sin(2Z) = t$ \\[2pt]
        22 & G$'$ & G$'$ & \fncite{Wohlgemuth01_TriplyPeriodic}$\sin(2X) \cos(Y) \sin(Z) + \sin(X) \sin(2Y) \cos(Z) + \cos(X) \sin(Y) \sin(2Z) + 0.32 = t$ \\[2pt]
        23 & G$'_{2}$ & G$'_{2}$ & \fncite{Hoffman03_TableSurfaces}$5 \left( \sin(2X) \cos(Y) \sin(Z) + \sin(X) \sin(2Y) \cos(Z) + \cos(X) \sin(Y) \sin(2Z) \right)$ \\
          & & & \fnindent${} + \cos(2X) \cos(2Y) + \cos(2Y) \cos(2Z) + \cos(2Z) \cos(2X) = t$ \\[2pt]
        24 & D$'$ & D$'$ & \fncite{Wohlgemuth01_TriplyPeriodic}$0.5 \left( \cos(X) \cos(Y) \cos(Z) + \cos(X) \sin(Y) \sin(Z) + \sin(X) \cos(Y) \sin(Z) + \sin(X) \sin(Y) \cos(Z) \right)$ \\
          & & & \fnindent${} - 0.5 \left( \sin(2X) \sin(2Y) + \sin(2Y) \sin(2Z) + \sin(2Z) \sin(2X) \right) - 0.2 = t$ \\[2pt]
        25 & Split--P & P2--DG & \fncite{Hoffman03_TableSurfaces}$1.1 \left( \sin(2X) \cos(Y) \sin(Z) + \sin(2Y) \cos(Z) \sin(X) + \sin(2Z) \cos(X) \sin(Y) \right)$ \\
          & & & \fnindent${} - 0.2 \left( \cos(2X) \cos(2Y) + \cos(2Y) \cos(2Z) + \cos(2Z) \cos(2X) \right) - 0.4 \left( \cos(2X) + \cos(2Y) + \cos(2Z) \right) = t$ \\[2pt]
        26 & Slotted--P & W$_{z}$I--W$_{xx}$ & \fncite{vonSchnering91_ThreedimensionalPeriodic}$-2 \left( \cos(X) \cos(Y) + \cos(Y) \cos(Z) + \cos(X) \cos(Z) \right) - 2 \left( \cos(2X) + \cos(2Y) + \cos(2Z) \right)$ \\
          & & & \fnindent${} + \cos(2X) \cos(Y) + \cos(2Y) \cos(Z) + \cos(X) \cos(2Z) - \cos(X) \cos(2Y) - \cos(Y) \cos(2Z) - \cos(2X) \cos(Z) = t$ \\
        \hline
    \end{tabular}}}
\end{table}
\end{landscape}

The effective elastic properties of TPMS can be obtained from experimental compression tests or from finite element analysis (FEA) models \citep{Abueidda19_MechanicalProperties, Al-Ketan18_TopologymechanicalProperty}. Both approaches not only give the apparent response of a single specimen, which depends on its size, on its boundary conditions, and on its manufacturing defects, but also are expensive to repeat for many geometries. Numerical homogenization of a single periodic unit cell instead provides the full effective stiffness tensor at a much lower cost \citep{Andreassen14_HowDetermine, Dong19_149Line}. For instance, it has been applied to TPMS by many authors \citep{Lu19_AnisotropicElastic, Viet22_MechanicalAttributes}. Several recent studies have tried to make this homogenization more efficient or more general. \citet{Nguyen25_EfficientNURBSbased} reconstructed TPMS with NURBS patches for isogeometric analysis, which greatly reduces the number of control points. However, periodic boundary conditions are not natural in a multi-patch NURBS model and can only be imposed approximately, which leads to large errors in the homogenized properties. \citet{Hoang25_StochasticMultiscale} developed a stochastic multiscale asymptotic homogenization that also accounts for material uncertainties and damage, but it relies on increasing the number of unit cells in the model to ensure periodicity, so that its computational cost grows as $\mathcal{O}(n^3)$ with the number $n$ of cells in each direction.  Data-driven methods have also emerged, where \citet{Mele25_HomogenizationArtificial} trained artificial neural networks to predict the stiffness of hybrid TPMS cells. \citet{Wang26_PretrainingfinetuningComputational} pretrained a Fourier neural operator to predict the cell response of TPMS and used its prediction to initialize an iterative solver. While these models generalize well within their training space, they are trained on FEA-generated data. Therefore, FEA-based homogenization remains the most reliable reference approach for TPMS metamaterials. However, in most FEA studies, the mesh resolution is fixed in advance, so that the convergence and the cubic symmetry of the computed stiffness are rarely checked or reported. In addition, each study only covers a few types and a single parent material, so that results from different studies cannot be compared directly.

For structural analysis and design, the homogenized properties are most useful in closed form. The most common description is the Gibson--Ashby power law $E^* = C(\rho^*)^n$ \citep{Gibson97_CellularSolids}, whose prefactor $C$ and exponent $n$ are fitted for each TPMS type and each parent material \citep{Lee17_StiffnessYield, Maskery18_InsightsMechanical}. Such a power law is accurate only over a limited range of densities and does not reproduce the fully solid limit. To overcome this, \citet{Nguyen-Xuan23_ModellingFunctionally} proposed two-phase piecewise functions of the relative density for the Young's modulus, shear modulus, and Poisson's ratio of the P, G, and I-WP sheet-based TPMS, in which the two phases correspond to different deformation mechanisms. These functions have since been widely used to model functionally graded TPMS plates and shells \citep{Phung-Van23_SmallScale, Thai24_MeshfreeMethod, Hung24_ModifiedStrain, Tang24_Isogeometric3D, Dong24_NonlinearThermomechanical, Han25_NonlinearDynamic}. However, they were fitted for metallic parent materials with $\nu_s = 0.3$ only, and their limitations appeared when they were later applied to composite parent materials, such as graphene-platelet- and carbon-nanotube-reinforced matrices \citep{Tran24_ThreeNovel, Tran25_NewThermoelastic}. Furthermore, the transition between their two phases is not smooth. For the P sheet, the switch at $\rho^* = 0.25$ makes the slope of the Zener anisotropy index with respect to the density discontinuous \citep{Tran24_Design3D}, and this discontinuity carries over to the structural response, such as the thermal buckling of P-type plates \citep{Tran25_ThermomechanicalBuckling}. More recently, \citet{Fisher23_CatalogTriply} compiled a catalog of TPMS and equation-based lattices with their homogenized elastic properties, which extends the characterization to many more types. While the parent material significantly affects the effective properties and, in particular, the anisotropic behavior of TPMS metamaterials, this catalog remains limited to metallic parent materials. Moreover, in all these models, the moduli are fitted independently of each other, which does not guarantee that together they describe a valid cubic material. In addition, these expressions are assessed by fitting metrics only, such as the coefficient of determination. Nothing ensures that they remain below the Voigt bound, that they increase with the density, or that the bulk modulus derived from them is admissible between and beyond the fitted points. The form of each expression, e.g., the number of terms or the degree of a polynomial, is also chosen by the user.

The anisotropy of TPMS metamaterials is a consequence of their cubic rather than isotropic symmetry. Their stiffness depends on the loading direction, which for a cubic material is described by three independent elastic constants and quantified by the Zener anisotropic index \citep{Zener49_ElasticityAnelasticity, Nye85_PhysicalProperties}. The anisotropy of TPMS and the ways to tailor it have been studied extensively \citep{Jiang23_ElasticallyAnisotropic, Yang23_AnisotropyDeformation}. It becomes essential when the unit cells are rotated or oriented within a structure, as in rotating TPMS (RotTPMS) plates \citep{Tran24_Design3D, Tran25_ThermomechanicalBuckling} and anisotropic functionally graded TPMS plates and shells \citep{Tran26_IterativeorderShear, Duong25_NaturalVibrations}. The analysis of such structures requires the complete cubic stiffness matrix, i.e., $C_{11}$, $C_{12}$, and $C_{44}$, rather than a single Young's modulus, and for any parent material that the design may call for. These studies reveal a significant gap between the effort on computing the properties of individual TPMS and the information that structural analysis requires. As a result, there is a practical need for a unified and verified procedure that turns an arbitrary cubic TPMS into closed-form, parent-material-dependent, and physically admissible expressions of its full cubic stiffness. Developing such a procedure and applying it to the 26 sheet-based TPMS types of \cref{tab: TPMS used} is the objective of this work.

To this end, an FEA-based unified homogenization framework is proposed. It consists of three steps, namely geometric pre-processing, homogenization processing, and formulation post-processing, each of which ends with explicit acceptance criteria and can be extended without modifying the others. The framework leads to four main contributions. First, its voxel-based FEA homogenization refines the grid of each case iteratively and accepts a result only after the relative density, the cubic symmetry, and the grid convergence have been checked, so that every entry of the database is verified. Second, it produces a database of the 26 sheet-based TPMS types over $0 \leq \rho^* \leq 1$ and for five Poisson's ratios of the parent material, i.e., 2,600 homogenized cases computed with the same procedure and settings. Third, it derives closed-form expressions of $E^*$, $G^*$, and $\nu^*$ as functions of both $\rho^*$ and $\nu_s$, which reproduce the fully solid limit and respect the physical bounds, and from which $K^*$, $A_z$, and the full stiffness matrix follow consistently through the exact cubic relations. Their coefficients are obtained by linear and constrained least squares, and their forms are selected by the procedure itself. The constrained fit makes every formula strictly satisfy the conditions of the Voigt bound at both ends of the density range. Apart from the largest polynomial degrees, which follow from the number of data, the only choice left to the user is a cap on the coefficients, which sets the balance between the length and the accuracy of the formulas. Unlike fits assessed by accuracy metrics alone, every expression is also required to be physically valid, i.e., $E^*$, $G^*$, and the derived $K^*$ must be positive, below the Voigt bound, and increasing with the density, and $\nu^*$ must keep the stiffness positive definite. Finally, the database allows the 26 types to be compared in terms of stiffness, low-density scaling, sensitivity to the parent material, and orientational behavior.

The remainder of this paper is organized as follows. \Cref{sec: TPMS model} presents the sheet-based TPMS metamaterials and their cubic-symmetric elastic model. \Cref{sec: Homogenization} describes the three steps of the framework. \Cref{sec: Results} verifies the framework, presents the database and the closed-form formulas, and discusses the orientational behavior of the 26 types. \Cref{sec: Conclusion} concludes the paper. The alternative implicit functions, the coefficients of the formulas, and the detailed comparisons with the FEA data are given in \cref{appx: alternative functions}, \cref{appx: coefficients}, and \cref{appx: comparisons}, respectively.

\section{Mechanical model of TPMS metamaterials}
\label{sec: TPMS model}
This section defines the sheet-based TPMS metamaterials studied in this work and the cubic-symmetric elastic model that describes their homogenized behavior. The quantities introduced here, namely the relative density, the three independent stiffness constants, the engineering constants, and the Zener anisotropic index, are the inputs and outputs of the homogenization framework presented in \cref{sec: Homogenization}.

\subsection{Sheet-based TPMS and relative density}
\label{subsec: TPMS geometry}
As described in \cref{tab: TPMS used}, each TPMS type is defined by its implicit function $f$, written in the scaled coordinates $X = 2\pi x/a$, $Y = 2\pi y/a$, and $Z = 2\pi z/a$, where $a$ is the edge length of a cubic unit cell $\mathcal{Y} = [0,a]^3$. A sheet-based TPMS is obtained by thickening the surface $f = 0$ symmetrically on both of its sides, so that the solid phase of the cell is
\begin{equation}
\label{eq: sheet solid}
\begin{aligned}
    \mathcal{Y}_s(t) &= \left\{ \mathbf{x} \in \mathcal{Y} : -t \leq f(\mathbf{x}) \leq t \right\} = \left\{ \mathbf{x} \in \mathcal{Y} : \phi(\mathbf{x};t) \leq 0 \right\}, \\
    \phi(\mathbf{x};t) &= \bigl(f(\mathbf{x}) + t\bigr)\bigl(f(\mathbf{x}) - t\bigr),
\end{aligned}
\end{equation}
where the level-set parameter $t \in [t_{min}, t_{max}]$, with $t_{min} = 0$ and $t_{max} = \max_{\mathcal{Y}} |f|$, controls the thickness of the sheet. 

The relative density of the cell is its solid volume fraction,
\begin{equation}
\label{eq: RD}
    \rho^* = \dfrac{\rho_{TPMS}}{\rho_s} = \dfrac{V_{TPMS}}{|\mathcal{Y}|} = \dfrac{1}{|\mathcal{Y}|} \int_{\mathcal{Y}} \mathcal{H}\bigl(-\phi(\mathbf{x};t)\bigr) \, \mathrm{d}\mathcal{Y},
\end{equation}
where $\rho_{TPMS}$ and $\rho_s$ are the mass densities of the TPMS and of its parent material, $|\mathcal{Y}| = a^3$, and $\mathcal{H}$ is the Heaviside function. The relative density grows monotonically from $\rho^*(t_{min}) = 0$ to $\rho^*(t_{max}) = 1$, but the shape of the $t$--$\rho^*$ relationship differs from one type to another and has no closed form, so it is computed numerically in the first step of the framework (see \cref{subsec: Step 1}). All 26 surfaces of \cref{tab: TPMS used} are cubic surfaces, i.e., their implicit functions are invariant under the operations of cubic space groups \citep{vonSchnering91_NodalSurfaces, Wohlgemuth01_TriplyPeriodic}. Their homogenized elastic tensors are therefore expected to have cubic symmetry, which is verified numerically for every computed case (see \cref{subsec: Step 2}).

\subsection{Cubic-symmetric elastic model}
\label{subsec: cubic model}
At the macroscale, the homogenized TPMS is treated as a linear elastic continuum, $\bar{\sigmabold} = \CC \bar{\varepsilonbold}$, where $\bar{\sigmabold}$ and $\bar{\varepsilonbold}$ are the volume averages of the stress and strain over the unit cell. In Voigt notation, $\bar{\sigmabold} = [\bar{\sigma}_{11}, \bar{\sigma}_{22}, \bar{\sigma}_{33}, \bar{\sigma}_{12}, \bar{\sigma}_{23}, \bar{\sigma}_{31}]^T$ and $\bar{\varepsilonbold} = [\bar{\varepsilon}_{11}, \bar{\varepsilon}_{22}, \bar{\varepsilon}_{33}, \bar{\gamma}_{12}, \bar{\gamma}_{23}, \bar{\gamma}_{31}]^T$, with engineering shear strains $\bar{\gamma}_{ij} = 2\bar{\varepsilon}_{ij}$. For a material with cubic symmetry whose symmetry axes coincide with the cell axes, the stiffness matrix has only three independent constants, $C_{11}$, $C_{12}$, and $C_{44}$ \citep{Nye85_PhysicalProperties}:
\begin{equation}
\label{eq: CC}
    \CC = \left[ \begin{matrix}
        C_{11} & C_{12} & C_{12} & 0 & 0 & 0 \\
        ~ & C_{11} & C_{12} & 0 & 0 & 0 \\
        ~ & ~ & C_{11} & 0 & 0 & 0 \\
        ~ & ~ & ~ & C_{44} & 0 & 0 \\
        ~ & sym & ~ & ~ & C_{44} & 0 \\
        ~ & ~ & ~ & ~ & ~ & C_{44} \\
    \end{matrix} \right].
\end{equation}

These constants determine the engineering constants measured along a cube axis, namely the Young's modulus $E$, the Poisson's ratio $\nu$, and the shear modulus $G$, as well as the bulk modulus $K$:
\begin{equation}
\label{eq: Homo}
    E = C_{11} - \dfrac{2C_{12}^2}{C_{11} + C_{12}}; \quad
    \nu = \dfrac{C_{12}}{C_{11} + C_{12}}; \quad
    G = C_{44}; \quad
    K = \dfrac{C_{11} + 2C_{12}}{3} = \dfrac{E}{3(1 - 2\nu)}.
\end{equation}

Conversely, the stiffness constants can be built either from $(E, G, \nu)$,
\begin{equation}
\label{eq: C_ij EGnu}
    C_{11} = \dfrac{E(1-\nu)}{(1+\nu)(1-2\nu)}; \quad
    C_{12} = \dfrac{E\nu}{(1+\nu)(1-2\nu)}; \quad
    C_{44} = G,
\end{equation}
or from $(E, G, K)$,
\begin{equation}
\label{eq: C_ij EGK}
    C_{11} = \dfrac{3K(3K+E)}{9K-E}; \quad
    C_{12} = \dfrac{3K(3K-E)}{9K-E}; \quad
    C_{44} = G,
\end{equation}
because only three of the four quantities $E$, $G$, $\nu$, and $K$ are independent.

Unlike in an isotropic solid, the shear modulus $G = C_{44}$ is not determined by $E$ and $\nu$, and in general $C_{44} \neq (C_{11} - C_{12})/2$. The ratio of these two shear stiffnesses is the Zener anisotropic index \citep{Zener49_ElasticityAnelasticity},
\begin{equation}
\label{eq: Az}
    A_z = \dfrac{2C_{44}}{C_{11} - C_{12}} = \left(\dfrac{3}{E} - \dfrac{1}{3K}\right)G = \dfrac{2(1+\nu)G}{E},
\end{equation}
which equals one for an isotropic material. A cubic material with $A_z > 1$ is stiffest along the body diagonals $\langle 111 \rangle$, whereas one with $A_z < 1$ is stiffest along the cube axes $\langle 100 \rangle$.

Additionally, this orientation dependence can be quantified from the compliance matrix $\mathbf{S} = \CC^{-1}$, whose non-zero entries are $S_{11} = 1/E$, $S_{12} = -\nu/E$, and $S_{44} = 1/G$ \citep{Nye85_PhysicalProperties}. Under a uniaxial stress along the unit vector $\mathbf{d} = [d_1, d_2, d_3]^T$, the Young's modulus is
\begin{equation}
\label{eq: directional E}
\begin{aligned}
    \dfrac{1}{E(\mathbf{d})} &= S_{11} - 2\left(S_{11} - S_{12} - \dfrac{S_{44}}{2}\right)\Gamma(\mathbf{d}) = \dfrac{1}{E} - \dfrac{A_z - 1}{G}\,\Gamma(\mathbf{d}), \\
    \Gamma(\mathbf{d}) &= d_1^2 d_2^2 + d_2^2 d_3^2 + d_3^2 d_1^2,
\end{aligned}
\end{equation}
where $\Gamma$ ranges from zero along the cube axes to $1/3$ along the body diagonals. The extreme values are therefore ${E_{[100]}} = E$ and ${E_{[111]}} = \left[ 1/E - (A_z - 1)/(3G) \right]^{-1}$.

Similarly, for a shear between $\mathbf{d}$ and a perpendicular unit vector $\mathbf{m} = [m_1, m_2, m_3]^T$, the shear modulus is
\begin{equation}
\label{eq: directional G}
\begin{gathered}
    \dfrac{1}{G(\mathbf{d}, \mathbf{m})} = S_{44} + 4\left(S_{11} - S_{12} - \dfrac{S_{44}}{2}\right)\Lambda(\mathbf{d}, \mathbf{m}) = \dfrac{1 + 2(A_z - 1)\,\Lambda(\mathbf{d}, \mathbf{m})}{G}, \\
    \Lambda(\mathbf{d}, \mathbf{m}) = d_1^2 m_1^2 + d_2^2 m_2^2 + d_3^2 m_3^2,
\end{gathered}
\end{equation}
where $\Lambda$ ranges from zero, when $\mathbf{d}$ is along a cube axis, to $1/2$, when $\mathbf{d}$ and $\mathbf{m}$ are along two perpendicular face diagonals. The shear modulus therefore lies between $G$ and $G/A_z = (C_{11} - C_{12})/2$. \Cref{eq: directional E,eq: directional G} show that $E$, $G$, and $A_z$ fully describe the orientational behavior.

\subsection{Normalized properties and physical bounds}
\label{subsec: normalized}
In this work, the parent material is assumed to be isotropic and linear elastic, with Young's modulus $E_s$, Poisson's ratio $\nu_s$, shear modulus $G_s = E_s/[2(1+\nu_s)]$, bulk modulus $K_s = E_s/[3(1-2\nu_s)]$, and stiffness matrix $\CC_s$. Because the unit-cell problem is linear and the void phase carries no stiffness, the homogenized stiffness of a given TPMS type scales linearly with $E_s$:
\begin{equation}
\label{eq: scaling}
    \CC(\rho^*, \nu_s; E_s) = E_s \, \hat{\CC}(\rho^*, \nu_s).
\end{equation}

Consequently, the normalized moduli
\begin{equation}
\label{eq: normalized moduli}
    E^* = \dfrac{E}{E_s}, \qquad G^* = \dfrac{G}{G_s}, \qquad K^* = \dfrac{K}{K_s},
\end{equation}
and the Poisson's ratio of the TPMS, which is denoted $\nu^*$ hereafter to distinguish it from that of the parent material, and the Zener index $A_z$ depend only on $\rho^*$ and $\nu_s$. This is why $E_s = 1$ can be used in all FEA computations without loss of generality, and why the closed-form expressions derived in \cref{subsec: Step 3} have $\rho^*$ and $\nu_s$ as their only arguments. Combining \cref{eq: Homo,eq: Az,eq: normalized moduli} expresses the normalized bulk modulus and the Zener index in terms of $E^*$, $G^*$, and $\nu^*$ as:
\begin{equation}
\label{eq: derived K Az}
    K^* = E^* \, \dfrac{1 - 2\nu_s}{1 - 2\nu^*}, \qquad A_z = \dfrac{1 + \nu^*}{1 + \nu_s} \, \dfrac{G^*}{E^*}.
\end{equation}

Furthermore, the normalized properties are subject to three physical constraints, which the formulation step uses to keep the fitted expressions admissible. First, a cell with $\rho^* = 1$ is the parent material itself, so that $E^* = G^* = K^* = 1$, $\nu^* = \nu_s$, and $A_z = 1$ at full density. Second, the strain energy stored in a porous cell under any uniform strain cannot exceed that of the parent material weighted by its volume fraction, which is the Voigt bound $\CC \preceq \rho^* \CC_s$ in the sense of quadratic forms \citep{Deng21_SoapFilm,Zhang25_AsymptoticAnalysis}. In other words, this implies $E^* \leq \rho^*$, $G^* \leq \rho^*$, and $K^* \leq \rho^*$. For the same reason, the stiffness matrix cannot decrease when solid is added to the cell, i.e., $\CC(\rho^*_a) \preceq \CC(\rho^*_b)$ for $\rho^*_a \leq \rho^*_b$, which implies that $E^*$, $G^*$, and $K^*$ increase monotonically with $\rho^*$. Third, the stiffness matrix must be positive definite. Its eigenvalues, $C_{11} + 2C_{12} = 3K$, $C_{11} - C_{12} = E/(1+\nu)$, and $C_{44} = G$, are all positive if and only if $E > 0$, $G > 0$, and $-1 < \nu < 1/2$.

\section{FEA-based unified homogenization framework}
\label{sec: Homogenization}
\begin{figure}[!ht]
    \centering
    \includegraphics[width=\textwidth]{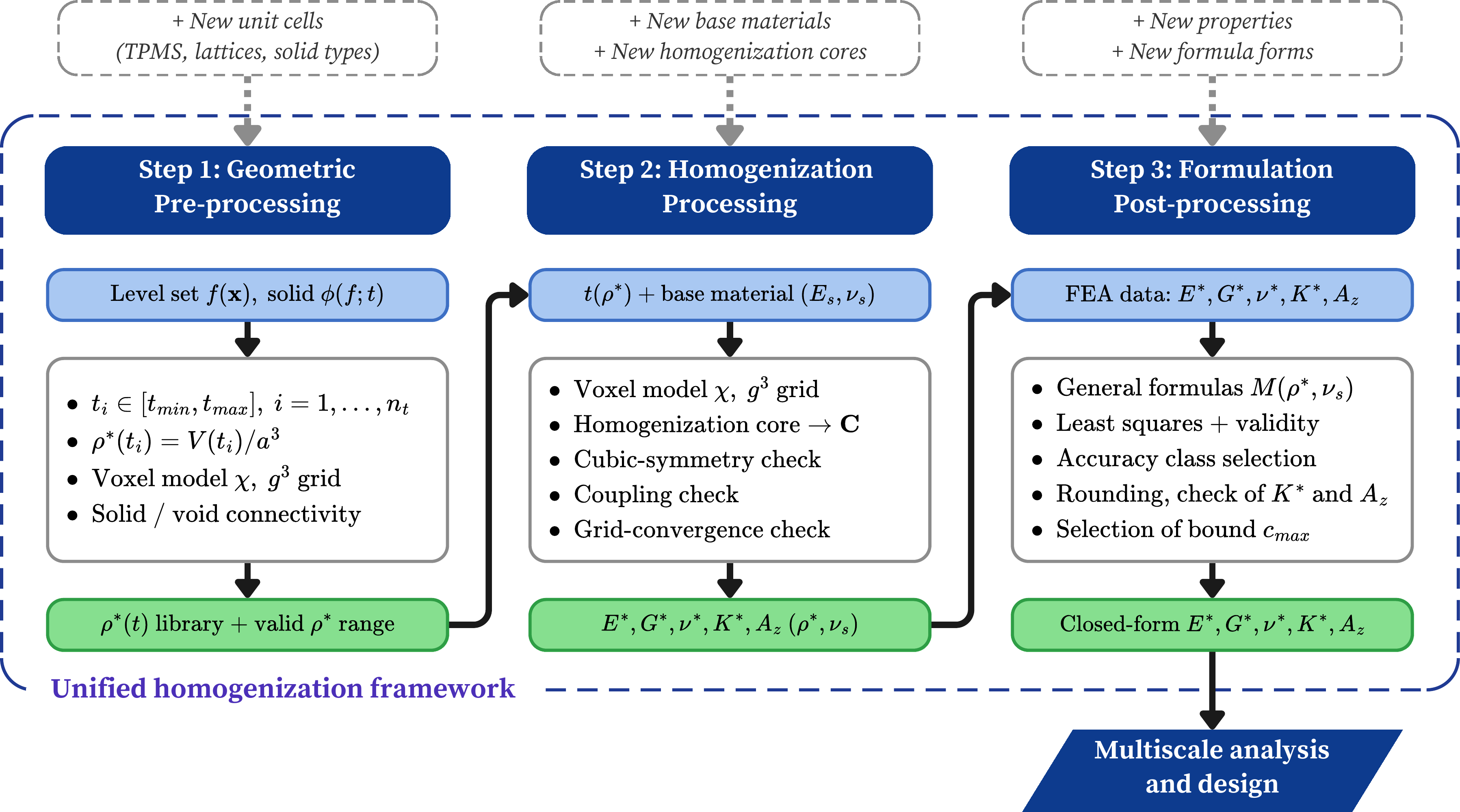}
    \caption{Overview of the unified homogenization framework for cubic-symmetric TPMS metamaterials: Step 1, geometric pre-processing; Step 2, homogenization processing; and Step 3, formulation post-processing. The dashed boxes at the top indicate where each step can be extended independently of the others.}
    \label{fig: flowchart overview}
\end{figure}

The proposed framework is summarized in \cref{fig: flowchart overview}, It consists of three steps executed in sequence, shown as the three columns of the flowchart: Geometric pre-processing (Step 1), Homogenization processing (Step 2), and Formulation post-processing (Step 3).
\begin{itemize}
    \item \textbf{Step 1} starts from the implicit function $f$ of a TPMS type and from the construction of its solid phase, $\phi(f;t) \leq 0$. It sweeps the level-set parameter $t$, evaluates the relative density $\rho^*(t)$, builds a voxel model of the cell, and checks whether the solid and void phases are connected across the cell. Its output is the $t$--$\rho^*$ library of the type together with the range of $\rho^*$ in which the sheet is connected. 
    \item \textbf{Step 2} uses this library to find the level-set value $t(\rho^*)$ of a target density and combines it with the elastic constants $(E_s, \nu_s)$ of the parent material. It computes the homogenized stiffness matrix $\CC$ on a voxel model with a homogenization core and accepts the result only after a cubic-symmetry check, a coupling check, and a grid-convergence check. Its output is the set of FEA values of $E^*$, $G^*$, $\nu^*$, $K^*$, and $A_z$ as functions of $(\rho^*, \nu_s)$. 
    \item \textbf{Step 3} fits general formulas $M(\rho^*, \nu_s)$ to these FEA data by linear and/or constrained least squares, keeps only the physically valid candidates, selects one formula per property by an accuracy class index based on thresholds of the fitting metrics, and checks the derived $K^*$ and $A_z$ against the FEA data. The constrained fit makes every formula strictly satisfy the conditions of the Voigt bound at both ends of the density range. The selection is repeated for an increasing bound on the coefficients, which are rounded as they are printed, and the bound that gives the most accurate derived $K^*$ and $A_z$ is kept. Its output, the closed-form $E^*$, $G^*$, $\nu^*$, $K^*$, and $A_z$, is what multiscale analysis and design require from the unit cell.
\end{itemize}

Notably, because the three steps communicate only through their outputs, each of them can be extended without modifying the others, as indicated by the dashed boxes at the top of \cref{fig: flowchart overview}. New unit cells, such as other TPMS, lattices, or other solid constructions, enter Step 1 through their implicit function and the definition of their solid phase. New parent materials and other homogenization cores, for example, a solver based on a different discretization, enter Step 2. New effective properties and other formula forms enter Step 3. The framework is therefore not specific to the 26 sheet-based TPMS considered here.

Whereas most studies on homogenized TPMS properties focus on a few topologies (mainly P, D, G, and I-WP) for a single parent material using fixed mesh settings and simple power-law fits $E^* = C(\rho^*)^n$ \citep{Lee17_StiffnessYield, Lu19_AnisotropicElastic, Abueidda19_MechanicalProperties, Fisher23_CatalogTriply, Mele25_HomogenizationArtificial, Wang26_PretrainingfinetuningComputational}, the framework in \cref{fig: flowchart overview} evaluates all 26 implicit cubic TPMS on an equal footing under identical settings. By explicitly incorporating the parent Poisson's ratio via \cref{eq: scaling}, each formula can be applied to any isotropic parent material and is explicitly constrained to reproduce the fully solid limit, to reduce to a Gibson--Ashby power law at low density \citep{Gibson97_CellularSolids}, and to obey the Voigt bound and positive definiteness of \cref{subsec: normalized}. While previous fits are judged solely by error metrics, every candidate formula here must also be physically valid beyond the data grid to ensure $E^*$, $G^*$, and the derived $K^*$ remain (i) positive, (ii) below the Voigt bound, and (iii) increasing with $\rho^*$, and (iv) $\nu^*$ must keep the stiffness positive definite. Finally, fitting only $E^*$, $G^*$, and $\nu^*$ and deriving $K^*$, $A_z$, and $\CC$ via exact cubic relations guarantees a valid cubic material and provides an independent check against the FEA data.

The detailed flowcharts of the three steps, \cref{fig: flowchart step 1,fig: flowchart step 2,fig: flowchart step 3}, share a common layout. The inputs are listed at the top. The operations performed for each case are enclosed in a dashed loop and grouped into Substeps labelled (a), (b), and so on, and the outputs passed to the next step are listed on the right. The parameter values used in this work are collected in the box at the bottom of each flowchart. They are settings of the present study rather than parts of the framework. The following subsections describe each step in the order of its flowchart, and Substep (a) of Step 1 is referred to as (1a), and so on.

\subsection{Step 1: Geometric pre-processing}
\label{subsec: Step 1}

\begin{figure}[!ht]
    \centering
    \includegraphics[width=\textwidth]{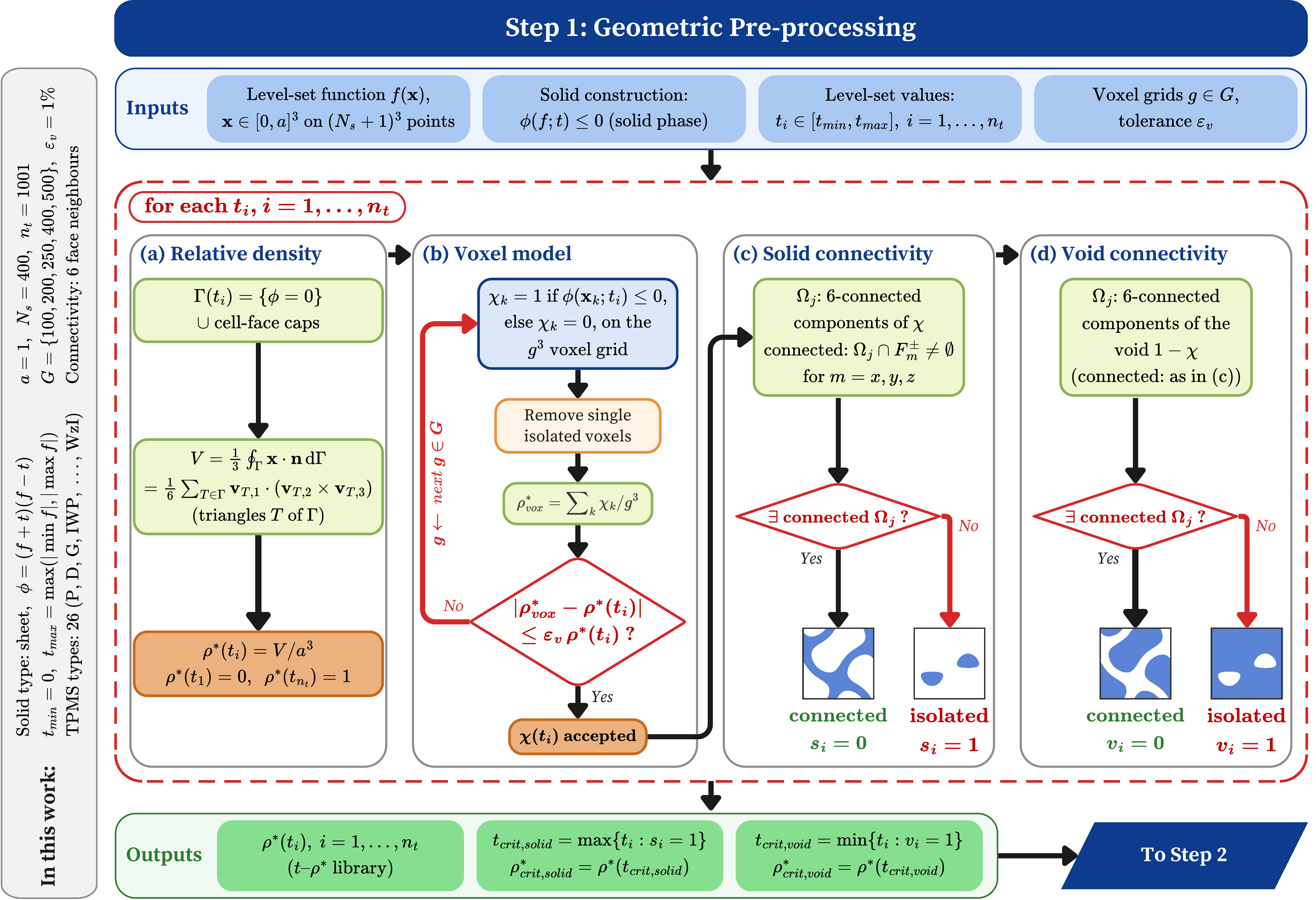}
    \caption{Step 1, geometric pre-processing: for each level-set value $t_i$, (a) relative density from the triangulated sheet, (b) voxel model checked against the exact density, (c) solid connectivity, and (d) void connectivity, which give the $t$--$\rho^*$ library and the critical densities of the TPMS type.}
    \label{fig: flowchart step 1}
\end{figure}

The first step builds, once for each TPMS type, the relationship between the level-set parameter $t$ and the relative density $\rho^*$, and determines the range of densities in which the sheet forms a connected solid (see \cref{fig: flowchart step 1}). Its inputs are the implicit function $f(\mathbf{x})$, sampled at $(N_s + 1)^3$ points of the unit cell, the construction of the solid phase, $\phi(f;t) \leq 0$, the level-set values to be analyzed, and a set of voxel grids $G$ with a tolerance $\varepsilon_v$. For the sheet-based TPMS of \cref{eq: sheet solid}, $t_{min} = 0$ and $t_{max} = \max(|\min f|, |\max f|)$, evaluated with $N_s = 400$, and the interval $[t_{min}, t_{max}]$ is divided into $n_t$ equally spaced values,
\begin{equation}
\label{eq: t sweep}
    t_i = t_{min} + \dfrac{i - 1}{n_t - 1}\,(t_{max} - t_{min}), \qquad i = 1, \dots, n_t,
\end{equation}
with $n_t = 1001$. For each $t_i$, the four Substeps below are carried out.

\textit{Substep 1a: Relative density.} The boundary $\Gamma(t_i)$ of the solid phase is triangulated as the isosurface $\phi = 0$, closed by caps on the faces of the cell. The enclosed volume follows from the divergence theorem as a sum of signed tetrahedra,
\begin{equation}
\label{eq: volume divergence}
    V = \dfrac{1}{3} \oint_{\Gamma} \mathbf{x} \cdot \mathbf{n} \, \mathrm{d}\Gamma = \dfrac{1}{6} \sum_{T \in \Gamma} \mathbf{v}_{T,1} \cdot \left(\mathbf{v}_{T,2} \times \mathbf{v}_{T,3}\right), \qquad \rho^*(t_i) = \dfrac{V}{a^3},
\end{equation}
where $\mathbf{v}_{T,1}$, $\mathbf{v}_{T,2}$, and $\mathbf{v}_{T,3}$ are the vertices of the triangle $T$, ordered consistently with the outward normal $\mathbf{n}$. The end points of the sweep are known exactly, $\rho^*(t_1) = 0$ and $\rho^*(t_{n_t}) = 1$, and are not computed. Measuring the volume on the triangulated surface avoids the staircase error of voxel counting, which is largest for the thin walls of low-density cells, so the library is more accurate than the voxel models used afterwards.

\textit{Substep 1b: Voxel model.} The connectivity checks of Substeps 1c and 1d, as well as the homogenization of Step 2, operate on a voxel model of the cell. The cell is divided into $g^3$ cubic voxels, and voxel $k$ is solid when the level-set function is non-positive at its centre $\mathbf{x}_k$,
\begin{equation}
\label{eq: voxel}
    \chi_k = \begin{cases} 1 & \text{if } \phi(\mathbf{x}_k; t_i) \leq 0, \\ 0 & \text{otherwise}, \end{cases}
\end{equation}
which makes the voxel model exactly periodic. Single solid voxels with no solid face neighbour are numerical artefacts of the sampling and are removed. The voxel density $\rho^*_{vox} = \sum_k \chi_k / g^3$ is then compared with the exact value of Substep 1a. If $|\rho^*_{vox} - \rho^*(t_i)| \leq \varepsilon_v \, \rho^*(t_i)$, the model $\chi(t_i)$ is accepted; otherwise, the next, finer grid of $G$ is used. In this work, $G = \{100, 200, 250, 400, 500\}$ and $\varepsilon_v = 1\%$.

\textit{Substep 1c: Solid connectivity.} The solid voxels are grouped into 6-connected components $\Omega_j$, i.e., sets of voxels linked through shared faces. A component connects the cell in direction $m$ if it touches both faces normal to that direction, $\Omega_j \cap F_m^- \neq \emptyset$ and $\Omega_j \cap F_m^+ \neq \emptyset$, and it is called connected if it does so for $m = x$, $y$, and $z$. If at least one connected component exists, the solid phase is connected ($s_i = 0$); otherwise, it is isolated ($s_i = 1$). An isolated solid cannot transmit load from one face of the cell to the opposite one, so its effective stiffness vanishes, and such densities are excluded from Step 2.

\textit{Substep 1d: Void connectivity.} The same analysis is applied to the void phase $1 - \chi$, which gives $v_i = 0$ if the void is connected across the cell and $v_i = 1$ if it is isolated. An isolated void corresponds to closed pores, which matters for applications that require fluid flow through the material and for the removal of unfused powder or uncured resin after additive manufacturing.

The outputs of Step 1 are the $t$--$\rho^*$ library, $\rho^*(t_i)$ for $i = 1, \dots, n_t$, and the critical values at which each phase becomes isolated:
\begin{equation}
\label{eq: critical values}
\begin{aligned}
    t_{crit,solid} &= \max\{ t_i : s_i = 1 \}, & \rho^*_{crit,solid} &= \rho^*(t_{crit,solid}), \\
    t_{crit,void}  &= \min\{ t_i : v_i = 1 \}, & \rho^*_{crit,void}  &= \rho^*(t_{crit,void}).
\end{aligned}
\end{equation}
Since these outputs depend only on the geometry, Step 1 is run once per TPMS type and its results are reused for every grid and every parent material in Step 2.

\subsection{Step 2: Homogenization processing}
\label{subsec: Step 2}

\begin{figure}[!ht]
    \centering
    \includegraphics[width=\textwidth]{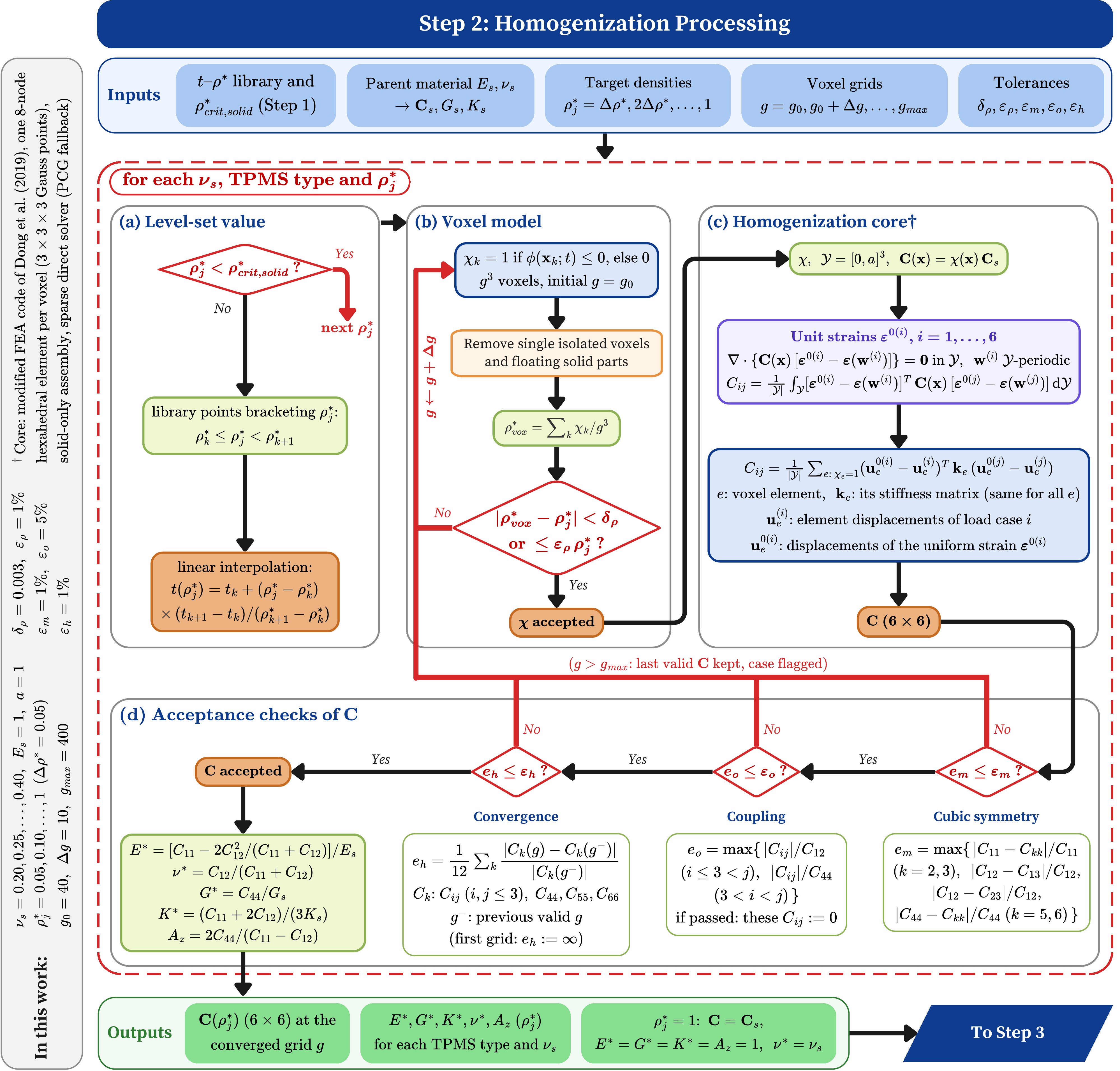}
    \caption{Step 2, homogenization processing: for each parent material, TPMS type, and target density, (a) level-set value from the library of Step 1, (b) voxel model checked against the target density, (c) homogenization core, and (d) acceptance checks of the stiffness matrix, with grid refinement until all checks are passed.}
    \label{fig: flowchart step 2}
\end{figure}

The second step computes the homogenized stiffness matrix of each TPMS type for prescribed pairs $(\rho^*, \nu_s)$ (see \cref{fig: flowchart step 2}). Its inputs are the $t$--$\rho^*$ library and $\rho^*_{crit,solid}$ from Step 1, the parent material $(E_s, \nu_s)$ with the associated $\CC_s$, $G_s$, and $K_s$, the target densities $\rho^*_j = \Delta\rho^*, 2\Delta\rho^*, \dots, 1$, the sequence of voxel grids $g = g_0, g_0 + \Delta g, \dots, g_{max}$, and the tolerances of the acceptance checks. In this work, $\Delta\rho^* = 0.05$, so that each type is analyzed at 20 densities between 0.05 and 1, the lower limit reflecting the practical limits of fabrication; five parent materials are considered, with $\nu_s = 0.20$, $0.25$, $0.30$, $0.35$, and $0.40$ and $E_s = 1$ by virtue of \cref{eq: scaling}; and the grids range from $g_0 = 40$ to $g_{max} = 400$ in steps of $\Delta g = 10$. This gives 100 cases per TPMS type and 2,600 cases in total, each processed by the four Substeps below.

\textit{Substep 2a: Level-set value.} If the target density lies below the critical density of the solid, $\rho^*_j < \rho^*_{crit,solid}$, the case is skipped, because the solid is not connected across the cell. Otherwise, the level-set value is obtained by linear interpolation between the two library points that bracket the target,
\begin{equation}
\label{eq: t interpolation}
    t(\rho^*_j) = t_k + (\rho^*_j - \rho^*_k)\, \dfrac{t_{k+1} - t_k}{\rho^*_{k+1} - \rho^*_k}, \qquad \rho^*_k \leq \rho^*_j < \rho^*_{k+1}.
\end{equation}
With 1001 library points, the interpolation error is negligible compared with the density tolerance of (2b).

\textit{Substep 2b: Voxel model.} The voxel model is built with \cref{eq: voxel} on a $g^3$ grid, starting from $g = g_0$, and single isolated solid voxels are removed as in (1b). Solid parts that float inside the cell, i.e., that are not connected to their own periodic images and therefore carry no load, are removed as well, whereas all parts connected through the periodic cell are kept. Here, two solid voxels are connected if they share a face, an edge, or a corner, also across opposite faces of the cell, since such voxels share nodes in the finite element model of Substep 2c. The model is accepted if its density matches the target, i.e., if $|\rho^*_{vox} - \rho^*_j| < \delta_\rho$ or $|\rho^*_{vox} - \rho^*_j| \leq \varepsilon_\rho \, \rho^*_j$, with $\delta_\rho = 0.003$ and $\varepsilon_\rho = 1\%$. The absolute criterion governs at low densities, where a relative criterion would require very fine grids to resolve the thin walls, and the relative criterion governs at high densities. If neither is met, the grid is refined, $g \leftarrow g + \Delta g$.

\textit{Substep 2c: Homogenization core.} The accepted voxel model defines a heterogeneous stiffness field $\CC(\mathbf{x}) = \chi(\mathbf{x}) \, \CC_s$ over the unit cell $\mathcal{Y}$. For each of the six unit macroscopic strains $\varepsilonbold^{0(i)}$, $i = 1, \dots, 6$, i.e., the columns of the $6 \times 6$ identity matrix, a $\mathcal{Y}$-periodic displacement fluctuation $\mathbf{w}^{(i)}$ is found from the cell problem
\begin{equation}
\label{eq: cell problem}
    \nabla \cdot \left\{ \CC(\mathbf{x}) \left[ \varepsilonbold^{0(i)} - \varepsilonbold(\mathbf{w}^{(i)}) \right] \right\} = \mathbf{0} \quad \text{in } \mathcal{Y}, \qquad \mathbf{w}^{(i)} \ \mathcal{Y}\text{-periodic},
\end{equation}
and the homogenized stiffness constants are the volume averages of the corresponding strain energies \citep{Andreassen14_HowDetermine,Dong19_149Line}:
\begin{equation}
\label{eq: homogenization}
    C_{ij} = \dfrac{1}{|\mathcal{Y}|} \int_{\mathcal{Y}} \left[ \varepsilonbold^{0(i)} - \varepsilonbold(\mathbf{w}^{(i)}) \right]^T \CC(\mathbf{x}) \left[ \varepsilonbold^{0(j)} - \varepsilonbold(\mathbf{w}^{(j)}) \right] \mathrm{d}\mathcal{Y}, \qquad i, j = 1, \dots, 6.
\end{equation}

The core used in this work is a modified version of the FEA code of \citet{Dong19_149Line}. Each voxel is one 8-node trilinear hexahedral element, so that the element stiffness matrix $\mathbf{k}_e$ is identical for all elements and is computed once with $3 \times 3 \times 3$ Gauss points. Void elements carry no stiffness and are not assembled, which reduces the size of the system at low density. Periodicity is imposed by assigning the same degrees of freedom to the nodes on opposite faces of the cell. One solid node of each solid part is also fixed to remove its rigid-body translation. For a part connected through the cell in one direction only, i.e., a rod, one more degree of freedom is fixed to remove its rotation about the rod axis, which periodicity leaves free. The six load cases are solved with a sparse direct solver, with the preconditioned conjugate gradient method as a fallback when the direct solver exceeds the available memory, and \cref{eq: homogenization} is evaluated element by element as
\begin{equation}
\label{eq: homogenization discrete}
    C_{ij} = \dfrac{1}{|\mathcal{Y}|} \sum_{e:\, \chi_e = 1} \left(\mathbf{u}_e^{0(i)} - \mathbf{u}_e^{(i)}\right)^T \mathbf{k}_e \left(\mathbf{u}_e^{0(j)} - \mathbf{u}_e^{(j)}\right),
\end{equation}
where $\mathbf{u}_e^{(i)}$ is the element displacement vector of load case $i$ and $\mathbf{u}_e^{0(i)}$ is the element displacement that produces the uniform strain $\varepsilonbold^{0(i)}$. The core is the only part of Step 2 that depends on the discretization, and it can be replaced by another solver without changing the other Substeps.

\textit{Substep 2d: Acceptance checks of $\CC$.} A computed matrix is accepted only if it passes three checks in sequence. The cubic-symmetry check measures how far the main entries deviate from the pattern of \cref{eq: CC},
\begin{equation}
\label{eq: cubic gate}
\begin{aligned}
    e_m = \max\Biggl\{ & \dfrac{|C_{11} - C_{kk}|}{C_{11}} \; (k = 2, 3), \; \dfrac{|C_{12} - C_{13}|}{C_{12}}, \\
    & \dfrac{|C_{12} - C_{23}|}{C_{12}}, \; \dfrac{|C_{44} - C_{kk}|}{C_{44}} \; (k = 5, 6) \Biggr\} \leq \varepsilon_m.
\end{aligned}
\end{equation}

The coupling check measures the entries that should vanish for a cubic material, i.e., the normal--shear and shear--shear couplings,
\begin{equation}
\label{eq: coupling gate}
    e_o = \max\left\{ \dfrac{|C_{ij}|}{C_{12}} \; (i \leq 3 < j), \; \dfrac{|C_{ij}|}{C_{44}} \; (3 < i < j) \right\} \leq \varepsilon_o,
\end{equation}
and, once it is passed, these couplings are set to zero. The convergence check compares the matrix with the one obtained on the previous valid grid $g^-$ through the mean relative change of its 12 non-zero entries,
\begin{equation}
\label{eq: convergence gate}
    e_h = \dfrac{1}{12} \sum_{k} \dfrac{\left| C_k(g) - C_k(g^-) \right|}{\left| C_k(g^-) \right|} \leq \varepsilon_h,
\end{equation}
where $C_k$ runs over $C_{ij}$ with $i, j \leq 3$ and over $C_{44}$, $C_{55}$, and $C_{66}$, and $e_h$ is set to infinity on the first valid grid so that at least two grids are always compared. In this work, $\varepsilon_m = 1\%$, $\varepsilon_o = 5\%$, and $\varepsilon_h = 1\%$. 

If any check fails, the grid is refined, $g \leftarrow g + \Delta g$, and the procedure returns to (2b). Thin walls at low density thus automatically receive finer grids than thick walls at high density, without a resolution fixed in advance. When all three checks are passed, the matrix is accepted, and $E^*$, $\nu^*$, $G^*$, $K^*$, and $A_z$ are computed from $C_{11}$, $C_{12}$, and $C_{44}$ with \cref{eq: Homo,eq: Az,eq: normalized moduli}. If no grid up to $g_{max}$ satisfies the checks, the last valid matrix is kept and the case is flagged, so that the quality of every data point remains traceable.

The outputs of Step 2 are the accepted matrices $\CC(\rho^*_j)$ with their converged grid sizes, and the FEA values of $E^*$, $G^*$, $K^*$, $\nu^*$, and $A_z$ for each TPMS type and each $\nu_s$. At $\rho^*_j = 1$, the cell is fully solid, so that $\CC = \CC_s$, $E^* = G^* = K^* = A_z = 1$, and $\nu^* = \nu_s$ without computation.

\subsection{Step 3: Formulation post-processing}
\label{subsec: Step 3}

\begin{figure}[!htp]
    \centering
    \includegraphics[width=\textwidth]{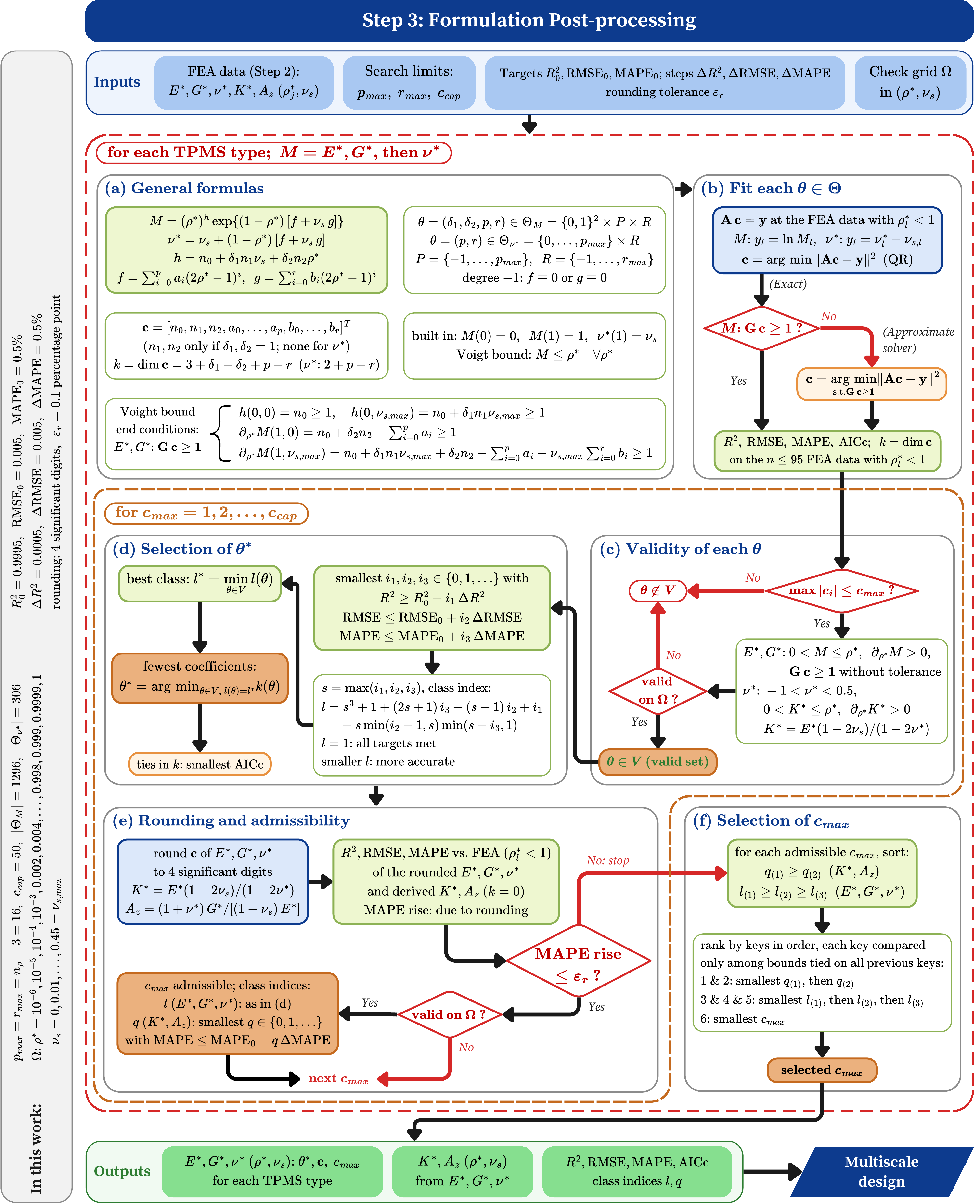}
    \caption{Step 3, formulation post-processing: for each TPMS type and property, (a) general formulas and candidate sets, (b) linear least-squares fit of each candidate, (c) physical validity of each candidate, including the derived $K^*$ for $\nu^*$, (d) selection of the formula by its accuracy class index, (e) rounding of the coefficients for each bound $c_{max}$, with the check of the derived $K^*$ and $A_z$ against the FEA data and the admissibility of the bound, and (f) selection of the bound $c_{max}$.}
    \label{fig: flowchart step 3}
\end{figure}

The third step turns the FEA data of Step 2 into closed-form expressions (\cref{fig: flowchart step 3}). Its inputs are the FEA values of $E^*$, $G^*$, $\nu^*$, $K^*$, and $A_z$ at all $(\rho^*_j, \nu_s)$, the accuracy targets of the selection, the limits of the search, and a check grid $\Omega$ in the $(\rho^*, \nu_s)$ plane. For each TPMS type, one formula is selected for each fitted property $M$, first for $E^*$ and $G^*$ and then for $\nu^*$, because the validity check of $\nu^*$ uses the already selected $E^*$. All FEA data points of a property are fitted at once, so that the dependence on $\rho^*$ and on $\nu_s$ is captured by a single expression.

\textit{Substep 3a: General formulas.} The normalized moduli and the Poisson's ratio are written as
\begin{equation}
\label{eq: formula general moduli}
    M(\rho^*, \nu_s) = (\rho^*)^{\,h(\rho^*, \nu_s)} \exp\Bigl\{ (1 - \rho^*) \bigl[ f(\rho^*) + \nu_s \, g(\rho^*) \bigr] \Bigr\}, \qquad M \in \{E^*, G^*\},
\end{equation}
\begin{equation}
\label{eq: formula general Poisson}
    \nu^*(\rho^*, \nu_s) = \nu_s + (1 - \rho^*) \bigl[ f(\rho^*) + \nu_s \, g(\rho^*) \bigr],
\end{equation}
with the exponent and the two polynomials
\begin{equation}
\label{eq: formula functions}
\begin{aligned}
    h(\rho^*, \nu_s) &= n_0 + \delta_1 n_1 \nu_s + \delta_2 n_2 \rho^*, \\
    f(\rho^*) &= \sum_{i=0}^{p} a_i (2\rho^* - 1)^i, \qquad
    g(\rho^*) = \sum_{i=0}^{r} b_i (2\rho^* - 1)^i,
\end{aligned}
\end{equation}
where $\delta_1, \delta_2 \in \{0, 1\}$ switch the optional exponent terms on or off, $p$ and $r$ are the polynomial degrees, and a polynomial is omitted, i.e., $f \equiv 0$ or $g \equiv 0$, when its degree is $-1$. 

Each property has its own functions, i.e., $h_E$, $f_E$, and $g_E$ for $E^*$, $h_G$, $f_G$, and $g_G$ for $G^*$, and $f_{\nu}$ and $g_{\nu}$ for $\nu^*$, which has no exponent $h$. The subscripts are omitted when the property is clear from the context. The exponent $h$ governs the scaling with the density, $f$ describes how the property departs from this scaling for $\nu_s = 0$, and $g$ describes the effect of the Poisson's ratio of the parent material. The selected formulas are therefore reported as the three functions $h$, $f$, and $g$ of each property. These forms are constructed so that the physical constraints of \cref{subsec: normalized} are built in. At $\rho^* = 1$, $(\rho^*)^{h} = 1$ and the factor $1 - \rho^*$ vanishes, so $M(1, \nu_s) = 1$ and $\nu^*(1, \nu_s) = \nu_s$ exactly. As $\rho^* \to 0$, $2\rho^* - 1 \to -1$ and $\rho^* \ln \rho^* \to 0$, and \cref{eq: formula general moduli} reduces to
\begin{equation}
\label{eq: low density limit}
\begin{aligned}
    M &\approx C_0(\nu_s) \, (\rho^*)^{\,n_0 + \delta_1 n_1 \nu_s}, \\
    C_0(\nu_s) &= \exp\bigl[ f(0) + \nu_s \, g(0) \bigr] = \exp\left[ \sum_{i=0}^{p} a_i (-1)^i + \nu_s \sum_{i=0}^{r} b_i (-1)^i \right],
\end{aligned}
\end{equation}
which is a power law of the Gibson--Ashby type \citep{Gibson97_CellularSolids} whose prefactor and exponent depend on the parent material. An exponent close to one indicates a stretching-dominated response and an exponent close to two a bending-dominated response, while the Voigt bound $M \leq \rho^*$ requires $n_0 + \delta_1 n_1 \nu_s \geq 1$. Writing the polynomials in $2\rho^* - 1 \in [-1, 1]$ rather than in $\rho^* \in [0, 1]$ keeps the fitting problem well conditioned at high degrees, and the exponential form of $M$ keeps it positive.

Although \cref{eq: formula general moduli} is nonlinear in $\rho^*$ and $\nu_s$, it becomes linear in its coefficients once its logarithm is taken,
\begin{equation}
\label{eq: ln M}
\begin{aligned}
    \ln M &= h \ln \rho^* + (1 - \rho^*)\bigl[ f + \nu_s \, g \bigr] \\
          &= n_0 \ln \rho^* + \delta_1 n_1 \nu_s \ln \rho^* + \delta_2 n_2 \rho^* \ln \rho^* \\
          &\quad + \sum_{i=0}^{p} a_i \, (1 - \rho^*) (2\rho^* - 1)^i + \sum_{i=0}^{r} b_i \, (1 - \rho^*) \, \nu_s (2\rho^* - 1)^i,
\end{aligned}
\end{equation}
and \cref{eq: formula general Poisson} is already linear in its coefficients,
\begin{equation}
\label{eq: nu linear}
    \nu^* - \nu_s = \sum_{i=0}^{p} a_i \, (1 - \rho^*) (2\rho^* - 1)^i + \sum_{i=0}^{r} b_i \, (1 - \rho^*) \, \nu_s (2\rho^* - 1)^i.
\end{equation}

Each right-hand side is a sum of known functions of $(\rho^*, \nu_s)$, such as $\ln \rho^*$, $\nu_s \ln \rho^*$, $\rho^* \ln \rho^*$, and $(1 - \rho^*)(2\rho^* - 1)^i$, weighted by the unknown coefficients. A formula is therefore defined by two kinds of unknowns, which are determined in different ways. The first kind are its \textit{hyperparameters}, $\theta = (\delta_1, \delta_2, p, r)$ for $E^*$ and $G^*$ and $\theta = (p, r)$ for $\nu^*$. They are discrete choices of the terms present in the formula and of the degrees of its polynomials, which cannot be obtained by fitting and are selected by the procedure itself in Substep 3d. The second kind are its \textit{coefficients}, i.e., for a given $\theta$, the real numbers
\begin{equation}
\label{eq: coefficients}
\begin{aligned}
    \mathbf{c} &= \bigl[ n_0, \, n_1, \, n_2, \, a_0, \dots, a_p, \, b_0, \dots, b_r \bigr]^T & & \text{for } E^*, G^*, \\
    \mathbf{c} &= \bigl[ a_0, \dots, a_p, \, b_0, \dots, b_r \bigr]^T & & \text{for } \nu^*,
\end{aligned}
\end{equation}
that weight its terms, which are computed automatically by solving a system of linear equations under linear conditions in Substep 3b. In \cref{eq: coefficients}, $n_1$ and $n_2$ are present only if $\delta_1 = 1$ and $\delta_2 = 1$, respectively. 

The number of coefficients is thus $k = \dim \mathbf{c} = 3 + \delta_1 + \delta_2 + p + r$ for the moduli and $k = 2 + p + r$ for the Poisson's ratio. For $\nu^*$, the polynomial $f$ is always kept, i.e., $p \geq 0$. Since $\nu^*$ has no exponent $h$, omitting $f$ would leave $\nu^* = \nu_s [1 + (1 - \rho^*) g(\rho^*)]$, which is proportional to $\nu_s$ and therefore cannot describe the lateral deformation caused by the geometry of the cell itself. The largest degrees $p_{max}$ and $r_{max}$ limit the search. They follow from the number of data, as shown in Substep 3b, and they only need to be high enough not to restrict the selection of Substep 3d, which favors the fewest coefficients. The candidate forms are
\begin{equation}
\label{eq: candidate sets}
\begin{aligned}
    \Theta_M &= \{0, 1\}^2 \times P \times R, & \Theta_{\nu^*} &= \{0, \dots, p_{max}\} \times R, \\
    P &= \{-1, \dots, p_{max}\}, & R &= \{-1, \dots, r_{max}\}.
\end{aligned}
\end{equation}
For each modulus, $\delta_1$ and $\delta_2$ take two values each, and $p$ and $r$ take the $p_{max} + 2$ and $r_{max} + 2$ values of $P$ and $R$, which gives $4(p_{max} + 2)(r_{max} + 2)$ candidates. For the Poisson's ratio, $p$ starts from 0 and takes only $p_{max} + 1$ values, which gives $(p_{max} + 1)(r_{max} + 2)$ candidates.

\textit{Substep 3b: Linear and constrained least-squares fit of each candidate.} For a candidate $\theta$, \cref{eq: ln M} or \cref{eq: nu linear} is written at the $N$ FEA data points with $\rho^*_l < 1$, $l = 1, \dots, N$, since the formulas are exact at $\rho^* = 1$. This gives $N$ linear equations in the $k$ coefficients,
\begin{equation}
\label{eq: linear system}
    \mathbf{A} \, \mathbf{c} = \mathbf{y},
\end{equation}
where, with $u_l = 2\rho^*_l - 1$ and $s_l = 1 - \rho^*_l$, the $l$-th row of the matrix $\mathbf{A} \in \mathbb{R}^{N \times k}$ and the $l$-th entry of the vector $\mathbf{y}$ are
\begin{equation}
\label{eq: linear system rows}
\begin{aligned}
    E^*, G^*: & \quad \mathbf{A}_{l} = \bigl[ \ln \rho^*_l, \, \nu_{s,l} \ln \rho^*_l, \, \rho^*_l \ln \rho^*_l, \, s_l u_l^0, \dots, s_l u_l^p, \\
    & \qquad\qquad s_l \nu_{s,l} u_l^0, \dots, s_l \nu_{s,l} u_l^r \bigr], & y_l &= \ln M_l, \\
    \nu^*: & \quad \mathbf{A}_{l} = \bigl[ s_l u_l^0, \dots, s_l u_l^p, \, s_l \nu_{s,l} u_l^0, \dots, s_l \nu_{s,l} u_l^r \bigr], & y_l &= \nu^*_l - \nu_{s,l},
\end{aligned}
\end{equation}
in which the second and third entries of the first row are present only if $\delta_1 = 1$ and $\delta_2 = 1$, and $(\rho^*_l, \nu_{s,l}, M_l)$ and $(\rho^*_l, \nu_{s,l}, \nu^*_l)$ are the FEA data. Since $N$, up to 95, exceeds $k$, the system is overdetermined and is solved in the least-squares sense,
\begin{equation}
\label{eq: least squares}
    \mathbf{c} = \arg\min_{\mathbf{c}} \, \bigl\| \mathbf{A} \mathbf{c} - \mathbf{y} \bigr\|^2
    \quad \Longleftrightarrow \quad
    \mathbf{A}^T \mathbf{A} \, \mathbf{c} = \mathbf{A}^T \mathbf{y},
\end{equation}
which, with the rows of \cref{eq: linear system rows}, is the same as fitting the formulas themselves,
\begin{equation}
\label{eq: objective}
\begin{aligned}
    E^*, G^*: & \quad \min_{\mathbf{c}} \, \sum_{l=1}^{N} \bigl[ \ln M(\rho^*_l, \nu_{s,l}; \mathbf{c}) - \ln M_l \bigr]^2, \\
    \nu^*: & \quad \min_{\mathbf{c}} \, \sum_{l=1}^{N} \bigl[ \nu^*(\rho^*_l, \nu_{s,l}; \mathbf{c}) - \nu^*_l \bigr]^2.
\end{aligned}
\end{equation}

The normal equations of \cref{eq: least squares} are solved through the QR factorization $\mathbf{A} = \mathbf{Q}\mathbf{R}$, as $\mathbf{R} \mathbf{c} = \mathbf{Q}^T \mathbf{y}$, which avoids squaring the condition number of $\mathbf{A}$. As the columns of $\mathbf{A}$ are linearly independent functions of the data, $\mathbf{A}$ has full column rank, and the solution is unique, provided that the number $n_\rho$ of distinct densities $\rho^*_l < 1$ in the data is at least $p + 3$. Indeed, $\ln \rho^*$, $\rho^* \ln \rho^*$, and the $p + 1$ terms $(1 - \rho^*)(2\rho^* - 1)^i$ of $f$ are $p + 3$ functions of $\rho^*$ alone, and $g$ adds at most $r + 2$ such functions multiplied by $\nu_s$. The largest degrees are therefore set from the data as $p_{max} = r_{max} = n_\rho - 3 = 16$, with the $n_\rho = 19$ relative densities $\rho^* = 0.05, 0.10, \dots, 0.95$ of Step 2. When it satisfies the end conditions given below, the solution is obtained in a single step, without a starting point, iterations, or the risk of converging to a local minimum, as a nonlinear regression of $M$ itself would require. This is what makes it affordable to fit every candidate of $\Theta$. Fitting the logarithm of the moduli minimizes their relative error, since $\Delta \ln M \approx \Delta M / M$, which gives the low-density data, whose moduli are two to three orders of magnitude smaller than those near full density, the same weight as the others.

Additionaly, the Voigt bound $M \leq \rho^*$ cannot be checked on a grid at the two ends of the density range, where $M$ and $\rho^*$ both tend to 0 or both equal 1. It is therefore imposed in the fit itself, through two necessary conditions. As $\rho^* \to 0$, the power law of \cref{eq: low density limit} stays below $\rho^*$ only if its exponent $h(0, \nu_s) = n_0 + \delta_1 n_1 \nu_s$ is at least 1. At $\rho^* = 1$, where $M = \rho^* = 1$, the bound holds just below full density only if the slope of $M$ is at least 1. Since $\ln \rho^* = 0$, $1 - \rho^* = 0$, and $2\rho^* - 1 = 1$ at $\rho^* = 1$, differentiating \cref{eq: ln M}, whose slope equals that of $M$ where $M = 1$, gives $\partial M / \partial \rho^* (1, \nu_s) = h(1, \nu_s) - f(1) - \nu_s \, g(1)$, with $f(1) = \sum_i a_i$ and $g(1) = \sum_i b_i$. Both conditions are linear in $\nu_s$, so that they hold for all $\nu_s \in [0, \nu_{s,max}]$ if they hold at $\nu_s = 0$ and at $\nu_s = \nu_{s,max} = 0.45$, the largest Poisson's ratio of the check grid $\Omega$ of Substep 3c. This gives four end conditions for $E^*$ and $G^*$,
\begin{equation}
\label{eq: end conditions}
\begin{aligned}
    & h(0, 0) = n_0 \geq 1, \qquad h(0, \nu_{s,max}) = n_0 + \delta_1 n_1 \nu_{s,max} \geq 1, \\
    & \dfrac{\partial M}{\partial \rho^*}(1, 0) = n_0 + \delta_2 n_2 - \sum_{i=0}^{p} a_i \geq 1, \\
    & \dfrac{\partial M}{\partial \rho^*}(1, \nu_{s,max}) = n_0 + \delta_1 n_1 \nu_{s,max} + \delta_2 n_2 - \sum_{i=0}^{p} a_i - \nu_{s,max} \sum_{i=0}^{r} b_i \geq 1,
\end{aligned}
\end{equation}
which are linear in the coefficients and are written together as $\mathbf{G} \mathbf{c} \geq \mathbf{1}$, with one row of $\mathbf{G} \in \mathbb{R}^{4 \times k}$ per condition. The Poisson's ratio has no such conditions. 

If the solution of \cref{eq: least squares} satisfies \cref{eq: end conditions}, it is also the exact solution of the constrained problem. Otherwise, the four conditions are imposed together, and the coefficients are obtained from the constrained least-squares problem
\begin{equation}
\label{eq: constrained least squares}
    \mathbf{c} = \arg\min_{\mathbf{c}} \, \bigl\| \mathbf{A} \mathbf{c} - \mathbf{y} \bigr\|^2 \quad \text{subject to} \quad \mathbf{G} \mathbf{c} \geq \mathbf{1}.
\end{equation}
Since $\mathbf{A}$ has full column rank, this problem is convex and has a unique solution. However, it is no longer solved in a single step by the QR factorization, but by an iterative solver of the interior-point type. Its solution is therefore not exact. It is an approximation within the tolerance of the solver and depends on this solver.

The accuracy of each candidate with $k = \dim \mathbf{c}$ coefficients is then measured on the data $y_l$ and the predictions $\hat{y}_l$ at the $n = N$ FEA data points of the fit, with $\rho^*_l < 1$ and $n \leq 95$, since the formulas are exact at $\rho^* = 1$, by
\begin{equation}
\label{eq: metrics}
\begin{gathered}
    R^2 = 1 - \dfrac{\sum_l (y_l - \hat{y}_l)^2}{\sum_l (y_l - \bar{y})^2}, \qquad
    \text{RMSE} = \sqrt{\dfrac{SSE}{n - k}}, \qquad
    \text{MAPE} = \dfrac{1}{n} \sum_{l=1}^{n} \left| \dfrac{y_l - \hat{y}_l}{y_l} \right|, \\[2mm]
    \text{AICc} = n \ln\left(\dfrac{SSE}{n}\right) + 2k + \dfrac{2k(k+1)}{n - k - 1}, \qquad SSE = \sum_l (y_l - \hat{y}_l)^2,
\end{gathered}
\end{equation}
where $\bar{y}$ is the mean of the data and AICc is the corrected Akaike information criterion, which penalizes the number of coefficients \citep{Cavanaugh19_AkaikeInformation}.

\textit{Substep 3c: Physical validity of each candidate.} The closed-form expressions reported for TPMS so far, whether power laws, polynomials, or piecewise functions, are accepted on the basis of fitting metrics alone. However, a good fit to the data does not guarantee a physically meaningful formula, especially between and beyond the data points. A candidate is therefore declared valid only if its coefficients are bounded, $\max_i |c_i| \leq c_{max}$, which excludes ill-conditioned fits, and if it satisfies the constraints of \cref{subsec: normalized} everywhere on the check grid $\Omega$:
\begin{align}
\label{eq: admissibility}
    & 0 < M \leq \rho^* \;\; \text{and} \;\; \dfrac{\partial M}{\partial \rho^*} > 0 && \text{for } M \in \{E^*, G^*\}, \\
\label{eq: admissibility Poisson}
    & \begin{aligned}
        & -1 < \nu^* < 0.5, \;\; 0 < K^* \leq \rho^*, \;\; \text{and} \;\; \dfrac{\partial K^*}{\partial \rho^*} > 0, \\
        & \text{with } K^* = E^* \, \dfrac{1 - 2\nu_s}{1 - 2\nu^*}
    \end{aligned} && \text{for } \nu^*,
\end{align}
where $E^*$ in \cref{eq: admissibility Poisson} is the formula already selected for the same TPMS type. 

In addition, the coefficients of $E^*$ and $G^*$ must satisfy the end conditions of \cref{eq: end conditions} exactly, without any tolerance, since the iterative solver of Substep 3b can meet them only up to its own tolerance. The bound $c_{max}$, in contrast, limits the complexity of the formulas and is not a physical constraint. It is therefore checked within a relative tolerance of $10^{-9}$, so that a coefficient placed by the iterative solver just inside an active end condition, e.g., $n_0 = 1 + 10^{-13}$ instead of $n_0 = 1$, does not exclude a formula at $c_{max} = 1$. The check of $K^*$ is necessary because $E^*$ and $\nu^*$ can each be valid while the bulk modulus derived from them is not. As $1 - 2\nu^*$ appears in the denominator, a slight overestimate of $\nu^*$ raises $K^*$ above its Voigt bound, particularly near full density, where $K^*$ is close to $\rho^*$, and an oscillation of $\nu^*$ can make $K^*$ decrease with the density. Once \cref{eq: admissibility,eq: admissibility Poisson} hold, $A_z = (1 + \nu^*) G^* / [(1 + \nu_s) E^*]$ is positive as well, and the three eigenvalues $3K$, $E/(1 + \nu)$, and $G$ of $\CC$ are positive. All five properties and the stiffness matrix derived from the selected formulas are thus physically admissible everywhere on $\Omega$, and not only at the data points. This requirement on the physical validity of $E^*$, $G^*$, and $K^*$, in addition to the accuracy metrics, is a distinctive feature of the present formulation compared with previous fits. The monotonicity is checked by finite differences. The grid $\Omega$ covers $\rho^* = 10^{-6}, 10^{-5}, 10^{-4}, 10^{-3}, 0.002, 0.004, \dots, 0.998, 0.999, 0.9999, 1$ and $\nu_s = 0, 0.01, \dots, 0.45$, which extends beyond the fitted data in both directions, and $c_{max}$ is selected in Substep 3f. The valid candidates form the set $V \subseteq \Theta$.

\textit{Substep 3d: Selection of the form $\theta^*$.} Among the valid candidates for the current $c_{max}$, the selection favors the simplest formula that is accurate enough. The accuracy of a candidate is rated by an accuracy class index, which is defined from accuracy targets and relaxation steps. For each metric, the number of steps by which its target must be relaxed before the candidate meets it is the smallest integer $i_1$, $i_2$, or $i_3 = 0, 1, 2, \dots$ such that
\begin{equation}
\label{eq: relaxation steps}
\begin{aligned}
    &R^2 \geq R^2_0 - i_1 \, \Delta R^2, \qquad \text{RMSE} \leq \text{RMSE}_0 + i_2 \, \Delta\text{RMSE}, \\
    &\text{MAPE} \leq \text{MAPE}_0 + i_3 \, \Delta\text{MAPE},
\end{aligned}
\end{equation}
where the targets are $R^2_0 = 0.9995$, $\text{RMSE}_0 = 0.005$, and $\text{MAPE}_0 = 0.5\%$, and the steps are $\Delta R^2 = 0.0005$, $\Delta\text{RMSE} = 0.005$, and $\Delta\text{MAPE} = 0.5\%$. The steps have no upper limit. They are combined into the accuracy class index of the candidate,
\begin{equation}
\label{eq: class index}
\begin{aligned}
    l &= s^3 + 1 + (2s + 1) \, i_3 + (s + 1) \, i_2 + i_1 - s \min(i_2 + 1, s) \min(s - i_3, 1), \\
    s &= \max(i_1, i_2, i_3),
\end{aligned}
\end{equation}
which numbers all combinations of the three steps as $l = 1, 2, 3, \dots$, without gaps or repetitions. The two minima act as switches: $\min(s - i_3, 1)$ is 0 if $i_3 = s$ and 1 if $i_3 < s$, and $\min(i_2 + 1, s)$ is $i_2 + 1$ if $i_2 < s$ and $s$ if $i_2 = s$.

A candidate that meets the three targets has $l = 1$, and the candidates whose largest step is $s$ have $s^3 < l \leq (s + 1)^3$. For the same $s$, the index increases with $i_3$ first, then with $i_2$, and then with $i_1$, so that a lower $R^2$ is accepted before a larger RMSE, and a larger RMSE before a larger MAPE. A smaller index thus denotes a more accurate candidate. The smallest index $l^*$ among the valid candidates is retained, and the formula with the fewest coefficients is selected from the candidates with this index, ties being broken by the smallest AICc:
\begin{equation}
\label{eq: selection}
    \theta^* = \arg\min_{\theta \in V, \; l(\theta) = l^*} k(\theta), \qquad l^* = \min_{\theta \in V} l(\theta).
\end{equation}

Choosing the shortest formula that meets the accuracy requirements, rather than the most accurate one, avoids over-fitting and keeps the formulas compact. Note that the selection only chooses among forms $\theta$, whose coefficients have already been computed in Substep 3b with \cref{eq: least squares} or \cref{eq: constrained least squares}. Since the steps have no upper limit, every valid candidate has an index, a formula is selected whenever $V$ is not empty, and $l^*$ reports how far the targets had to be relaxed.

\textit{Substep 3e: Rounding, check of $K^*$ and $A_z$, and admissibility.} The bulk modulus and the Zener index are not fitted. They are derived from the selected $E^*$, $G^*$, and $\nu^*$ with \cref{eq: derived K Az} and compared with their FEA values from Step 2 in terms of $R^2$, RMSE, and MAPE, with $k = 0$ in \cref{eq: metrics} since none of their coefficients is fitted to these values. Because the FEA values of $K^*$ and $A_z$ were computed directly from $\CC$ and were not used in the fit, this comparison is an independent check of the three selected formulas.

The bound $c_{max}$ of Substep 3c is a hyperparameter as well, since it decides which candidates are valid. A small bound admits only formulas with small coefficients, which are usually short, whereas a larger bound also admits formulas of higher degree, which can reach a smaller accuracy class index in Substep 3d. A sequence of bounds is therefore rounded and checked in the following steps, and one of them is selected in Substep 3f.
\begin{enumerate}
    \item \textit{Sequence of bounds.} Substeps 3c and 3d are repeated for $c_{max} = 1, 2, 3, \dots, c_{cap}$, which gives the formulas $E^*$, $G^*$, and $\nu^*$ for each bound.
    \item \textit{Rounding.} For each bound, the coefficients of the three formulas are rounded to four significant digits, as they are printed in \cref{appx: coefficients}, and $K^*$ and $A_z$ are derived from the rounded formulas. The metrics of all five properties are computed with the rounded coefficients. The rounding is part of the process because four significant digits is the limit of the presentation of the coefficients in tables, and the printed formulas must remain valid and accurate. It is not a limit of the method itself.
    \item \textit{Admissibility.} A bound is admissible if the rounded formulas satisfy \cref{eq: admissibility,eq: admissibility Poisson} on $\Omega$ and if the rounding does not raise the MAPE of any of $E^*$, $G^*$, $\nu^*$, $K^*$, and $A_z$ by more than $\varepsilon_r = 0.1$ percentage point. The sequence stops at the first bound that exceeds this tolerance, or at $c_{cap}$.
    \item \textit{Accuracy class indices.} The rounded $E^*$, $G^*$, and $\nu^*$ have the indices $l$ of \cref{eq: class index}. The derived $K^*$ and $A_z$, which are rated by their MAPE only, have the accuracy class index $q = i_3$ of \cref{eq: relaxation steps}, i.e., $q = 0$ for a MAPE up to 0.5\%, $q = 1$ up to 1.0\%, and so on.
\end{enumerate}

Although the rounding changes each coefficient value by less than 0.005\%, the error of the rounded formula grows with $\max_i |c_i|$, which is why the tolerance $\varepsilon_r$ limits the sequence. All metrics below and in \cref{sec: Results} are those of the full-precision formulas, and the rounded formulas printed in \cref{appx: coefficients} have a MAPE that is larger by at most $\varepsilon_r$. The rounded formulas are checked on $\Omega$ and raise the MAPE of all properties by less than $\varepsilon_r$ percentage points.

\textit{Substep 3f: Selection of the bound $c_{max}$.} For each admissible bound, the accuracy class indices $q$ of $K^*$ and $A_z$ are sorted in decreasing order as $q_{(1)} \geq q_{(2)}$, and the indices $l$ of $E^*$, $G^*$, and $\nu^*$ as $l_{(1)} \geq l_{(2)} \geq l_{(3)}$, so that $q_{(1)}$ and $l_{(1)}$ belong to the least accurate property of each group. The admissible bounds are then ranked by the six keys
\begin{equation}
\label{eq: c_max ranking}
    \bigl( q_{(1)}, \; q_{(2)}, \; l_{(1)}, \; l_{(2)}, \; l_{(3)}, \; c_{max} \bigr)
\end{equation}
in this order. Each key is compared only between the bounds that tie on all previous keys, and the bound with the smallest values is selected. Keys 1 and 2 compare the less accurate of $K^*$ and $A_z$ first and then the other one, keys 3 to 5 compare the fitted formulas starting from the least accurate one, and key 6 takes the smallest bound last. Comparing class indices rather than MAPE values in \cref{eq: c_max ranking} means that a larger bound, and thus a longer formula, is selected only if it improves a derived property by at least one step $\Delta\text{MAPE}$ or gives a fitted formula a smaller index. Conversely, comparing the indices $l$ before the bounds prevents a smaller bound from being selected with less accurate fitted formulas merely because the derived properties have the same indices $q$.

The cap $c_{cap}$ is the only hyperparameter chosen by the user, whereas $p_{max}$ and $r_{max}$ follow from the number of data (Substep 3b). It sets the balance between the complexity and the accuracy of the formulas. A larger cap admits formulas of higher degree with larger coefficients, which can make the derived $K^*$ and $A_z$ more accurate at the cost of more coefficients. In this work, $c_{cap} = 50$, and the selected bounds range from 2 to 39. Without a cap, the sequence of the types L, D$'$, and Y would continue up to $c_{max} = 108$--174 before the rounding tolerance is exceeded. The MAPE of the derived $K^*$ of L and D$'$ would then fall from 0.97\% and 0.85\%, respectively, to 0.43\%, but with 11 and 20 more coefficients.

The outputs of Step 3 are, for each TPMS type, the selected forms $\theta^*$ and coefficients $\mathbf{c}$ of $E^*(\rho^*, \nu_s)$, $G^*(\rho^*, \nu_s)$, and $\nu^*(\rho^*, \nu_s)$, reported as the functions $h$, $f$, and $g$ of \cref{eq: formula functions} with coefficients rounded to four significant digits in \cref{appx: coefficients}, the selected bound $c_{max}$, the accuracy class indices $l$ of $E^*$, $G^*$, and $\nu^*$ and $q$ of $K^*$ and $A_z$, the derived $K^*(\rho^*, \nu_s)$ and $A_z(\rho^*, \nu_s)$, and the accuracy metrics of each formula. Together with \cref{eq: CC,eq: C_ij EGnu}, they give the complete cubic stiffness matrix $\CC(\rho^*, \nu_s) = E_s \hat{\CC}(\rho^*, \nu_s)$ of each TPMS type in closed form, which is the input required for multiscale analysis and design.

\FloatBarrier
\section{Results and discussions}
\label{sec: Results}
This section first verifies the FEA data of Step 2 against published data in \cref{subsec: Verification}. It then presents the database of the 26 sheet-based TPMS types in \cref{subsec: TPMS}, namely their effective properties, the closed-form formulas fitted to them and compared with published ones, and the scaling of the moduli with the density together with their sensitivity to the parent material. Finally, \cref{subsec: Param study} uses the formulas to analyze the directional moduli of rotated unit cells. Unless stated otherwise, the results are given for a parent material with $\nu_s = 0.30$, for which published data are available, and all properties are normalized as in \cref{eq: normalized moduli}. The figures that compare the 26 types use the same color, marker, and line style for each type throughout, with the types in the order of \cref{tab: TPMS used}.

\subsection{Numerical verification}
\label{subsec: Verification}
The FEA data of Step 2 are first verified against the FEA data of sheet-based TPMS published by other authors. Only FEA data are compared, without any closed-form formula of this work or of the references, so that the comparison concerns the geometric model of Step 1 and the homogenization of Step 2 alone. Four sources are used. The first three are the FEA results of \citet{Abueidda16_EffectiveConductivities} for the P, G, and I-WP sheets at $\rho^* \leq 0.35$, of \citet{Chen19_HybridCellular} for the P and G sheets at $0.09 \leq \rho^* \leq 0.77$, and of \citet{Viet22_MechanicalAttributes} for the P, G, and I-WP sheets at $0.14 \leq \rho^* \leq 0.55$. The fourth is the catalog of \citet{Fisher23_CatalogTriply}, which provides the homogenized stiffness matrices of the sheet lattices of all 26 types of \cref{tab: TPMS used}, mostly at volume fractions between 10\% and 90\% in steps of 10\%. Like most published data, all four sources are limited to a single parent material, with $\nu_s = 0.30$, which is typical of metallic alloys. The comparison is therefore made with the FEA data of Step 2 for $\nu_s = 0.30$. Since Step 2 applies the same procedure to every parent material and only $\CC_s$ changes, this comparison also verifies the procedure used for the other values of $\nu_s$.

The reference data are normalized as in \cref{eq: normalized moduli}. The shear and bulk moduli of \citet{Abueidda16_EffectiveConductivities}, which are reported relative to $E_s$, are converted with the $G_s$ and $K_s$ of \cref{subsec: normalized}. The moduli of \citet{Chen19_HybridCellular}, which are reported divided by the relative density, are multiplied by it. The parent material of the catalog of \citet{Fisher23_CatalogTriply}, identified from the stiffness matrices of the fully solid cells in its data files, has $E_s = 2$~GPa and $\nu_s = 0.30$ for all types, and its value of $E_s$ does not affect the normalized properties by virtue of \cref{eq: scaling}. Because its matrices are only approximately cubic, the properties are averaged over the three cube axes, i.e., $E^* = \frac{1}{3} \sum_{i=1}^{3} 1/(S_{ii} E_s)$, $G^* = \frac{1}{3} \sum_{i=4}^{6} C_{ii}/G_s$, $\nu^*$ is the mean of $-S_{12}/S_{11}$, $-S_{13}/S_{11}$, and $-S_{23}/S_{22}$, and $K^* = \sum_{i=1}^{3} \sum_{j=1}^{3} C_{ij}/(9 K_s)$, where $\mathbf{S} = \CC^{-1}$. Since the reference densities differ from those of Step 2, the present values at the reference densities are obtained by linear interpolation between the two nearest FEA points, which are 0.05 apart, and reference points outside the density range of the present FEA data of a type are not compared. For each property $X = E^*$, $G^*$, $K^*$, or $\nu^*$, the relative difference between the reference value $X_{ref}$ and the present value $X$ is $\Delta = (X_{ref} - X)/X$.

\begin{figure}[!ht]
    \centering
    \includegraphics[width=\textwidth]{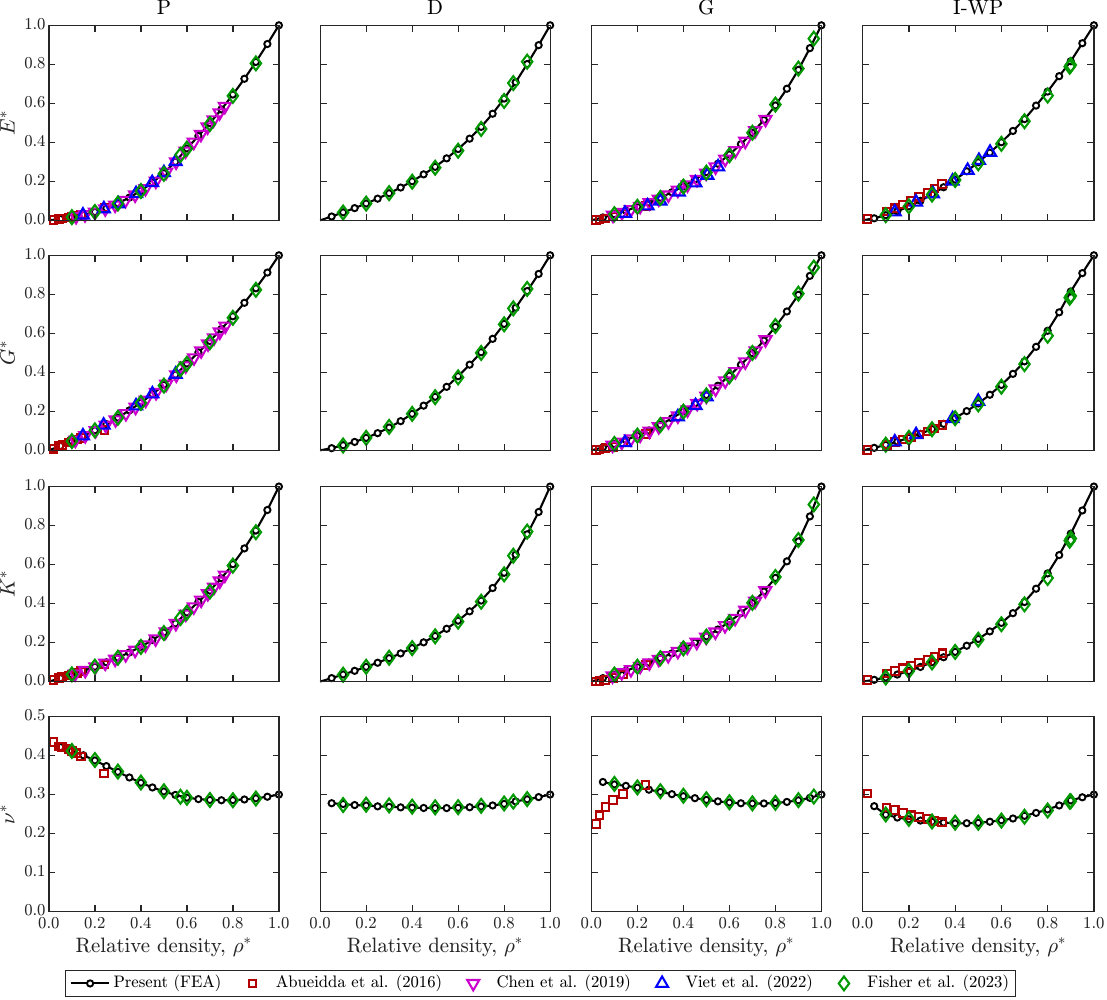}
    \caption{Comparison of the present FEA data of Step 2 with the published FEA data of \citet{Abueidda16_EffectiveConductivities}, \citet{Chen19_HybridCellular}, \citet{Viet22_MechanicalAttributes}, and \citet{Fisher23_CatalogTriply}, for $\nu_s = 0.30$: $E^*$, $G^*$, $K^*$, and $\nu^*$ of the P, D, G, and I-WP sheets as functions of the relative density. The present FEA points are connected by straight lines, with the moduli starting from $M = 0$ at $\rho^* = 0$.}
    \label{fig: verification curves}
\end{figure}

\begin{figure}[!ht]
    \centering
    \includegraphics[width=\textwidth]{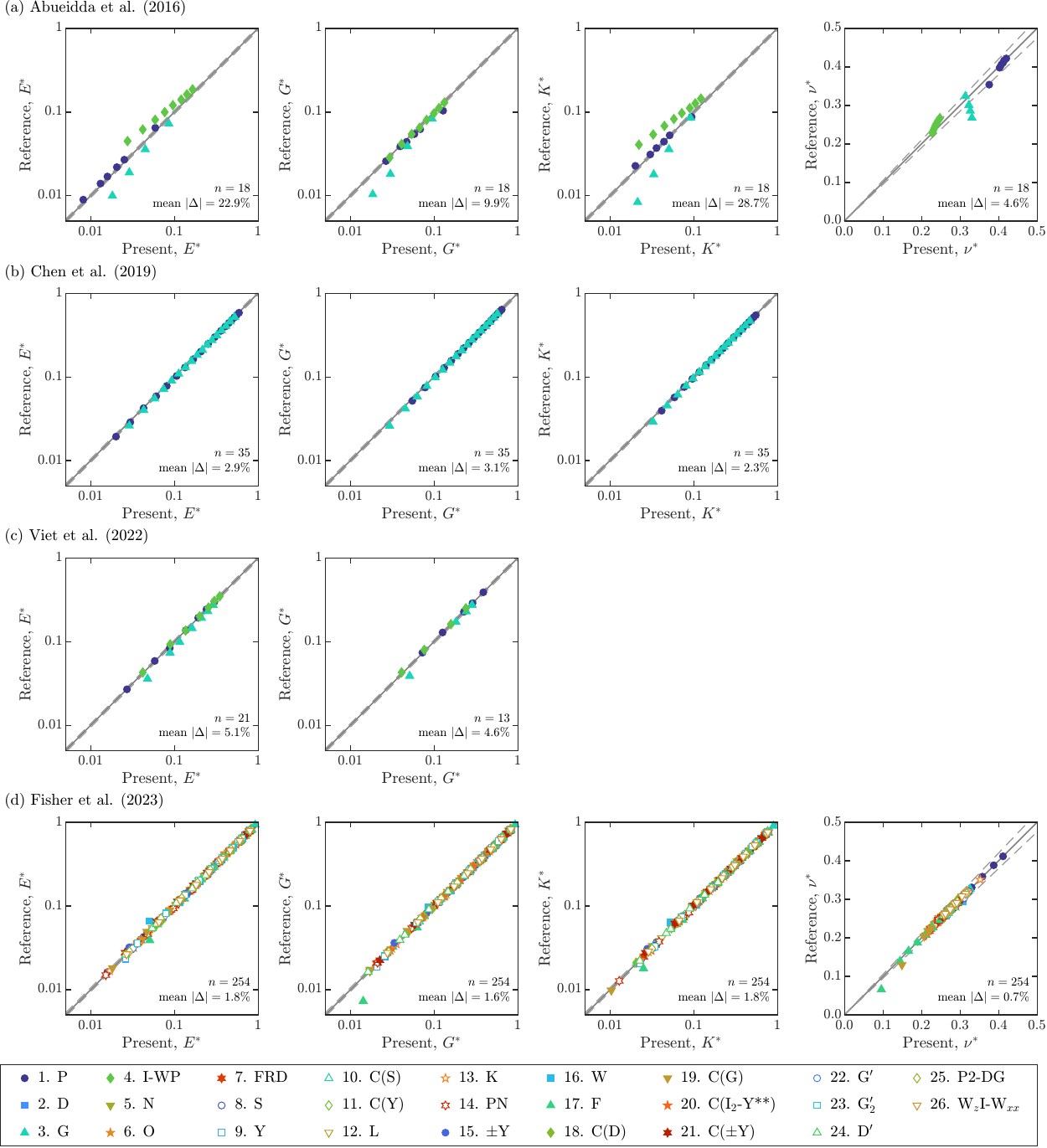}
    \caption{Published versus present FEA values of $E^*$, $G^*$, $K^*$, and $\nu^*$ for $\nu_s = 0.30$: (a) \citet{Abueidda16_EffectiveConductivities} for P, G, and I-WP, (b) \citet{Chen19_HybridCellular} for P and G, without $\nu^*$, (c) \citet{Viet22_MechanicalAttributes} for P, G, and I-WP, with only $E^*$ and $G^*$ compared, and (d) \citet{Fisher23_CatalogTriply} for the 26 types. The solid lines mark equal values and the dashed lines differences of $\pm 5\%$, $n$ is the number of compared points, and mean $|\Delta|$ is the mean absolute relative difference.}
    \label{fig: verification parity}
\end{figure}

\Cref{fig: verification curves} compares the four properties as functions of the relative density for the P, D, G, and I-WP sheets, which are the most studied types, and \cref{fig: verification parity} compares every reference point with the present value, i.e., 254 points per property of the 26 types from \citet{Fisher23_CatalogTriply}, 35 points per property of P and G from \citet{Chen19_HybridCellular}, and 13 to 21 points per property of P, G, and I-WP from each of \citet{Abueidda16_EffectiveConductivities} and \citet{Viet22_MechanicalAttributes}. The agreement with \citet{Fisher23_CatalogTriply} is close for all 26 types. The mean $|\Delta|$ is 1.75\% for $E^*$, 1.60\% for $G^*$, 1.79\% for $K^*$, and 0.72\% for $\nu^*$, and 96\% of the moduli and 99\% of the Poisson's ratios differ by less than 5\%. For G, the most studied type, $|\Delta|$ is at most 1.2\% for $E^*$, 0.9\% for $G^*$, 2.0\% for $K^*$, and 0.6\% for $\nu^*$. From $\rho^* = 0.3$ onwards, all differences of the 26 types are below 5.5\%. The 30 values that differ by more than 5\% all lie at $\rho^* \leq 0.3$, and 27 of them at $\rho^* \leq 0.2$. The largest differences occur for F at $\rho^* = 0.1$, where the reference is lower by 23\% for $E^*$, 49\% for $G^*$, and 29\% for $K^*$, and for W at $\rho^* = 0.2$, where it is higher by 30\%, 15\%, and 21\%, respectively, while Y and $\pm$Y differ by about 10\% at $\rho^* = 0.1$. These are the densities at which the walls are the thinnest relative to the cell and at which the convergence check of Step 2 required its finest grids, with $g = 120$ for F at $\rho^* = 0.1$, $g = 150$ for W at $\rho^* = 0.2$, and $g = 160$ and 110 for Y and $\pm$Y at $\rho^* = 0.1$. \citet{Fisher23_CatalogTriply} used the same homogenization code \citep{Dong19_149Line}, but limited the resolution to 100 voxels per cell edge, whereas these cases require up to 150 voxels or more to converge, so that their values may not be the most accurate solution. Finding this solution is a key contribution of the present unified framework, which refines the grid of every case until it has converged.

The data of \citet{Chen19_HybridCellular}, computed with a homogenization based on the fast Fourier transform, also agree closely with the present ones, with a mean $|\Delta|$ of 2.3--3.1\% for the moduli of the P and G sheets. In contrast, those of \citet{Viet22_MechanicalAttributes} are lower by up to 25\% for the G sheet, and those of \citet{Abueidda16_EffectiveConductivities} are lower by up to 45\% for the $E^*$ of G and higher by up to 84\% for the $K^*$ of I-WP. Such a wide scatter among published data for the same type, which is also evident in the data compiled by \citet{Nguyen-Xuan23_ModellingFunctionally}, stems largely from the numerical models. Most studies rely on FEA software such as Abaqus, in which the periodic boundary conditions are not properly constrained but replaced by an approximation with prescribed face displacements, initially proposed for TPMS by \citet{Abueidda16_EffectiveConductivities} and \citet{Lee17_StiffnessYield} and adopted in later works \citep{Viet22_MechanicalAttributes}. The present framework instead enforces the periodicity exactly and verifies the symmetry and convergence of every case, and its G and I-WP data agree with the independent data of \citet{Fisher23_CatalogTriply} within 2.0\% and 4.3\%, respectively. The FEA data of Step 2 are therefore considered verified, and the closed-form formulas fitted to them are assessed in \cref{subsubsec: database formulas}.

\subsection{Sheet-based TPMS metamaterial database}
\label{subsec: TPMS}
The database generated with the framework of \cref{sec: Homogenization} contains, for each of the 26 sheet-based TPMS types, the homogenized stiffness matrix at 20 relative densities and for five parent materials, i.e., 2,600 cases, together with the closed-form formulas fitted to them. Reporting 26 sets of curves and coefficient tables in the main text would obscure the comparison between the types, which is the main interest of a unified database. The results are therefore condensed in this section into two figures and one table that compare all types directly, while the functions $h$, $f$, and $g$ of the selected formulas are listed in \cref{appx: coefficients}, and the comparisons between the formulas and the FEA data for each type and each parent material are shown in \cref{appx: comparisons}.

\subsubsection{Effective properties of the 26 TPMS types}
\label{subsubsec: database properties}
\begin{figure}[!ht]
    \centering
    \includegraphics[width=\textwidth]{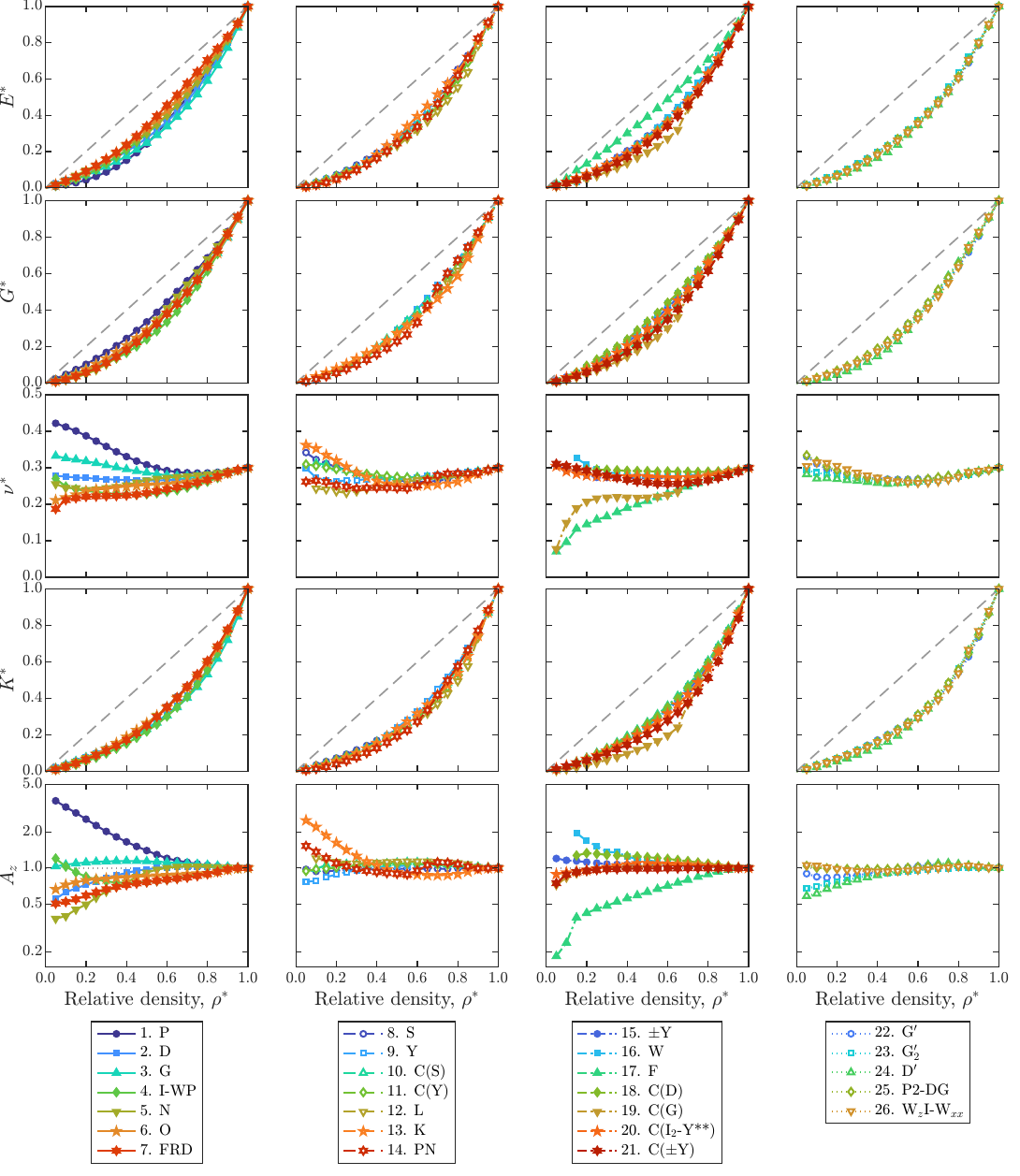}
    \caption{Normalized Young's modulus $E^*$, shear modulus $G^*$, Poisson's ratio $\nu^*$, bulk modulus $K^*$, and Zener index $A_z$ of the 26 sheet-based TPMS types as functions of the relative density for $\nu_s = 0.30$: FEA data (markers) connected by straight lines, with the moduli starting from $M = 0$ at $\rho^* = 0$, and the types 1--7, 8--14, 15--21, and 22--26 of \cref{tab: TPMS used} from left to right. The dashed lines are the Voigt bound, and the dotted lines mark the isotropic value $A_z = 1$.}
    \label{fig: database properties}
\end{figure}

\Cref{fig: database properties} shows the FEA values of $E^*$, $G^*$, $\nu^*$, $K^*$, and $A_z$ as functions of the relative density for all 26 types, for a parent material with $\nu_s = 0.30$, which is representative of common metallic alloys. Only the FEA data of Step 2 are shown. The points of each type are connected by straight lines, and the lines of the moduli start from their limit $M = 0$ at $\rho^* = 0$ and end at $M = 1$ at $\rho^* = 1$. To keep the curves legible, the types are divided into four groups in the order of \cref{tab: TPMS used}, i.e., the types 1--7, 8--14, 15--21, and 22--26, and each type has its own combination of color, marker, and line style. The Voigt bound, $E^* = G^* = K^* = \rho^*$, is drawn in the panels of the moduli as a reference, and $A_z$ is plotted on a logarithmic scale, on which $A_z$ and $1/A_z$ are equally far from the isotropic value $A_z = 1$.

All moduli lie below the Voigt bound, and their ratio to it increases with the density, i.e., the sheets become more efficient as they thicken. At $\rho^* = 0.1$, the ratio $E^*/\rho^*$ ranges from 0.15 for PN to 0.51 for F, and at $\rho^* = 0.5$, from 0.39 for C(G) to 0.78 for F. Type F is thus the stiffest under normal loading at all densities, followed by N, O, and FRD, and by D at low densities. The ranking under shear loading is different. Type P has the largest $G^*/\rho^*$ at low densities, 0.47 at $\rho^* = 0.1$, followed by K, $\pm$Y, and G, whereas C(D) and W come within 5\% of the shear stiffness of P from $\rho^* = 0.3$ onwards. Type F, which is the stiffest under normal loading, is the most compliant under shear, with $G^*/\rho^* = 0.14$ at $\rho^* = 0.1$, while P, which has one of the lowest $E^*$, has the highest $G^*$. The bulk modulus is less sensitive to the type at low densities, where $K^*/\rho^*$ is about 0.35 for D, P, G, and S and drops to 0.10--0.15 only for C(G), PN, and L. All moduli approach the Voigt bound only near full density, where every modulus tends to $M = \rho^* = 1$.

The effective Poisson's ratio varies between 0.07 and 0.42 for $\nu_s = 0.30$. At low densities, it is the largest for P, about 0.42, and the smallest for F and C(G), below 0.1, and it converges to $\nu_s$ as $\rho^* \to 1$ for every type, which \cref{eq: formula general Poisson} imposes on the formulas. The Zener index shows that most types are anisotropic at low densities and become isotropic only near full density. Types P, K, and PN have $A_z > 1$, i.e., they are stiffer under shear than under normal loading along the cubic axes, with $A_z = 3.6$ for P at $\rho^* = 0.05$, whereas F, N, FRD, and D have $A_z < 1$, down to $A_z = 0.18$ for F. In contrast, P2--DG, W$_z$I--W$_{xx}$, S, and C(Y) remain within 10\% of isotropy over the whole density range, which makes them the natural candidates when a nearly isotropic response is required.

\subsubsection{Closed-form formulas}
\label{subsubsec: database formulas}
\Cref{tab: summary formulas} summarizes the formulas selected in Step 3. For each type, it reports the largest absolute coefficient $\max_i |c_i|$ of the three fitted formulas, which is bounded by the selected $c_{max}$, and, for each fitted property, the number of coefficients $k$ of the selected formula, which measures its complexity, together with its accuracy in terms of $R^2$, RMSE, and MAPE over the FEA points with $\rho^* < 1$, i.e., 95 points for most types. For the derived $K^*$ and $A_z$, it reports the MAPE of \cref{eq: derived K Az} with respect to the FEA values, which is the independent check of Substep 3e. All values are those of the full-precision formulas. The formulas with the coefficients rounded to four significant digits in \cref{appx: coefficients} have MAPE values that differ from them by at most $\varepsilon_r$. The table thus shows at a glance which types require longer formulas, whether the selected formulas meet the strictest accuracy requirements, and whether the three fitted formulas are consistent with each other through the cubic relations. The selected forms $\theta^*$, the functions $h$, $f$, and $g$ needed to evaluate the formulas, and their accuracy class indices are given in \cref{appx: coefficients}.

The selected bounds range from $c_{max} = 2$ to 39, with a mean of 6.1, and 18 of the 26 types need no more than $c_{max} = 3$. The largest coefficients $\max_i |c_i|$ follow these bounds closely. They range from 1.28 for N to 38.55 for F and are below 3 for the same 18 types. The formulas are short. On average, $E^*$ has 6.7 coefficients, $G^*$ 8.1, and $\nu^*$ 9.2, and the three formulas of a type have 24.0 coefficients in total, from 14 for G, O, and W to 50 for C(G). The strictest targets of Substep 3d, i.e., the accuracy class index $l = 1$, are met by the $E^*$ of 20 types, the $G^*$ of 21 types, and the $\nu^*$ of 24 types. Six of the other 13 formulas have $l = 5$, i.e., they meet the targets of $R^2$ and RMSE but need one step $\Delta\text{MAPE}$, i.e., a MAPE up to 1.0\%. The others belong to the types W, PN, F, and C(G). The $G^*$ of F has $l = 107$, i.e., a MAPE up to 2.5\% with one step of $R^2$ and RMSE each, because its shear modulus at low densities is the smallest of all types, which magnifies the relative errors. All fitted formulas have $R^2 \geq 0.9986$, and their RMSE is at most 0.0065 for $E^*$, for C(G), 0.0075 for $G^*$, for F, and 0.0025 for $\nu^*$, for C(G). Their mean MAPE is 0.56\% for $E^*$, 0.58\% for $G^*$, and 0.27\% for $\nu^*$, with maxima of 1.09\% for the $E^*$ of W, 2.48\% for the $G^*$ of F, and 0.71\% for the $\nu^*$ of C(G).

The derived properties are nearly as accurate as the fitted ones, although none of their values was used in the fit. The MAPE of $K^*$ is 0.64\% on average and at most 1.42\%, for C(G). It is below 0.5\% for 7 types, below 1.0\% for 17 others, and below 1.5\% for F and C(G). The MAPE of $A_z$ is 0.59\% on average and at most 2.19\%, for F. It is below 0.5\% for 13 types and below 1.0\% for 12 others. The three fitted formulas of each type are therefore consistent with each other through the cubic relations of \cref{eq: derived K Az}, and the complete stiffness matrix derived from them reproduces the FEA data with an accuracy comparable to that of the individual formulas.

\begin{table}[!ht]
    \centering
    \caption{Summary of the closed-form formulas of the 26 TPMS types: largest absolute coefficient $\max_i |c_i|$ of the three formulas, number of coefficients $k$, coefficient of determination $R^2$, RMSE, and MAPE (in \%) of the fitted $E^*$, $G^*$, and $\nu^*$, and MAPE (in \%) of the derived $K^*$ and $A_z$ with respect to the FEA data, all with the full-precision coefficients. The selected forms and functions $h$, $f$, and $g$ are given in \cref{appx: coefficients}.}
    \label{tab: summary formulas}
    \footnotesize
    {\renewcommand\arraystretch{1.1}
    {\tabcolsep = 0.75mm
    \resizebox{\linewidth}{!}{%
    \begin{tabular}{rl c cccc cccc cccc cc}
        \toprule
        No. & Type & $\max_i |c_i|$ & \multicolumn{4}{c}{$E^*$} & \multicolumn{4}{c}{$G^*$} & \multicolumn{4}{c}{$\nu^*$} & $K^*$ & $A_z$ \\
        \cmidrule(lr){4-7} \cmidrule(lr){8-11} \cmidrule(lr){12-15} \cmidrule(lr){16-16} \cmidrule(lr){17-17}
        ~ & ~ & ~ & $k$ & $R^2$ & RMSE & MAPE & $k$ & $R^2$ & RMSE & MAPE & $k$ & $R^2$ & RMSE & MAPE & MAPE & MAPE \\
        \midrule
        1  & P                    & 2.37 & 9 & 1.0000 & 0.0018 & 0.47 &  6 & 1.0000 & 0.0018 & 0.50 &  7 & 0.9996 & 0.0012 & 0.28 & 0.60 & 0.59 \\
        2  & D                    & 1.49 &  5 & 0.9999 & 0.0027 & 0.41 & 6 & 1.0000 & 0.0016 & 0.50 &  5 & 0.9995 & 0.0009 & 0.25 & 0.62 & 0.61 \\
        3  & G                    &  1.43 &  4 & 1.0000 & 0.0017 & 0.40 &  5 & 0.9999 & 0.0028 & 0.46 &  5 & 0.9998 & 0.0006 & 0.16 & 0.35 & 0.32 \\
        4  & I-WP                 &  2.36 &  5 & 0.9999 & 0.0021 & 0.37 &  7 & 0.9999 & 0.0034 & 0.49 &  9 & 0.9997 & 0.0008 & 0.27 & 0.44 & 0.64 \\
        5  & N                    &  1.28 &  5 & 1.0000 & 0.0015 & 0.48 & 8 & 1.0000 & 0.0020 & 0.48 &  9 & 0.9995 & 0.0011 & 0.33 & 0.46 & 0.74 \\
        6  & O                    &  1.55 &  4 & 0.9999 & 0.0030 & 0.41 &  5 & 0.9999 & 0.0027 & 0.45 &  5 & 0.9995 & 0.0011 & 0.36 & 0.47 & 0.47 \\
        7  & FRD                  & 1.44 & 6 & 0.9999 & 0.0029 & 0.49 & 9 & 0.9999 & 0.0023 & 0.42 &  8 & 0.9996 & 0.0010 & 0.32 & 0.47 & 0.64 \\
        8  & S                    &  1.76 &  7 & 0.9999 & 0.0022 & 0.41 & 7 & 0.9999 & 0.0027 & 0.50 & 10 & 0.9996 & 0.0009 & 0.25 & 0.59 & 0.33 \\
        9  & Y                    &  2.77 &  6 & 0.9999 & 0.0030 & 0.80 &  6 & 0.9999 & 0.0030 & 0.75 & 13 & 0.9996 & 0.0009 & 0.25 & 0.64 & 0.68 \\
        10 & C(S)                 & 4.89 &  8 & 1.0000 & 0.0011 & 0.43 & 10 & 1.0000 & 0.0009 & 0.34 &  9 & 0.9995 & 0.0009 & 0.26 & 0.63 & 0.31 \\
        11 & C(Y)                 &  1.42 & 6 & 0.9999 & 0.0024 & 0.46 &  4 & 0.9999 & 0.0032 & 0.36 & 6 & 0.9996 & 0.0008 & 0.19 & 0.58 & 0.50 \\
        12 & L                    & 5.63 & 9 & 0.9997 & 0.0047 & 0.85 & 9 & 0.9998 & 0.0035 & 0.42 & 16 & 0.9998 & 0.0007 & 0.17 & 0.92 & 0.75 \\
        13 & K                    & 1.74 &  7 & 0.9999 & 0.0022 & 0.42 & 9 & 0.9998 & 0.0037 & 0.48 & 10 & 0.9995 & 0.0012 & 0.35 & 0.74 & 0.58 \\
        14 & PN                   & 11.91 &  7 & 0.9999 & 0.0025 & 0.50 & 15 & 0.9996 & 0.0062 & 0.99 & 16 & 0.9996 & 0.0010 & 0.27 & 0.56 & 0.98 \\
        15 & $\pm$Y               &  1.45 &  8 & 1.0000 & 0.0014 & 0.49 & 7 & 1.0000 & 0.0012 & 0.40 & 10 & 0.9995 & 0.0010 & 0.22 & 0.61 & 0.27 \\
        16 & W                    & 1.96 & 4 & 0.9999 & 0.0026 & 1.09 &  3 & 0.9999 & 0.0029 & 0.77 & 7 & 0.9992 & 0.0013 & 0.26 & 0.95 & 0.84 \\
        17 & F                    & 38.55 & 7 & 0.9999 & 0.0023 & 0.98 & 17 & 0.9994 & 0.0075 & 2.48 & 13 & 0.9998 & 0.0012 & 0.47 & 1.05 & 2.19 \\
        18 & C(D)                 & 6.69 &  5 & 1.0000 & 0.0017 & 0.48 &  8 & 0.9999 & 0.0023 & 0.42 & 7 & 0.9996 & 0.0009 & 0.23 & 0.53 & 0.42 \\
        19 & C(G)                 & 29.76 & 22 & 0.9996 & 0.0065 & 1.04 & 12 & 0.9996 & 0.0061 & 0.97 & 16 & 0.9986 & 0.0025 & 0.71 & 1.42 & 0.42 \\
        20 & C(I$_{2}$-Y**)       &  1.55 &  5 & 0.9999 & 0.0020 & 0.44 &  8 & 0.9999 & 0.0025 & 0.36 &  8 & 0.9997 & 0.0008 & 0.20 & 0.46 & 0.33 \\
        21 & C($\pm$Y)            &  1.48 &  5 & 0.9999 & 0.0023 & 0.45 & 5 & 0.9999 & 0.0024 & 0.35 &  5 & 0.9997 & 0.0007 & 0.20 & 0.50 & 0.31 \\
        22 & G$'$                 &  9.11 &  6 & 1.0000 & 0.0011 & 0.33 &  7 & 0.9999 & 0.0023 & 0.36 &  8 & 0.9997 & 0.0008 & 0.22 & 0.43 & 0.32 \\
        23 & G$'_{2}$             &  1.50 & 7 & 1.0000 & 0.0015 & 0.50 &  6 & 0.9999 & 0.0021 & 0.49 &  6 & 0.9995 & 0.0010 & 0.25 & 0.60 & 0.59 \\
        24 & D$'$                 & 10.98 &  4 & 0.9998 & 0.0038 & 0.94 & 17 & 1.0000 & 0.0014 & 0.44 & 11 & 0.9996 & 0.0009 & 0.23 & 0.90 & 0.89 \\
        25 & P2--DG               & 1.69 &  6 & 1.0000 & 0.0015 & 0.48 & 6 & 0.9999 & 0.0020 & 0.43 & 9 & 0.9998 & 0.0006 & 0.16 & 0.61 & 0.38 \\
        26 & W$_{z}$I--W$_{xx}$   &  1.34 &  7 & 0.9999 & 0.0028 & 0.43 &  8 & 0.9998 & 0.0045 & 0.42 & 12 & 0.9996 & 0.0009 & 0.20 & 0.60 & 0.35 \\
        \bottomrule
    \end{tabular}}}}
\end{table}

The closed-form functions of \citet{Nguyen-Xuan23_ModellingFunctionally} for the P, G, and I-WP sheets have been widely used to model functionally graded TPMS structures \citep{Phung-Van23_SmallScale, Thai24_MeshfreeMethod, Hung24_ModifiedStrain, Tang24_Isogeometric3D, Dong24_NonlinearThermomechanical, Han25_NonlinearDynamic}. However, they depend on the relative density only, because they were fitted for a parent material with $\nu_s = 0.30$. Studies on graphene-platelet- and carbon-nanotube-reinforced TPMS structures have pointed out this limitation in the Poisson's ratio of the parent material \citep{Tran24_ThreeNovel, Tran25_NewThermoelastic}. The present formulas instead depend on both $\rho^*$ and $\nu_s$. Moreover, whereas the accuracy of the published functions was reported by $R^2$ and adjusted $R^2$ only, the RMSE and MAPE of \cref{eq: metrics} are also given here, which reveal errors that a high $R^2$ can hide. \Cref{tab: comparison published} compares the two models for the I-WP sheet, as a representative type, with $\nu_s = 0.30$. Since the homogenization data to which the published functions were fitted are not as accurate as the present ones (\cref{subsec: Verification}), the present FEA data are used as the reference, and all metrics of the published functions are recalculated with respect to them. The present formulas have a higher $R^2$, above 0.999, and a MAPE of at most 0.42\%, whereas that of the published functions ranges from 3.8\% for $G^*$ to 52\% for $K^*$, with a negative $R^2$ for $\nu^*$.

\Cref{tab: comparison nu_s} extends the comparison to the five parent materials. Even for $E^*$, the published function has a large MAPE of 7.2--9.6\%, which its $R^2$ above 0.997 does not reveal. For $\nu_s = 0.30$, it overestimates the stiffness of thin sheets, $\rho^* \leq 0.20$, by 16--48\%, but these small moduli hardly affect $R^2$. The published $K^*$ and $\nu^*$ fail completely for other parent materials. The MAPE of $K^*$ rises to 170\% at $\nu_s = 0.40$, where the function gives 2.0 to 3.7 times the FEA values, because the normalized bulk modulus of the sheet decreases as $\nu_s$ increases while the function remains unchanged. Similarly, the published $\nu^*$ overestimates the FEA values by up to 47\% at $\nu_s = 0.20$ and underestimates them by up to 25\% at $\nu_s = 0.40$, with a negative $R^2$ for all five materials. Moreover, the errors of $E^*$, $G^*$, and $\nu^*$ are not even the smallest at $\nu_s = 0.30$, for which the functions were fitted, which indicates that they also stem from the less accurate data used in the fit. In contrast, the MAPE of the present formulas remains below 1\% for all properties and parent materials.

\begin{table}[!ht]
    \centering
    \caption{Accuracy for the I-WP sheet with $\nu_s = 0.30$ ($k = 0$ in \cref{eq: metrics}; $K^*$ for $\rho^* \leq 0.35$).}
    \label{tab: comparison published}
    \footnotesize
    {\renewcommand\arraystretch{1.0}
    {\tabcolsep = 1.8mm
    \begin{tabular}{l cc cc cc}
        \toprule
        ~ & \multicolumn{2}{c}{$R^2$} & \multicolumn{2}{c}{RMSE} & \multicolumn{2}{c}{MAPE} \\
        \cmidrule(lr){2-3} \cmidrule(lr){4-5} \cmidrule(lr){6-7}
        Property & \citep{Nguyen-Xuan23_ModellingFunctionally} & Present & \citep{Nguyen-Xuan23_ModellingFunctionally} & Present & \citep{Nguyen-Xuan23_ModellingFunctionally} & Present \\
        \midrule
        $E^*$   & 0.9986    & 1.0000 & 0.0104 & 0.0019 &  8.56\% & 0.36\% \\
        $G^*$   & 0.9980    & 0.9999 & 0.0121 & 0.0032 &  3.76\% & 0.42\% \\
        $K^*$   & 0.7157    & 1.0000 & 0.0208 & 0.0002 & 52.29\% & 0.31\% \\
        $\nu^*$ & $-$2.6037 & 0.9991 & 0.0382 & 0.0006 & 13.78\% & 0.19\% \\
        \bottomrule
    \end{tabular}}}
\end{table}

\begin{table}[!ht]
    \centering
    \caption{MAPE for the I-WP sheet with the five parent materials.}
    \label{tab: comparison nu_s}
    \footnotesize
    {\renewcommand\arraystretch{1.0}
    {\tabcolsep = 1.5mm
    \begin{tabular}{c cc cc cc cc}
        \toprule
        ~ & \multicolumn{2}{c}{$E^*$} & \multicolumn{2}{c}{$G^*$} & \multicolumn{2}{c}{$K^*$} & \multicolumn{2}{c}{$\nu^*$} \\
        \cmidrule(lr){2-3} \cmidrule(lr){4-5} \cmidrule(lr){6-7} \cmidrule(lr){8-9}
        $\nu_s$ & \citep{Nguyen-Xuan23_ModellingFunctionally} & Present & \citep{Nguyen-Xuan23_ModellingFunctionally} & Present & \citep{Nguyen-Xuan23_ModellingFunctionally} & Present & \citep{Nguyen-Xuan23_ModellingFunctionally} & Present \\
        \midrule
        0.20 & 9.63\% & 0.41\% & 5.77\% & 0.58\% &  17.36\% & 0.55\% & 41.50\% & 0.42\% \\
        0.25 & 9.12\% & 0.34\% & 4.73\% & 0.47\% &  28.51\% & 0.30\% & 25.79\% & 0.25\% \\
        0.30 & 8.56\% & 0.36\% & 3.76\% & 0.42\% &  52.29\% & 0.31\% & 13.78\% & 0.19\% \\
        0.35 & 7.93\% & 0.36\% & 2.85\% & 0.46\% &  92.05\% & 0.56\% & 10.42\% & 0.19\% \\
        0.40 & 7.23\% & 0.40\% & 2.21\% & 0.52\% & 169.92\% & 0.97\% & 12.20\% & 0.28\% \\
        \bottomrule
    \end{tabular}}}
\end{table}

\subsubsection{\texorpdfstring{Density scaling and sensitivity to the parent material}{Density scaling and sensitivity to the parent material}}
\label{subsubsec: database scaling}
\begin{figure}[!ht]
    \centering
    \includegraphics[width=\textwidth]{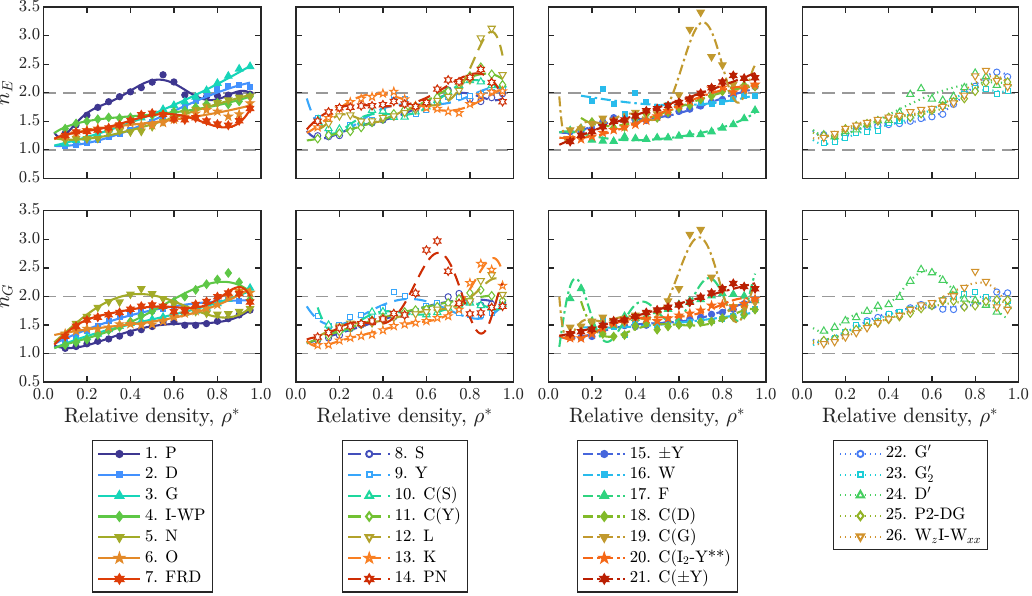}
    \caption{Local scaling exponents $n_E$ and $n_G$ of \cref{eq: local exponent} for $\nu_s = 0.30$, from the closed-form formulas (lines) within the density range of the FEA data and from the FEA data by central differences (markers). The dashed lines mark the stretching-dominated (one) and bending-dominated (two) responses, and the types 1--7, 8--14, 15--21, and 22--26 of \cref{tab: TPMS used} are shown from left to right.}
    \label{fig: database scaling}
\end{figure}

This section examines how the properties of each type scale with the density and how they depend on the parent material. The first is characterized by the local scaling exponent of a modulus,
\begin{equation}
\label{eq: local exponent}
    n_M(\rho^*) = \dfrac{\partial \ln M}{\partial \ln \rho^*}, \qquad M \in \{E^*, G^*\},
\end{equation}
which is the exponent of the power law $M \propto (\rho^*)^{n_M}$ that matches both the modulus and its slope at a given density. The exponents $n_E$ and $n_G$ represent the deformation mode of the cell, as do the exponents of the power laws fitted to TPMS in earlier works \citep{Lee17_StiffnessYield, Maskery18_InsightsMechanical, Al-Ketan18_TopologymechanicalProperty} and those of the two-phase functions of \citet{Nguyen-Xuan23_ModellingFunctionally}. For a power law of the Gibson--Ashby type, $n_M$ is constant, and a value close to one indicates a stretching-dominated response, whereas a value close to two indicates a bending-dominated response \citep{Gibson97_CellularSolids}. A higher exponent thus means a poorer stiffness performance, because the modulus is lost faster as material is removed from the solid, whereas a lower exponent means a stiffer and more efficient cell. \Cref{fig: database scaling} shows $n_M$ of the formulas, drawn within the density range of the FEA data, together with the exponent of the FEA data, obtained by central differences as $\ln(M_{j+1}/M_{j-1}) / \ln(\rho^*_{j+1}/\rho^*_{j-1})$.

The formulas reproduce not only the FEA values but also their slopes, since the lines of \cref{fig: database scaling} follow the markers for all types, including the local maxima discussed below. This is a stringent test, because differentiation amplifies the errors of a fit, and it results from fitting $\ln M$ in \cref{eq: ln M}, i.e., from controlling the relative rather than the absolute errors. At low densities, the exponents lie between one and about two, so that none of the 26 types is purely stretching- or bending-dominated. At $\rho^* = 0.2$, $n_E$ ranges from 1.12 for D to 1.92 for W, with a mean of 1.39, and $n_G$ from 1.14 for P to 1.68 for N, with a mean of 1.42, and each of them is below 1.5 for 20 of the 26 types. The sheets thus deform mostly by stretching, which is consistent with the high stiffness of sheet-based TPMS compared with strut-based lattices \citep{Al-Ketan18_TopologymechanicalProperty}. The exponents increase with the density, to a mean of 1.64 for $n_E$ and 1.72 for $n_G$ at $\rho^* = 0.5$. Near full density, they approach the slope of the modulus at $\rho^* = 1$, which the Voigt bound requires to be at least one.

The exponents of $E^*$ and $G^*$ differ for most types, which explains the density dependence of the Zener index in \cref{fig: database properties}. With \cref{eq: Az,eq: normalized moduli}, $A_z = (1 + \nu^*) G^* / [(1 + \nu_s) E^*]$, so that $\partial \ln A_z / \partial \ln \rho^* = n_G - n_E + \partial \ln (1 + \nu^*) / \partial \ln \rho^*$, in which the last term is small. The types with $n_G < n_E$ at $\rho^* = 0.2$, i.e., P, I-WP, L, K, PN, $\pm$Y, W, and W$_z$I--W$_{xx}$, therefore have a Zener index that decreases with the density, whereas the other types, e.g., D, N, FRD, and F, have an increasing $A_z$. Type P is the extreme case of the first group. Its shear modulus scales almost linearly, with $n_G = 1.10$--$1.14$ for $\rho^* \leq 0.2$, i.e., the sheet carries shear mainly by stretching, whereas its $n_E$ rises from 1.26 at $\rho^* = 0.1$ to 2.03 at $\rho^* = 0.4$ and 2.3 at $\rho^* = 0.55$, i.e., normal loads are carried increasingly by bending. The two-phase function of \citet{Nguyen-Xuan23_ModellingFunctionally} reflects the same change of mode, with an exponent of $E^*$ of 1.264 for $\rho^* \leq 0.25$ and 2.006 for $\rho^* > 0.25$, but it switches between the two abruptly. As a result, $A_z$ is nearly continuous at $\rho^* = 0.25$, whereas its slope is not \citep{Tran24_Design3D, Tran25_ThermomechanicalBuckling}. The present formula instead passes smoothly from one mode to the other, with $n_E = 1.75$ at $\rho^* = 0.25$, and does so for any parent material. The Zener index of P thus decreases smoothly from 3.6 at $\rho^* = 0.05$ towards one. Type F is the opposite case, with $n_E \approx 1.2$--1.3 and $n_G$ up to 2.3, so that its Zener index increases from 0.18 towards one.

In several types, the local exponent has a pronounced maximum at an intermediate density, e.g., $n_E = 2.3$ for P at $\rho^* = 0.55$, $n_G = 3.0$ for PN at $\rho^* = 0.65$, and $n_E = 3.4$ for C(G) at $\rho^* = 0.70$, which both the formulas and the FEA data show. For P and PN, as well as for the $n_E$ of S at $\rho^* = 0.75$ and of L at $\rho^* = 0.90$, these maxima lie within 0.03 of the critical density $\rho^*_{crit,void}$ of Step 1, i.e., 0.57, 0.62, 0.77, and 0.91, respectively, at which the void phase becomes isolated. The narrowing and closing of the void channels thus most likely stiffens the cell faster than elsewhere in the density range. This density also marks the limit beyond which the pores can no longer be emptied of unfused powder or uncured resin after additive manufacturing (Substep 1d), so that the steep gain of stiffness near $\rho^*_{crit,void}$ cannot be exploited in practice.

\begin{figure}[!ht]
    \centering
    \includegraphics[width=\textwidth]{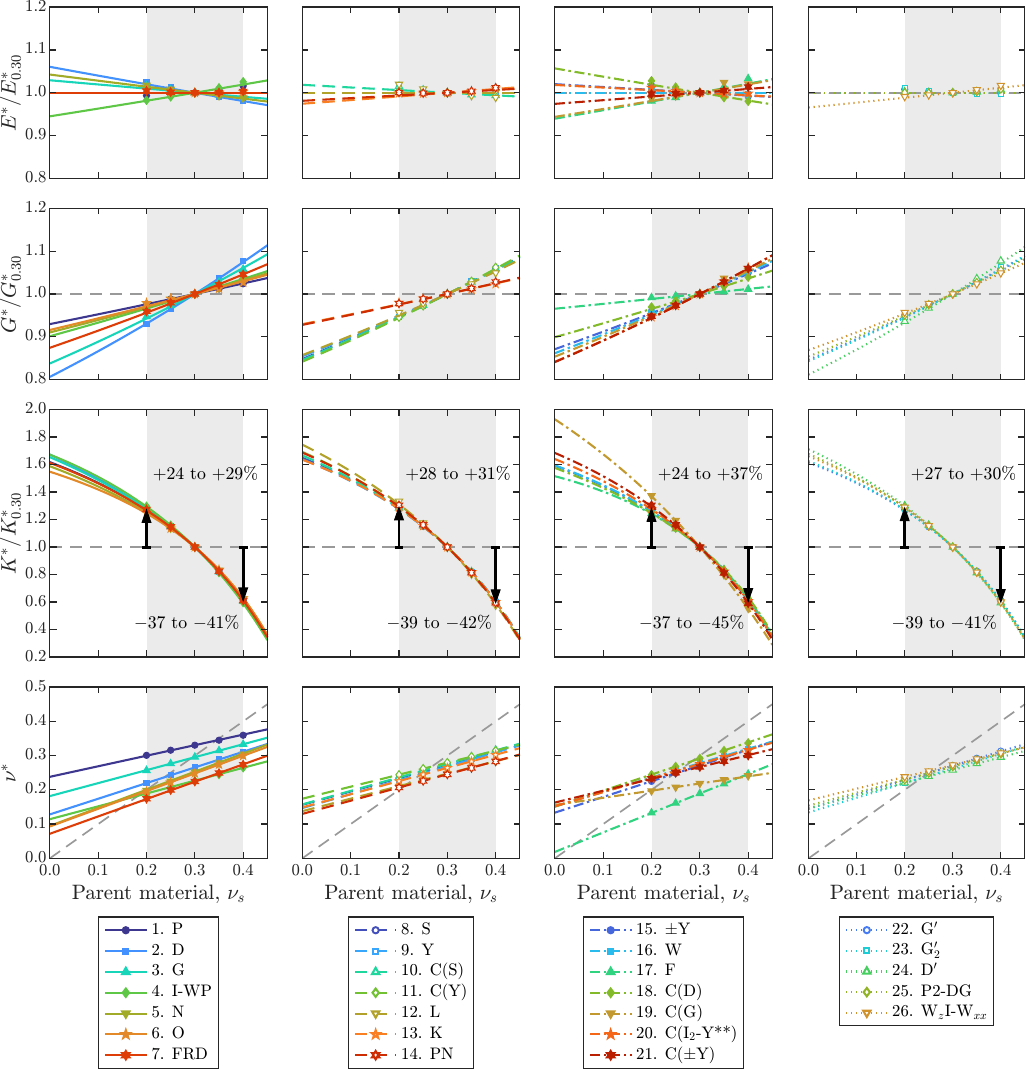}
    \caption{Sensitivity to the Poisson's ratio of the parent material at $\rho^* = 0.40$: ratios of $E^*$, $G^*$, and $K^*$ to their values for $\nu_s = 0.30$, and Poisson's ratio $\nu^*$, from the closed-form formulas (lines) and the FEA data (markers). The range of the FEA data, $0.20 \leq \nu_s \leq 0.40$, is shaded, the dashed lines mark a ratio of one and $\nu^* = \nu_s$, the arrows in the $K^*$ panels mark its change from $\nu_s = 0.30$ to 0.20 and 0.40, with the range over the types of each panel, and the types 1--7, 8--14, 15--21, and 22--26 of \cref{tab: TPMS used} are shown from left to right.}
    \label{fig: database nu sensitivity}
\end{figure}

The dependence on the parent material is shown in \cref{fig: database nu sensitivity} through the ratios $E^*(\rho^*, \nu_s)/E^*(\rho^*, 0.30)$, $G^*(\rho^*, \nu_s)/G^*(\rho^*, 0.30)$, and $K^*(\rho^*, \nu_s)/K^*(\rho^*, 0.30)$, and the Poisson's ratio $\nu^*(\rho^*, \nu_s)$, at $\rho^* = 0.40$ for $0 \leq \nu_s \leq 0.45$. The ratios of $E^*$ and $G^*$ are shown within $\pm$20\% of one, whereas that of $K^*$ requires a much wider scale. This range extends beyond the parent materials of the FEA data, $0.20 \leq \nu_s \leq 0.40$, to cover ceramics, with $\nu_s$ of about 0.1--0.2, and polymers, with $\nu_s$ up to about 0.45. Outside the range of the FEA data, the curves are extrapolations of the formulas, which are physically admissible by construction (Substep 3c) but not verified by FEA.

The parent material has no significant effect on $E^*$ and $G^*$, whose ratios remain close to one. Between $\nu_s = 0.20$ and 0.40, $E^*$ stays within 4\% and $G^*$ within 8\% of their values for $\nu_s = 0.30$. This is not specific to $\rho^* = 0.40$, since the changes remain below 6\% for $E^*$ and 11\% for $G^*$ at all densities of the FEA data. For 12 types, i.e., P, O, FRD, S, Y, C(Y), L, W, G$'$, G$'_2$, D$'$, and P2--DG, the selected formula of $E^*$ does not depend on $\nu_s$ at all, because a formula without $\nu_s$ already reaches the smallest accuracy class index of the valid candidates in Substep 3d with fewer coefficients. $G^*$ increases slightly with $\nu_s$ for all types, least for F, by about 1\%, and most for D, by about 7\%. The axial and shear stiffness of a lattice are thus controlled by its topology and density, so that they can be designed almost independently of the parent material.

The bulk modulus, in contrast, is very sensitive to the parent material. Compared with $\nu_s = 0.30$, $K^*$ is 24--37\% higher for $\nu_s = 0.20$ and 37--45\% lower for $\nu_s = 0.40$, as marked by the arrows in \cref{fig: database nu sensitivity}. Within the range of the FEA data alone, $K^*$ is thus reduced by 49--60\% from $\nu_s = 0.20$ to 0.40, and it drops ever faster as $\nu_s$ approaches 0.5. The reason is that the bulk modulus of the parent material, $K_s = E_s/[3(1 - 2\nu_s)]$, grows without limit as the solid becomes incompressible, whereas the porous cell remains compressible because its walls can deform into the voids. Moreover, the 26 types follow nearly the same curve, i.e., this sensitivity is governed by the parent material rather than by the topology. A function of $K^*$ that ignores $\nu_s$ therefore cannot be transferred to other parent materials, as found in \cref{tab: comparison nu_s}.

The Poisson's ratio $\nu^*$ increases linearly with $\nu_s$, but more slowly than $\nu_s$ itself, with slopes $\partial \nu^* / \partial \nu_s$ from 0.21 for C(G) to 0.57 for F. All curves thus cross the line $\nu^* = \nu_s$, i.e., a lattice contracts laterally more than its parent material when $\nu_s$ is small and less when $\nu_s$ is large. Even for $\nu_s = 0$, $\nu^*$ remains positive, from 0.02 for F to 0.24 for P, which shows that part of the lateral contraction is a purely geometric effect. All these trends vary smoothly over $0 \leq \nu_s \leq 0.45$, without a change of slope at the limits of the FEA range. This supports the use of the formulas for ceramic and polymeric parent materials, although their values outside $0.20 \leq \nu_s \leq 0.40$ remain to be confirmed by FEA.

\subsection{Orientational behaviors}
\label{subsec: Param study}
In applications such as RotTPMS metamaterials \citep{Tran24_Design3D, Tran25_ThermomechanicalBuckling}, the unit cells are rotated with respect to the structural axes, so that the stiffness along a loading direction differs from the moduli $E^*$ and $G^*$ along the cube axes. Since the closed-form formulas give $E^*$, $G^*$, and $\nu^*$ at any density, they give the complete cubic compliance matrix $\mathbf{S}$ of \cref{subsec: cubic model}, and hence the Young's modulus $E(\mathbf{d})$ and the shear modulus $G(\mathbf{d}, \mathbf{m})$ along any direction with \cref{eq: directional E,eq: directional G}. Two rotations are considered:
\begin{itemize}
    \item A rotation by an angle $\theta$ about $\langle 001 \rangle$ turns the loading direction $\mathbf{d} = [\cos\theta, \sin\theta, 0]^T$ from $\langle 100 \rangle$ at $\theta = 0$ to $\langle 110 \rangle$ at $\theta = 45^\circ$. With $\mathbf{m} = [-\sin\theta, \cos\theta, 0]^T$, \cref{eq: directional E,eq: directional G} give $\Gamma = \sin^2 2\theta / 4$ and the shear modulus in the rotated plane, $G(\theta) = G / [1 + (A_z - 1) \sin^2 2\theta]$, which equals $G$ at $\theta = 0$ and $G/A_z$ at $\theta = 45^\circ$. By cubic symmetry, $\theta$ coincides with the angle $\alpha_A$ of curve A in \citet{Tran24_Design3D}.
    \item A rotation by an angle $\varphi$ in the $(1\bar{1}0)$ plane turns $\mathbf{d} = [\sin\varphi/\sqrt{2}, \sin\varphi/\sqrt{2}, \cos\varphi]^T$ from $\langle 001 \rangle$ at $\varphi = 0$ through $\langle 111 \rangle$ at $\varphi = \arctan\sqrt{2} \approx 54.7^\circ$ to $\langle 110 \rangle$ at $\varphi = 90^\circ$, and thus covers both extreme directions of the Young's modulus. By cubic symmetry, these are the directions of curve B in \citet{Tran24_Design3D}, whose angle $\alpha_B$ is related to $\varphi$ by $\tan\alpha_B = \sqrt{2}\cot\varphi$, i.e., $\alpha_B = 90^\circ$, $45^\circ$, and $0$ at $\varphi = 0$, $54.7^\circ$, and $90^\circ$.
\end{itemize}

The directional moduli obtained with these expressions agree to machine precision with those obtained by a direct rotation of the fourth-order stiffness tensor. All results of this section are given for $\nu_s = 0.30$ and are normalized by the moduli along the cube axes, i.e., $E^*_{[100]} = E^*$ and $G^*_{[100]} = G^*$.

\begin{figure}[ht!]
    \centering
    \includegraphics[width=\textwidth]{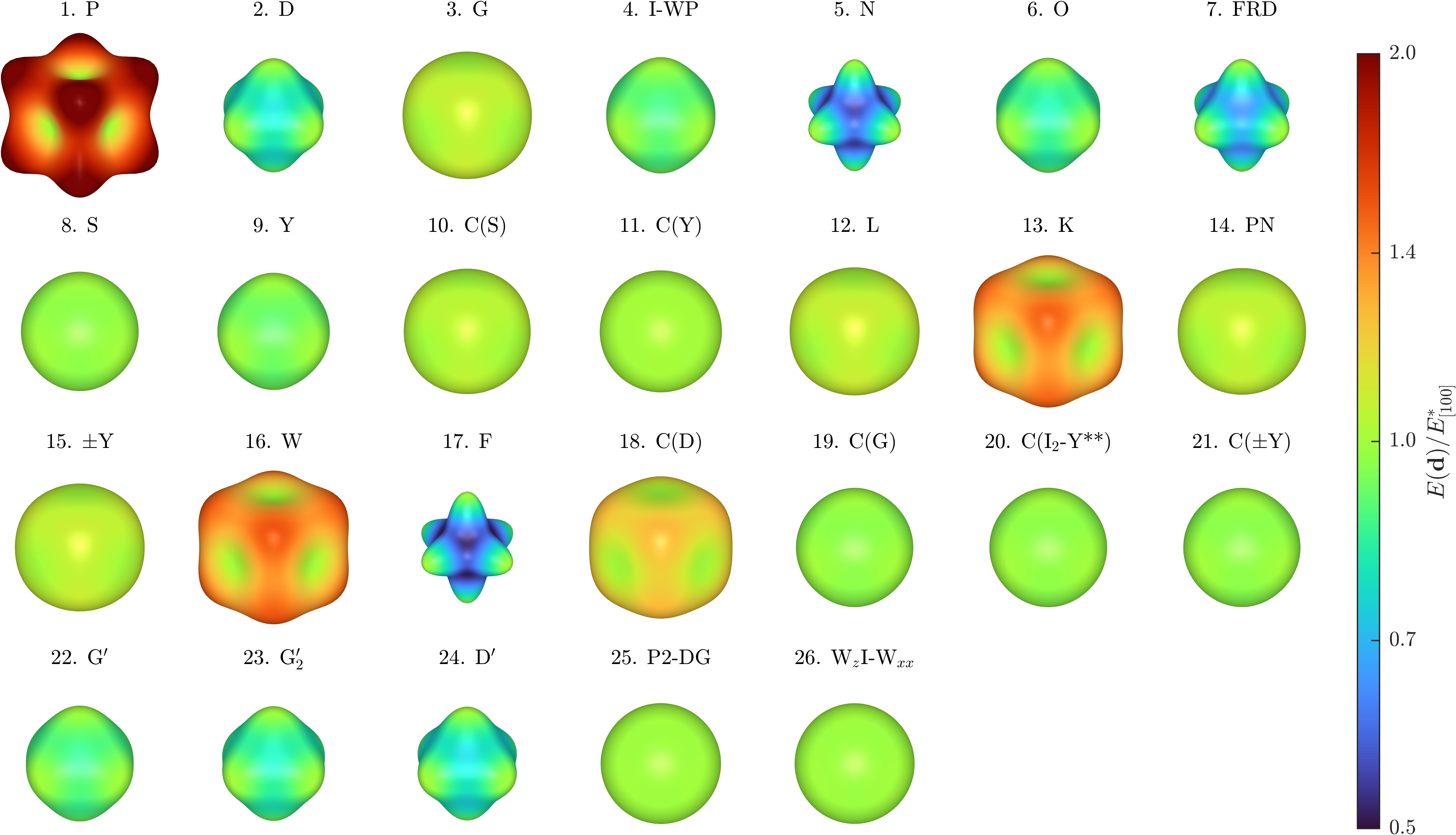}
    \caption{Directional Young's modulus $E(\mathbf{d})/E^*_{[100]}$ of the 26 TPMS types at $\rho^* = 0.20$ and $\nu_s = 0.30$, from the closed-form formulas: the distance from the origin and the color of each surface give the modulus along the direction $\mathbf{d}$, with the color on a logarithmic scale.}
    \label{fig: directional 3D}
\end{figure}

\Cref{fig: directional 3D} shows the directional Young's modulus of the 26 types at $\rho^* = 0.2$ as surfaces whose distance from the origin and color give $E(\mathbf{d})/E^*_{[100]}$. Three groups of shapes appear. The types with $A_z > 1$ are stiffest along the body diagonals $\langle 111 \rangle$, markedly for P, W, K, and C(D), with $E_{[111]}/E_{[100]} = 2.28$, 1.55, 1.50, and 1.27, respectively, and slightly for G, L, $\pm$Y, PN, and C(S). The types with $A_z < 1$ are stiffest along the cube axes and form cross-like surfaces, markedly for F, N, FRD, D$'$, and D, with $E_{[111]}/E_{[100]} = 0.51$, 0.54, 0.64, 0.74, and 0.76, respectively. Finally, S, C(Y), C(G), C(I$_2$-Y**), C($\pm$Y), P2--DG, and W$_z$I--W$_{xx}$ are nearly isotropic, with $E_{max}/E_{min} \leq 1.05$. The anisotropy at the same density thus varies widely among the types, from these nearly isotropic sheets to $E_{max}/E_{min} = 2.28$ for P, 1.95 for F, and 1.84 for N.

\begin{figure}[ht!]
    \centering
    \includegraphics[width=\textwidth]{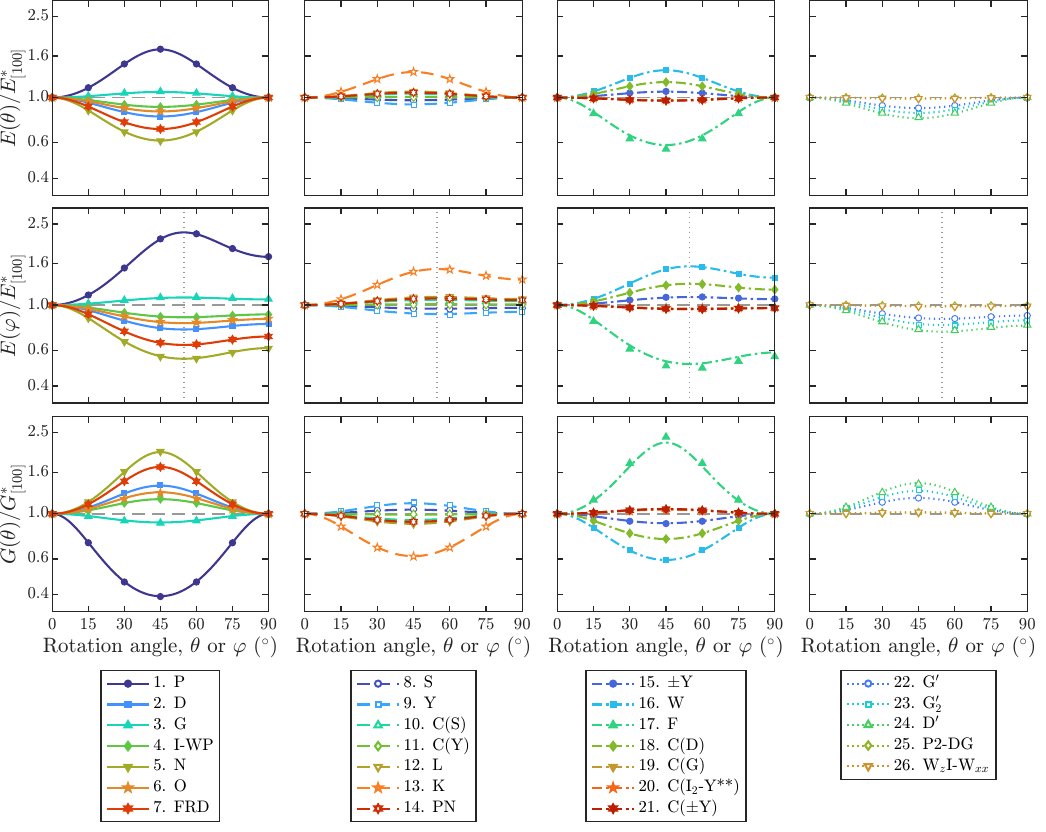}
    \caption{Directional moduli of the 26 TPMS types at $\rho^* = 0.20$ and $\nu_s = 0.30$ versus the rotation angle, normalized by their values along the cube axes: Young's modulus $E(\theta)$ for a rotation by $\theta$ about $\langle 001 \rangle$ (top row), Young's modulus $E(\varphi)$ for a rotation by $\varphi$ in the $(1\bar{1}0)$ plane, with the direction $\langle 111 \rangle$ at $\varphi = 54.7^\circ$ marked by dotted lines (middle row), and shear modulus $G(\theta)$ of \cref{eq: directional G} (bottom row), from the closed-form formulas (lines) and the FEA data (markers). The types 1--7, 8--14, 15--21, and 22--26 of \cref{tab: TPMS used} are shown from left to right.}
    \label{fig: directional rotation}
\end{figure}

\Cref{fig: directional rotation} quantifies the effect of rotating the unit cell at $\rho^* = 0.2$. A rotation by $45^\circ$ about $\langle 001 \rangle$ increases the Young's modulus of P along the loading direction by 73\%, but it reduces the shear modulus in the rotated plane to 39\% of its value along the cube axes, i.e., by the factor $1/A_z$ of \cref{eq: directional G}. For F, the same rotation reduces the Young's modulus by 42\% and increases the shear modulus by a factor of 2.2. The rotation therefore exchanges normal and shear stiffness, in proportions set by $A_z$. A rotation in the $(1\bar{1}0)$ plane reaches the extreme directions, and the Young's modulus along $\langle 111 \rangle$ ranges from 0.51 times that along $\langle 100 \rangle$ for F to 2.28 times for P. In contrast, rotations change the moduli of the nearly isotropic types by at most 6\%, so that their orientation is irrelevant for design, whereas for P, F, N, FRD, K, and W, the orientation of the unit cell is a design variable as influential as its density. The directional moduli computed from the FEA data (markers) coincide with those of the formulas, which is consistent with the accuracy of the derived $A_z$ in \cref{tab: summary formulas}.

\begin{figure}[ht!]
    \centering
    \includegraphics[width=\textwidth]{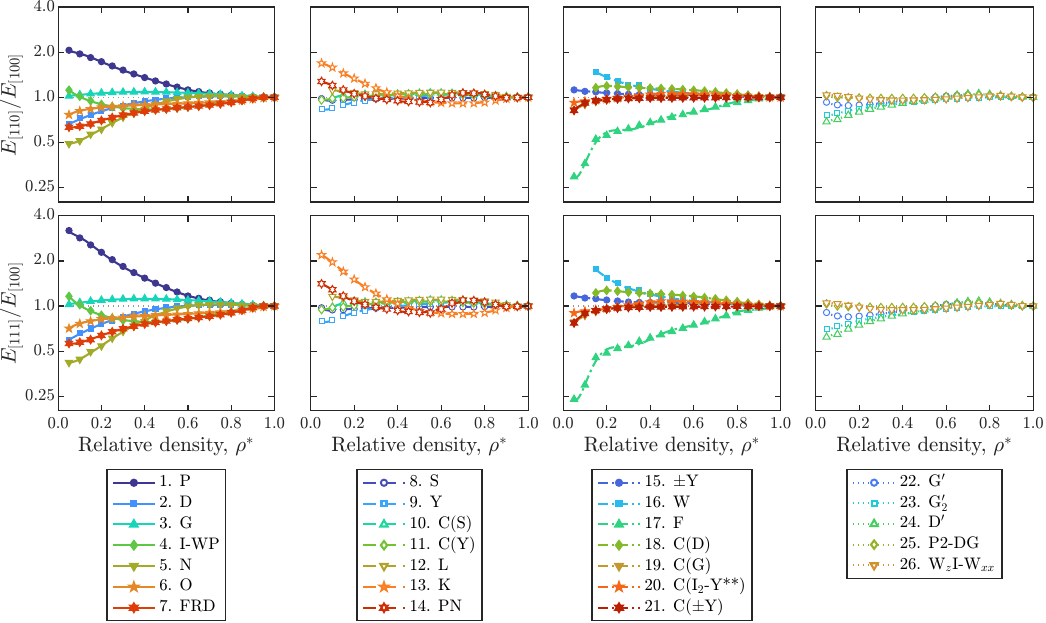}
    \caption{Ratios $E_{[110]}/E_{[100]}$ (top row) and $E_{[111]}/E_{[100]}$ (bottom row) of the 26 TPMS types versus the relative density for $\nu_s = 0.30$, from the closed-form formulas (lines) and the FEA data (markers), on a logarithmic scale. The types 1--7, 8--14, 15--21, and 22--26 of \cref{tab: TPMS used} are shown from left to right.}
    \label{fig: directional ratios}
\end{figure}

The ratios $E_{[110]}/E_{[100]}$ and $E_{[111]}/E_{[100]}$ in \cref{fig: directional ratios} show how the anisotropy evolves with the density. For most types, both ratios tend to one as the density increases, i.e., the anisotropy is largest for the thinnest sheets. For P, $E_{[111]}/E_{[100]}$ decreases from 2.87 at $\rho^* = 0.1$ to 1.32 at $\rho^* = 0.5$, and for F, it increases from 0.30 to 0.69, consistently with the scaling exponents of \cref{subsubsec: database scaling}. A few types behave differently. I-WP and G become more anisotropic as the density increases, e.g., $E_{[111]}/E_{[100]}$ of I-WP changes from 1.01 at $\rho^* = 0.1$ to 0.79 at $\rho^* = 0.5$. More importantly for design, the stiffest direction of some types changes with the density. For K and PN, it moves from $\langle 111 \rangle$ to $\langle 100 \rangle$ at about $\rho^* = 0.45$ and 0.3, respectively, and for C(S), C(I$_2$-Y**), and Y, it moves from $\langle 100 \rangle$ to $\langle 111 \rangle$ at about $\rho^* = 0.1$, 0.3, and 0.4, respectively, although the anisotropy of these three types is small near the transition. In anisotropic functionally graded TPMS structures \citep{Tran26_IterativeorderShear, Duong25_NaturalVibrations}, the best orientation of the unit cells may therefore depend on the local density. Since the formulas give the complete cubic stiffness for any density and parent material, the stiffness of a rotated cell follows from the standard tensor rotation of $\CC$ at no additional cost, which allows such orientations to be analyzed and optimized directly at the structural scale.

\section{Conclusions}
\label{sec: Conclusion}
This work proposed an FEA-based unified homogenization framework that turns a cubic TPMS defined by an implicit function into verified homogenized data and into closed-form, parent-material-dependent, and physically admissible formulas of its full cubic stiffness. The framework was applied to 26 sheet-based TPMS types over $0 \leq \rho^* \leq 1$ and for $0.20 \leq \nu_s \leq 0.40$. The main conclusions are as follows.
\begin{itemize}
    \item The three steps of the framework, i.e., geometric pre-processing, homogenization processing, and formulation post-processing, each end with explicit acceptance criteria. The grid of every homogenized case and the form of every formula are therefore selected automatically, and the same procedure and settings apply to all types. Since the steps communicate only through their output, new unit cells, parent materials, homogenization cores, and properties can be added to one step without modifying the others.
    \item The FEA data agree with the catalog of \citet{Fisher23_CatalogTriply} for all 26 types, with a mean difference of 1.6--1.8\% for the moduli and 0.7\% for the Poisson's ratio. Larger differences occur only for the thinnest walls, at $\rho^* \leq 0.3$, where the checks of Step 2 required the finest grids, of up to 160 voxels per cell edge. These differences are attributed to the catalog grid, which is limited to 100 voxels per cell edge, whereas the present framework refines the grid of every case automatically until it has converged, and thus obtains the most accurate value. The scatter among other published data for the same type is much larger than these differences.
    \item The closed-form formulas of $E^*$, $G^*$, and $\nu^*$ are short, with 24 coefficients per type on average for the three formulas together, and accurate, with $R^2 \geq 0.9986$ and a mean MAPE of 0.56\%, 0.58\%, and 0.27\%, respectively. Their coefficients are obtained by linear and constrained least squares, so that every formula strictly satisfies the conditions of the Voigt bound at both ends of the density range. Every formula is also physically valid on a check grid that extends beyond the data, in density and in $\nu_s$.
    \item The present formulas are much more accurate than the widely used functions of \citet{Nguyen-Xuan23_ModellingFunctionally}, which do not account for the Poisson's ratio of the parent material. Applying these functions to different parent materials leads to significant errors, which reach 42\% for $\nu^*$ and 170\% for $K^*$ of the I-WP sheet, while the errors of the present formulas remain below 1\%.
    \item The bulk modulus $K^*$, the Zener index $A_z$, and the full stiffness matrix are derived from the three fitted formulas through the exact cubic relations, without any fit of their own. They reproduce FEA data with a mean MAPE of 0.64\% and 0.59\%, respectively, which shows that the three formulas of each type describe a consistent cubic material.
    \item The stiffness of the types differs markedly. Type F is the stiffest under normal loading and the most compliant under shear, whereas P has the largest shear modulus at low densities. At $\rho^* = 0.2$, the local scaling exponents of $E^*$ and $G^*$ are between about 1.1 and 1.9, so the sheets deform mainly by stretching. For several types, the exponents have pronounced maxima close to the density $\rho^*_{crit,void}$ at which the void phase becomes isolated.
    \item The parent material has no significant effect on $E^*$ and $G^*$, which change by less than 6\% and 11\%, respectively, on $0.20 \leq \nu_s \leq 0.40$ at any density, and the selected $E^*$ of 12 types does not depend on $\nu_s$ at all. In contrast, it strongly affects $K^*$, which changes by up to 48\%, and $\nu^*$, which increases linearly with $\nu_s$. All trends vary smoothly over $0 \leq \nu_s \leq 0.45$, which supports the use of the formulas for ceramic and polymeric parent materials.
    \item The orientation of the unit cell matters as much as its density for the most anisotropic types. At $\rho^* = 0.2$, the Young's modulus along $\langle 111 \rangle$ ranges from 0.51 times that along $\langle 100 \rangle$ for F to 2.28 times for P, whereas seven types are nearly isotropic, with $E_{max}/E_{min} \leq 1.05$. For K, PN, C(S), C(I$_2$-Y**), and Y, the stiffest direction changes with the density, so that the best orientation of the cells in graded structures may depend on the local density.
\end{itemize}

The formulas give the complete cubic stiffness of the 26 types for any density and any isotropic parent material with $0 \leq \nu_s \leq 0.45$ at a negligible computational cost, which allows their direct use in the multiscale analysis and design of TPMS structures, e.g., functionally graded plates and shells as well as RotTPMS metamaterials. They also enable material design and optimization, e.g., the selection of the type, density distribution, and orientation of unit cells that give a target stiffness or anisotropy. In addition, they can guide experiments by identifying the most promising types and densities before any specimen is printed, reducing the number of tests required. The present work is limited to the linear elastic behavior of ideal, infinitely periodic unit cells. Manufacturing defects, such as surface roughness, internal porosity, and wall thickness deviations, as well as the size effects of finite specimens, are not considered. Future work will validate the formulas by compression tests on additively manufactured Ti-6Al-4V specimens and extend the framework to the post-elastic regime, i.e., to the yield and plateau stresses and the absorbed energy, and to other effective properties, such as thermal conductivity, and other unit cells, such as network-based TPMS and strut-based lattices.


\section*{Acknowledgments}
This work was supported by the project entitled VUNI.2526.CAIR.11 -- ``BioDroneX: AI-Enhanced Bio-Inspired Drone for Adaptive Multi-Environment Missions'' at the Center for AI Research, VinUniversity. Cluster computing was used in part in this work through the Research Group Linkage Program at the CIRTech Institute, HUTECH University. 

\appendix

\section{Alternative implicit functions of the TPMS types}
\label[appendix]{appx: alternative functions}
\setcounter{table}{0}
\renewcommand{\thetable}{A.\arabic{table}}

Several of the surfaces in \cref{tab: TPMS used} have been approximated by more than one implicit function in the literature. \Cref{tab: TPMS alternative} lists the alternative functions that were not used in this work, numbered as in \cref{tab: TPMS used}. They approximate the same surfaces, but, according to the mean curvature computed by \citet{Fisher23_CatalogTriply}, their zero level sets do not ensure a zero mean curvature everywhere on the surface, which is why the functions of \cref{tab: TPMS used} were preferred. Since the alternative functions also produce sheets of different shapes and different $t$--$\rho^*$ relationships, the formulas of this work apply only to the functions of \cref{tab: TPMS used}.

\begin{table}[!ht]
    \centering
    \caption{Alternative implicit functions $f(X,Y,Z) = t$ reported in the literature for some of the TPMS types of \cref{tab: TPMS used}.}
    \label{tab: TPMS alternative}
    \footnotesize
    {\renewcommand\arraystretch{1.0}
    {\tabcolsep = 1.5mm
    \resizebox{\linewidth}{!}{%
    \begin{tabular}{rll}
        \hline
        No. & Type & Implicit function $f(X,Y,Z) = t$ \\
        \hline
        2 & D & \fncite{vonSchnering91_NodalSurfaces}$\cos(X) \cos(Y) \cos(Z) + \sin(X) \sin(Y) \cos(Z) + \sin(X) \cos(Y) \sin(Z) + \cos(X) \sin(Y) \sin(Z) = t$ \\
          & & \fncite{vonSchnering91_NodalSurfaces}$\cos(X) \cos(Y) \cos(Z) + \sin(X) \sin(Y) \sin(Z) = t$ \\[2pt]
        4 & I-WP & \fncite{Wohlgemuth01_TriplyPeriodic}$\cos(X) \cos(Y) + \cos(Y) \cos(Z) + \cos(Z) \cos(X) + 0.25 = t$ \\[2pt]
        5 & N & \fncite{vonSchnering91_NodalSurfaces}$\cos(X) + \cos(Y) + \cos(Z) + 4 \cos(X) \cos(Y) \cos(Z) = t$ \\
          & & \fncite{Wohlgemuth01_TriplyPeriodic}$0.6 \left( \cos(X) + \cos(Y) + \cos(Z) \right) - 0.4 \cos(X) \cos(Y) \cos(Z) + 0.3 = t$ \\[2pt]
        6 & O & \fncite{Wohlgemuth01_TriplyPeriodic}$0.6 \left( \cos(X) \cos(Y) + \cos(Y) \cos(Z) + \cos(Z) \cos(X) \right) - 0.4 \left( \cos(X) + \cos(Y) + \cos(Z) \right) - 1 = t$ \\[2pt]
        7 & FRD & \fncite{vonSchnering91_NodalSurfaces}$4 \cos(X) \cos(Y) \cos(Z) - \left( \cos(2X) \cos(2Y) + \cos(2Y) \cos(2Z) + \cos(2Z) \cos(2X) \right) = t$ \\[2pt]
        13 & K & \fncite{Hoffman03_TableSurfaces}$0.6 \left( \cos(X) + \cos(Y) + \cos(Z) \right) + 0.7 \left( \cos(X) \cos(Y) + \cos(Y) \cos(Z) + \cos(Z) \cos(X) \right)$ \\
          & & \fnindent${} - 0.9 \cos(2X) \cos(2Y) \cos(2Z) + 0.4 = t$ \\[2pt]
        14 & PN & \fncite{Wohlgemuth01_TriplyPeriodic}$0.35 \cos(X) \cos(Y) \cos(Z) + 0.2 \left( \cos(X) + \cos(Y) + \cos(Z) \right) + 0.2 \cos(2X) \cos(2Y) \cos(2Z)$ \\
          & & \fnindent${} + 0.1 \left( \cos(2X) + \cos(2Y) + \cos(2Z) \right) + 0.05 \left( \cos(3X) + \cos(3Y) + \cos(3Z) \right)$ \\
          & & \fnindent${} + 0.1 \left( \cos(X) \cos(Y) + \cos(Y) \cos(Z) + \cos(Z) \cos(X) \right) = t$ \\[2pt]
        18 & C(D) & \fncite{vonSchnering91_NodalSurfaces}$\cos(3X) \cos(Y) \cos(Z) - \sin(3X) \sin(Y) \sin(Z) + \cos(X) \cos(3Y) \cos(Z) - \sin(X) \sin(3Y) \sin(Z)$ \\
          & & \fnindent${} + \cos(X) \cos(Y) \cos(3Z) - \sin(X) \sin(Y) \sin(3Z) = t$ \\[2pt]
        25 & P2--DG & \fncite{Wohlgemuth01_TriplyPeriodic}$0.7 \left( \sin(2X) \cos(Y) \sin(Z) + \sin(2Y) \cos(Z) \sin(X) + \sin(2Z) \cos(X) \sin(Y) \right)$ \\
          & & \fnindent${} - 0.1 \left( \cos(2X) \cos(2Y) + \cos(2Y) \cos(2Z) + \cos(2Z) \cos(2X) \right)$ \\
          & & \fnindent${} - 0.2 \left( \cos(2X) + \cos(2Y) + \cos(2Z) \right) = t$ \\
        \hline
    \end{tabular}}}}
\end{table}

\section{Coefficients of the closed-form formulas}
\label[appendix]{appx: coefficients}
\setcounter{table}{0}
\renewcommand{\thetable}{B.\arabic{table}}

This appendix lists, for each of the 26 TPMS types, the selected form $\theta^*$ and the functions $h(\rho^*, \nu_s)$, $f(\rho^*)$, and $g(\rho^*)$ of \cref{eq: formula functions}, with $u = 2\rho^* - 1$, of the closed-form formulas of $E^*$, $G^*$, and $\nu^*$ (\cref{eq: formula general moduli,eq: formula general Poisson}), together with their accuracy metrics, in \cref{tab: formulas E,tab: formulas G,tab: formulas nu}. With these functions, the derived $K^*$ and $A_z$ follow from \cref{eq: derived K Az}, and the complete stiffness matrix follows from \cref{eq: CC,eq: C_ij EGnu}. The coefficients are printed with four significant digits. This is a limit of the presentation in tables, which is why the rounding is part of Substep 3e, where the rounded formulas are checked to be physically valid on $\Omega$ and to have a MAPE at most $\varepsilon_r$ above that of the full-precision formulas. The accuracy metrics reported in this work are those of the full-precision formulas. A function equal to 0 is omitted from the formula, i.e., $p = -1$ for $f$ and $r = -1$ for $g$. The accuracy class index $l$ of \cref{eq: class index} indicates which accuracy targets each formula meets, with $l = 1$ for the strictest ones. \Cref{tab: formulas K Az} lists, for each type, the largest absolute coefficient $\max_i |c_i|$ of the three formulas and the accuracy of the derived $K^*$ and $A_z$, including their weighted MAPE, with their accuracy class index $q$ of Substep 3e.

\begin{landscape}
\begin{table}[!p]
    \centering
    \caption{Selected formulas of the normalized Young's modulus, $E^*(\rho^*, \nu_s) = (\rho^*)^{h} \exp\{(1 - \rho^*) [f + \nu_s \, g]\}$, with $u = 2\rho^* - 1$: form $\theta^* = (\delta_1, \delta_2, p, r)$, number of coefficients $k$, accuracy class index $l$, accuracy metrics, and functions $h(\rho^*, \nu_s)$, $f(\rho^*)$, and $g(\rho^*)$.}
    \label{tab: formulas E}
    \footnotesize
    {\renewcommand\arraystretch{1.15}
    {\tabcolsep = 1.2mm
    \begin{tabular}{rl c c c c c c >{\raggedright\arraybackslash}p{2.9cm} >{\raggedright\arraybackslash}p{6.7cm} >{\raggedright\arraybackslash}p{4.0cm}}
        \toprule
        No. & Type & $\theta^*$ & $k$ & $l$ & $R^2$ & RMSE & MAPE (\%) & $h(\rho^*, \nu_s)$ & $f(\rho^*)$ & $g(\rho^*)$ \\
        \midrule
        1 & P & $(0, 0, 7, -1)$ & 9 & 1 & 0.99996 & 0.0018 & 0.47 & $2.345$ & $0.4298 + 0.1710u + 0.7325u^{2} - 1.871u^{3} - 1.522u^{4} + 2.292u^{5} + 2.366u^{6} - 2.066u^{7}$ & $0$ \\
        2 & D & $(0, 0, 2, 0)$ & 5 & 1 & 0.99990 & 0.0027 & 0.41 & $1.084$ & $-0.9834 - 0.2277u + 0.1807u^{2}$ & $-0.3265$ \\
        3 & G & $(1, 0, 1, -1)$ & 4 & 1 & 0.99996 & 0.0017 & 0.40 & $1.000 + 0.1044\nu_s$ & $-1.366 - 0.1822u$ & $0$ \\
        4 & I-WP & $(0, 1, 1, 0)$ & 5 & 1 & 0.99995 & 0.0021 & 0.37 & $1.069 - 1.922\rho^*$ & $-2.362 - 0.5799u$ & $0.3151$ \\
        5 & N & $(0, 1, -1, 2)$ & 5 & 1 & 0.99997 & 0.0015 & 0.48 & $1.283 + 0.7523\rho^*$ & $0$ & $-0.2159 + 0.1155u + 0.1987u^{2}$ \\
        6 & O & $(0, 1, 1, -1)$ & 4 & 1 & 0.99989 & 0.0030 & 0.41 & $1.044 - 1.103\rho^*$ & $-1.547 - 0.3360u$ & $0$ \\
        7 & FRD & $(0, 0, 4, -1)$ & 6 & 1 & 0.99990 & 0.0029 & 0.49 & $1.049$ & $-0.7167 + 0.3966u + 0.1657u^{2} - 0.3677u^{3} - 0.5994u^{4}$ & $0$ \\
        8 & S & $(0, 0, 5, -1)$ & 7 & 1 & 0.99994 & 0.0022 & 0.41 & $1.759$ & $-0.1676 - 0.4125u + 0.4690u^{2} + 0.4592u^{3} + 0.2273u^{4} - 0.9728u^{5}$ & $0$ \\
        9 & Y & $(0, 0, 4, -1)$ & 6 & 5 & 0.99989 & 0.0030 & 0.80 & $2.771$ & $1.223 - 0.7221u + 0.3440u^{2} - 1.092u^{3} + 1.114u^{4}$ & $0$ \\
        10 & C(S) & $(1, 0, 5, -1)$ & 8 & 1 & 0.99998 & 0.0011 & 0.43 & $4.885 + 0.06652\nu_s$ & $4.091 - 2.493u + 0.9161u^{2} - 0.03089u^{3} + 2.447u^{4} - 2.240u^{5}$ & $0$ \\
        11 & C(Y) & $(0, 0, 4, -1)$ & 6 & 1 & 0.99992 & 0.0024 & 0.46 & $1.165$ & $-1.224 - 0.2026u + 0.08220u^{2} + 0.2317u^{3} + 0.2504u^{4}$ & $0$ \\
        12 & L & $(0, 0, 7, -1)$ & 9 & 5 & 0.99970 & 0.0047 & 0.85 & $4.778$ & $3.697 - 2.473u + 1.470u^{2} - 2.355u^{3} - 2.336u^{4} + 3.692u^{5} + 5.626u^{6} - 3.542u^{7}$ & $0$ \\
        13 & K & $(0, 0, 4, 0)$ & 7 & 1 & 0.99994 & 0.0022 & 0.42 & $1.264$ & $-0.8069 + 0.4629u - 0.8246u^{2} - 0.2707u^{3} + 0.5500u^{4}$ & $0.1446$ \\
        \bottomrule
    \end{tabular}}}
\end{table}

\begin{table}[!p]
    \centering
    \addtocounter{table}{-1}
    \renewcommand{\thetable}{B.\arabic{table} (continued)}
    \caption{Selected formulas of the normalized Young's modulus, $E^*(\rho^*, \nu_s) = (\rho^*)^{h} \exp\{(1 - \rho^*) [f + \nu_s \, g]\}$, with $u = 2\rho^* - 1$: form $\theta^* = (\delta_1, \delta_2, p, r)$, number of coefficients $k$, accuracy class index $l$, accuracy metrics, and functions $h(\rho^*, \nu_s)$, $f(\rho^*)$, and $g(\rho^*)$.}
    \footnotesize
    {\renewcommand\arraystretch{1.15}
    {\tabcolsep = 1.2mm
    \begin{tabular}{rl c c c c c c >{\raggedright\arraybackslash}p{2.9cm} >{\raggedright\arraybackslash}p{6.7cm} >{\raggedright\arraybackslash}p{4.0cm}}
        \toprule
        No. & Type & $\theta^*$ & $k$ & $l$ & $R^2$ & RMSE & MAPE (\%) & $h(\rho^*, \nu_s)$ & $f(\rho^*)$ & $g(\rho^*)$ \\
        \midrule
        14 & PN & $(1, 0, 4, -1)$ & 7 & 1 & 0.99992 & 0.0025 & 0.50 & $1.130 - 0.06942\nu_s$ & $-1.296 + 0.05911u - 0.2782u^{2} + 0.8564u^{3} + 0.3621u^{4}$ & $0$ \\
        15 & $\pm$Y & $(0, 1, -1, 5)$ & 8 & 1 & 0.99997 & 0.0014 & 0.49 & $1.454 + 0.6570\rho^*$ & $0$ & $-0.08219 - 0.004953u - 0.6421u^{2} + 0.6365u^{3} + 0.8763u^{4} - 0.8668u^{5}$ \\
        16 & W & $(0, 1, 1, -1)$ & 4 & 19 & 0.99991 & 0.0026 & 1.09 & $1.957 - 0.7537\rho^*$ & $-0.3492 - 0.4555u$ & $0$ \\
        17 & F & $(0, 1, 3, 0)$ & 7 & 5 & 0.99993 & 0.0023 & 0.98 & $1.000 - 5.788\rho^*$ & $-4.607 - 2.355u + 0.5165u^{2} - 0.2290u^{3}$ & $0.3479$ \\
        18 & C(D) & $(1, 1, 1, -1)$ & 5 & 1 & 0.99996 & 0.0017 & 0.48 & $2.772 + 0.2010\nu_s + 6.688\rho^*$ & $5.943 + 1.442u$ & $0$ \\
        19 & C(G) & $(1, 0, 9, 9)$ & 22 & 22 & 0.99958 & 0.0065 & 1.04 & $6.574 + 12.77\nu_s$ & $5.742 - 4.210u + 1.975u^{2} + 6.150u^{3} + 13.44u^{4} - 15.36u^{5} - 29.76u^{6} + 9.278u^{7} + 22.35u^{8} - 4.042u^{9}$ & $18.04 - 7.849u + 4.486u^{2} - 3.474u^{3} + 2.589u^{4} - 9.737u^{5} - 2.857u^{6} + 21.18u^{7} + 11.84u^{8} - 21.44u^{9}$ \\
        20 & C(I$_{2}$-Y**) & $(1, 0, 2, -1)$ & 5 & 1 & 0.99995 & 0.0020 & 0.44 & $1.227 + 0.06558\nu_s$ & $-0.9316 - 0.1892u + 0.2521u^{2}$ & $0$ \\
        21 & C($\pm$Y) & $(0, 0, 0, 2)$ & 5 & 1 & 0.99993 & 0.0023 & 0.45 & $1.000$ & $-1.477$ & $0.1845 + 0.1581u - 0.1630u^{2}$ \\
        22 & G$'$ & $(0, 0, 4, -1)$ & 6 & 1 & 0.99998 & 0.0011 & 0.33 & $1.620$ & $-0.3536 - 0.6256u - 0.3018u^{2} + 0.008796u^{3} + 0.9043u^{4}$ & $0$ \\
        23 & G$'_{2}$ & $(0, 0, 5, -1)$ & 7 & 1 & 0.99997 & 0.0015 & 0.50 & $1.449$ & $-0.5702 - 0.3793u + 0.1969u^{2} + 0.3396u^{3} + 0.3709u^{4} - 0.5426u^{5}$ & $0$ \\
        24 & D$'$ & $(0, 1, 1, -1)$ & 4 & 5 & 0.99981 & 0.0038 & 0.94 & $1.738 + 4.562\rho^*$ & $2.719 + 1.451u$ & $0$ \\
        25 & P2--DG & $(0, 0, 4, -1)$ & 6 & 1 & 0.99997 & 0.0015 & 0.48 & $1.517$ & $-0.5105 - 0.3431u - 0.2501u^{2} - 0.08934u^{3} + 0.7095u^{4}$ & $0$ \\
        26 & W$_{z}$I--W$_{xx}$ & $(0, 0, 4, 0)$ & 7 & 1 & 0.99990 & 0.0028 & 0.43 & $1.282$ & $-0.9679 - 0.2351u - 0.2870u^{2} + 0.2069u^{3} + 0.6733u^{4}$ & $0.1954$ \\
        \bottomrule
    \end{tabular}}}
\end{table}
\end{landscape}

\begin{landscape}
\begin{table}[!p]
    \centering
    \caption{Selected formulas of the normalized shear modulus, $G^*(\rho^*, \nu_s) = (\rho^*)^{h} \exp\{(1 - \rho^*) [f + \nu_s \, g]\}$, with $u = 2\rho^* - 1$: form $\theta^* = (\delta_1, \delta_2, p, r)$, number of coefficients $k$, accuracy class index $l$, accuracy metrics, and functions $h(\rho^*, \nu_s)$, $f(\rho^*)$, and $g(\rho^*)$.}
    \label{tab: formulas G}
    \footnotesize
    {\renewcommand\arraystretch{1.15}
    {\tabcolsep = 1.2mm
    \begin{tabular}{rl c c c c c c >{\raggedright\arraybackslash}p{2.9cm} >{\raggedright\arraybackslash}p{6.7cm} >{\raggedright\arraybackslash}p{4.0cm}}
        \toprule
        No. & Type & $\theta^*$ & $k$ & $l$ & $R^2$ & RMSE & MAPE (\%) & $h(\rho^*, \nu_s)$ & $f(\rho^*)$ & $g(\rho^*)$ \\
        \midrule
        1 & P & $(0, 1, -1, 3)$ & 6 & 1 & 0.99996 & 0.0018 & 0.50 & $1.281 + 0.8389\rho^*$ & $0$ & $0.6077 + 1.069u + 0.06529u^{2} - 1.113u^{3}$ \\
        2 & D & $(0, 0, 1, 2)$ & 6 & 1 & 0.99997 & 0.0016 & 0.50 & $1.073$ & $-1.488 + 0.1524u$ & $1.275 + 0.3804u - 0.07590u^{2}$ \\
        3 & G & $(0, 0, 0, 2)$ & 5 & 1 & 0.99989 & 0.0028 & 0.46 & $1.011$ & $-1.432$ & $1.034 + 0.1772u - 0.3482u^{2}$ \\
        4 & I-WP & $(0, 0, 3, 1)$ & 7 & 1 & 0.99985 & 0.0034 & 0.49 & $1.022$ & $-1.645 - 0.1487u + 0.3167u^{2} + 0.2577u^{3}$ & $0.6760 + 0.4934u$ \\
        5 & N & $(0, 0, 3, 2)$ & 8 & 1 & 0.99996 & 0.0020 & 0.48 & $1.034$ & $-1.248 + 0.8029u - 0.5322u^{2} - 0.3948u^{3}$ & $0.5739 + 0.3310u + 0.3782u^{2}$ \\
        6 & O & $(0, 0, 2, 0)$ & 5 & 1 & 0.99990 & 0.0027 & 0.45 & $1.280$ & $-0.8478 - 0.1405u - 0.1382u^{2}$ & $0.4879$ \\
        7 & FRD & $(0, 0, 6, 0)$ & 9 & 1 & 0.99994 & 0.0023 & 0.42 & $1.000$ & $-1.444 + 0.4196u - 0.2822u^{2} - 0.3631u^{3} - 0.5033u^{4} + 0.7729u^{5} + 0.9492u^{6}$ & $0.7462$ \\
        8 & S & $(0, 0, 3, 1)$ & 7 & 1 & 0.99991 & 0.0027 & 0.50 & $1.118$ & $-1.332 + 0.05783u + 0.1411u^{2} + 0.06394u^{3}$ & $0.9813 + 0.3258u$ \\
        9 & Y & $(0, 0, 3, 0)$ & 6 & 5 & 0.99989 & 0.0030 & 0.75 & $2.229$ & $0.3179 + 0.02708u + 0.4693u^{2} - 1.039u^{3}$ & $0.8738$ \\
        10 & C(S) & $(0, 0, 6, 1)$ & 10 & 1 & 0.99999 & 0.0009 & 0.34 & $4.231$ & $3.100 - 1.738u + 0.5727u^{2} - 0.7904u^{3} + 2.666u^{4} - 1.090u^{5} - 1.023u^{6}$ & $0.9894 + 0.2978u$ \\
        11 & C(Y) & $(0, 0, 0, 1)$ & 4 & 1 & 0.99987 & 0.0032 & 0.36 & $1.106$ & $-1.419$ & $1.055 + 0.4913u$ \\
        12 & L & $(0, 1, -1, 6)$ & 9 & 1 & 0.99984 & 0.0035 & 0.42 & $1.566 + 1.067\rho^*$ & $0$ & $0.9652 + 0.5636u + 0.06540u^{2} - 0.8238u^{3} - 3.299u^{4} + 1.085u^{5} + 5.073u^{6}$ \\
        13 & K & $(0, 0, 6, 0)$ & 9 & 1 & 0.99982 & 0.0037 & 0.48 & $1.685$ & $-0.3892 - 0.6122u - 0.08444u^{2} - 0.9007u^{3} - 0.3241u^{4} + 1.074u^{5} + 1.739u^{6}$ & $0.4062$ \\
        \bottomrule
    \end{tabular}}}
\end{table}

\begin{table}[!p]
    \centering
    \addtocounter{table}{-1}
    \renewcommand{\thetable}{B.\arabic{table} (continued)}
    \caption{Selected formulas of the normalized shear modulus, $G^*(\rho^*, \nu_s) = (\rho^*)^{h} \exp\{(1 - \rho^*) [f + \nu_s \, g]\}$, with $u = 2\rho^* - 1$: form $\theta^* = (\delta_1, \delta_2, p, r)$, number of coefficients $k$, accuracy class index $l$, accuracy metrics, and functions $h(\rho^*, \nu_s)$, $f(\rho^*)$, and $g(\rho^*)$.}
    \footnotesize
    {\renewcommand\arraystretch{1.15}
    {\tabcolsep = 1.2mm
    \begin{tabular}{rl c c c c c c >{\raggedright\arraybackslash}p{2.9cm} >{\raggedright\arraybackslash}p{6.7cm} >{\raggedright\arraybackslash}p{4.0cm}}
        \toprule
        No. & Type & $\theta^*$ & $k$ & $l$ & $R^2$ & RMSE & MAPE (\%) & $h(\rho^*, \nu_s)$ & $f(\rho^*)$ & $g(\rho^*)$ \\
        \midrule
        14 & PN & $(0, 0, 8, 4)$ & 15 & 7 & 0.99961 & 0.0062 & 0.99 & $1.000$ & $-1.748 - 0.04509u + 2.148u^{2} + 5.096u^{3} - 3.296u^{4} - 11.91u^{5} - 1.381u^{6} + 7.983u^{7} + 3.150u^{8}$ & $0.5062 + 0.6879u + 1.047u^{2} - 0.9675u^{3} - 1.274u^{4}$ \\
        15 & $\pm$Y & $(0, 1, -1, 4)$ & 7 & 1 & 0.99998 & 0.0012 & 0.40 & $1.446 + 0.8670\rho^*$ & $0$ & $0.9189 + 0.6204u - 0.8095u^{2} - 0.3953u^{3} + 1.004u^{4}$ \\
        16 & W & $(0, 1, -1, 0)$ & 3 & 5 & 0.99989 & 0.0029 & 0.77 & $1.559 + 0.4416\rho^*$ & $0$ & $0.8278$ \\
        17 & F & $(0, 0, 8, 6)$ & 17 & 107 & 0.99940 & 0.0075 & 2.48 & $1.000$ & $-1.314 + 0.1584u - 2.241u^{2} - 1.139u^{3} + 16.93u^{4} + 4.061u^{5} - 38.55u^{6} - 2.254u^{7} + 24.35u^{8}$ & $0.2881 + 0.2903u - 0.8322u^{2} + 1.222u^{3} + 4.786u^{4} - 1.875u^{5} - 3.879u^{6}$ \\
        18 & C(D) & $(0, 0, 4, 1)$ & 8 & 1 & 0.99993 & 0.0023 & 0.42 & $6.530$ & $6.670 - 3.268u + 1.995u^{2} - 2.337u^{3} + 1.521u^{4}$ & $0.6544 + 0.3168u$ \\
        19 & C(G) & $(0, 0, 9, 0)$ & 12 & 7 & 0.99960 & 0.0061 & 0.97 & $9.978$ & $10.45 - 5.907u + 4.090u^{2} + 5.181u^{3} + 9.579u^{4} - 20.84u^{5} - 23.66u^{6} + 20.95u^{7} + 21.93u^{8} - 13.20u^{9}$ & $0.8798$ \\
        20 & C(I$_{2}$-Y**) & $(0, 0, 4, 1)$ & 8 & 1 & 0.99992 & 0.0025 & 0.36 & $1.551$ & $-0.6023 - 0.2366u - 0.2094u^{2} - 0.2330u^{3} + 0.6823u^{4}$ & $1.032 + 0.3698u$ \\
        21 & C($\pm$Y) & $(0, 1, 0, 1)$ & 5 & 1 & 0.99992 & 0.0024 & 0.35 & $1.301 + 0.3861\rho^*$ & $-1.012$ & $1.036 + 0.3673u$ \\
        22 & G$'$ & $(0, 1, 2, 1)$ & 7 & 1 & 0.99994 & 0.0023 & 0.36 & $1.794 + 9.107\rho^*$ & $5.898 + 3.257u - 0.9307u^{2}$ & $1.018 + 0.4590u$ \\
        23 & G$'_{2}$ & $(0, 0, 2, 1)$ & 6 & 1 & 0.99995 & 0.0021 & 0.49 & $1.075$ & $-1.498 + 0.1438u + 0.1103u^{2}$ & $1.030 + 0.4157u$ \\
        24 & D$'$ & $(0, 0, 8, 6)$ & 17 & 1 & 0.99998 & 0.0014 & 0.44 & $1.105$ & $-1.749 + 0.8706u + 1.583u^{2} - 0.9311u^{3} - 5.945u^{4} + 1.137u^{5} + 10.98u^{6} - 0.6300u^{7} - 7.276u^{8}$ & $1.185 + 0.2468u + 0.7220u^{2} - 0.08917u^{3} - 4.118u^{4} - 0.03277u^{5} + 3.784u^{6}$ \\
        25 & P2--DG & $(0, 1, 1, 1)$ & 6 & 1 & 0.99995 & 0.0020 & 0.43 & $1.310 + 1.688\rho^*$ & $0.1264 + 0.6479u$ & $0.9267 + 0.2525u$ \\
        26 & W$_{z}$I--W$_{xx}$ & $(0, 0, 4, 1)$ & 8 & 1 & 0.99976 & 0.0045 & 0.42 & $1.337$ & $-1.162 - 0.2325u + 0.1887u^{2} + 0.2245u^{3} + 0.6430u^{4}$ & $0.8821 + 0.5087u$ \\
        \bottomrule
    \end{tabular}}}
\end{table}
\end{landscape}

\begin{landscape}
\begin{table}[!p]
    \centering
    \caption{Selected formulas of the effective Poisson's ratio, $\nu^*(\rho^*, \nu_s) = \nu_s + (1 - \rho^*) [f + \nu_s \, g]$, with $u = 2\rho^* - 1$: form $\theta^* = (p, r)$, number of coefficients $k$, accuracy class index $l$, accuracy metrics, and functions $f(\rho^*)$ and $g(\rho^*)$.}
    \label{tab: formulas nu}
    \footnotesize
    {\renewcommand\arraystretch{1.15}
    {\tabcolsep = 1.2mm
    \begin{tabular}{rl c c c c c c >{\raggedright\arraybackslash}p{8.8cm} >{\raggedright\arraybackslash}p{6.0cm}}
        \toprule
        No. & Type & $\theta^*$ & $k$ & $l$ & $R^2$ & RMSE & MAPE (\%) & $f(\rho^*)$ & $g(\rho^*)$ \\
        \midrule
        1 & P & $(3, 2)$ & 7 & 1 & 0.99963 & 0.0012 & 0.28 & $0.3659 - 0.1715u - 0.07468u^{2} + 0.06954u^{3}$ & $-1.168 - 0.02155u + 0.2616u^{2}$ \\
        2 & D & $(1, 2)$ & 5 & 1 & 0.99953 & 0.0009 & 0.25 & $0.2264 + 0.06310u$ & $-0.9902 - 0.4405u - 0.06464u^{2}$ \\
        3 & G & $(1, 2)$ & 5 & 1 & 0.99981 & 0.0006 & 0.16 & $0.3156 + 0.06347u$ & $-1.144 - 0.5745u - 0.1546u^{2}$ \\
        4 & I-WP & $(6, 1)$ & 9 & 1 & 0.99968 & 0.0008 & 0.27 & $0.1790 - 0.05001u + 0.04851u^{2} + 0.01957u^{3} - 0.1369u^{4} + 0.06876u^{5} + 0.2293u^{6}$ & $-1.080 - 0.1913u$ \\
        5 & N & $(5, 2)$ & 9 & 1 & 0.99950 & 0.0011 & 0.33 & $0.1828 + 0.1303u + 0.001925u^{2} - 0.1390u^{3} + 0.05556u^{4} + 0.07949u^{5}$ & $-0.8490 - 0.3458u - 0.1833u^{2}$ \\
        6 & O & $(0, 3)$ & 5 & 1 & 0.99953 & 0.0011 & 0.36 & $0.1551$ & $-0.8390 - 0.2027u - 0.1807u^{2} + 0.04188u^{3}$ \\
        7 & FRD & $(5, 1)$ & 8 & 1 & 0.99965 & 0.0010 & 0.32 & $0.1136 - 0.02445u + 0.01463u^{2} - 0.06247u^{3} + 0.01768u^{4} + 0.1620u^{5}$ & $-0.8415 - 0.09655u$ \\
        8 & S & $(5, 3)$ & 10 & 1 & 0.99963 & 0.0009 & 0.25 & $0.2549 - 0.03538u - 0.02824u^{2} + 0.04523u^{3} + 0.02313u^{4} - 0.07416u^{5}$ & $-1.089 - 0.3392u + 0.1639u^{2} + 0.2344u^{3}$ \\
        9 & Y & $(6, 5)$ & 13 & 1 & 0.99959 & 0.0009 & 0.25 & $0.2436 - 0.004304u + 0.06001u^{2} + 0.2907u^{3} - 0.1376u^{4} - 0.3879u^{5} + 0.09907u^{6}$ & $-1.012 - 0.1094u - 0.1042u^{2} - 0.6468u^{3} + 0.05793u^{4} + 0.7380u^{5}$ \\
        10 & C(S) & $(5, 2)$ & 9 & 1 & 0.99952 & 0.0009 & 0.26 & $0.2674 + 0.04266u + 0.07559u^{2} - 0.07353u^{3} - 0.02690u^{4} + 0.08867u^{5}$ & $-1.073 - 0.3469u - 0.1392u^{2}$ \\
        11 & C(Y) & $(1, 3)$ & 6 & 1 & 0.99962 & 0.0008 & 0.19 & $0.3009 + 0.05347u$ & $-1.175 - 0.4786u - 0.05150u^{2} + 0.03409u^{3}$ \\
        12 & L & $(8, 6)$ & 16 & 1 & 0.99978 & 0.0007 & 0.17 & $0.2649 + 0.1733u + 0.009239u^{2} + 0.2481u^{3} + 0.4314u^{4} - 1.011u^{5} - 0.4582u^{6} + 0.6202u^{7} - 0.3200u^{8}$ & $-1.163 - 0.5520u - 0.2443u^{2} - 0.8101u^{3} - 1.620u^{4} + 1.522u^{5} + 2.730u^{6}$ \\
        13 & K & $(3, 5)$ & 10 & 1 & 0.99952 & 0.0012 & 0.35 & $0.2077 - 0.1831u + 0.1262u^{2} + 0.1721u^{3}$ & $-1.007 + 0.06472u - 0.3195u^{2} - 0.8068u^{3} + 0.1064u^{4} + 0.4752u^{5}$ \\
        \bottomrule
    \end{tabular}}}
\end{table}

\begin{table}[!p]
    \centering
    \addtocounter{table}{-1}
    \renewcommand{\thetable}{B.\arabic{table} (continued)}
    \caption{Selected formulas of the effective Poisson's ratio, $\nu^*(\rho^*, \nu_s) = \nu_s + (1 - \rho^*) [f + \nu_s \, g]$, with $u = 2\rho^* - 1$: form $\theta^* = (p, r)$, number of coefficients $k$, accuracy class index $l$, accuracy metrics, and functions $f(\rho^*)$ and $g(\rho^*)$.}
    \footnotesize
    {\renewcommand\arraystretch{1.15}
    {\tabcolsep = 1.2mm
    \begin{tabular}{rl c c c c c c >{\raggedright\arraybackslash}p{8.8cm} >{\raggedright\arraybackslash}p{6.0cm}}
        \toprule
        No. & Type & $\theta^*$ & $k$ & $l$ & $R^2$ & RMSE & MAPE (\%) & $f(\rho^*)$ & $g(\rho^*)$ \\
        \midrule
        14 & PN & $(10, 4)$ & 16 & 1 & 0.99957 & 0.0010 & 0.27 & $0.2099 - 0.02224u + 0.2979u^{2} + 1.609u^{3} + 0.7154u^{4} - 6.559u^{5} - 5.716u^{6} + 9.176u^{7} + 9.299u^{8} - 4.334u^{9} - 4.774u^{10}$ & $-1.084 - 0.3609u - 0.2788u^{2} + 0.2806u^{3} + 0.4318u^{4}$ \\
        15 & $\pm$Y & $(3, 5)$ & 10 & 1 & 0.99950 & 0.0010 & 0.22 & $0.2300 + 0.04874u + 0.04066u^{2} - 0.05887u^{3}$ & $-0.9592 - 0.3419u - 0.2695u^{2} + 0.03987u^{3} + 0.1541u^{4} + 0.08778u^{5}$ \\
        16 & W & $(3, 2)$ & 7 & 2 & 0.99922 & 0.0013 & 0.26 & $0.2438 - 0.02620u + 0.08470u^{2} - 0.06502u^{3}$ & $-0.9793 - 0.09979u - 0.1644u^{2}$ \\
        17 & F & $(2, 9)$ & 13 & 1 & 0.99979 & 0.0012 & 0.47 & $0.04295 + 0.06844u + 0.04660u^{2}$ & $-0.7485 - 0.2285u - 0.1662u^{2} + 1.462u^{3} + 0.2516u^{4} - 7.851u^{5} - 0.5021u^{6} + 15.21u^{7} + 0.1481u^{8} - 9.166u^{9}$ \\
        18 & C(D) & $(3, 2)$ & 7 & 1 & 0.99964 & 0.0009 & 0.23 & $0.2619 + 0.06277u + 0.03610u^{2} - 0.02276u^{3}$ & $-0.9389 - 0.3244u - 0.2355u^{2}$ \\
        19 & C(G) & $(11, 3)$ & 16 & 14 & 0.99863 & 0.0025 & 0.71 & $0.2722 + 0.005298u - 0.3014u^{2} + 0.4793u^{3} + 3.708u^{4} + 2.536u^{5} - 14.48u^{6} - 17.09u^{7} + 20.62u^{8} + 28.86u^{9} - 10.21u^{10} - 15.35u^{11}$ & $-1.450 - 0.5479u + 0.6930u^{2} + 0.7186u^{3}$ \\
        20 & C(I$_{2}$-Y**) & $(4, 2)$ & 8 & 1 & 0.99967 & 0.0008 & 0.20 & $0.2665 + 0.05773u - 0.04693u^{2} - 0.01856u^{3} + 0.07296u^{4}$ & $-1.057 - 0.4101u - 0.1126u^{2}$ \\
        21 & C($\pm$Y) & $(0, 3)$ & 5 & 1 & 0.99970 & 0.0007 & 0.20 & $0.2714$ & $-1.182 - 0.4794u - 0.07463u^{2} + 0.07727u^{3}$ \\
        22 & G$'$ & $(4, 2)$ & 8 & 1 & 0.99968 & 0.0008 & 0.22 & $0.2543 + 0.07940u + 0.05461u^{2} - 0.02938u^{3} + 0.04227u^{4}$ & $-1.058 - 0.5069u - 0.2623u^{2}$ \\
        23 & G$'_{2}$ & $(1, 3)$ & 6 & 1 & 0.99951 & 0.0010 & 0.25 & $0.2279 + 0.02074u$ & $-1.031 - 0.3738u + 0.04331u^{2} + 0.09290u^{3}$ \\
        24 & D$'$ & $(6, 3)$ & 11 & 1 & 0.99958 & 0.0009 & 0.23 & $0.2549 + 0.07589u + 0.1157u^{2} + 0.02571u^{3} - 0.2581u^{4} - 0.08280u^{5} + 0.1635u^{6}$ & $-1.140 - 0.4635u + 0.05975u^{2} + 0.2040u^{3}$ \\
        25 & P2--DG & $(5, 2)$ & 9 & 1 & 0.99979 & 0.0006 & 0.16 & $0.2600 + 0.03830u + 0.1079u^{2} + 0.02229u^{3} - 0.07662u^{4} - 0.08144u^{5}$ & $-1.104 - 0.3727u - 0.1153u^{2}$ \\
        26 & W$_{z}$I--W$_{xx}$ & $(9, 1)$ & 12 & 1 & 0.99955 & 0.0009 & 0.20 & $0.2737 - 0.04185u + 0.009029u^{2} + 0.06194u^{3} - 0.08995u^{4} - 0.06228u^{5} + 0.9336u^{6} + 0.9299u^{7} - 0.9880u^{8} - 0.9874u^{9}$ & $-1.163 - 0.3492u$ \\
        \bottomrule
    \end{tabular}}}
\end{table}
\end{landscape}

\begin{table}[!ht]
    \centering
    \caption{Largest coefficient $\max_i |c_i|$ of the three formulas of each type and accuracy of the derived $K^*$ and $A_z$ (\cref{eq: derived K Az}) with respect to the FEA data: accuracy class index $q$, $R^2$, RMSE, MAPE, weighted MAPE (wMAPE), and largest absolute percentage error (maxAPE), the last three in \%.}
    \label{tab: formulas K Az}
    \footnotesize
    {\renewcommand\arraystretch{1.1}
    {\tabcolsep = 1.0mm
    \resizebox{\linewidth}{!}{%
    \begin{tabular}{rl c cccccc cccccc}
        \toprule
        No. & Type & $\max_i |c_i|$ & \multicolumn{6}{c}{$K^*$} & \multicolumn{6}{c}{$A_z$} \\
        \cmidrule(lr){4-9} \cmidrule(lr){10-15}
        ~ & ~ & ~ & $q$ & $R^2$ & RMSE & MAPE & wMAPE & maxAPE & $q$ & $R^2$ & RMSE & MAPE & wMAPE & maxAPE \\
        \midrule
        1  & P                    & 2.37 & 1 & 0.9998 & 0.0034 & 0.60 & 0.57 & 2.4 & 1 & 0.9994 & 0.0189 & 0.59 & 0.71 & 2.0 \\
        2  & D                    & 1.49 & 1 & 0.9996 & 0.0047 & 0.62 & 0.81 & 3.3 & 1 & 0.9983 & 0.0062 & 0.61 & 0.58 & 2.2 \\
        3  & G                    &  1.43 & 0 & 1.0000 & 0.0012 & 0.35 & 0.23 & 1.5 & 0 & 0.9899 & 0.0046 & 0.32 & 0.32 & 1.7 \\
        4  & I-WP                 &  2.36 & 0 & 1.0000 & 0.0018 & 0.44 & 0.40 & 2.1 & 1 & 0.9960 & 0.0074 & 0.64 & 0.66 & 2.4 \\
        5  & N                    &  1.28 & 0 & 1.0000 & 0.0016 & 0.46 & 0.35 & 1.5 & 1 & 0.9990 & 0.0075 & 0.74 & 0.68 & 3.1 \\
        6  & O                    &  1.55 & 0 & 0.9999 & 0.0023 & 0.47 & 0.46 & 1.5 & 0 & 0.9941 & 0.0059 & 0.47 & 0.49 & 1.7 \\
        7  & FRD                  & 1.44 & 0 & 0.9999 & 0.0024 & 0.47 & 0.47 & 2.4 & 1 & 0.9981 & 0.0063 & 0.64 & 0.64 & 2.3 \\
        8  & S                    &  1.76 & 1 & 0.9999 & 0.0030 & 0.59 & 0.59 & 2.7 & 0 & 0.9548 & 0.0040 & 0.33 & 0.32 & 1.1 \\
        9  & Y                    &  2.77 & 1 & 0.9999 & 0.0019 & 0.64 & 0.46 & 2.3 & 1 & 0.9930 & 0.0080 & 0.68 & 0.67 & 2.1 \\
        10 & C(S)                 & 4.89 & 1 & 0.9999 & 0.0024 & 0.63 & 0.51 & 2.3 & 0 & 0.9844 & 0.0047 & 0.31 & 0.31 & 1.3 \\
        11 & C(Y)                 &  1.42 & 1 & 0.9998 & 0.0038 & 0.58 & 0.67 & 3.6 & 0 & 0.9759 & 0.0065 & 0.50 & 0.49 & 1.8 \\
        12 & L                    & 5.63 & 1 & 0.9996 & 0.0049 & 0.92 & 0.95 & 3.4 & 1 & 0.9491 & 0.0102 & 0.75 & 0.75 & 2.6 \\
        13 & K                    & 1.74 & 1 & 0.9998 & 0.0039 & 0.74 & 0.79 & 2.4 & 1 & 0.9996 & 0.0091 & 0.58 & 0.57 & 2.3 \\
        14 & PN                   & 11.91 & 1 & 0.9999 & 0.0019 & 0.56 & 0.46 & 2.2 & 1 & 0.9931 & 0.0132 & 0.98 & 0.94 & 3.8 \\
        15 & $\pm$Y               &  1.45 & 1 & 1.0000 & 0.0013 & 0.61 & 0.31 & 2.9 & 0 & 0.9941 & 0.0040 & 0.27 & 0.28 & 1.1 \\
        16 & W                    & 1.96 & 1 & 0.9999 & 0.0019 & 0.95 & 0.39 & 5.1 & 1 & 0.9955 & 0.0175 & 0.84 & 0.91 & 4.5 \\
        17 & F                    & 38.55 & 2 & 0.9999 & 0.0020 & 1.05 & 0.41 & 6.7 & 4 & 0.9961 & 0.0145 & 2.19 & 1.95 & 7.9 \\
        18 & C(D)                 & 6.69 & 1 & 1.0000 & 0.0018 & 0.53 & 0.39 & 2.5 & 0 & 0.9965 & 0.0058 & 0.42 & 0.42 & 1.1 \\
        19 & C(G)                 & 29.76 & 2 & 0.9993 & 0.0070 & 1.42 & 1.50 & 8.5 & 0 & 0.9955 & 0.0057 & 0.42 & 0.43 & 1.6 \\
        20 & C(I$_{2}$-Y**)       &  1.55 & 0 & 0.9999 & 0.0025 & 0.46 & 0.51 & 2.4 & 0 & 0.9958 & 0.0039 & 0.33 & 0.32 & 0.8 \\
        21 & C($\pm$Y)            &  1.48 & 1 & 0.9999 & 0.0023 & 0.50 & 0.46 & 2.8 & 0 & 0.9949 & 0.0042 & 0.31 & 0.30 & 1.8 \\
        22 & G$'$                 &  9.11 & 0 & 0.9999 & 0.0024 & 0.43 & 0.42 & 2.1 & 0 & 0.9979 & 0.0037 & 0.32 & 0.32 & 0.9 \\
        23 & G$'_{2}$             &  1.50 & 1 & 0.9999 & 0.0019 & 0.60 & 0.40 & 2.9 & 1 & 0.9967 & 0.0063 & 0.59 & 0.58 & 2.2 \\
        24 & D$'$                 & 10.98 & 1 & 0.9998 & 0.0034 & 0.90 & 0.83 & 2.9 & 1 & 0.9965 & 0.0097 & 0.89 & 0.86 & 3.0 \\
        25 & P2--DG               & 1.69 & 1 & 0.9999 & 0.0020 & 0.61 & 0.45 & 2.9 & 0 & 0.9678 & 0.0047 & 0.38 & 0.38 & 1.4 \\
        26 & W$_{z}$I--W$_{xx}$   &  1.34 & 1 & 0.9997 & 0.0042 & 0.60 & 0.77 & 3.1 & 0 & 0.9863 & 0.0050 & 0.35 & 0.35 & 1.4 \\
        \bottomrule
    \end{tabular}}}}
\end{table}

\section{Comparison of the closed-form formulas with the FEA data}
\label[appendix]{appx: comparisons}
\setcounter{figure}{0}
\renewcommand{\thefigure}{C.\arabic{figure}}
This appendix compares, for each of the 26 TPMS types and each of the five parent materials, $\nu_s = 0.20$, 0.25, 0.30, 0.35, and 0.40, the FEA values of $E^*$, $G^*$, and $\nu^*$ with the closed-form formulas, and the FEA values of $K^*$ and of the Zener index $A_z$ with those derived from the formulas with \cref{eq: derived K Az}, in \cref{fig: comparison 1,fig: comparison 2,fig: comparison 3,fig: comparison 4}, in the order of \cref{tab: TPMS used}. Each panel reports the $R^2$, RMSE, and MAPE of the formula over all its FEA points. The formulas follow the FEA data of all parent materials, and the separation of the curves of different $\nu_s$, which is the largest for $\nu^*$, $K^*$, and $A_z$, is reproduced by the term $\nu_s \, g(\rho^*)$ and, where present, by $\delta_1 n_1 \nu_s$. For the types C(D), W, C(S), and L, for which the FEA cases at the lowest densities are missing, the derived $A_z$ is not constrained by data below $\rho^* = 0.1$--0.15 and varies steeply there, although the fitted $E^*$, $G^*$, and $\nu^*$ remain physically valid on the whole check grid $\Omega$.
\begin{figure}[!p]
    \centering
    \begin{minipage}[c]{0.022\textwidth}\centering\rotatebox{90}{\fontsize{5.5}{6.5}\selectfont P}\end{minipage}%
    \begin{minipage}[c]{0.973\textwidth}
        \includegraphics[width=0.196\linewidth]{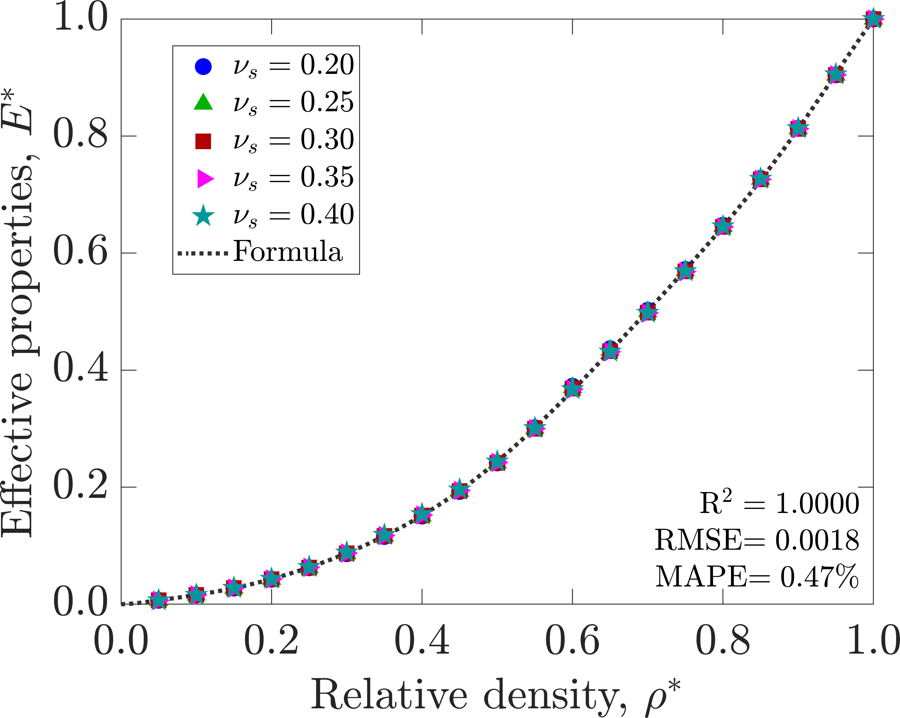}\hfill
        \includegraphics[width=0.196\linewidth]{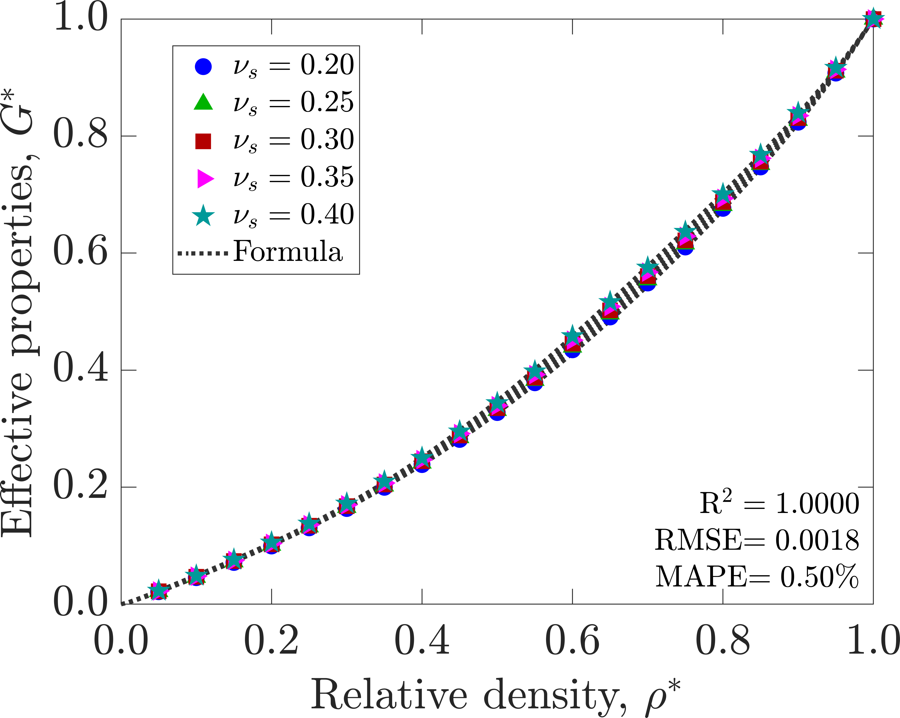}\hfill
        \includegraphics[width=0.196\linewidth]{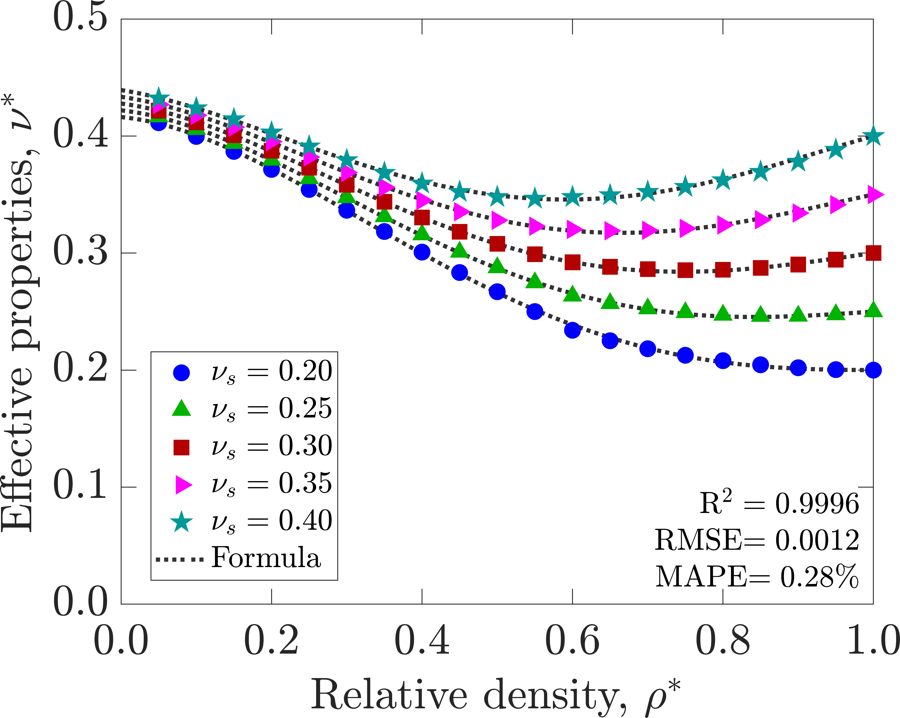}\hfill
        \includegraphics[width=0.196\linewidth]{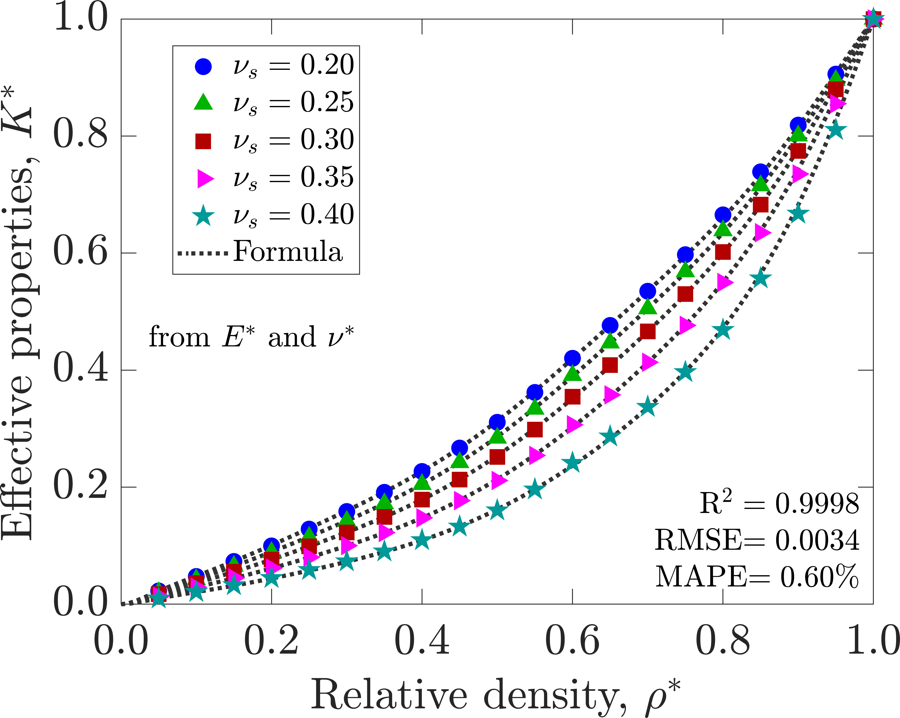}\hfill
        \includegraphics[width=0.196\linewidth]{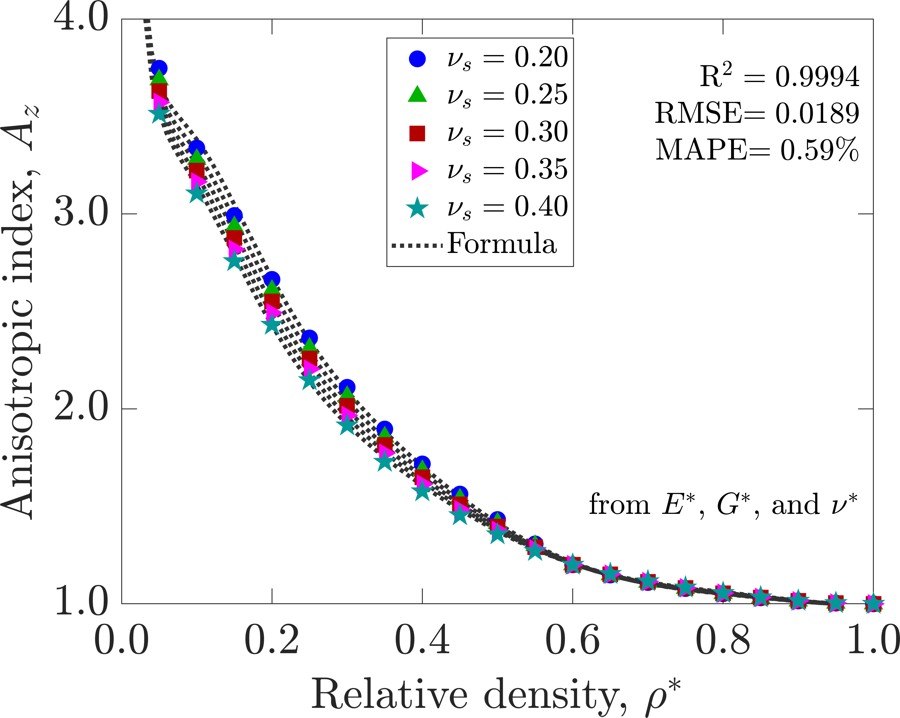}
    \end{minipage}
    \\[1mm]
    \begin{minipage}[c]{0.022\textwidth}\centering\rotatebox{90}{\fontsize{5.5}{6.5}\selectfont D}\end{minipage}%
    \begin{minipage}[c]{0.973\textwidth}
        \includegraphics[width=0.196\linewidth]{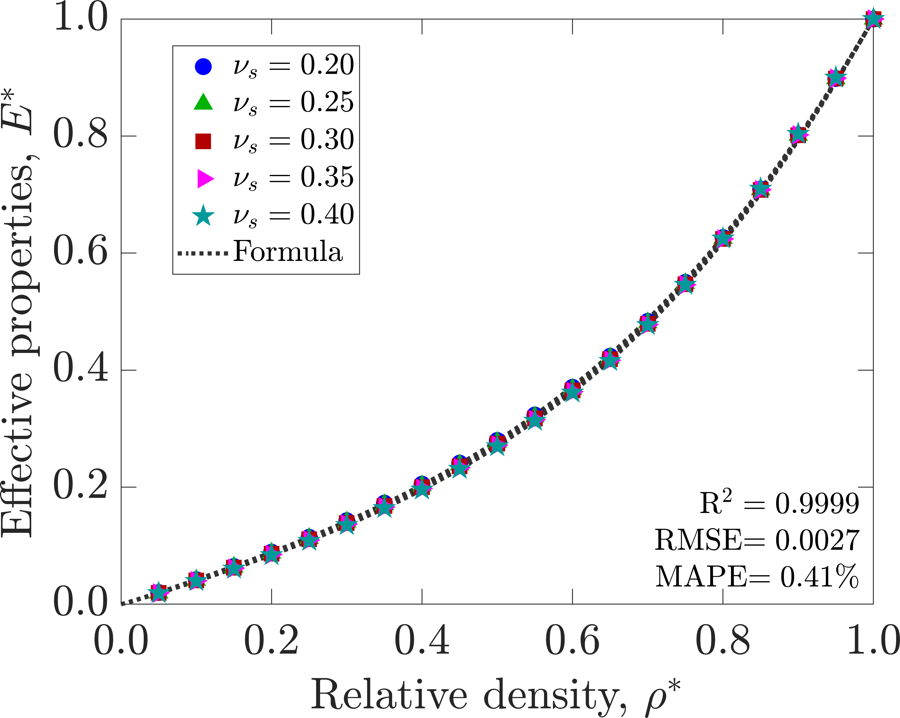}\hfill
        \includegraphics[width=0.196\linewidth]{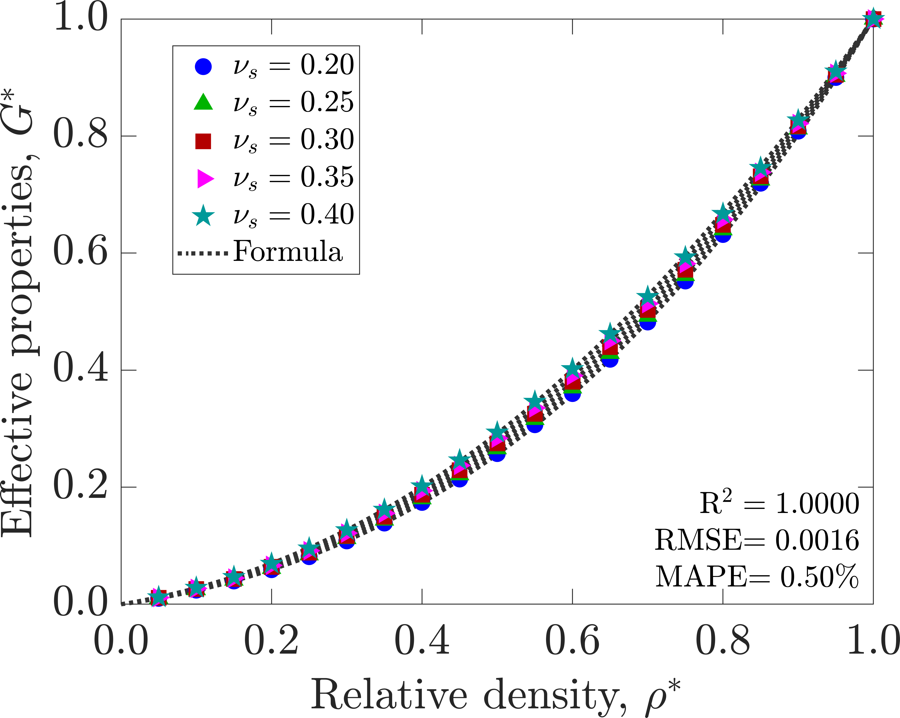}\hfill
        \includegraphics[width=0.196\linewidth]{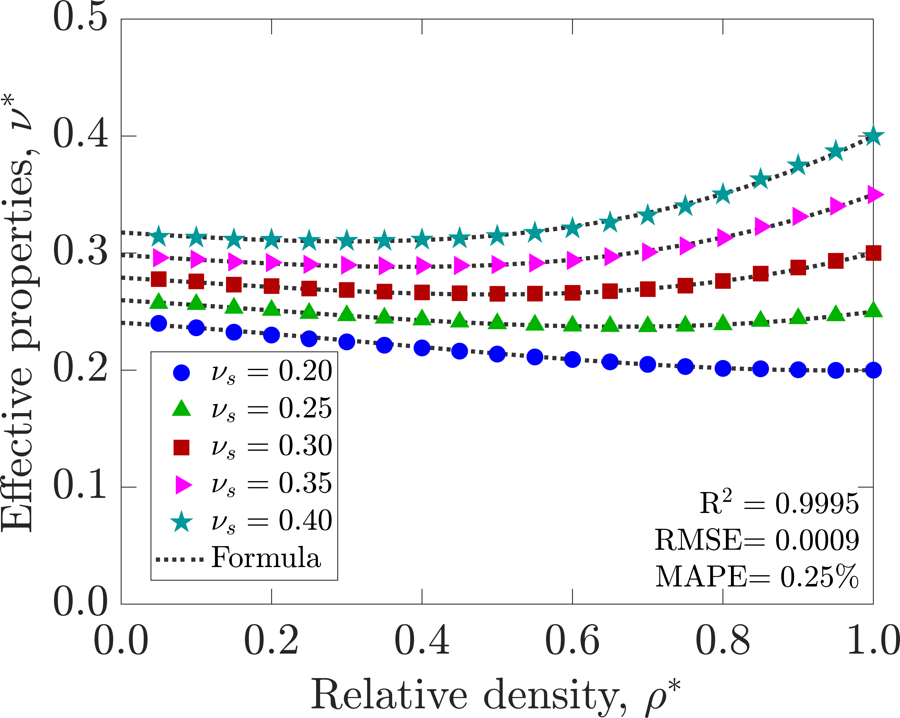}\hfill
        \includegraphics[width=0.196\linewidth]{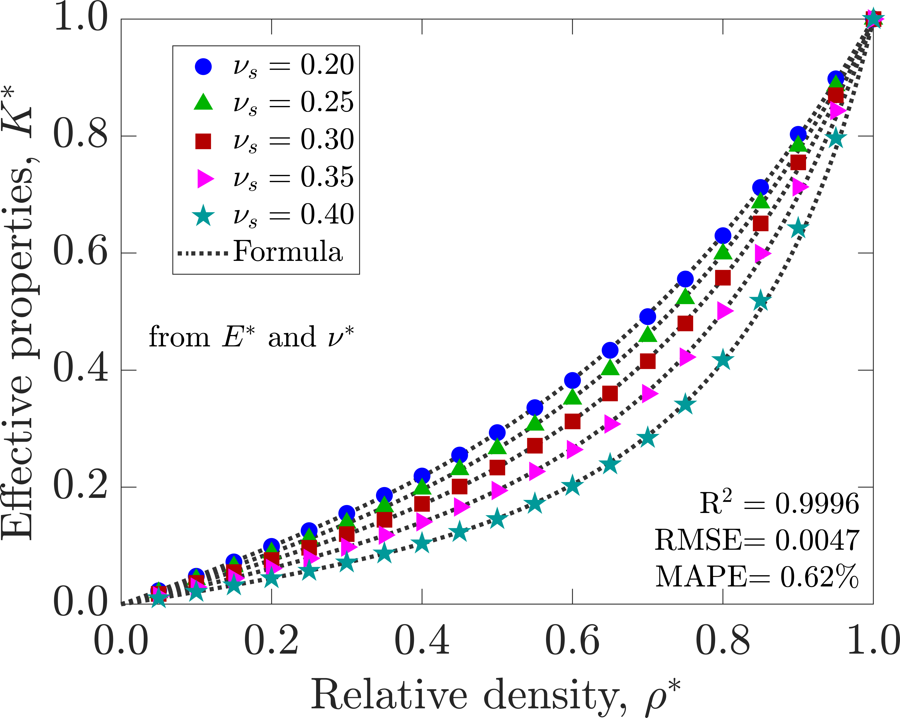}\hfill
        \includegraphics[width=0.196\linewidth]{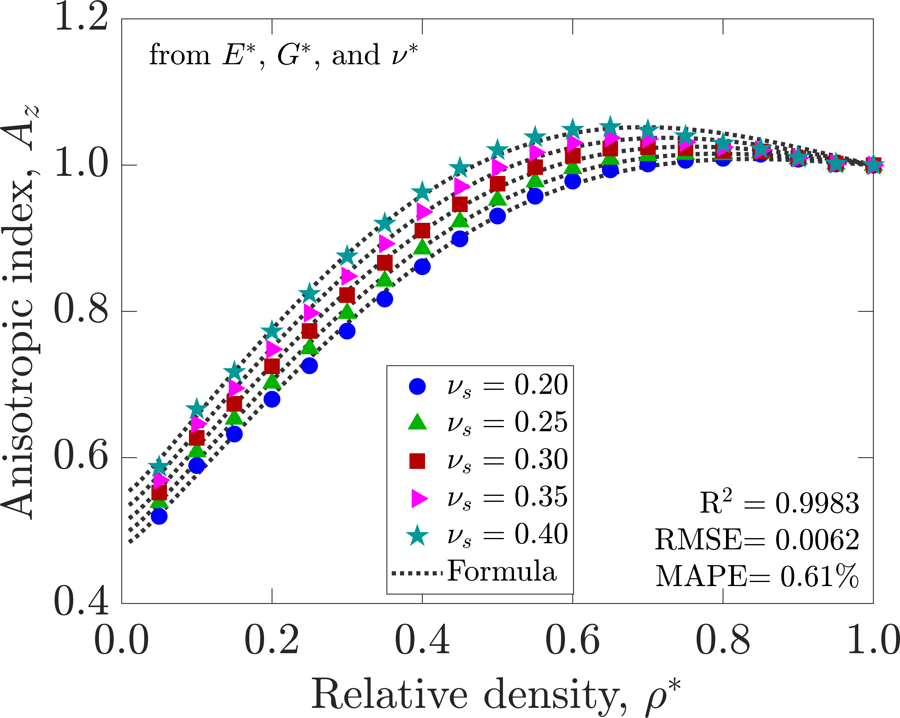}
    \end{minipage}
    \\[1mm]
    \begin{minipage}[c]{0.022\textwidth}\centering\rotatebox{90}{\fontsize{5.5}{6.5}\selectfont G}\end{minipage}%
    \begin{minipage}[c]{0.973\textwidth}
        \includegraphics[width=0.196\linewidth]{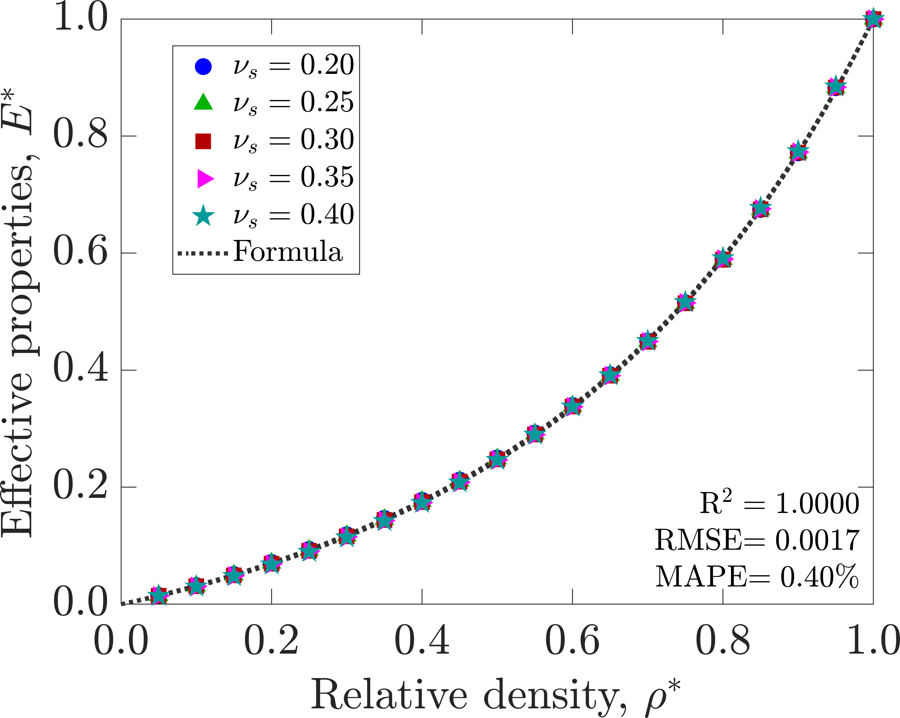}\hfill
        \includegraphics[width=0.196\linewidth]{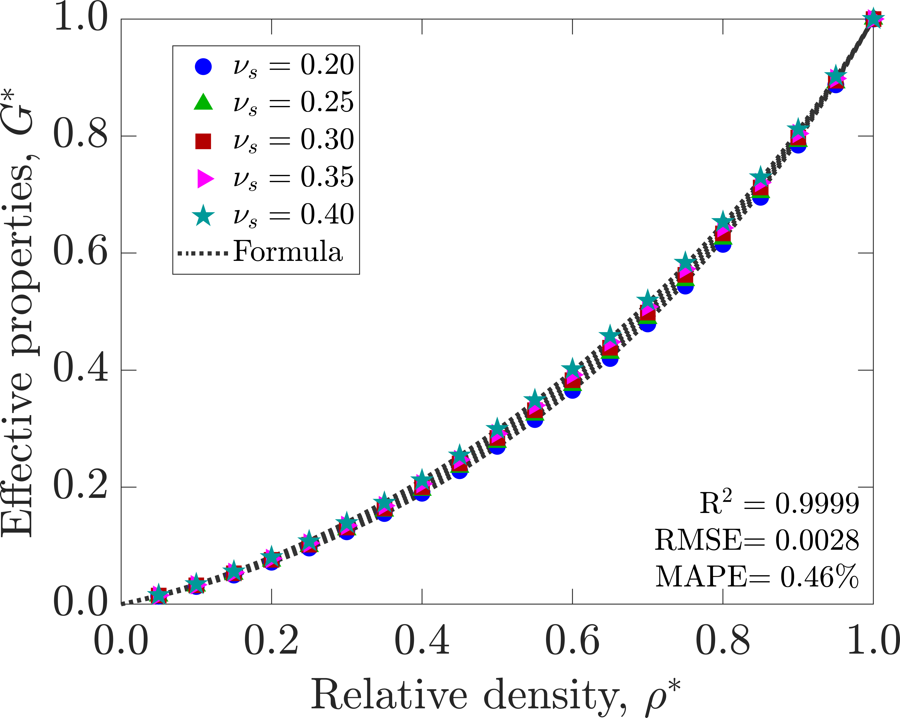}\hfill
        \includegraphics[width=0.196\linewidth]{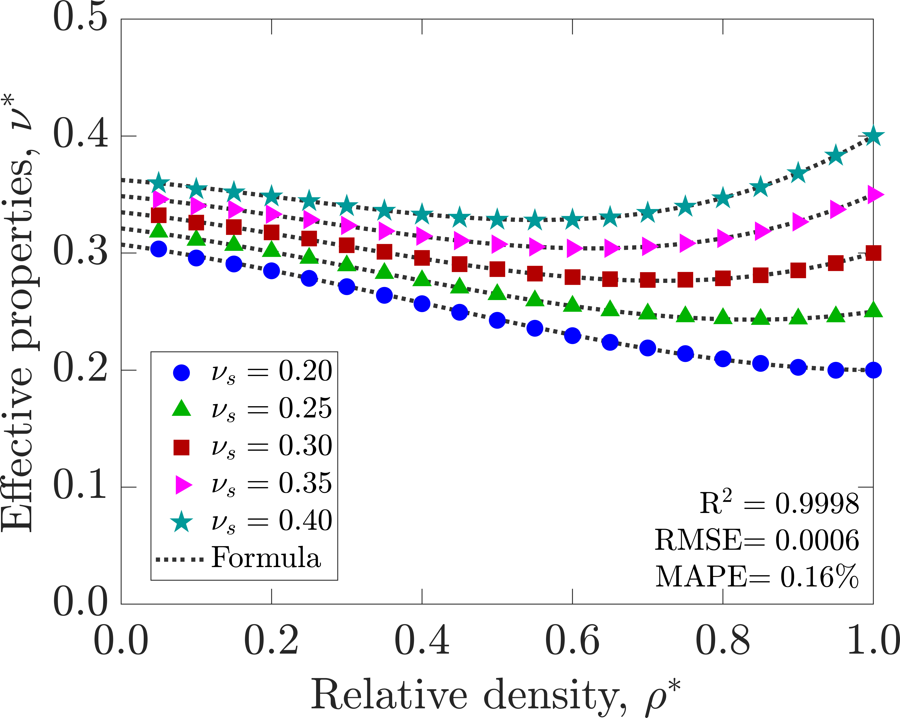}\hfill
        \includegraphics[width=0.196\linewidth]{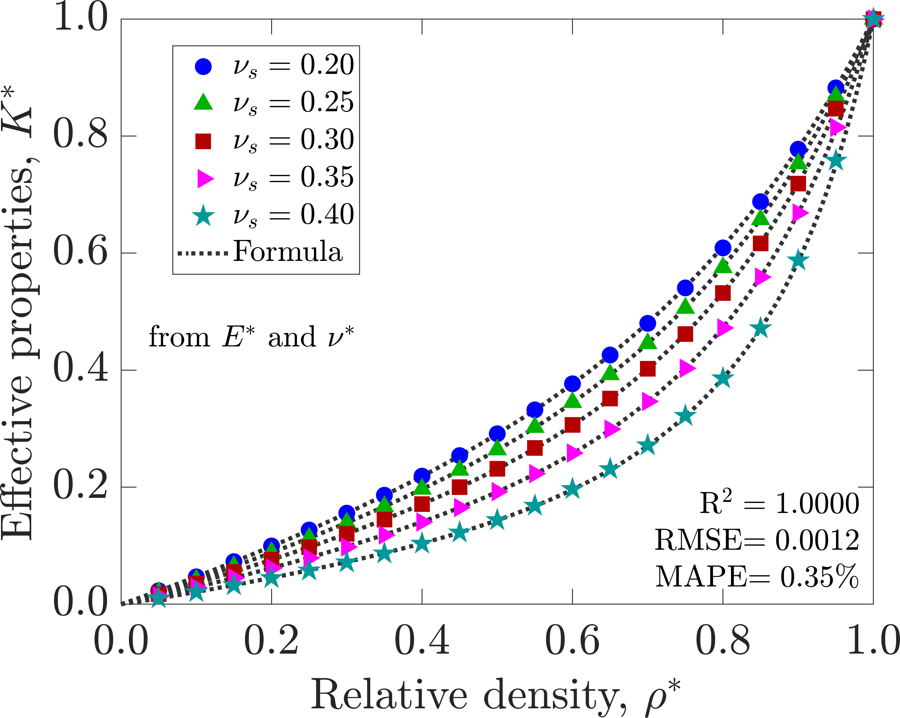}\hfill
        \includegraphics[width=0.196\linewidth]{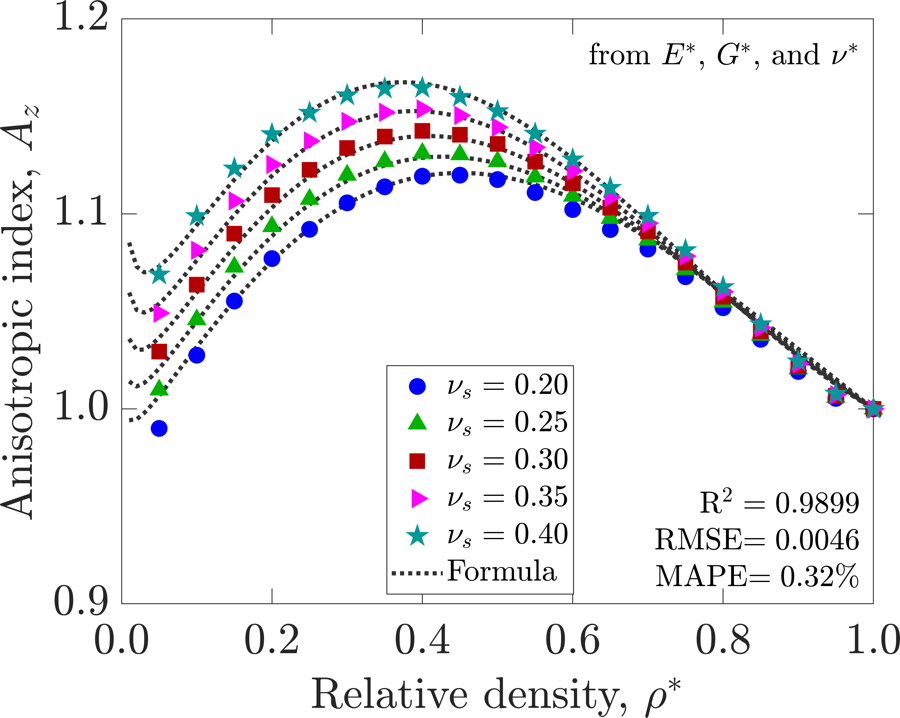}
    \end{minipage}
    \\[1mm]
    \begin{minipage}[c]{0.022\textwidth}\centering\rotatebox{90}{\fontsize{5.5}{6.5}\selectfont I-WP}\end{minipage}%
    \begin{minipage}[c]{0.973\textwidth}
        \includegraphics[width=0.196\linewidth]{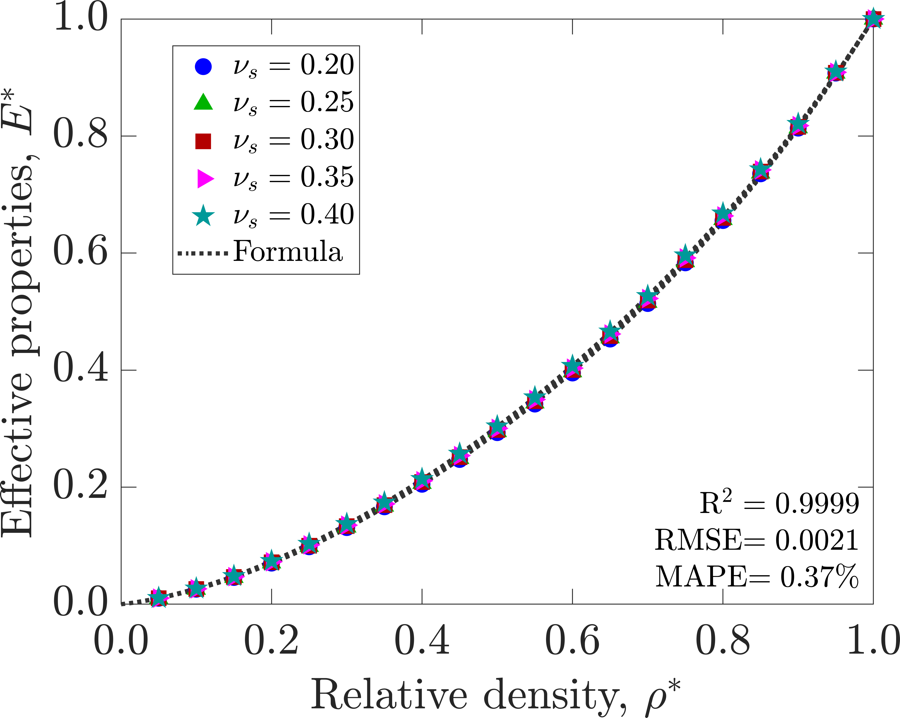}\hfill
        \includegraphics[width=0.196\linewidth]{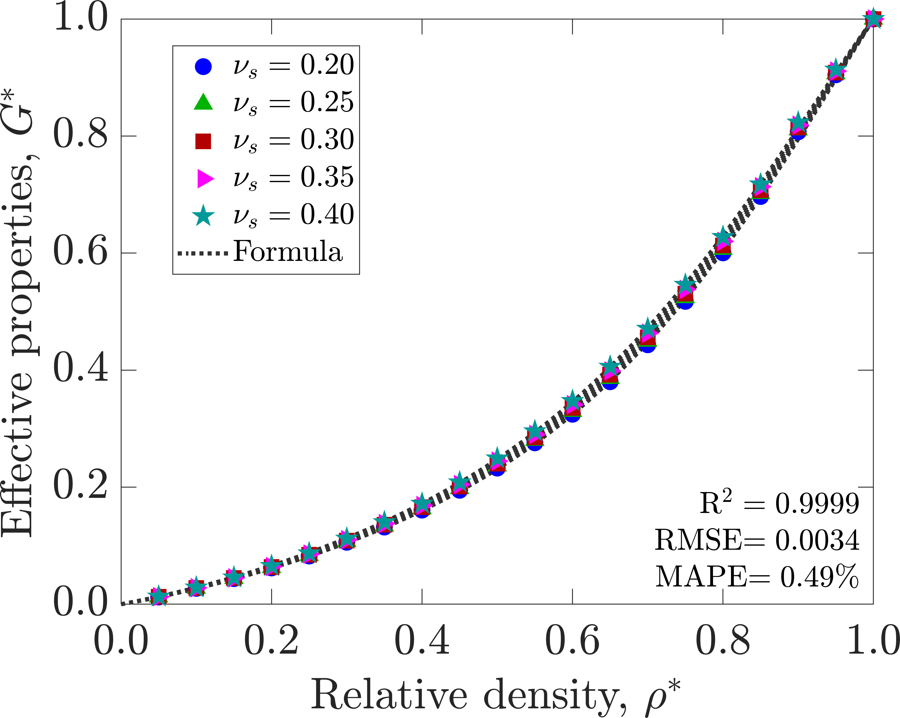}\hfill
        \includegraphics[width=0.196\linewidth]{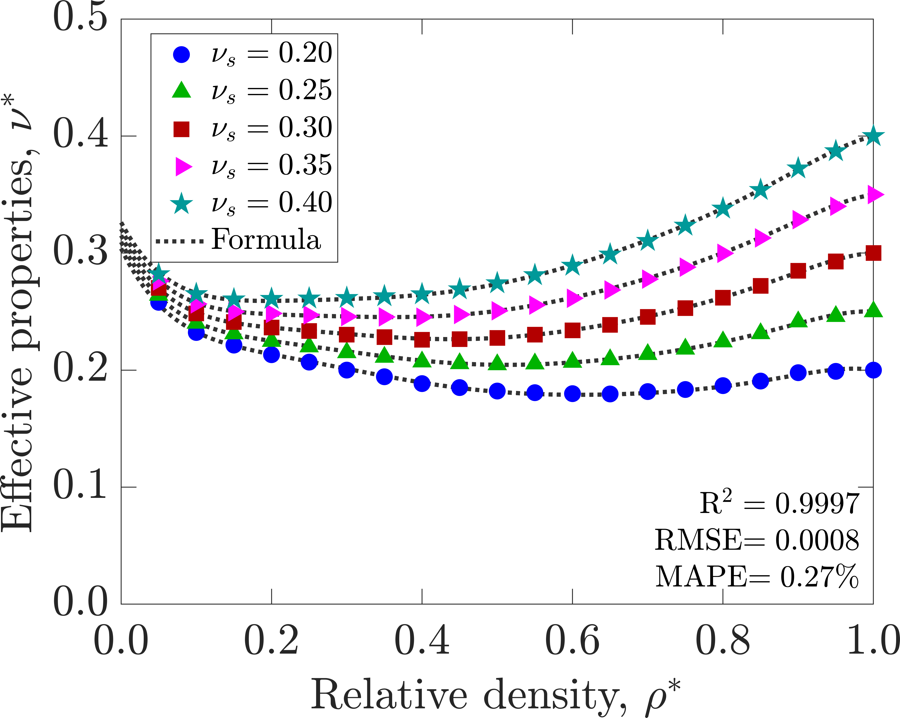}\hfill
        \includegraphics[width=0.196\linewidth]{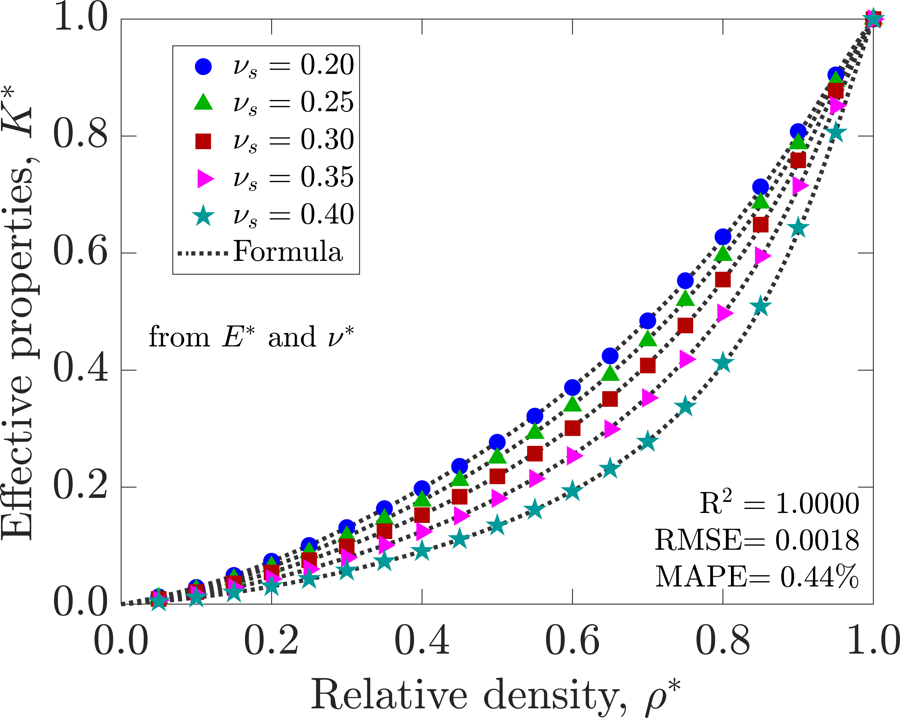}\hfill
        \includegraphics[width=0.196\linewidth]{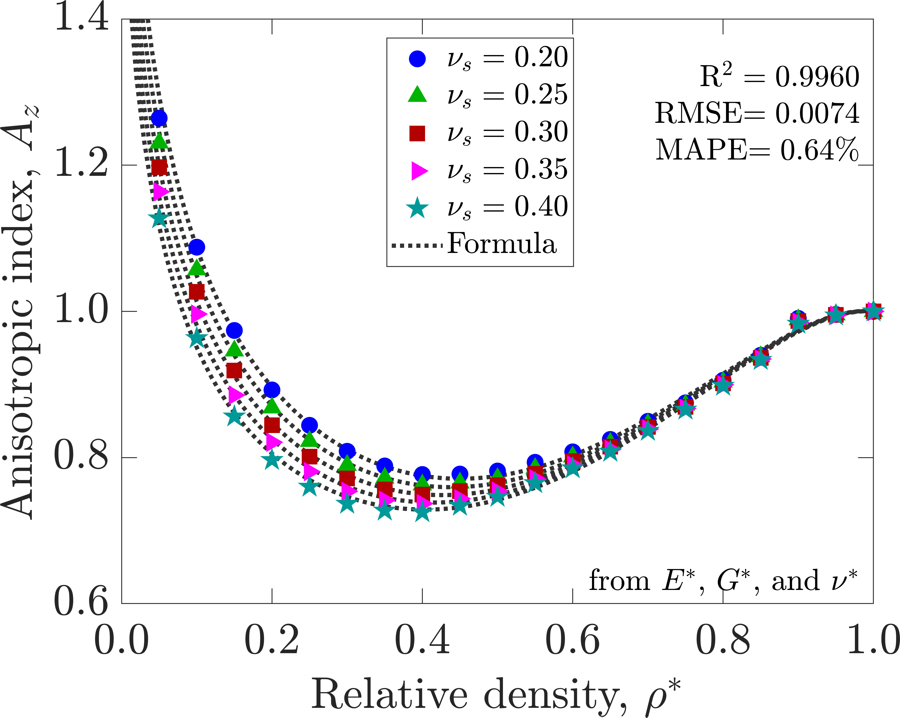}
    \end{minipage}
    \\[1mm]
    \begin{minipage}[c]{0.022\textwidth}\centering\rotatebox{90}{\fontsize{5.5}{6.5}\selectfont N}\end{minipage}%
    \begin{minipage}[c]{0.973\textwidth}
        \includegraphics[width=0.196\linewidth]{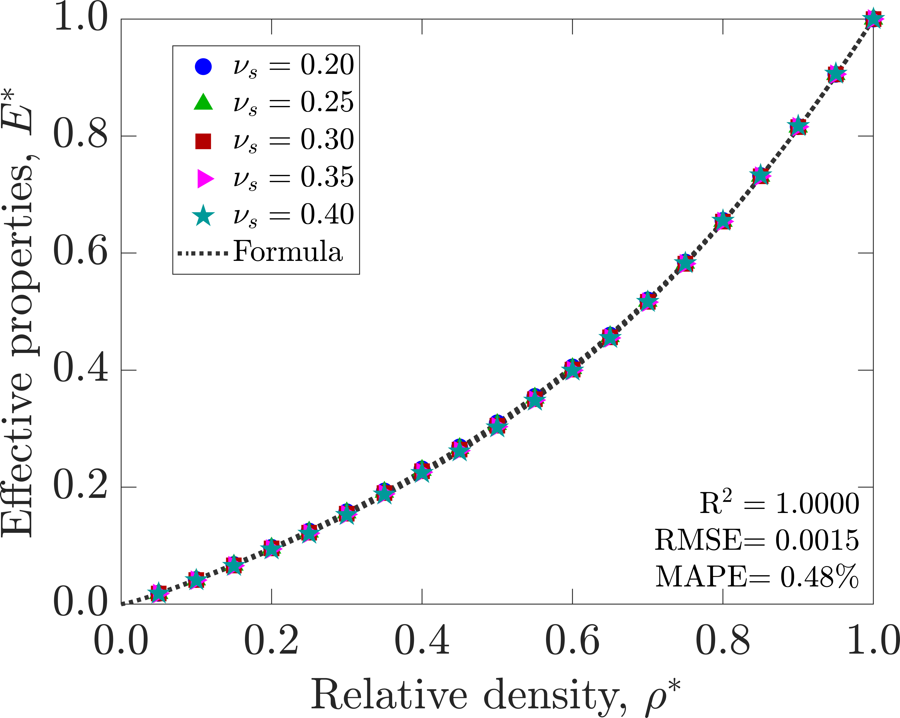}\hfill
        \includegraphics[width=0.196\linewidth]{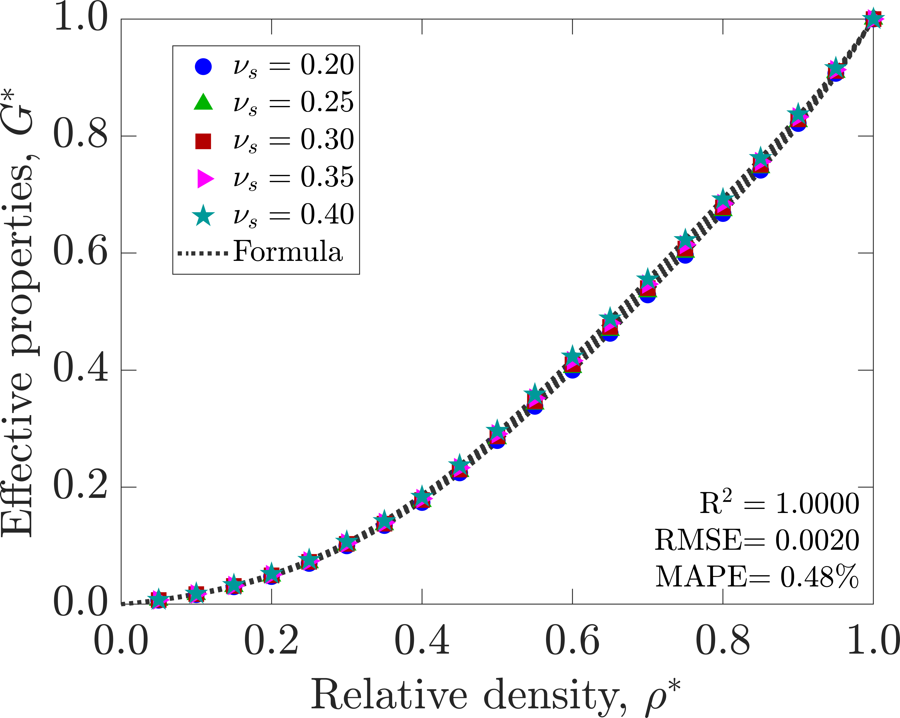}\hfill
        \includegraphics[width=0.196\linewidth]{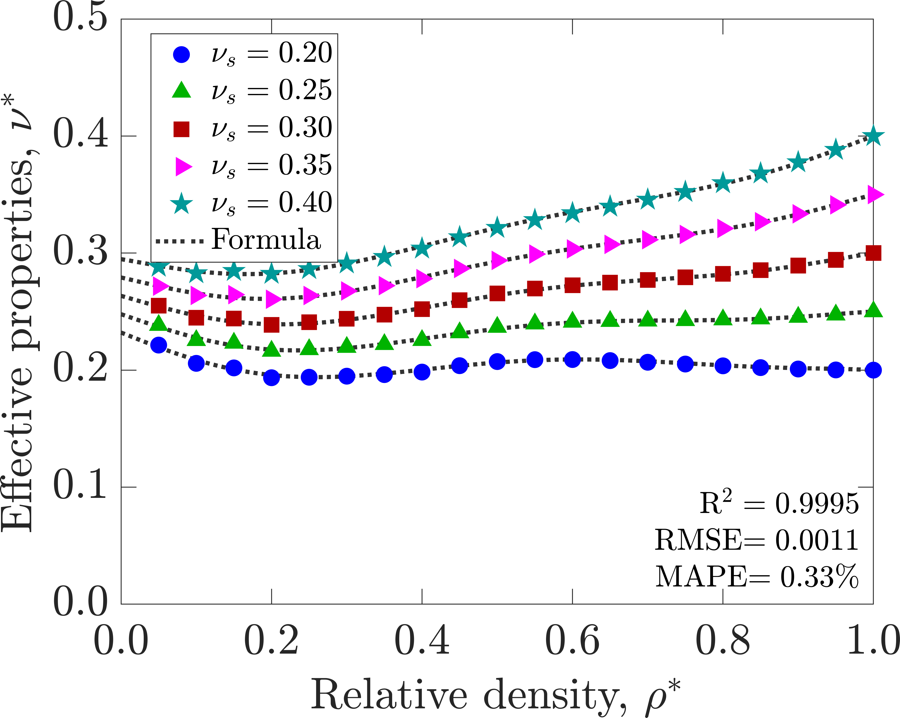}\hfill
        \includegraphics[width=0.196\linewidth]{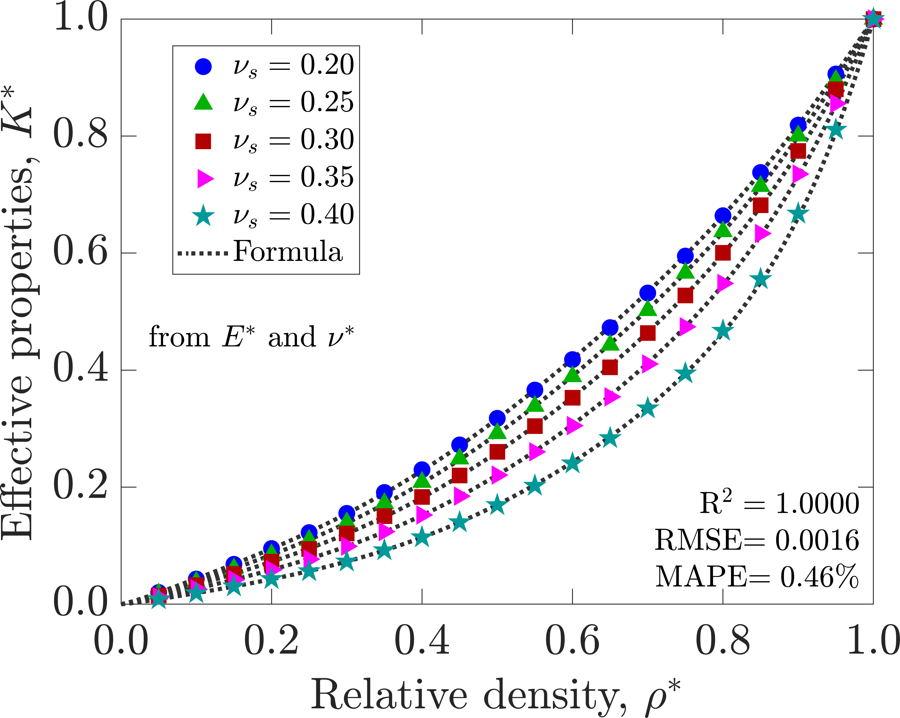}\hfill
        \includegraphics[width=0.196\linewidth]{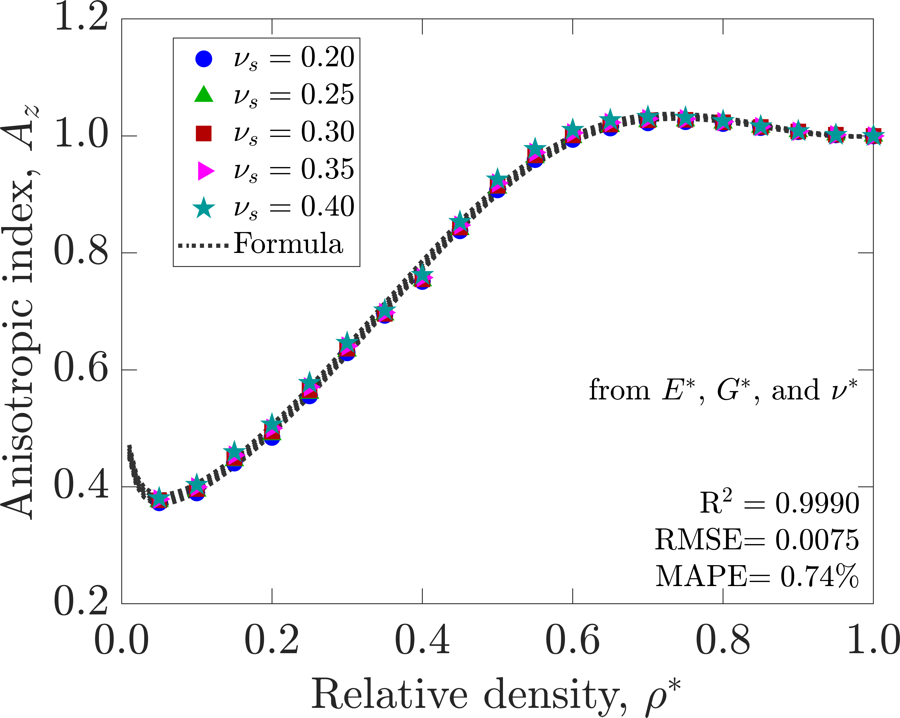}
    \end{minipage}
    \\[1mm]
    \begin{minipage}[c]{0.022\textwidth}\centering\rotatebox{90}{\fontsize{5.5}{6.5}\selectfont O}\end{minipage}%
    \begin{minipage}[c]{0.973\textwidth}
        \includegraphics[width=0.196\linewidth]{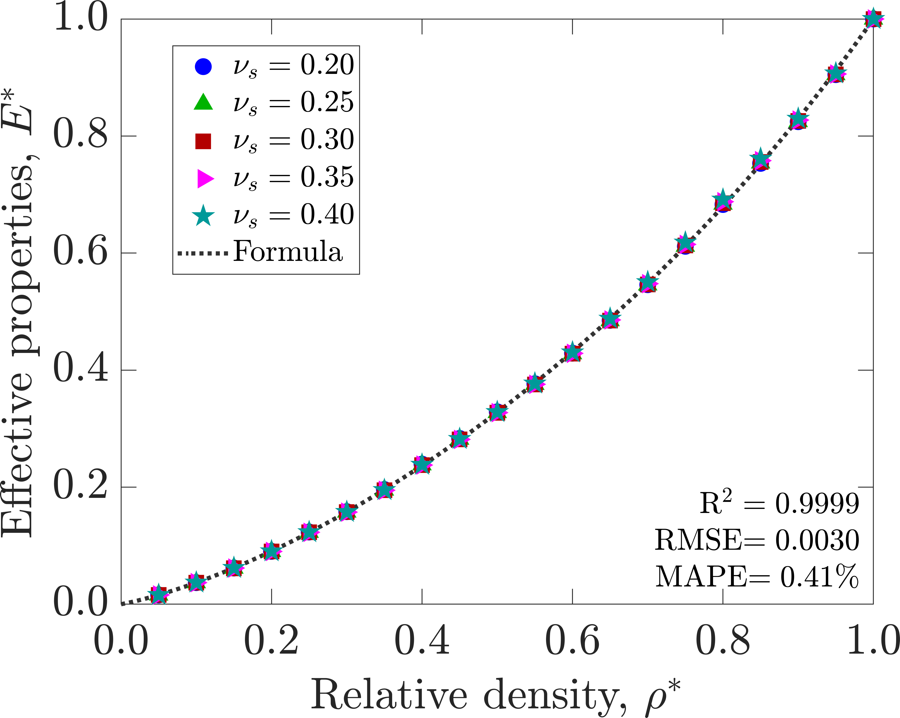}\hfill
        \includegraphics[width=0.196\linewidth]{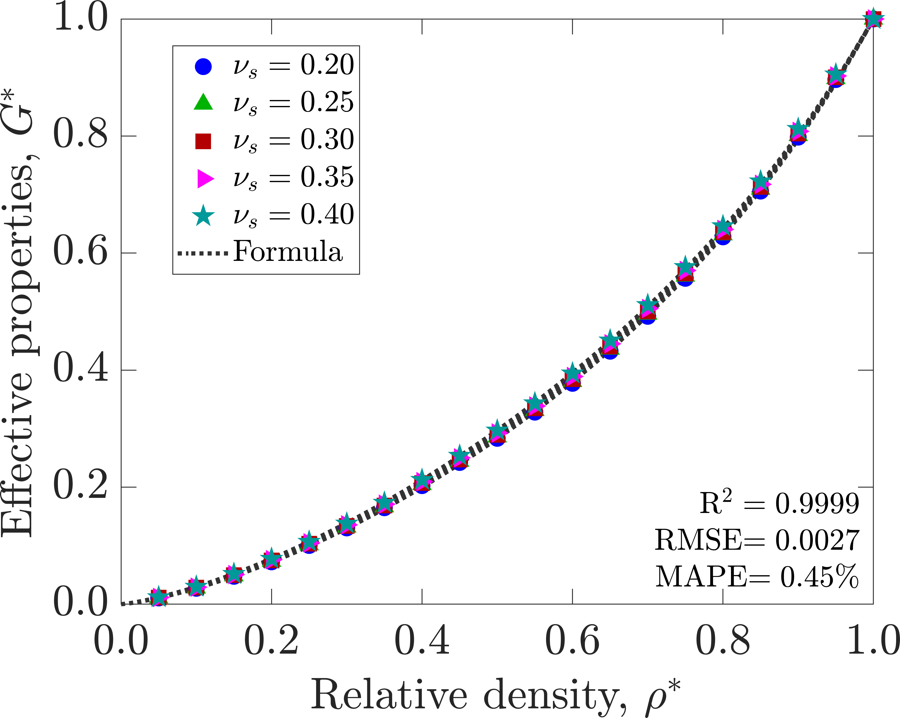}\hfill
        \includegraphics[width=0.196\linewidth]{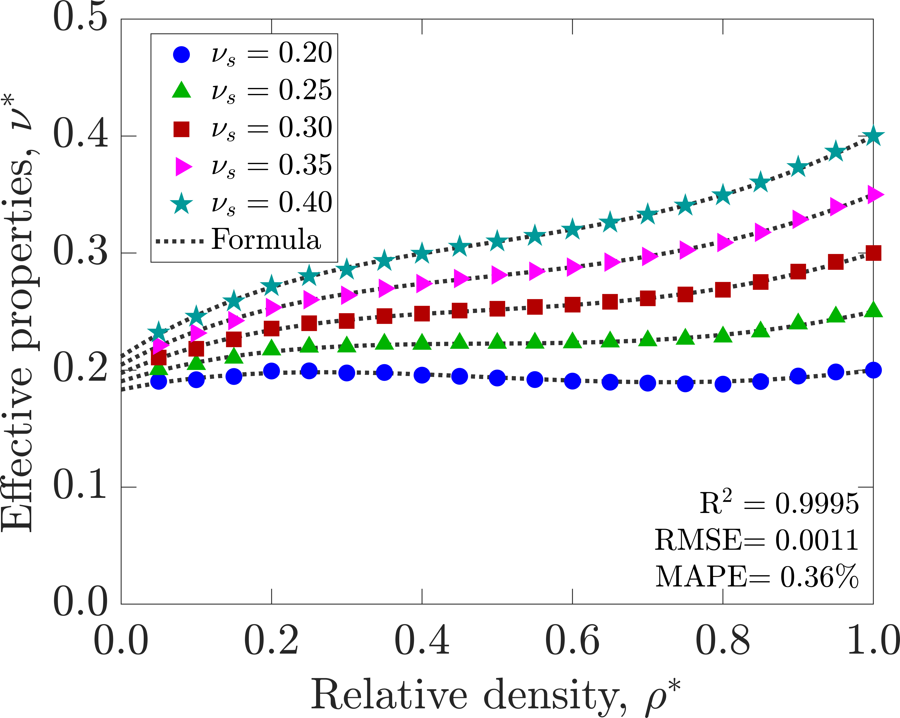}\hfill
        \includegraphics[width=0.196\linewidth]{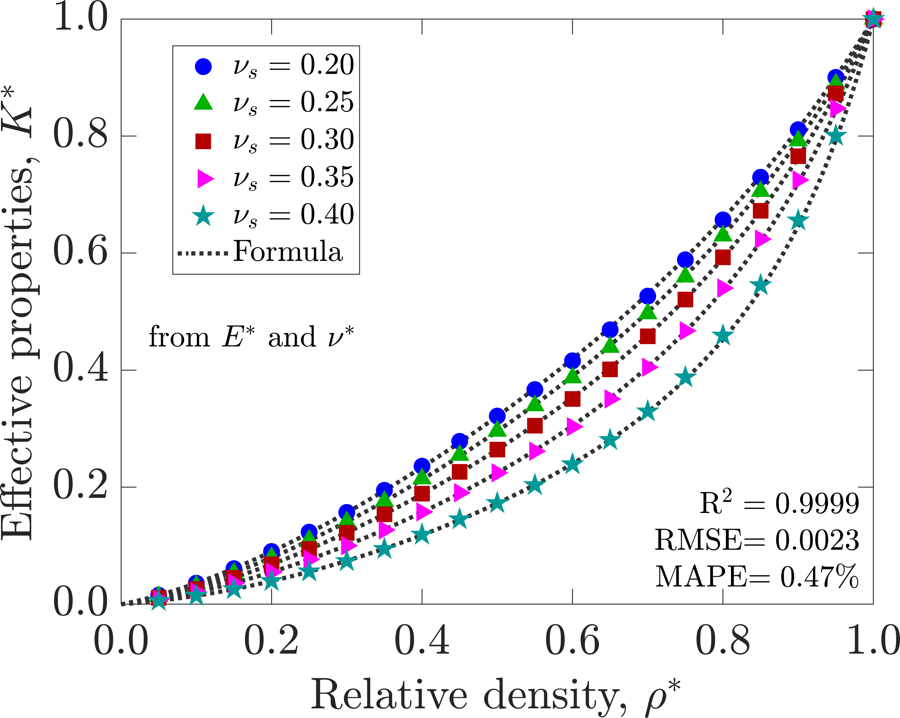}\hfill
        \includegraphics[width=0.196\linewidth]{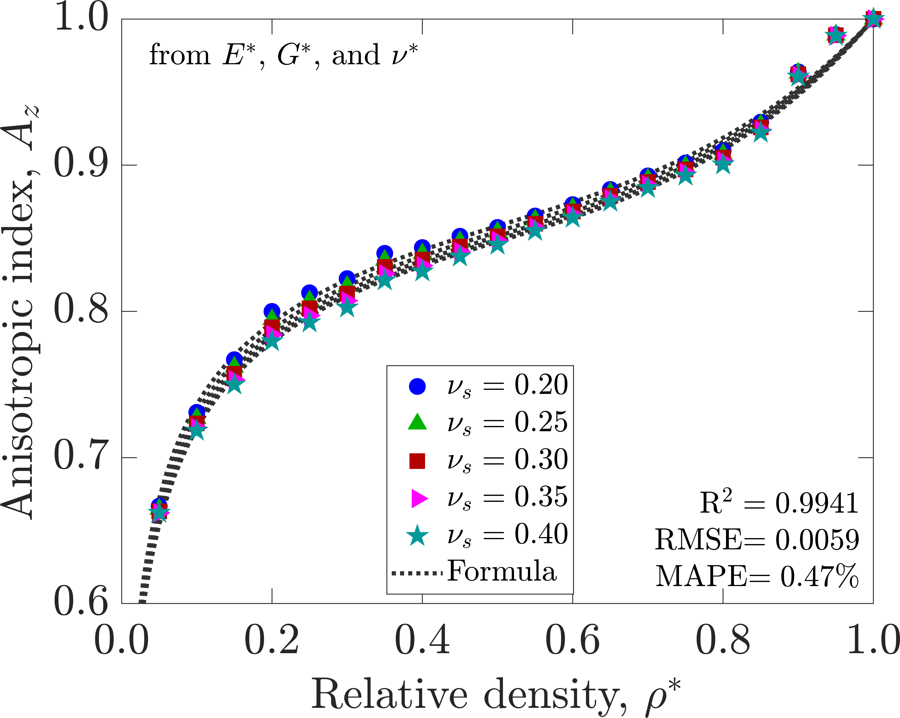}
    \end{minipage}
    \\[1mm]
    \begin{minipage}[c]{0.022\textwidth}\centering\rotatebox{90}{\fontsize{5.5}{6.5}\selectfont FRD}\end{minipage}%
    \begin{minipage}[c]{0.973\textwidth}
        \includegraphics[width=0.196\linewidth]{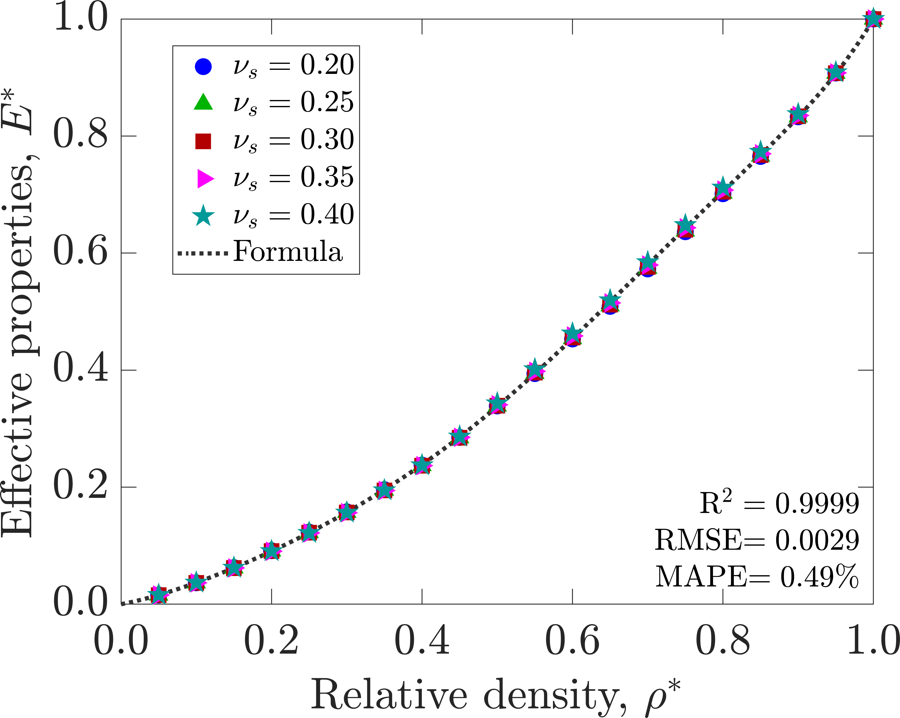}\hfill
        \includegraphics[width=0.196\linewidth]{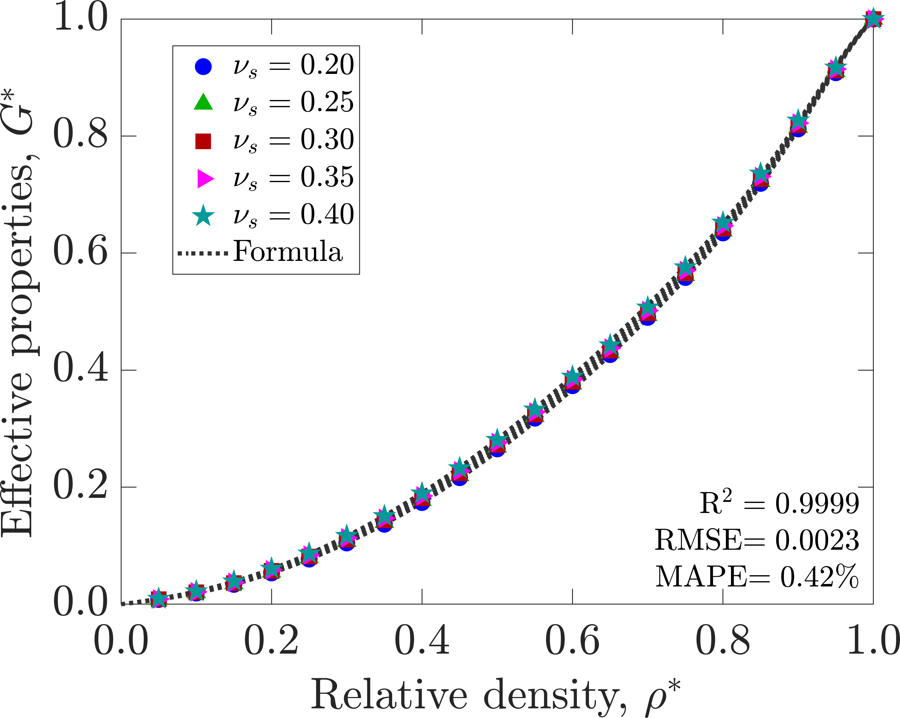}\hfill
        \includegraphics[width=0.196\linewidth]{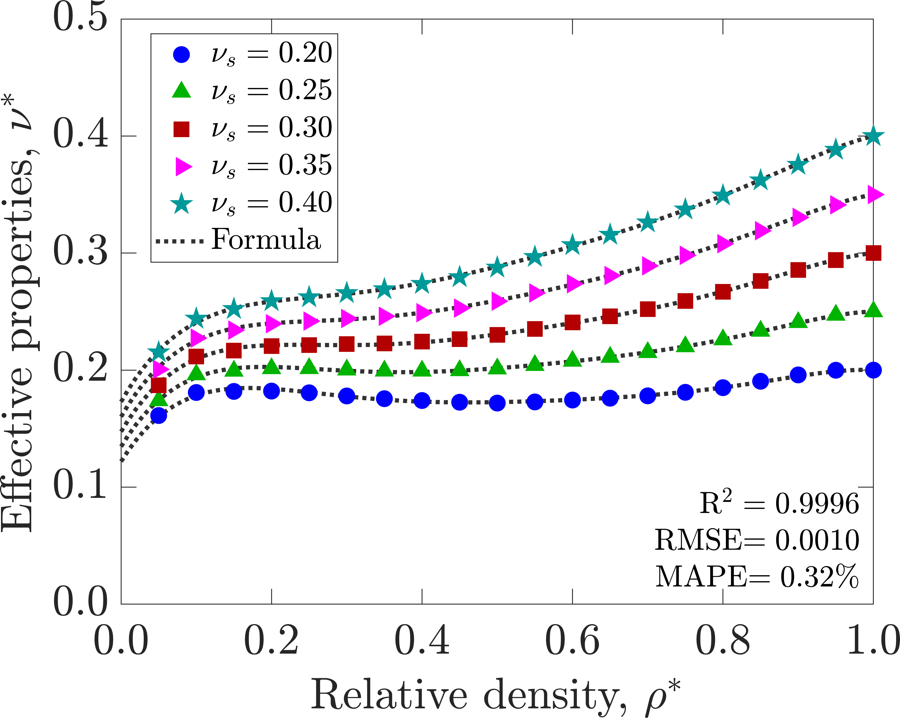}\hfill
        \includegraphics[width=0.196\linewidth]{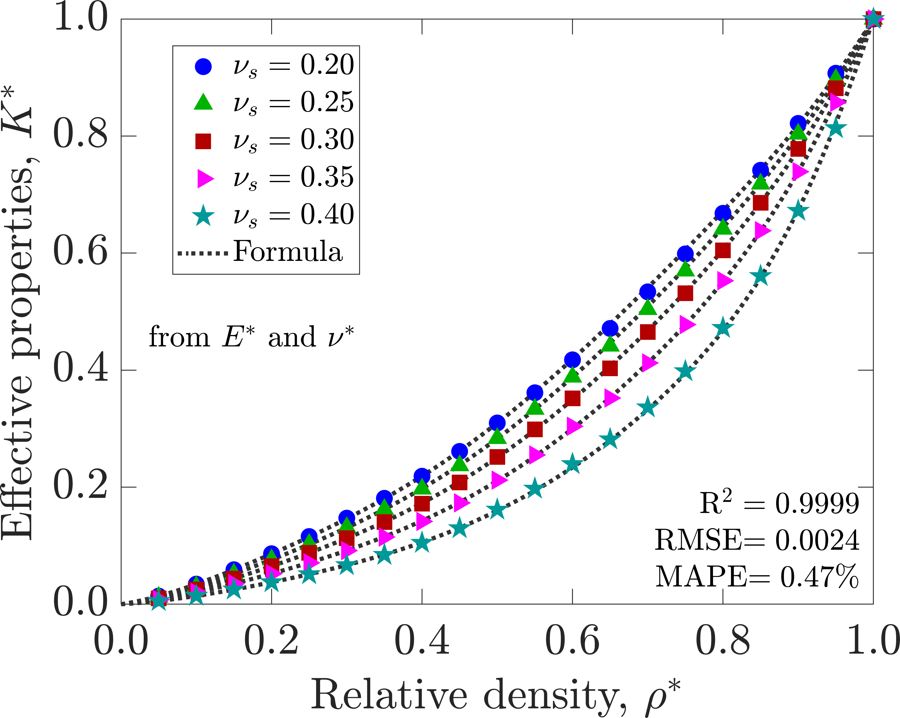}\hfill
        \includegraphics[width=0.196\linewidth]{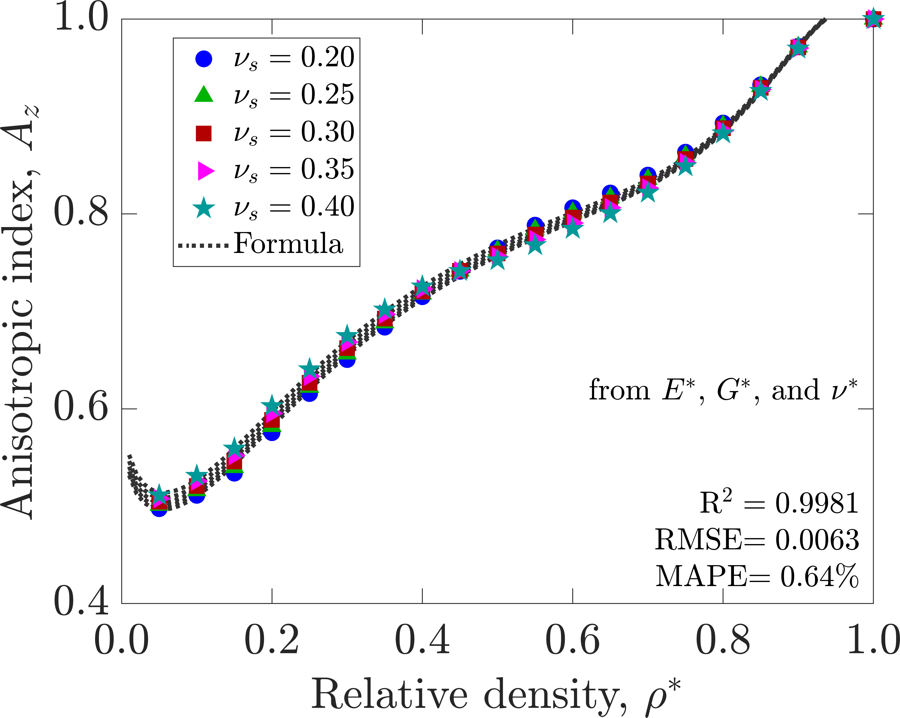}
    \end{minipage}
    \caption{Closed-form formulas (dotted lines) and FEA data (markers) of the types 1 to 7 (P to FRD) for the five parent materials: from left to right, $E^*$, $G^*$, $\nu^*$, the derived $K^*$, and the derived $A_z$.}
    \label{fig: comparison 1}
\end{figure}

\begin{figure}[!p]
    \centering
    \begin{minipage}[c]{0.022\textwidth}\centering\rotatebox{90}{\fontsize{5.5}{6.5}\selectfont S}\end{minipage}%
    \begin{minipage}[c]{0.973\textwidth}
        \includegraphics[width=0.196\linewidth]{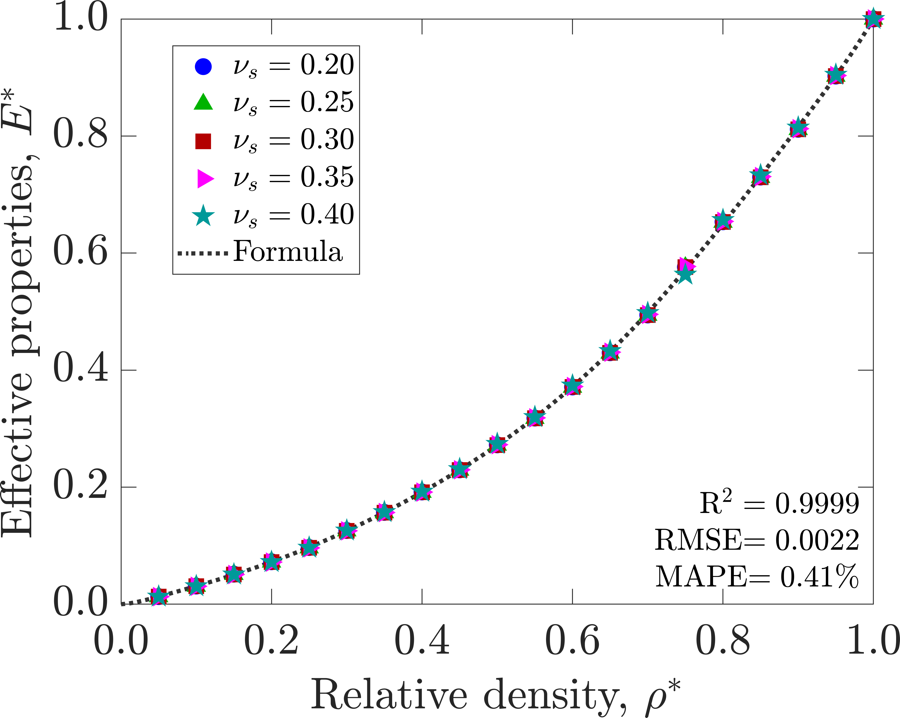}\hfill
        \includegraphics[width=0.196\linewidth]{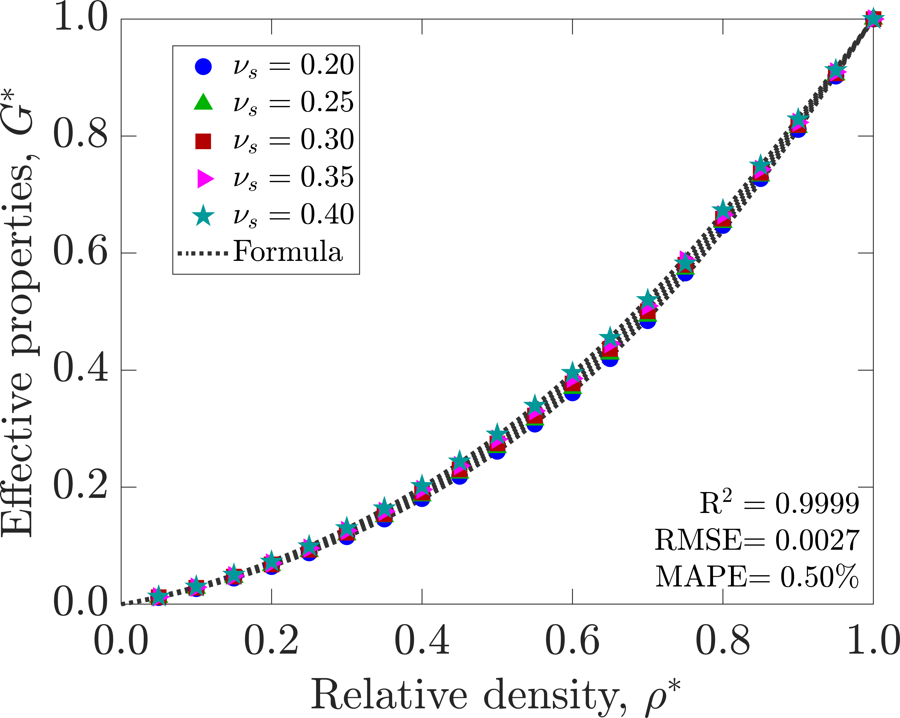}\hfill
        \includegraphics[width=0.196\linewidth]{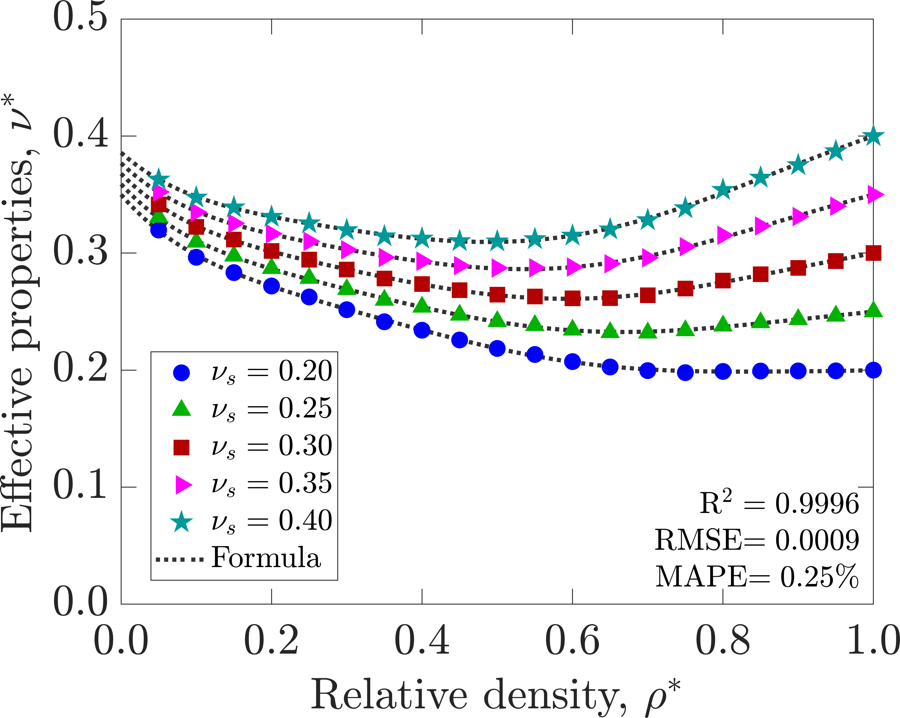}\hfill
        \includegraphics[width=0.196\linewidth]{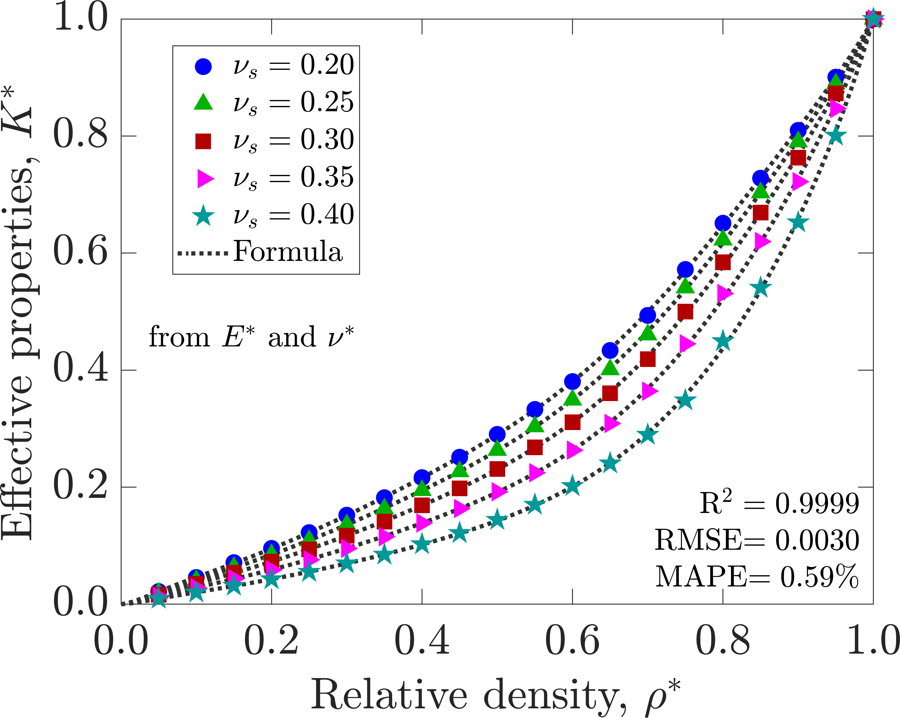}\hfill
        \includegraphics[width=0.196\linewidth]{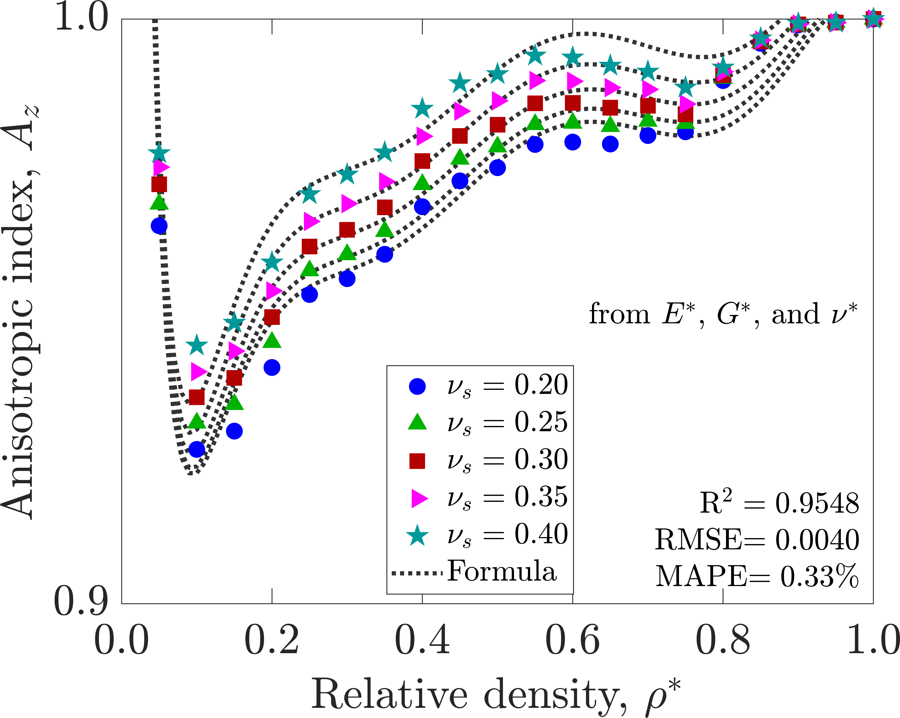}
    \end{minipage}
    \\[1mm]
    \begin{minipage}[c]{0.022\textwidth}\centering\rotatebox{90}{\fontsize{5.5}{6.5}\selectfont Y}\end{minipage}%
    \begin{minipage}[c]{0.973\textwidth}
        \includegraphics[width=0.196\linewidth]{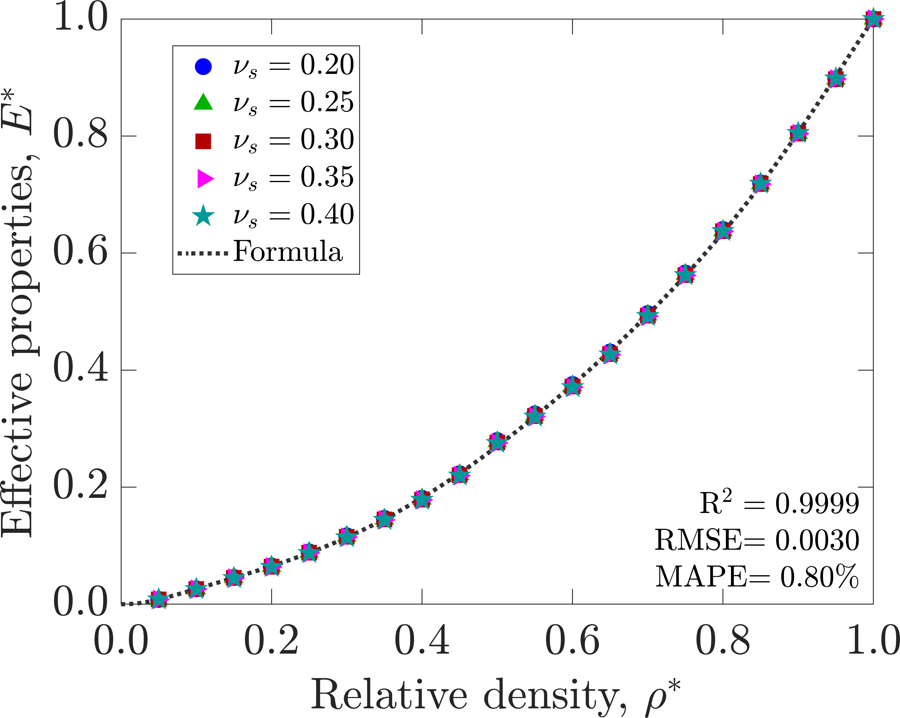}\hfill
        \includegraphics[width=0.196\linewidth]{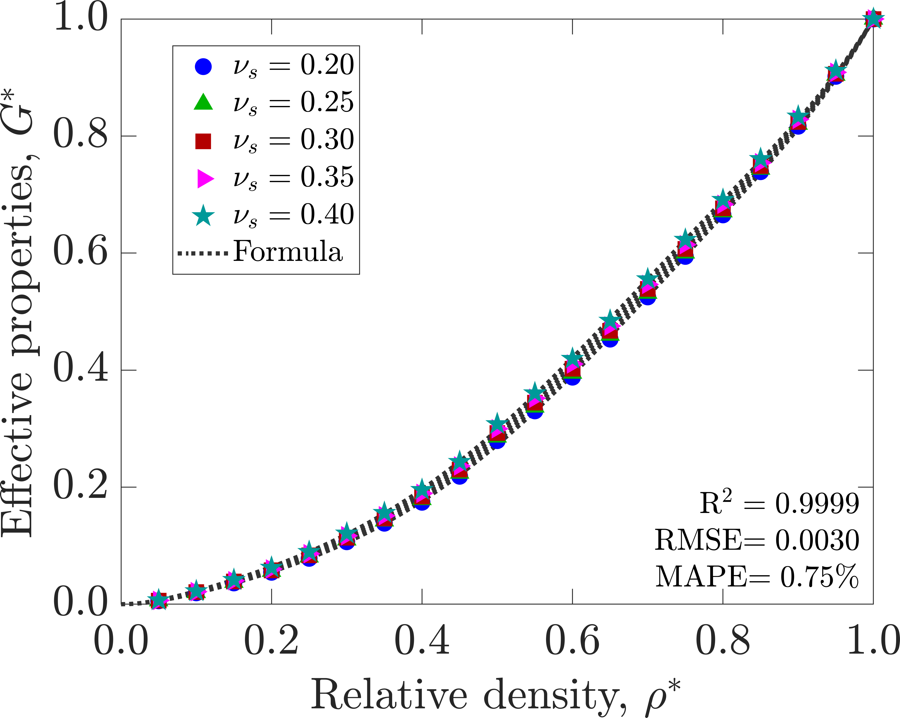}\hfill
        \includegraphics[width=0.196\linewidth]{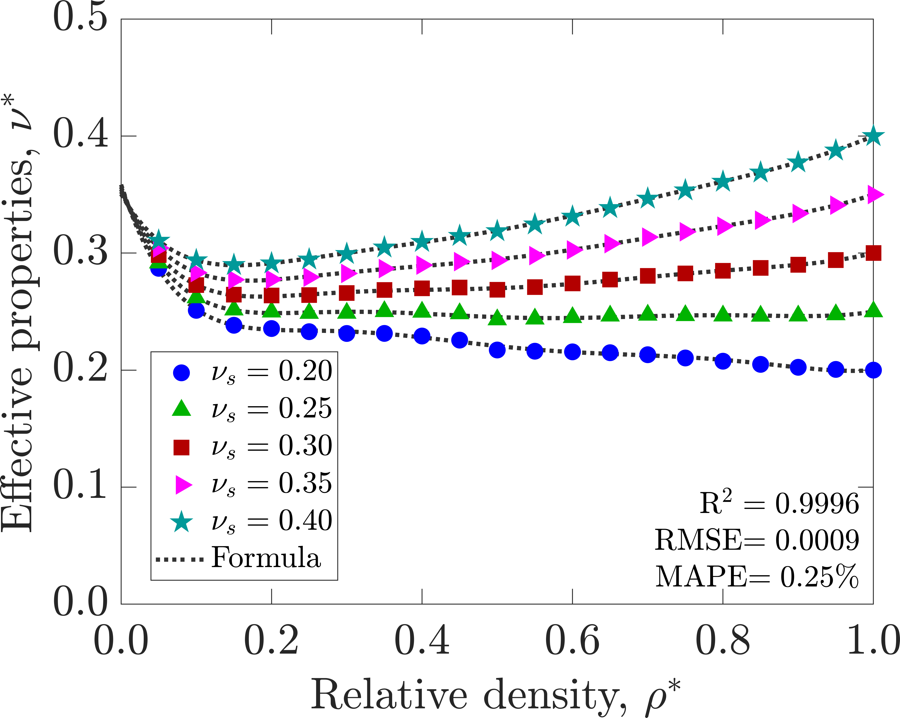}\hfill
        \includegraphics[width=0.196\linewidth]{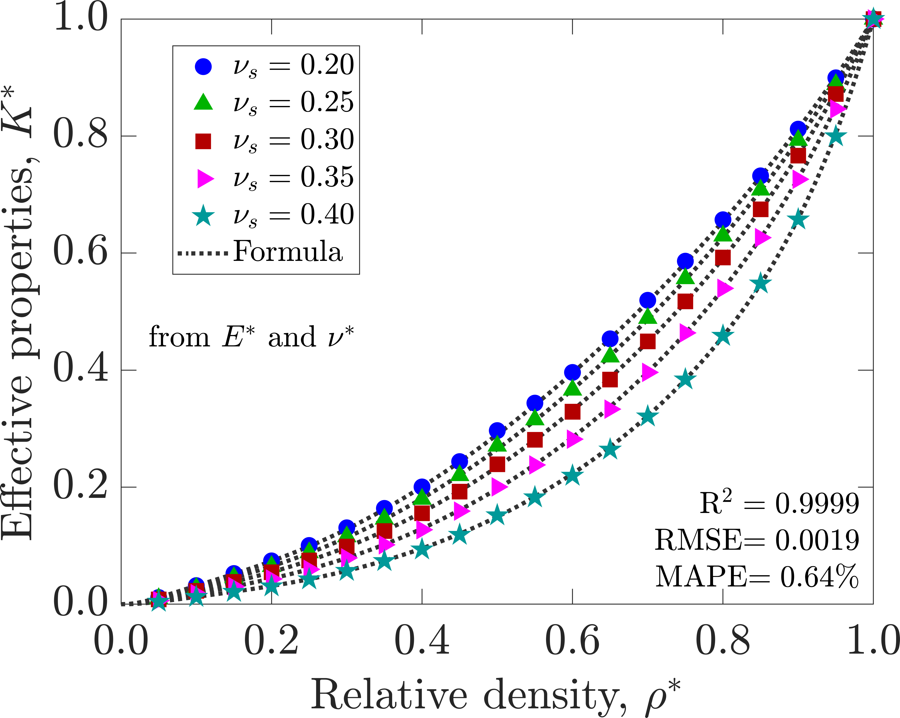}\hfill
        \includegraphics[width=0.196\linewidth]{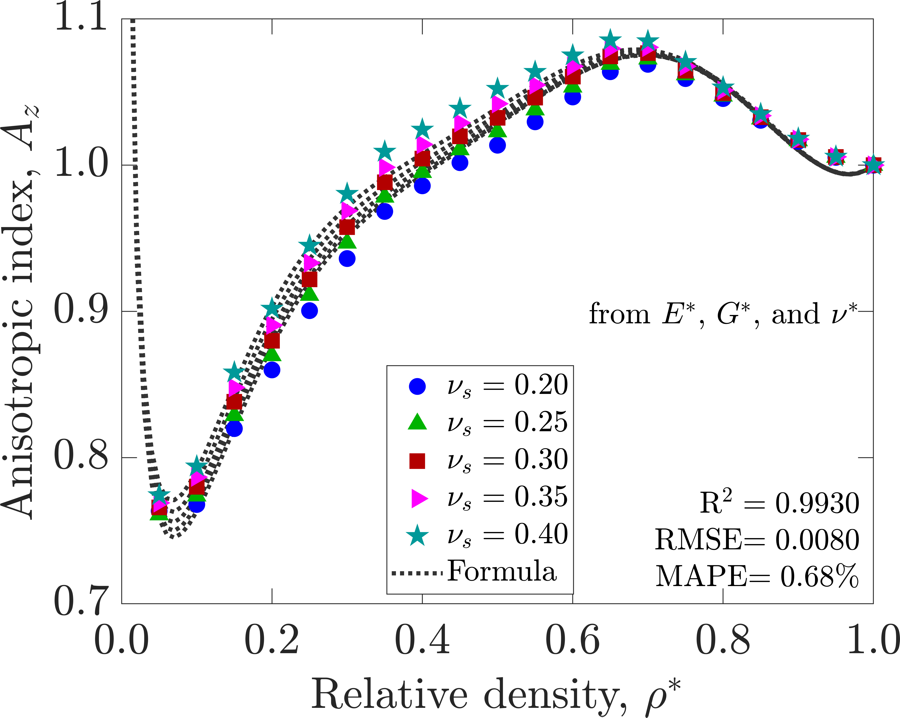}
    \end{minipage}
    \\[1mm]
    \begin{minipage}[c]{0.022\textwidth}\centering\rotatebox{90}{\fontsize{5.5}{6.5}\selectfont C(S)}\end{minipage}%
    \begin{minipage}[c]{0.973\textwidth}
        \includegraphics[width=0.196\linewidth]{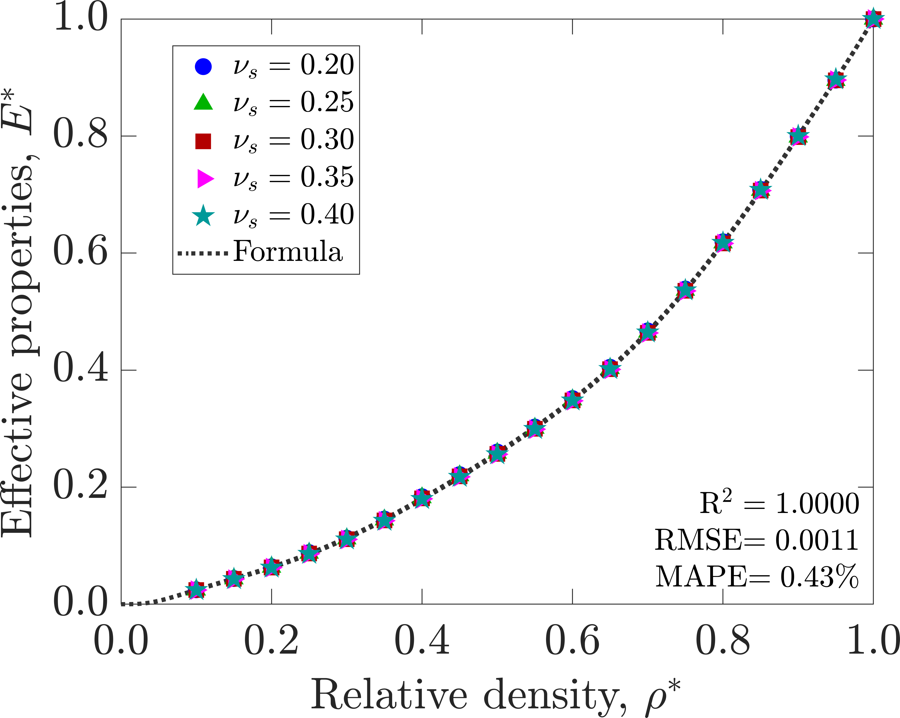}\hfill
        \includegraphics[width=0.196\linewidth]{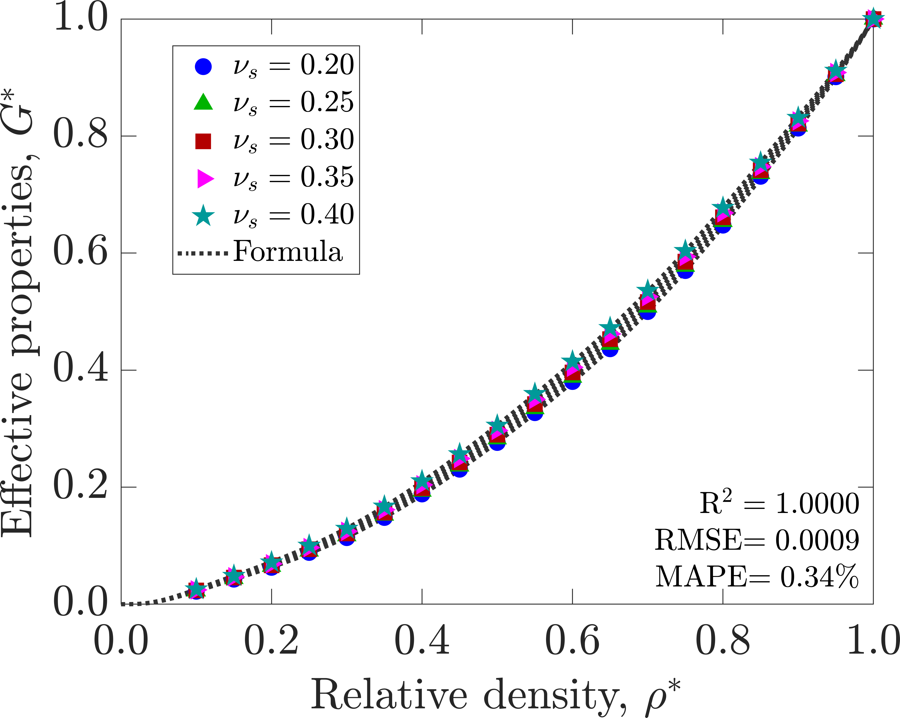}\hfill
        \includegraphics[width=0.196\linewidth]{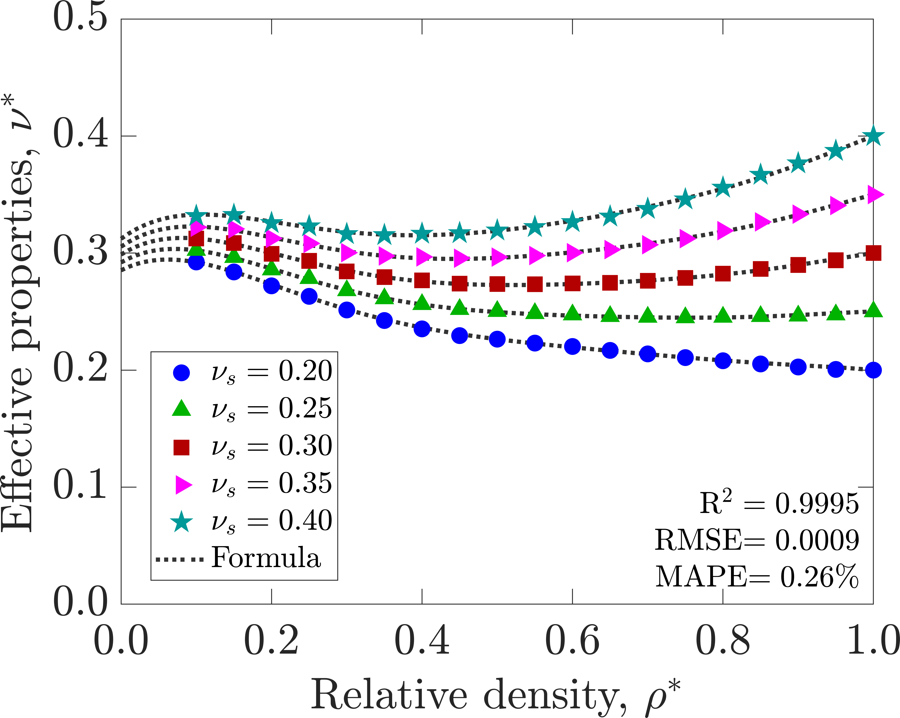}\hfill
        \includegraphics[width=0.196\linewidth]{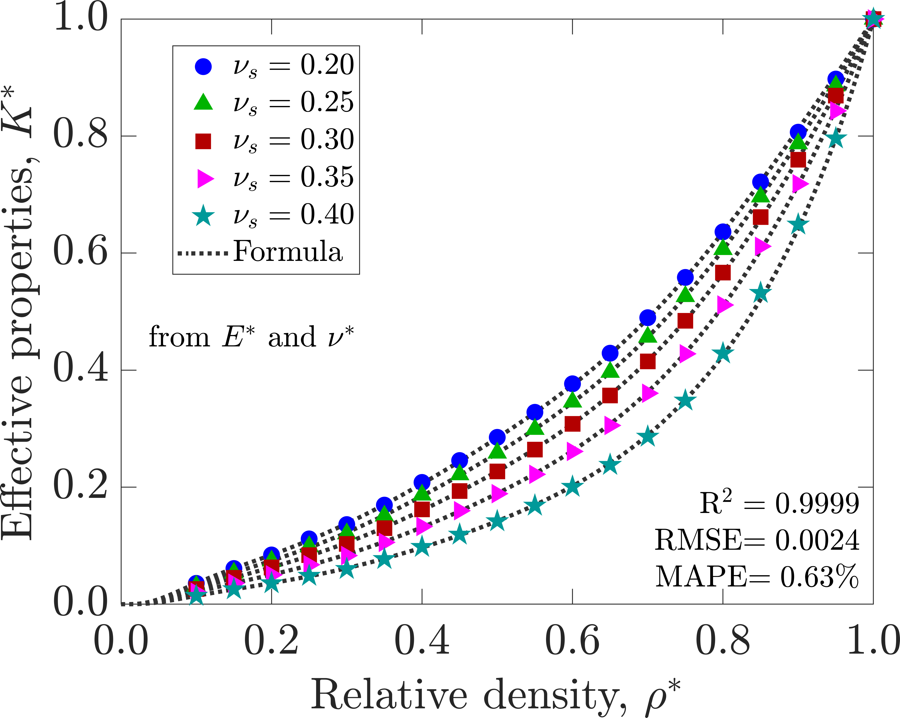}\hfill
        \includegraphics[width=0.196\linewidth]{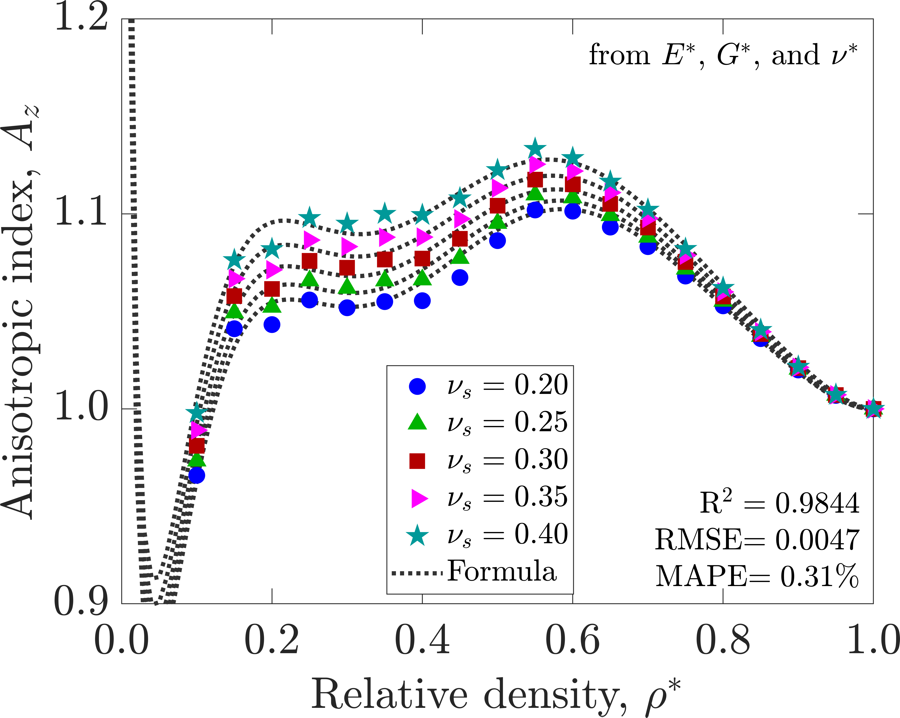}
    \end{minipage}
    \\[1mm]
    \begin{minipage}[c]{0.022\textwidth}\centering\rotatebox{90}{\fontsize{5.5}{6.5}\selectfont C(Y)}\end{minipage}%
    \begin{minipage}[c]{0.973\textwidth}
        \includegraphics[width=0.196\linewidth]{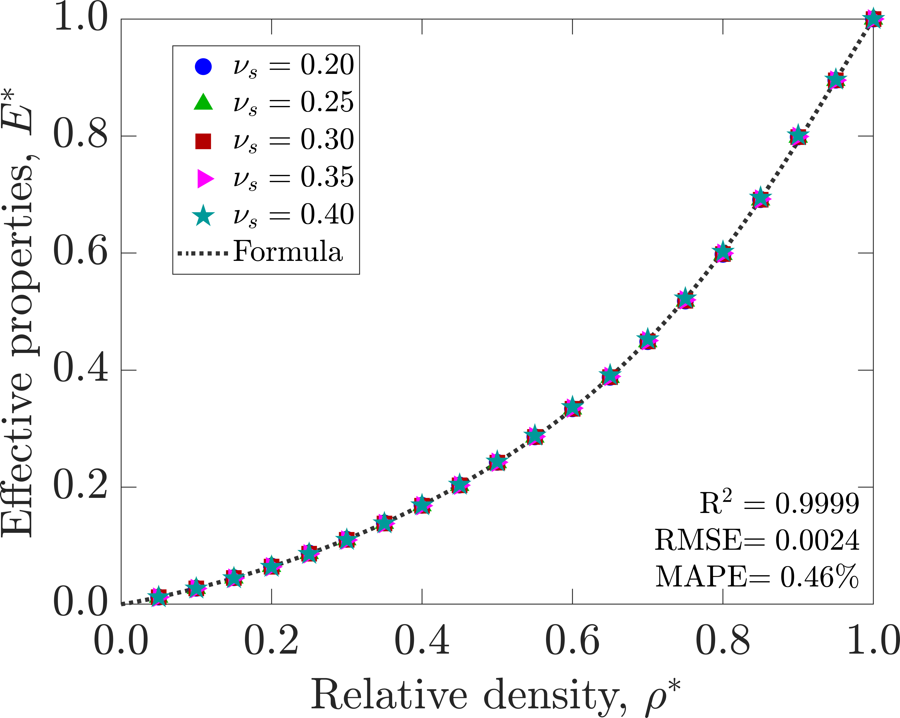}\hfill
        \includegraphics[width=0.196\linewidth]{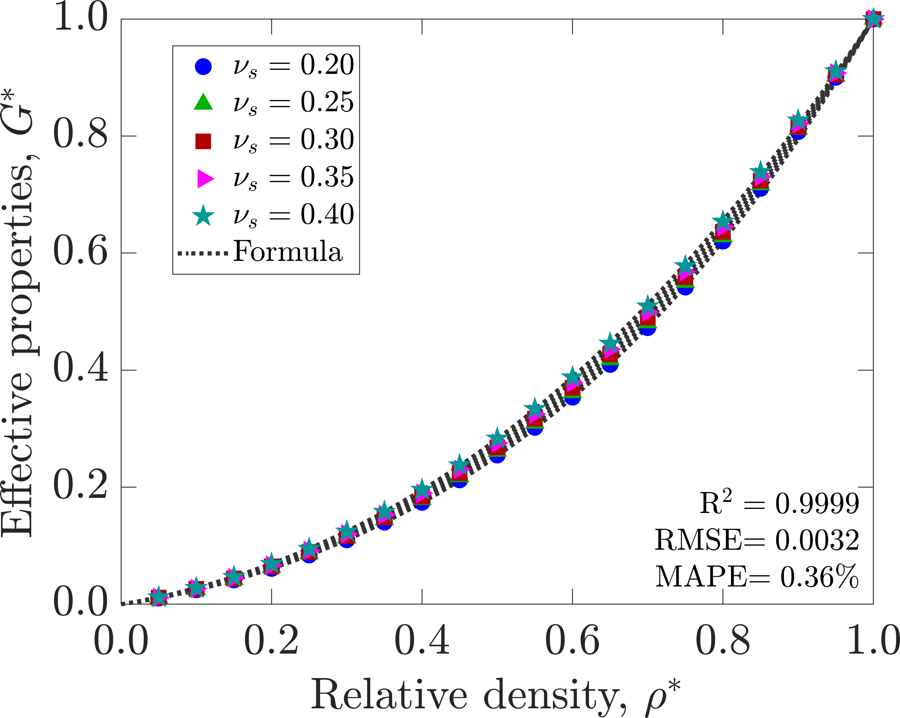}\hfill
        \includegraphics[width=0.196\linewidth]{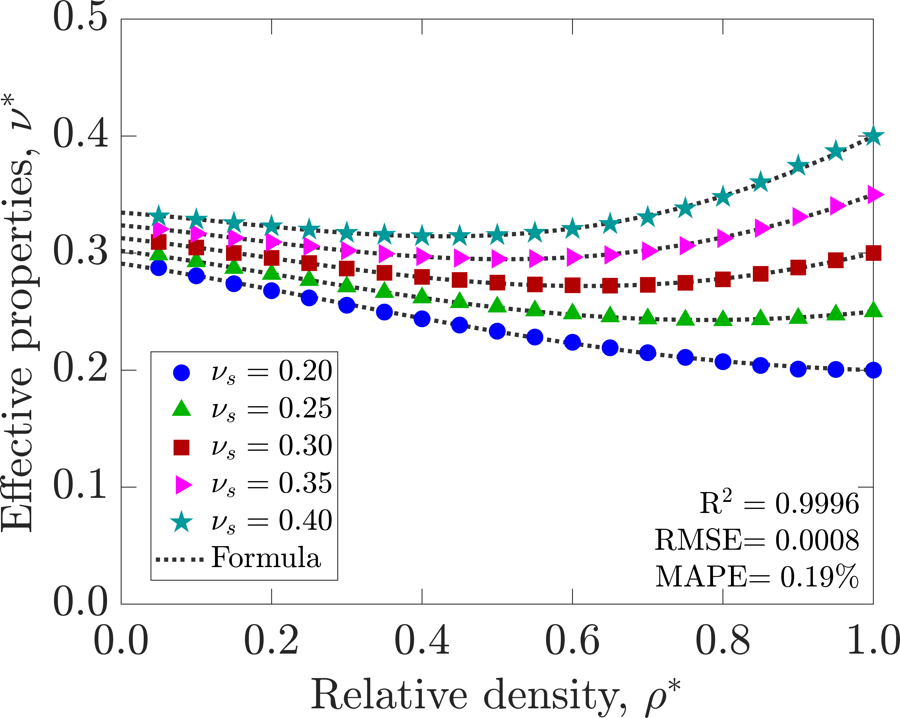}\hfill
        \includegraphics[width=0.196\linewidth]{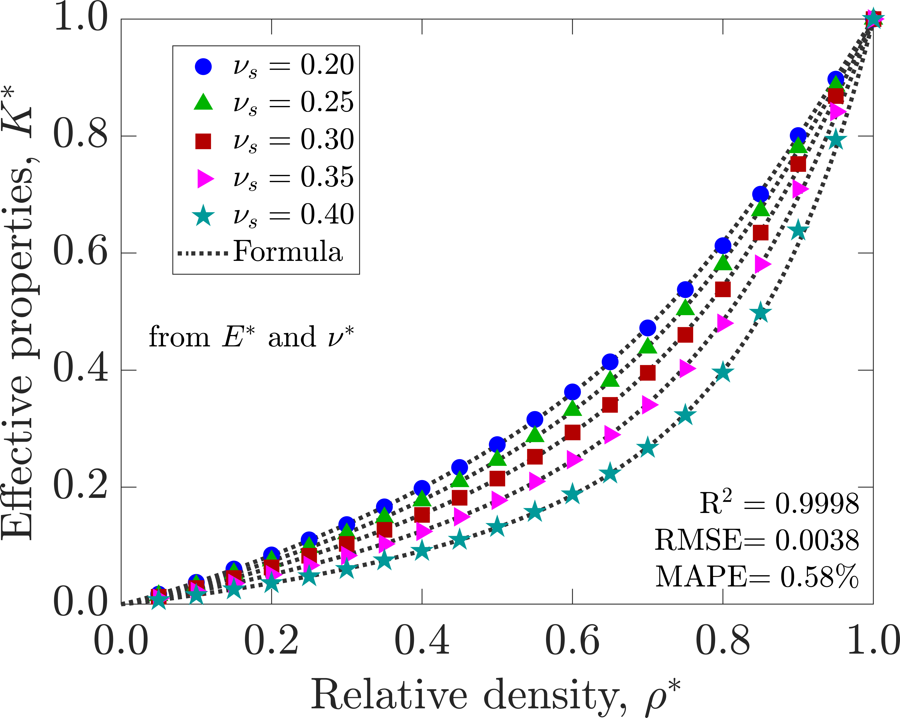}\hfill
        \includegraphics[width=0.196\linewidth]{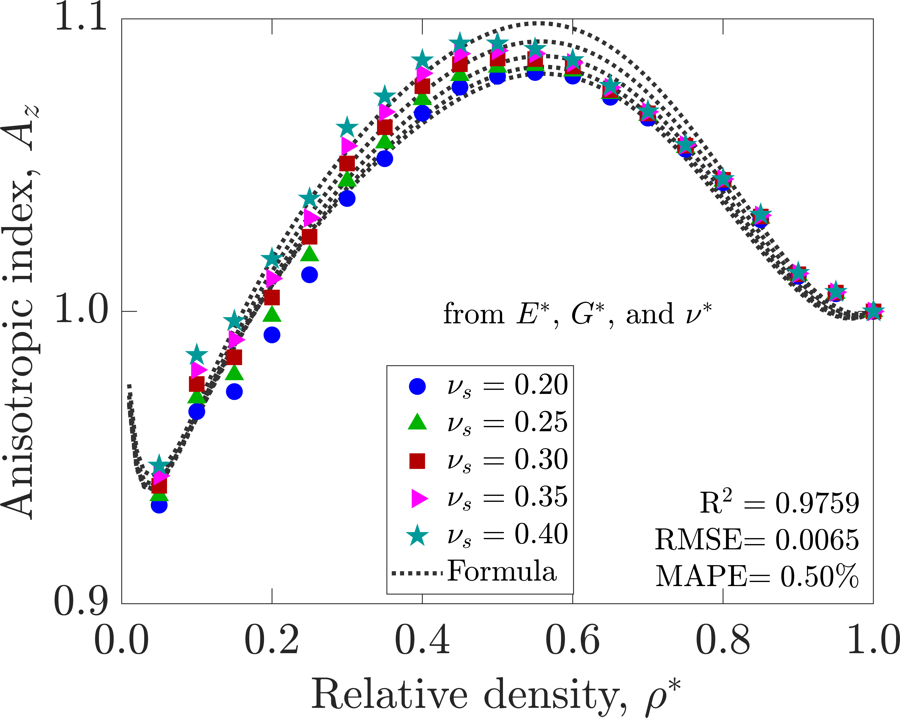}
    \end{minipage}
    \\[1mm]
    \begin{minipage}[c]{0.022\textwidth}\centering\rotatebox{90}{\fontsize{5.5}{6.5}\selectfont L}\end{minipage}%
    \begin{minipage}[c]{0.973\textwidth}
        \includegraphics[width=0.196\linewidth]{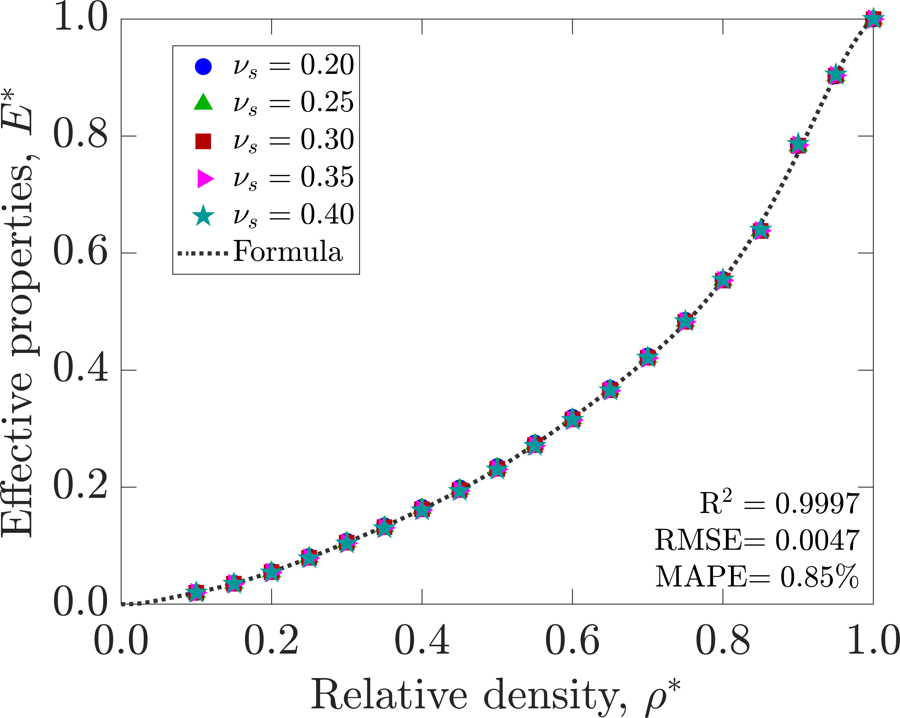}\hfill
        \includegraphics[width=0.196\linewidth]{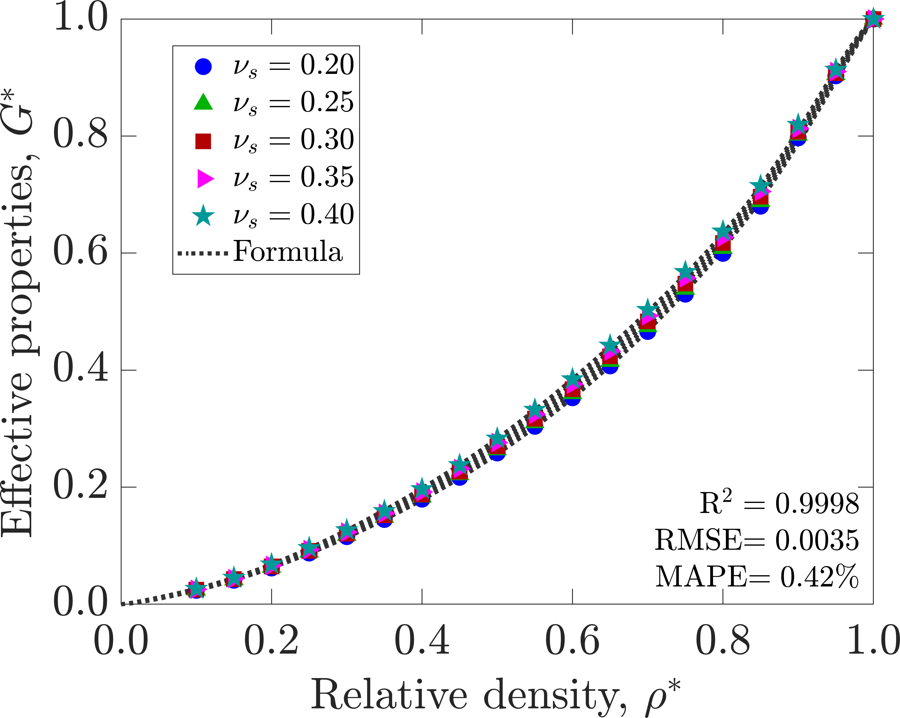}\hfill
        \includegraphics[width=0.196\linewidth]{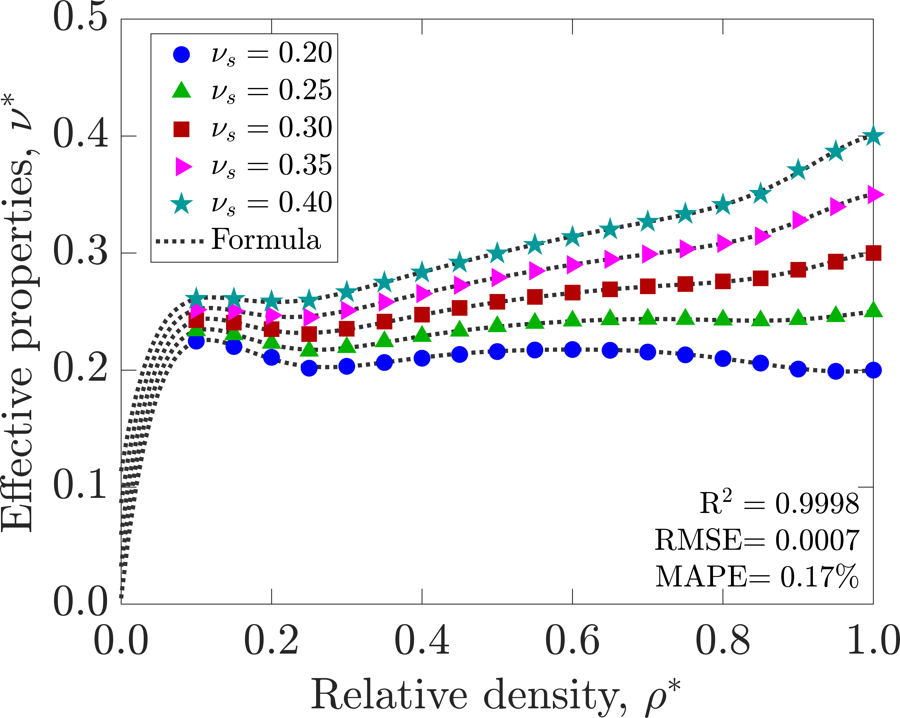}\hfill
        \includegraphics[width=0.196\linewidth]{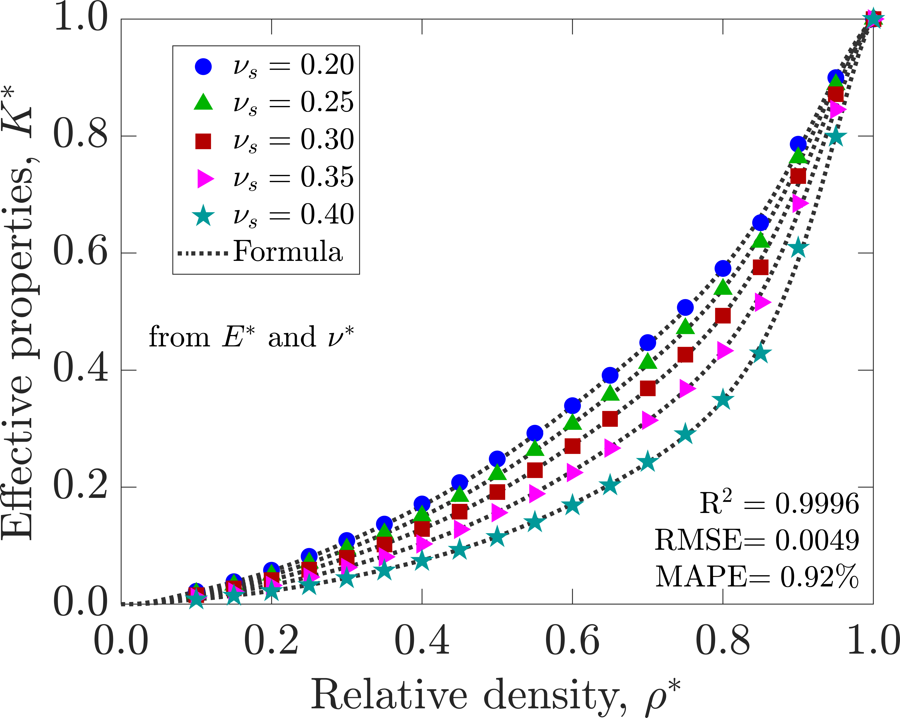}\hfill
        \includegraphics[width=0.196\linewidth]{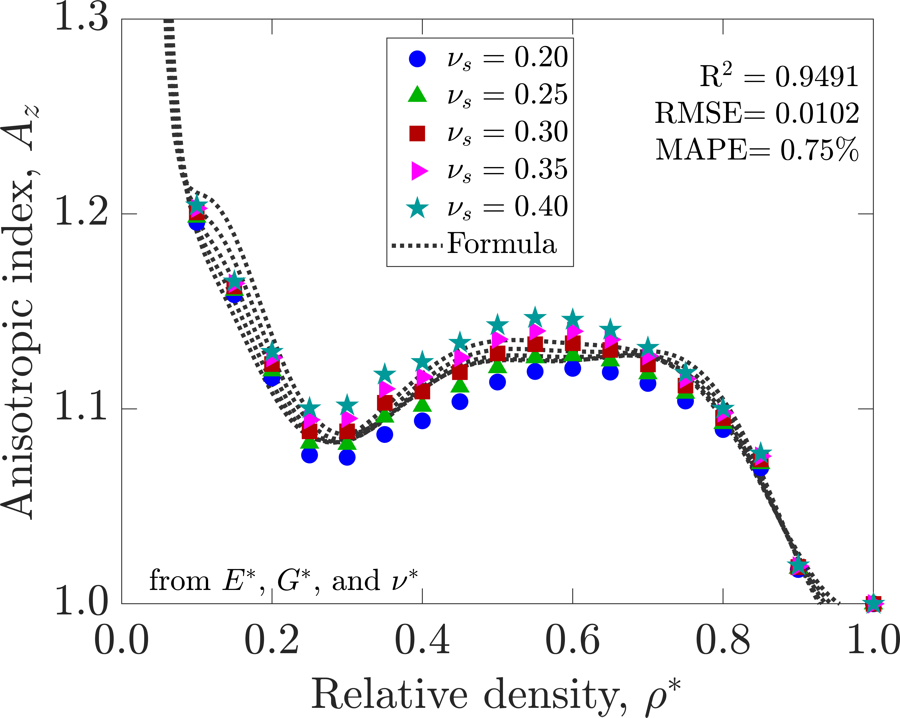}
    \end{minipage}
    \\[1mm]
    \begin{minipage}[c]{0.022\textwidth}\centering\rotatebox{90}{\fontsize{5.5}{6.5}\selectfont K}\end{minipage}%
    \begin{minipage}[c]{0.973\textwidth}
        \includegraphics[width=0.196\linewidth]{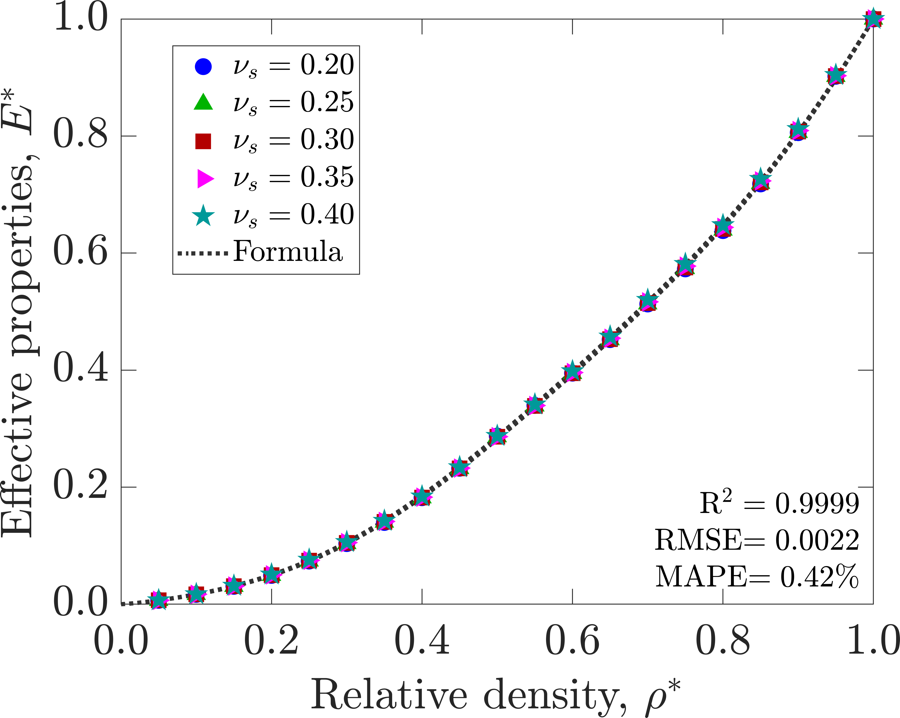}\hfill
        \includegraphics[width=0.196\linewidth]{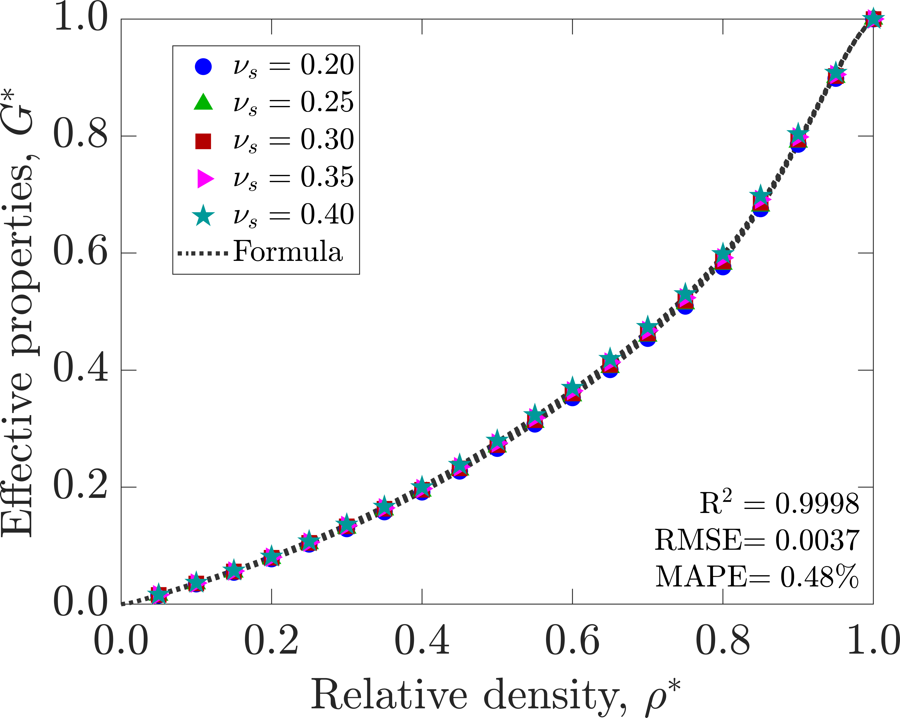}\hfill
        \includegraphics[width=0.196\linewidth]{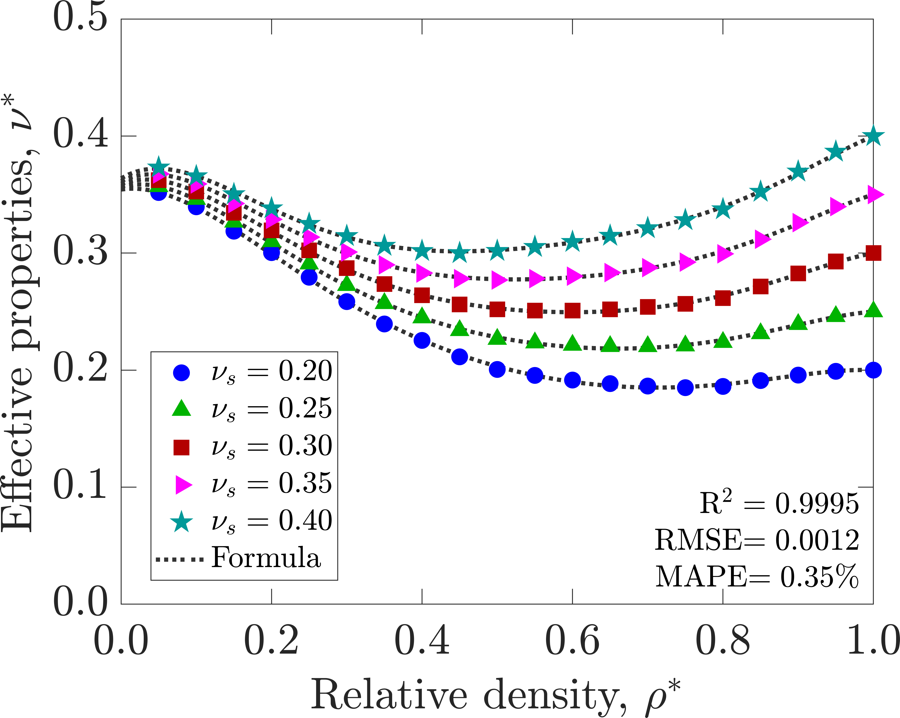}\hfill
        \includegraphics[width=0.196\linewidth]{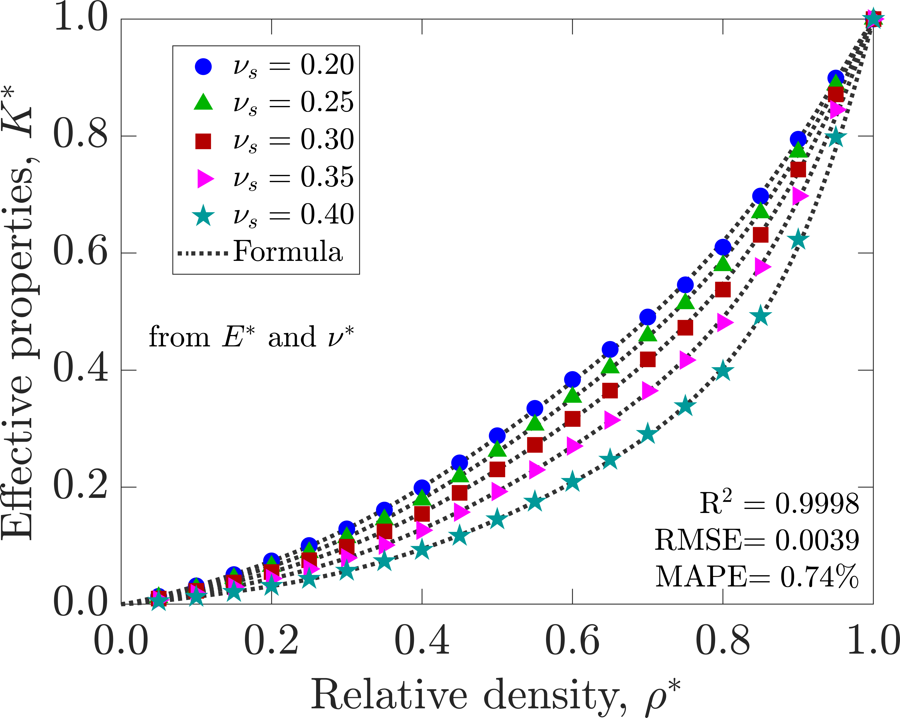}\hfill
        \includegraphics[width=0.196\linewidth]{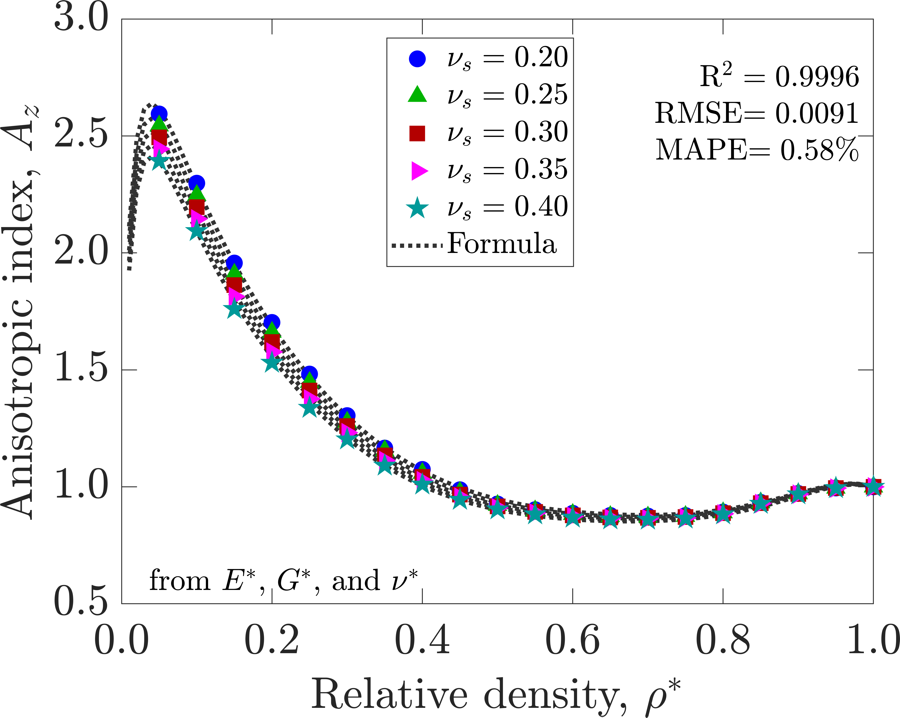}
    \end{minipage}
    \\[1mm]
    \begin{minipage}[c]{0.022\textwidth}\centering\rotatebox{90}{\fontsize{5.5}{6.5}\selectfont PN}\end{minipage}%
    \begin{minipage}[c]{0.973\textwidth}
        \includegraphics[width=0.196\linewidth]{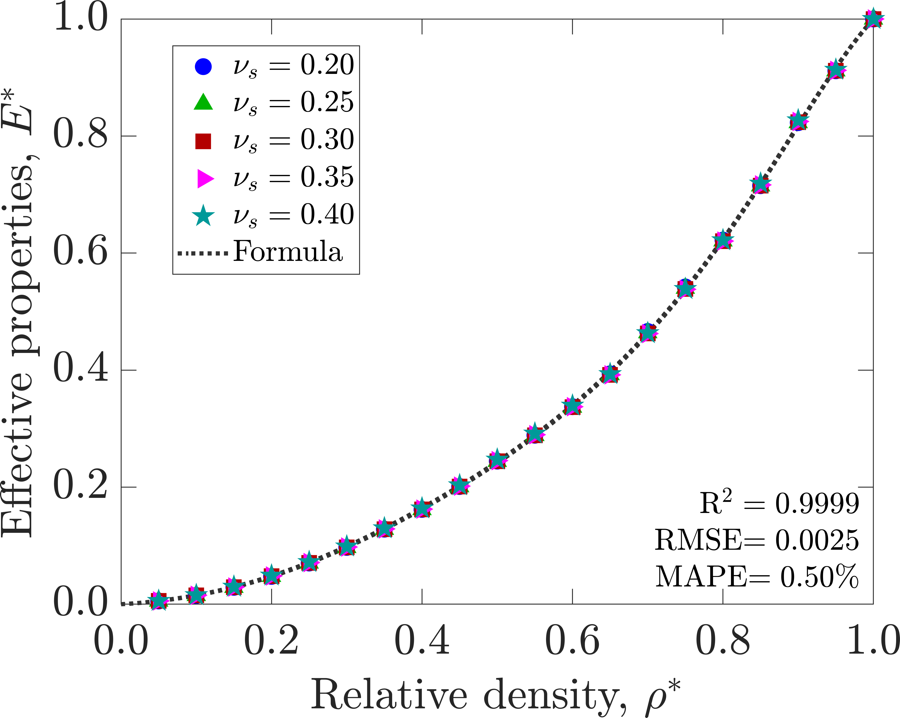}\hfill
        \includegraphics[width=0.196\linewidth]{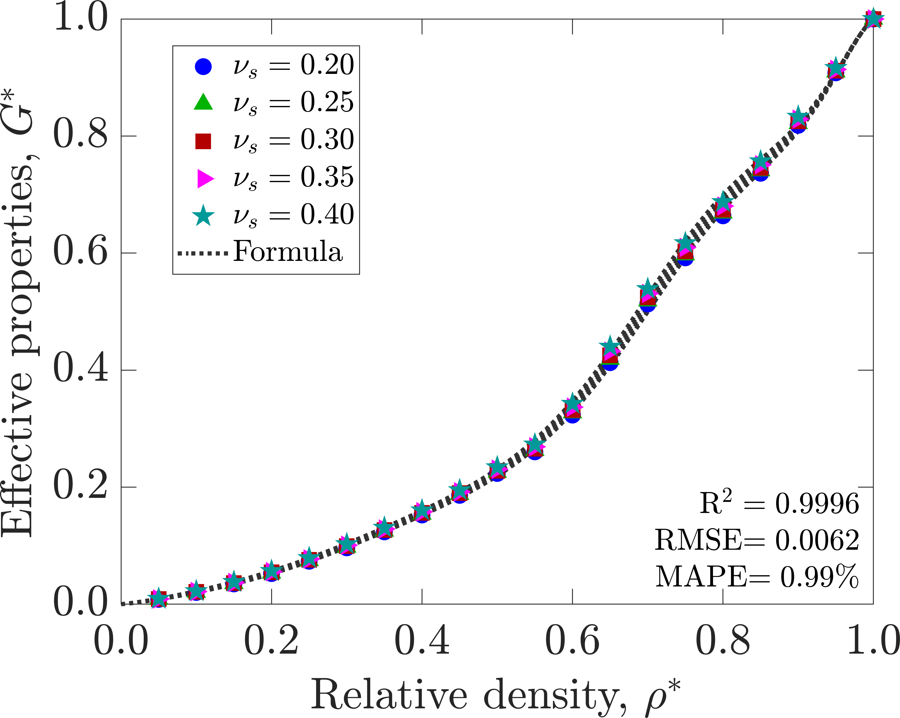}\hfill
        \includegraphics[width=0.196\linewidth]{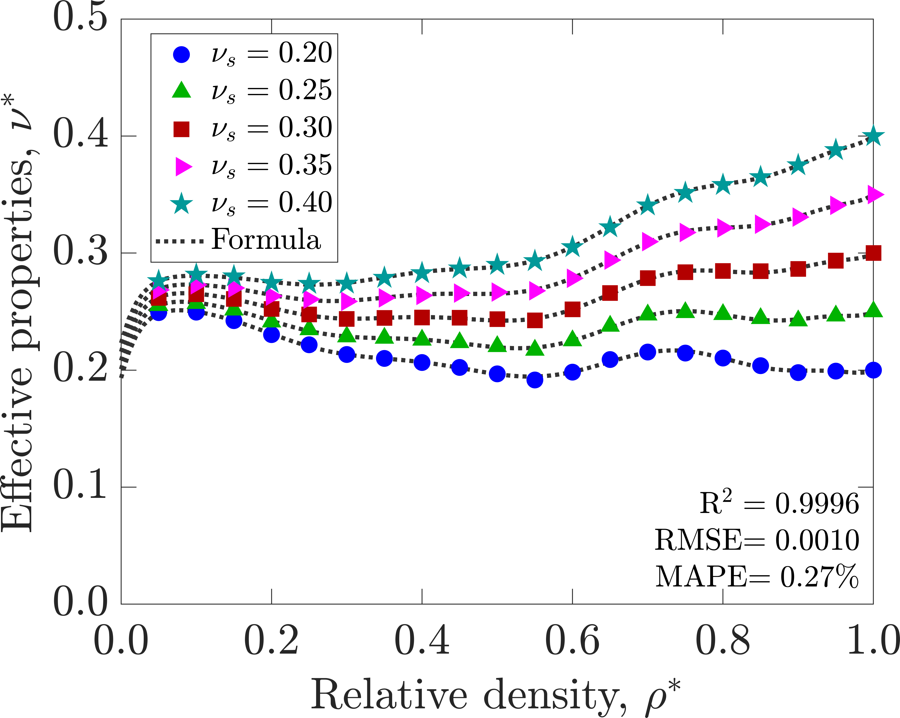}\hfill
        \includegraphics[width=0.196\linewidth]{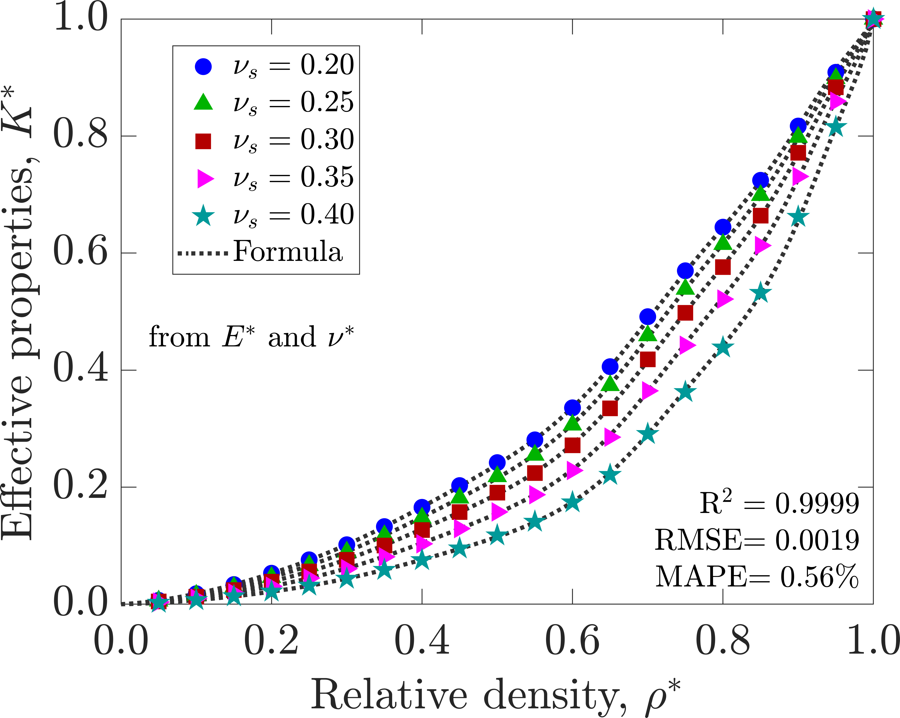}\hfill
        \includegraphics[width=0.196\linewidth]{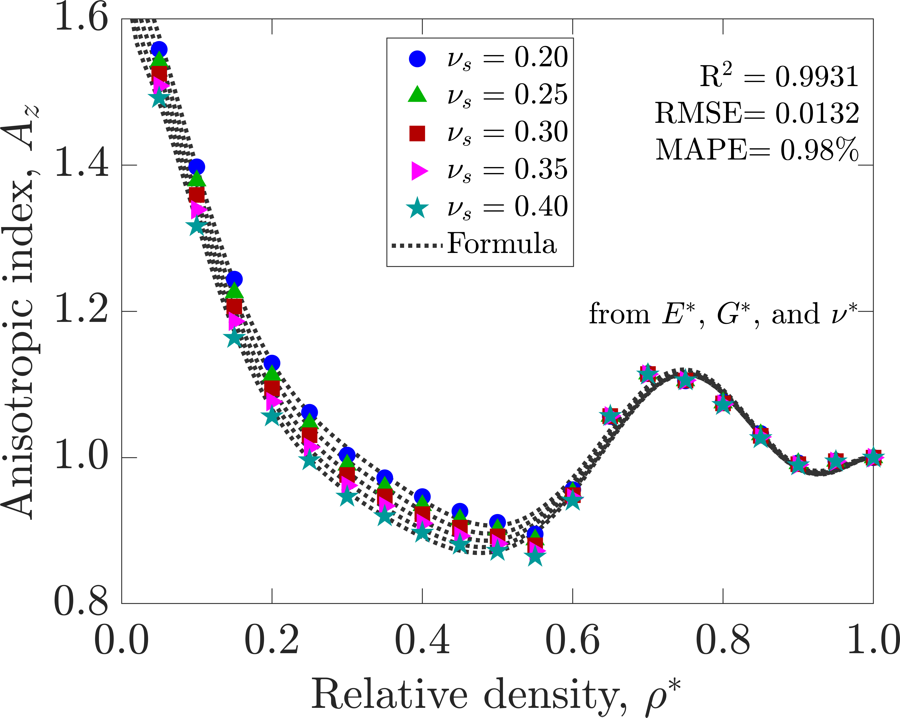}
    \end{minipage}
    \caption{Closed-form formulas (dotted lines) and FEA data (markers) of the types 8 to 14 (S to PN) for the five parent materials: from left to right, $E^*$, $G^*$, $\nu^*$, the derived $K^*$, and the derived $A_z$.}
    \label{fig: comparison 2}
\end{figure}

\begin{figure}[!p]
    \centering
    \begin{minipage}[c]{0.022\textwidth}\centering\rotatebox{90}{\fontsize{5.5}{6.5}\selectfont $\pm$Y}\end{minipage}%
    \begin{minipage}[c]{0.973\textwidth}
        \includegraphics[width=0.196\linewidth]{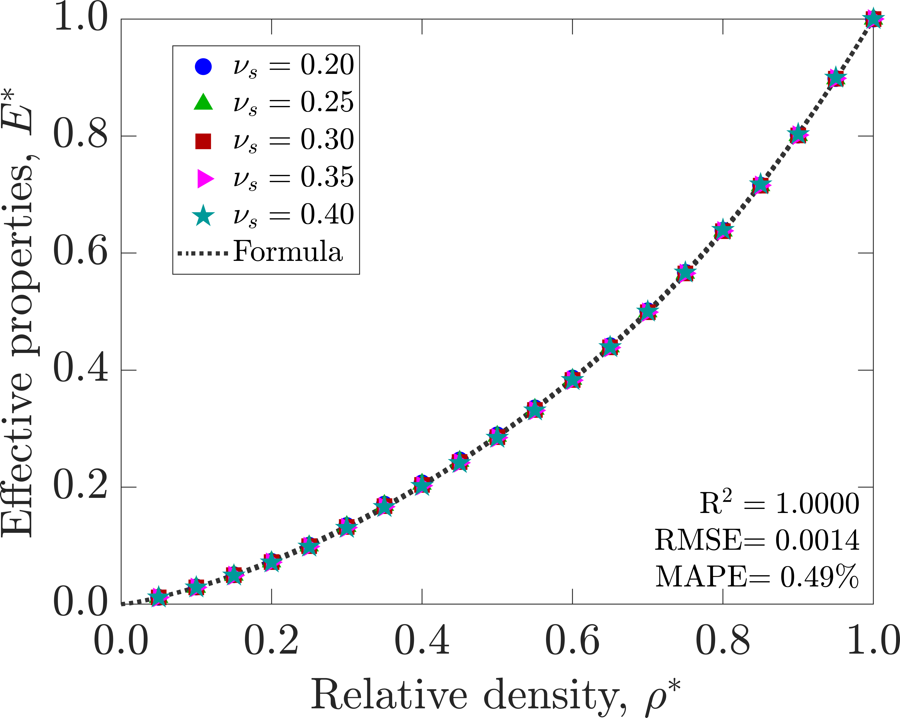}\hfill
        \includegraphics[width=0.196\linewidth]{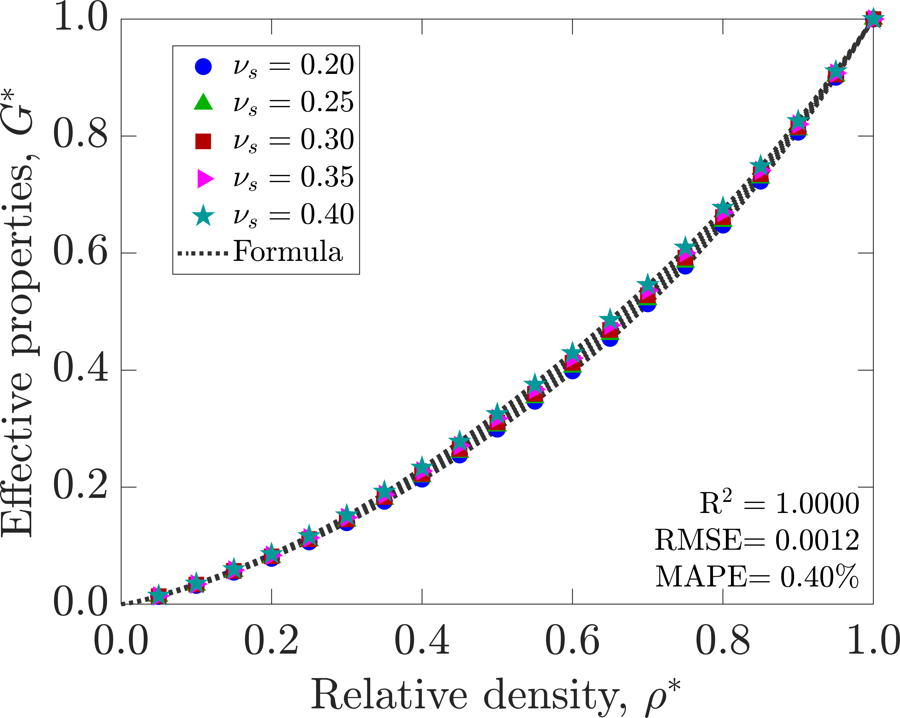}\hfill
        \includegraphics[width=0.196\linewidth]{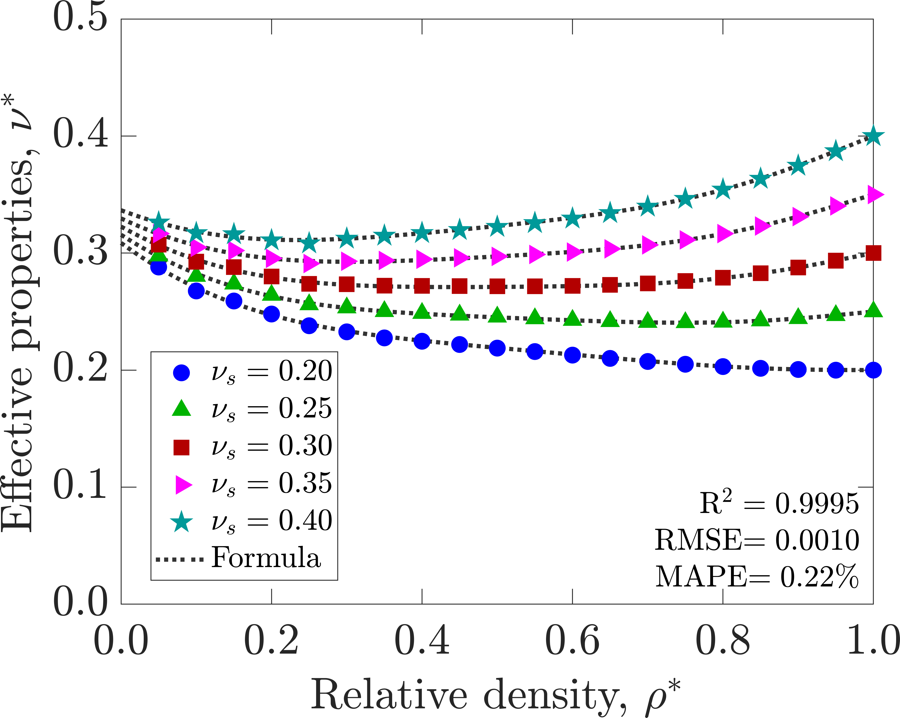}\hfill
        \includegraphics[width=0.196\linewidth]{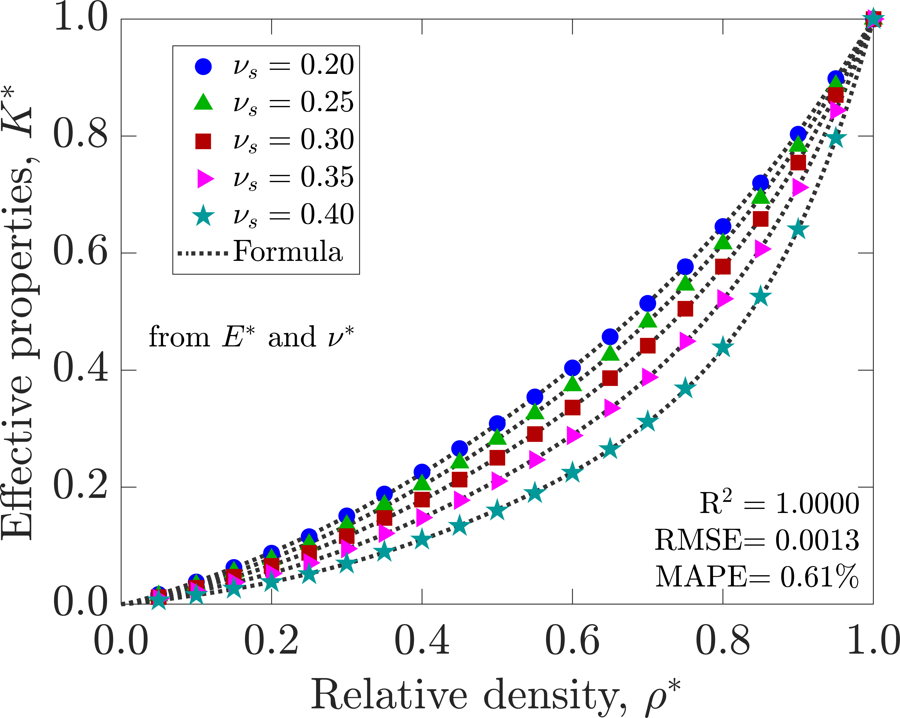}\hfill
        \includegraphics[width=0.196\linewidth]{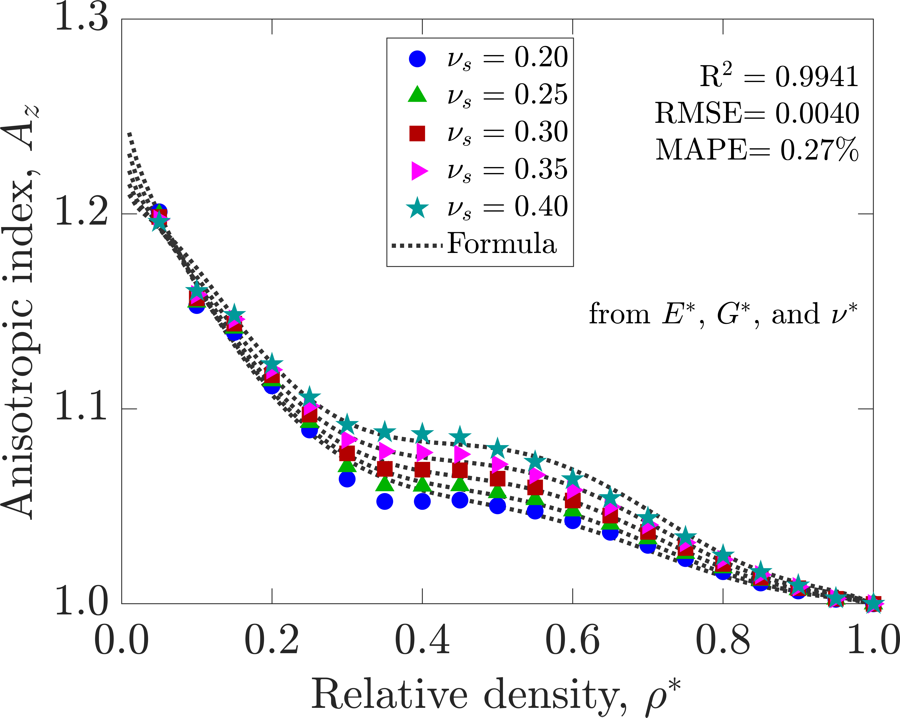}
    \end{minipage}
    \\[1mm]
    \begin{minipage}[c]{0.022\textwidth}\centering\rotatebox{90}{\fontsize{5.5}{6.5}\selectfont W}\end{minipage}%
    \begin{minipage}[c]{0.973\textwidth}
        \includegraphics[width=0.196\linewidth]{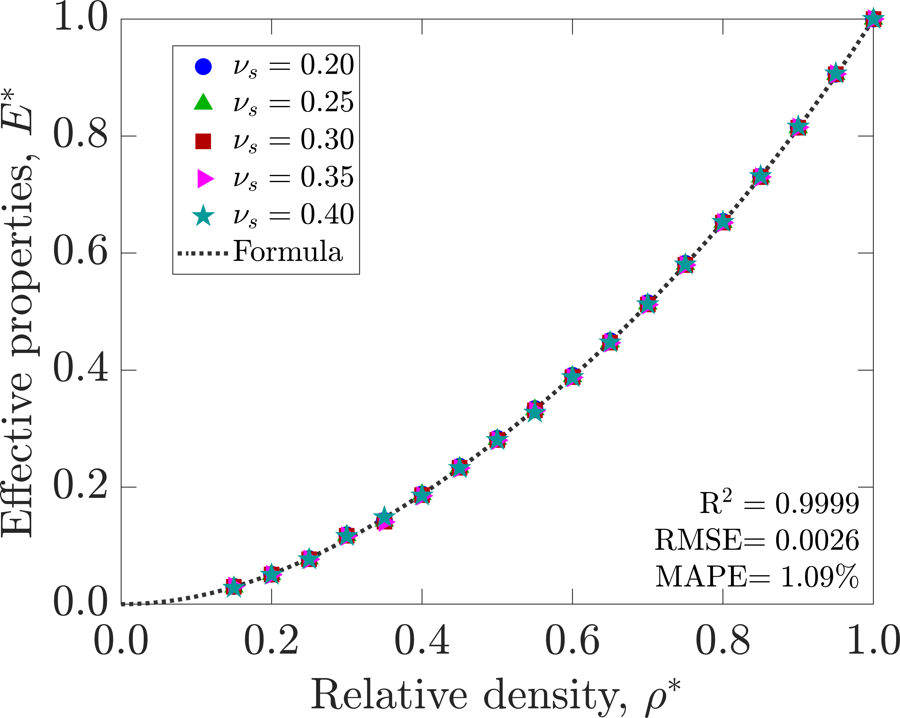}\hfill
        \includegraphics[width=0.196\linewidth]{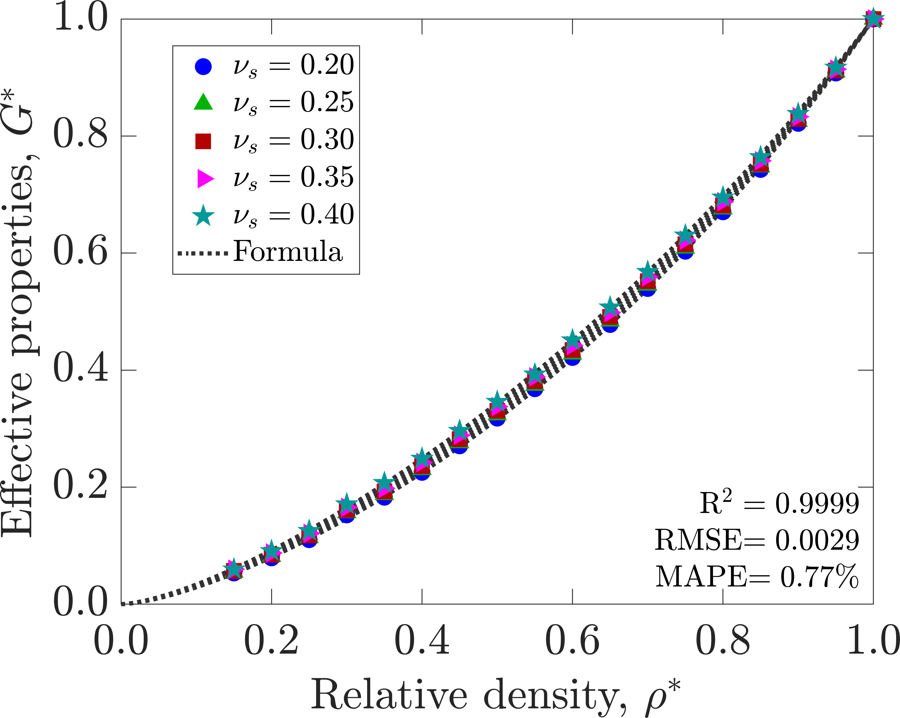}\hfill
        \includegraphics[width=0.196\linewidth]{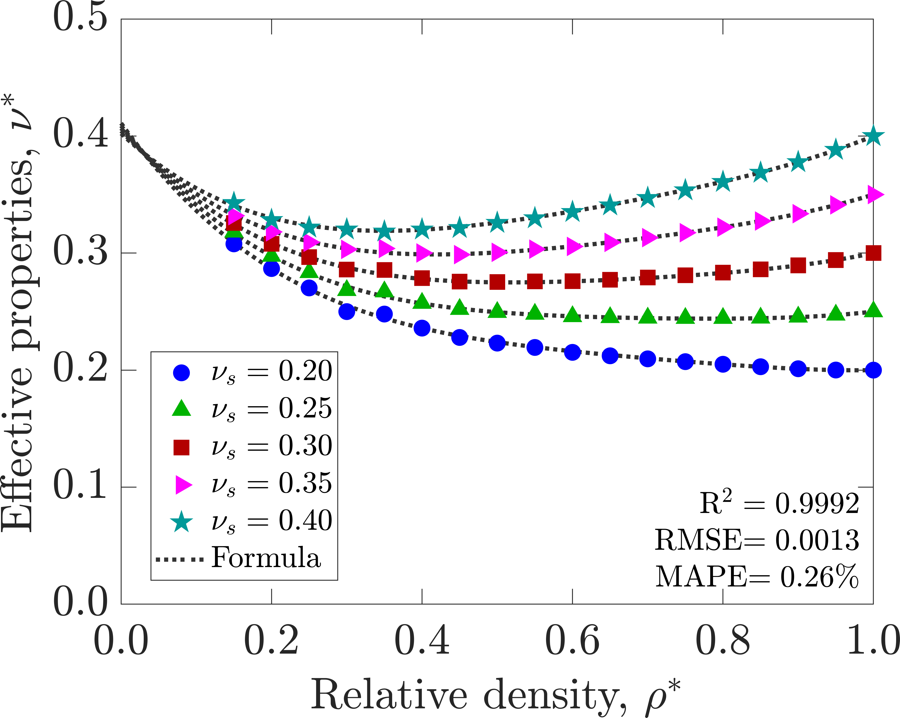}\hfill
        \includegraphics[width=0.196\linewidth]{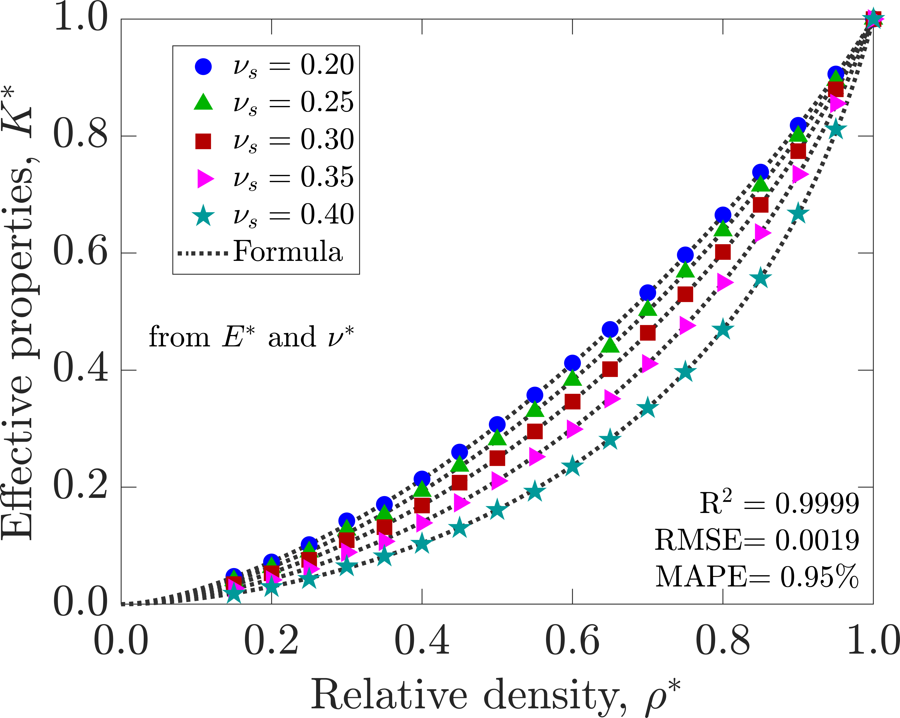}\hfill
        \includegraphics[width=0.196\linewidth]{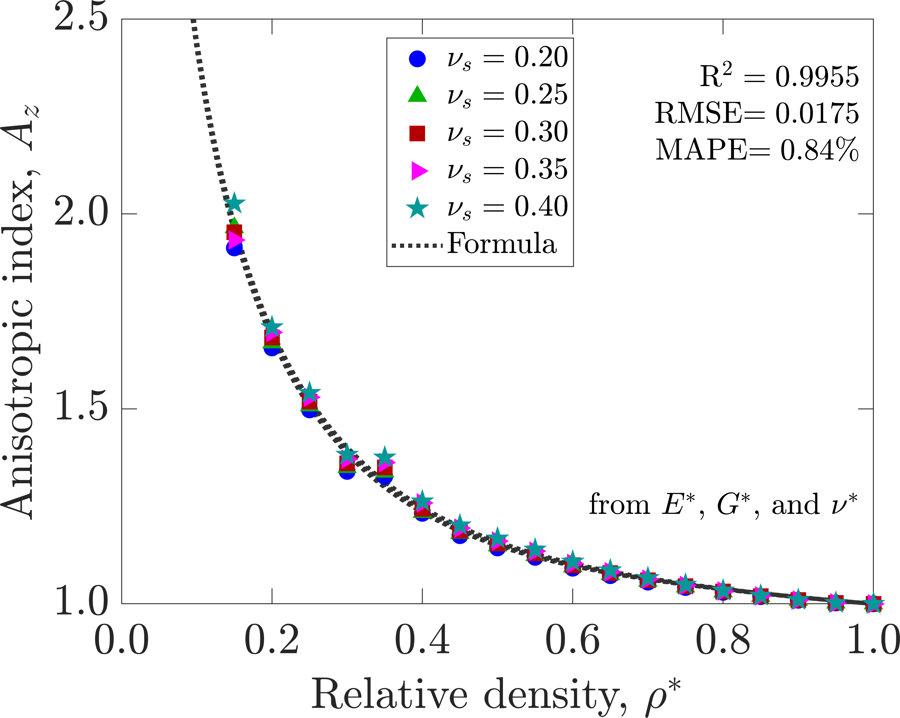}
    \end{minipage}
    \\[1mm]
    \begin{minipage}[c]{0.022\textwidth}\centering\rotatebox{90}{\fontsize{5.5}{6.5}\selectfont F}\end{minipage}%
    \begin{minipage}[c]{0.973\textwidth}
        \includegraphics[width=0.196\linewidth]{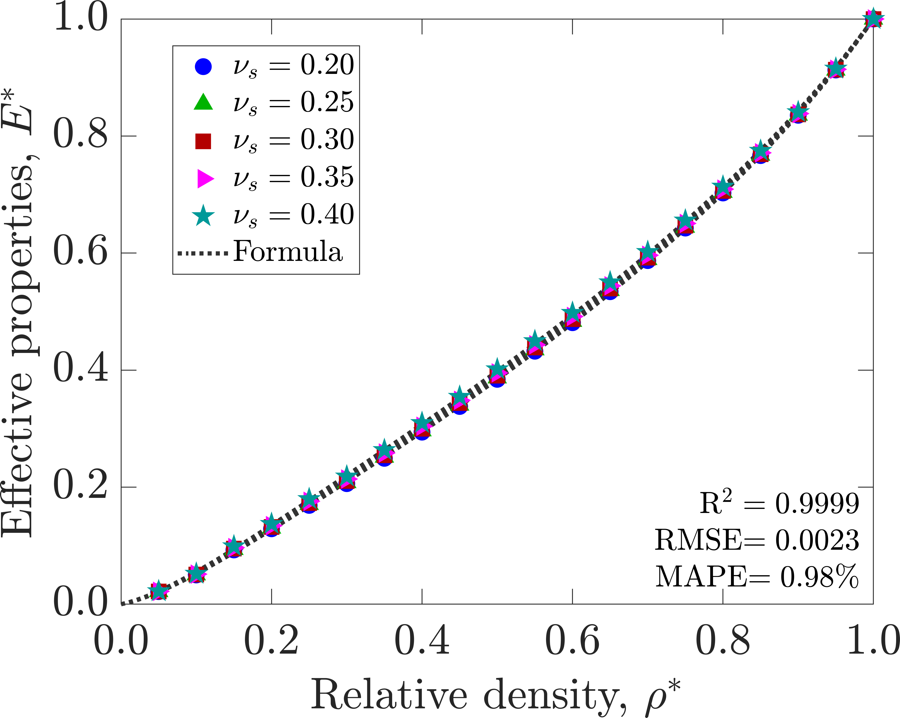}\hfill
        \includegraphics[width=0.196\linewidth]{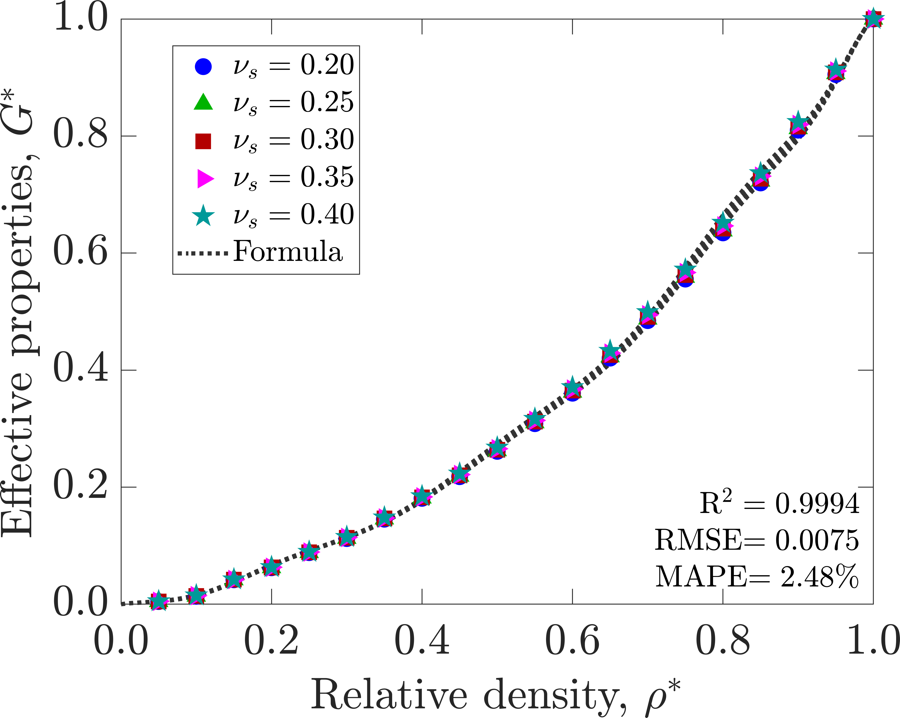}\hfill
        \includegraphics[width=0.196\linewidth]{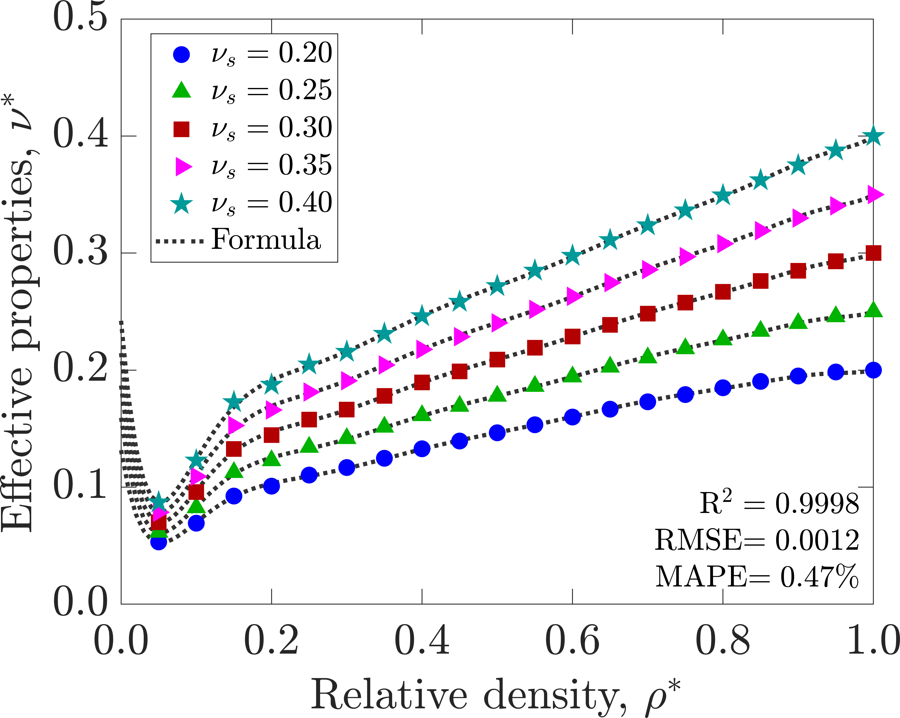}\hfill
        \includegraphics[width=0.196\linewidth]{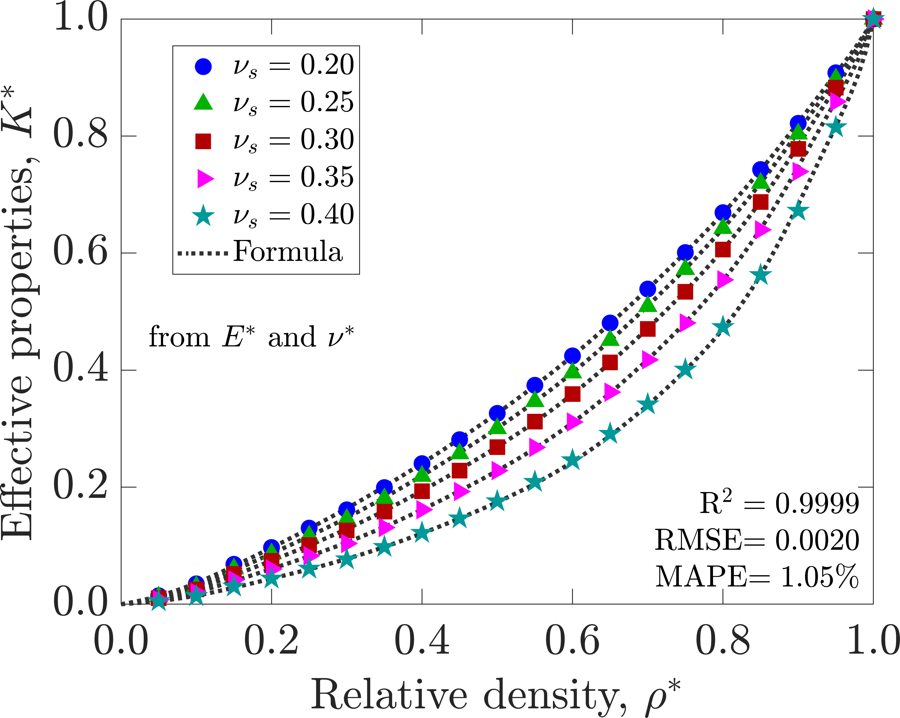}\hfill
        \includegraphics[width=0.196\linewidth]{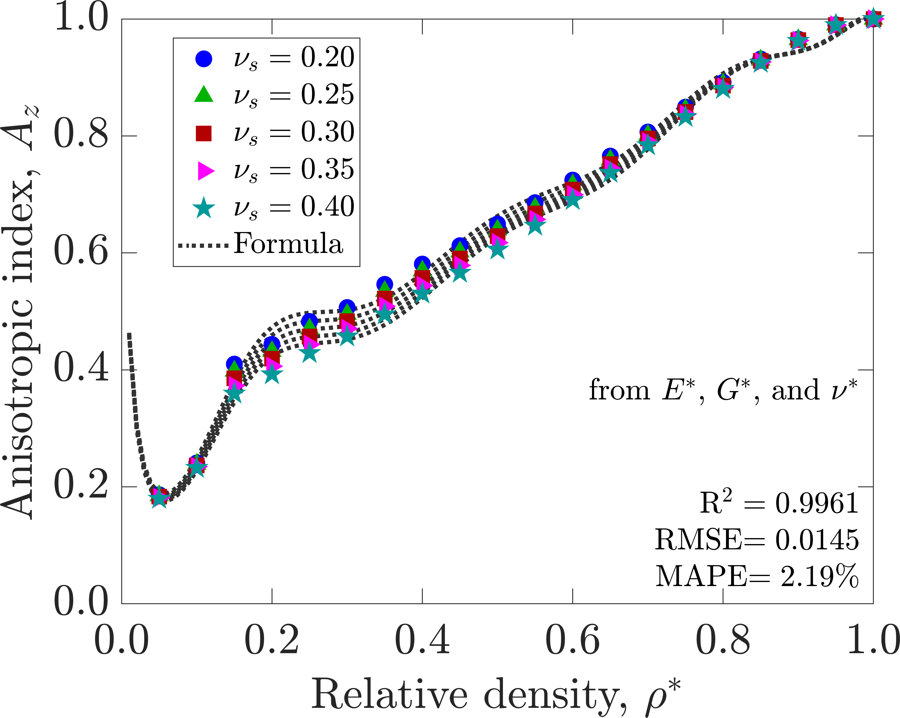}
    \end{minipage}
    \\[1mm]
    \begin{minipage}[c]{0.022\textwidth}\centering\rotatebox{90}{\fontsize{5.5}{6.5}\selectfont C(D)}\end{minipage}%
    \begin{minipage}[c]{0.973\textwidth}
        \includegraphics[width=0.196\linewidth]{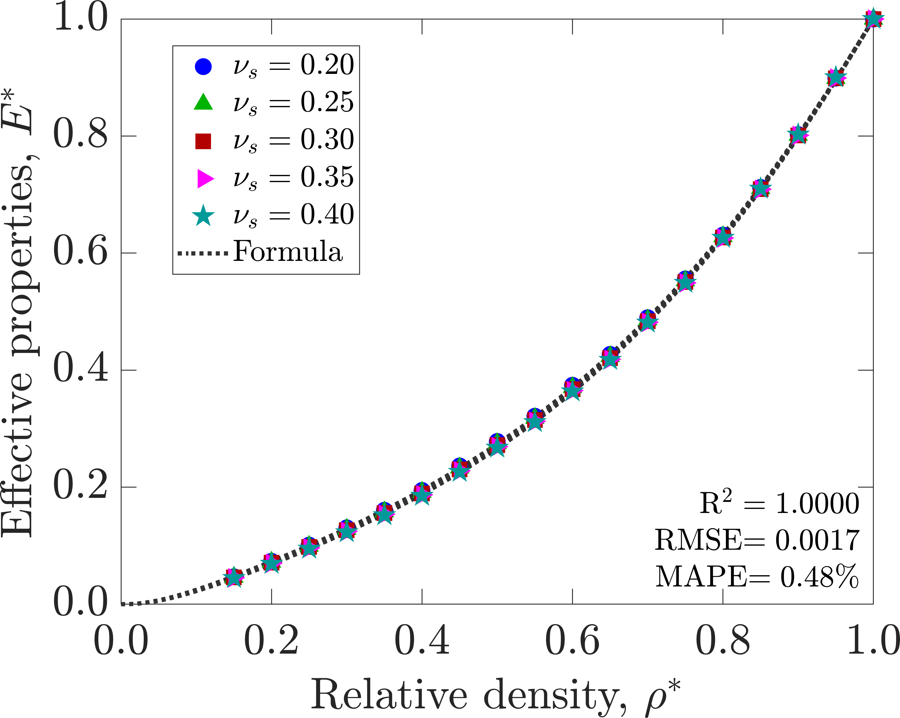}\hfill
        \includegraphics[width=0.196\linewidth]{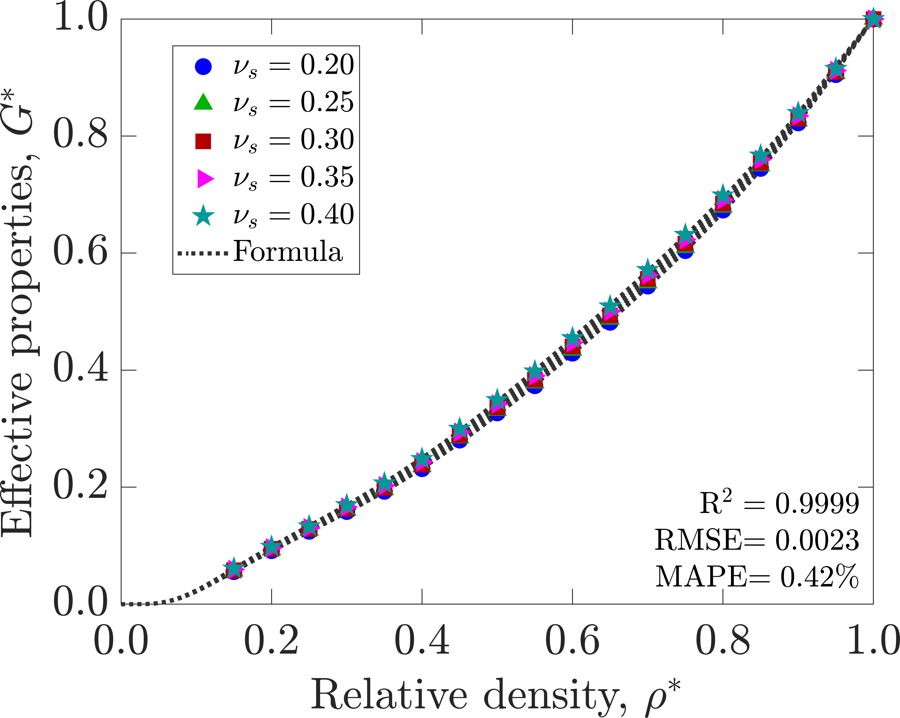}\hfill
        \includegraphics[width=0.196\linewidth]{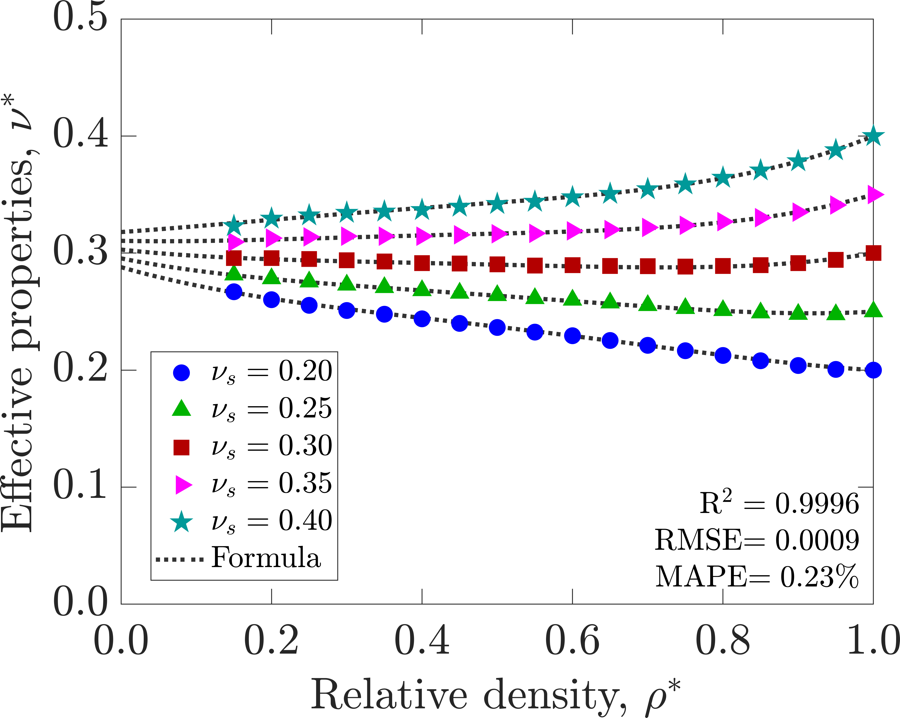}\hfill
        \includegraphics[width=0.196\linewidth]{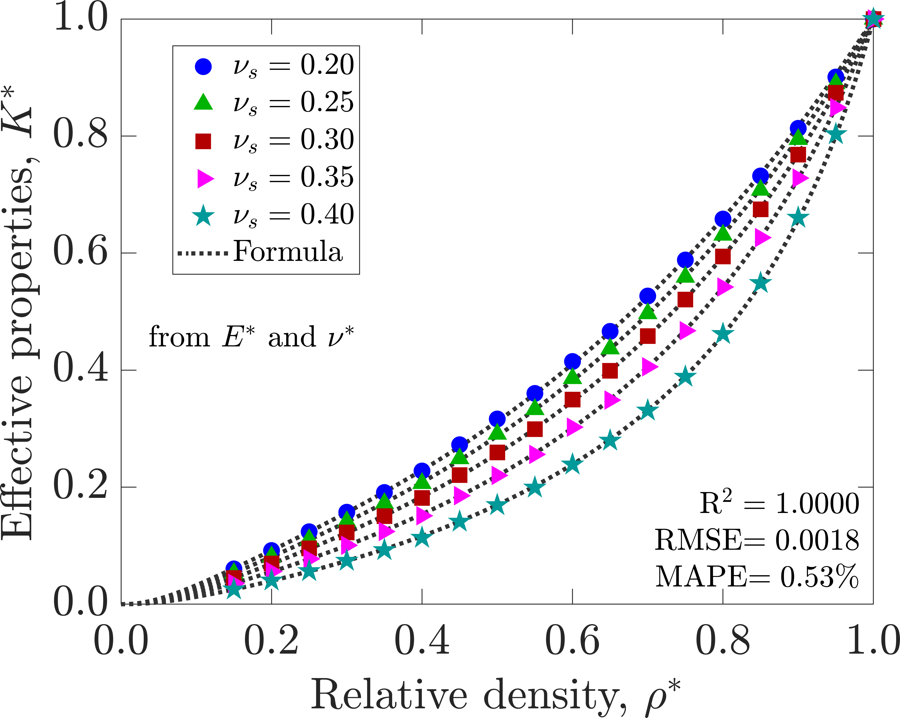}\hfill
        \includegraphics[width=0.196\linewidth]{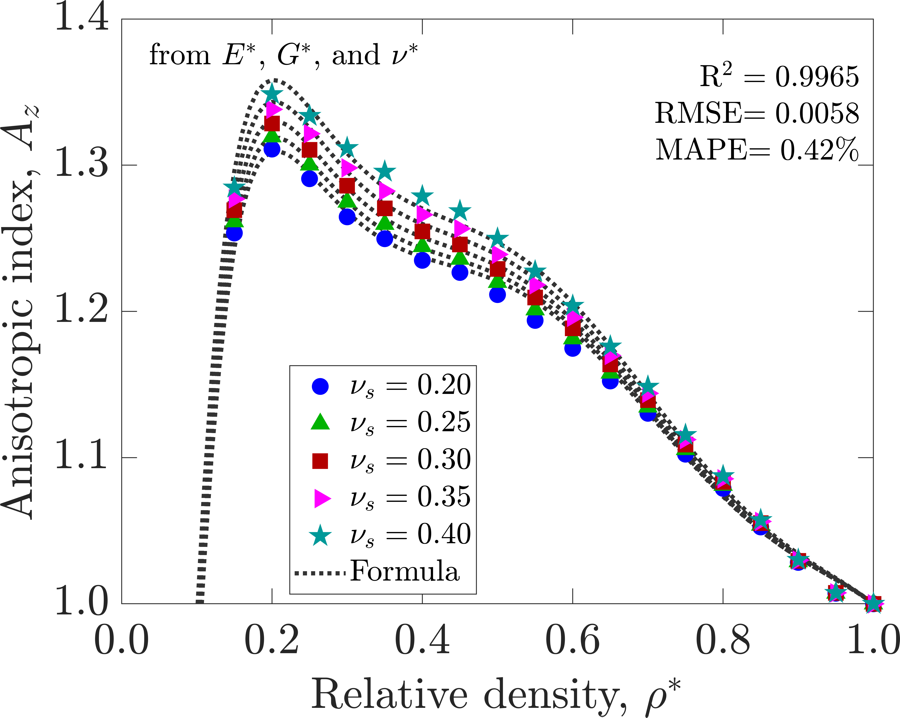}
    \end{minipage}
    \\[1mm]
    \begin{minipage}[c]{0.022\textwidth}\centering\rotatebox{90}{\fontsize{5.5}{6.5}\selectfont C(G)}\end{minipage}%
    \begin{minipage}[c]{0.973\textwidth}
        \includegraphics[width=0.196\linewidth]{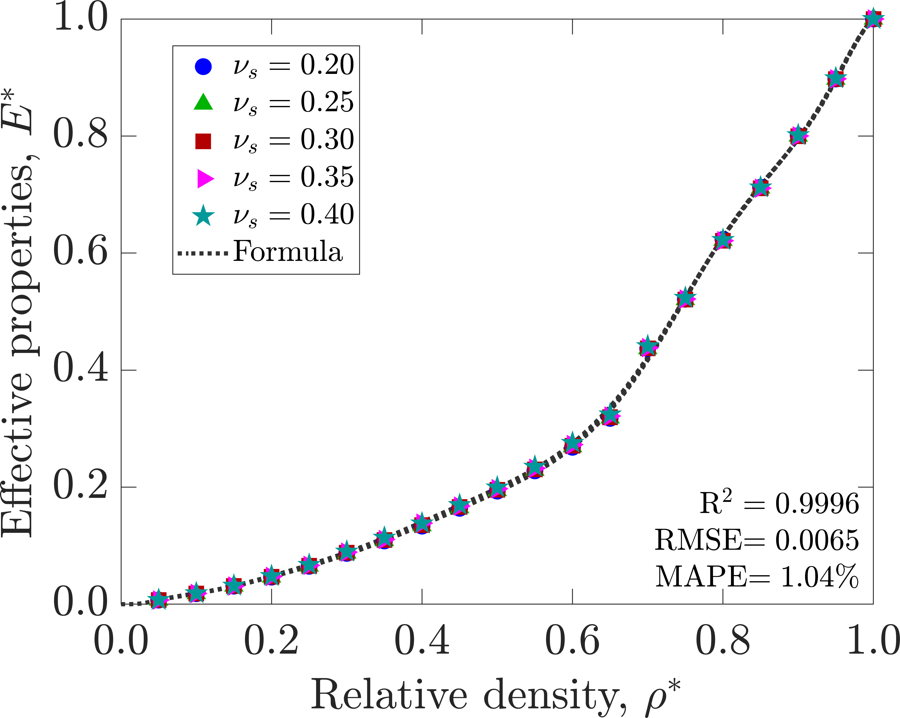}\hfill
        \includegraphics[width=0.196\linewidth]{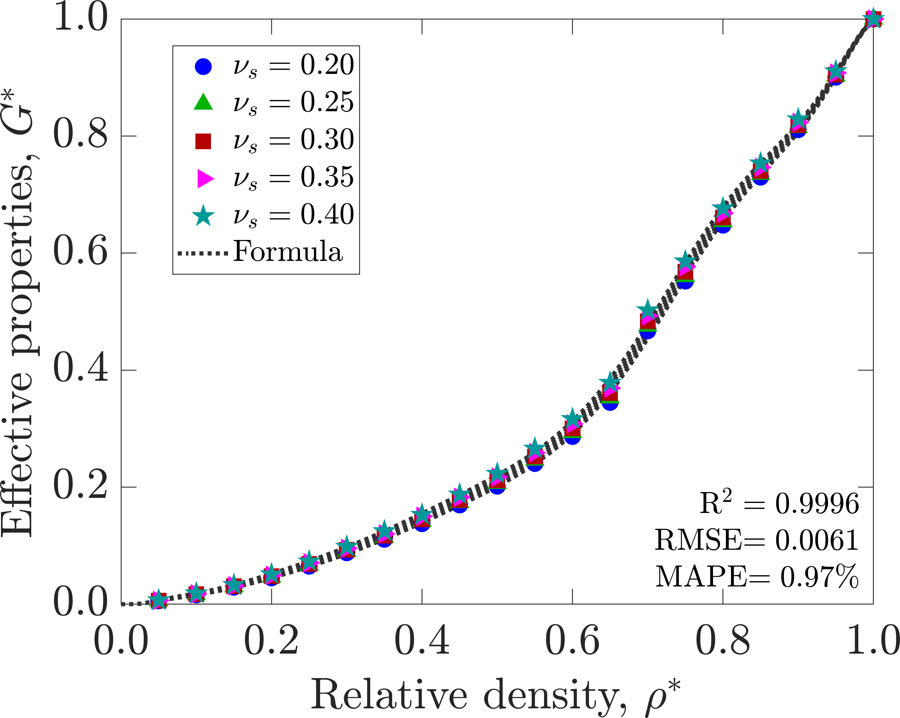}\hfill
        \includegraphics[width=0.196\linewidth]{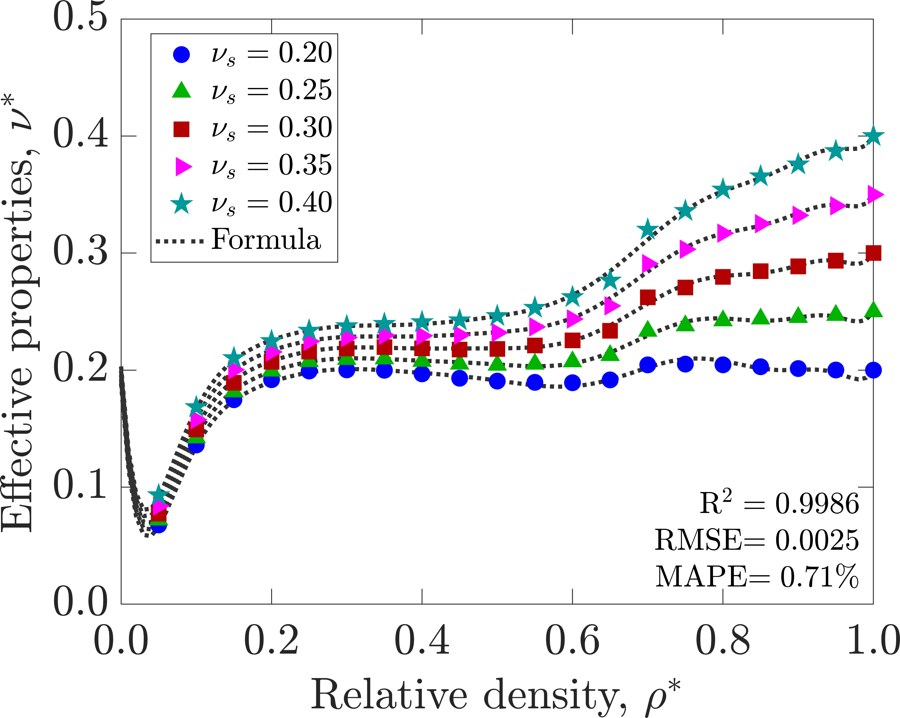}\hfill
        \includegraphics[width=0.196\linewidth]{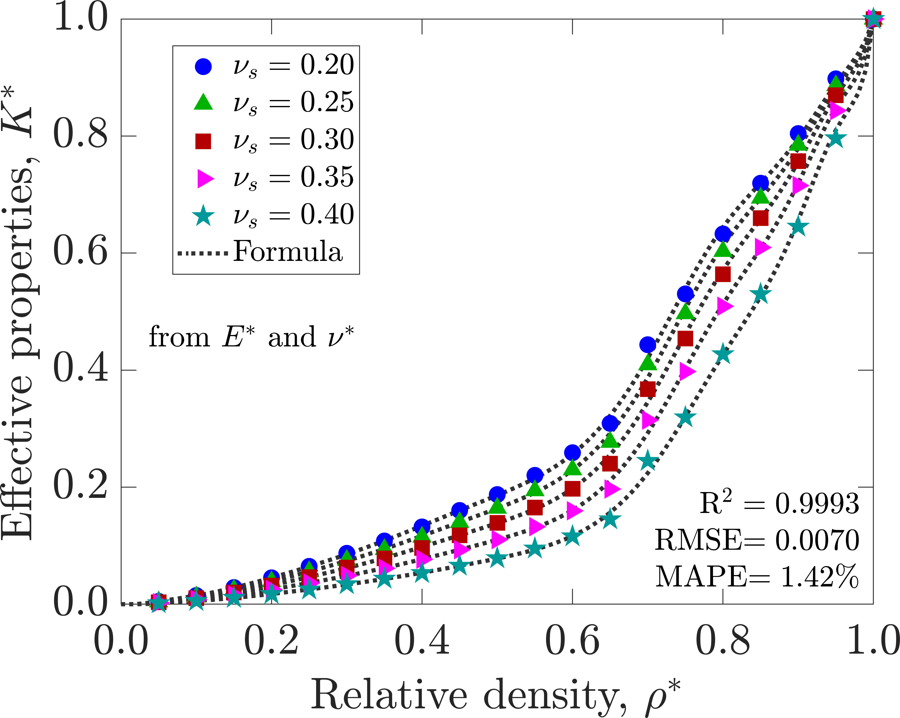}\hfill
        \includegraphics[width=0.196\linewidth]{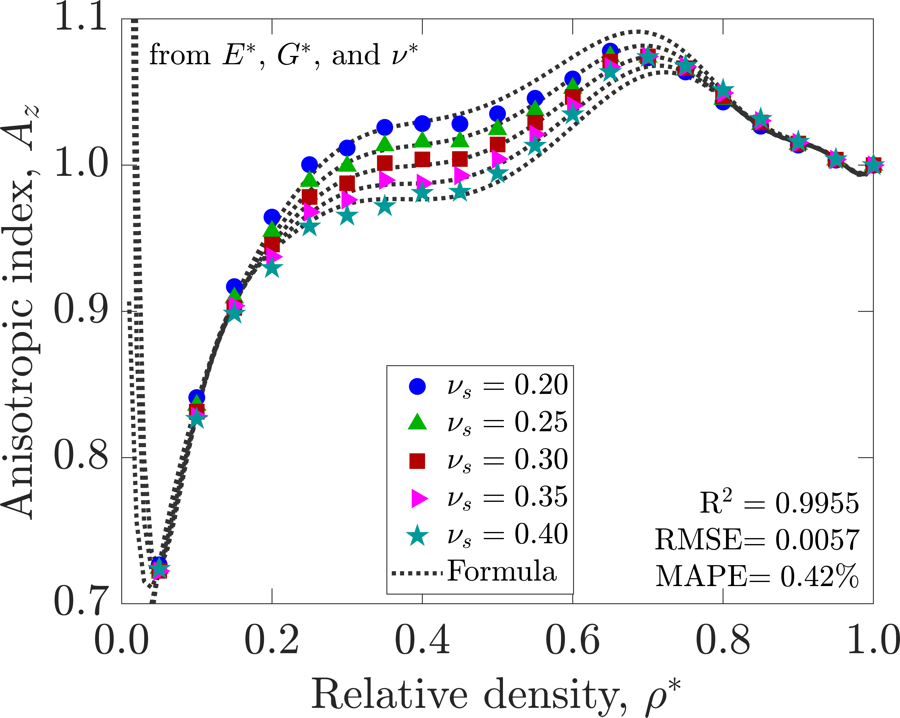}
    \end{minipage}
    \\[1mm]
    \begin{minipage}[c]{0.022\textwidth}\centering\rotatebox{90}{\fontsize{5.5}{6.5}\selectfont C(I$_{2}$-Y**)}\end{minipage}%
    \begin{minipage}[c]{0.973\textwidth}
        \includegraphics[width=0.196\linewidth]{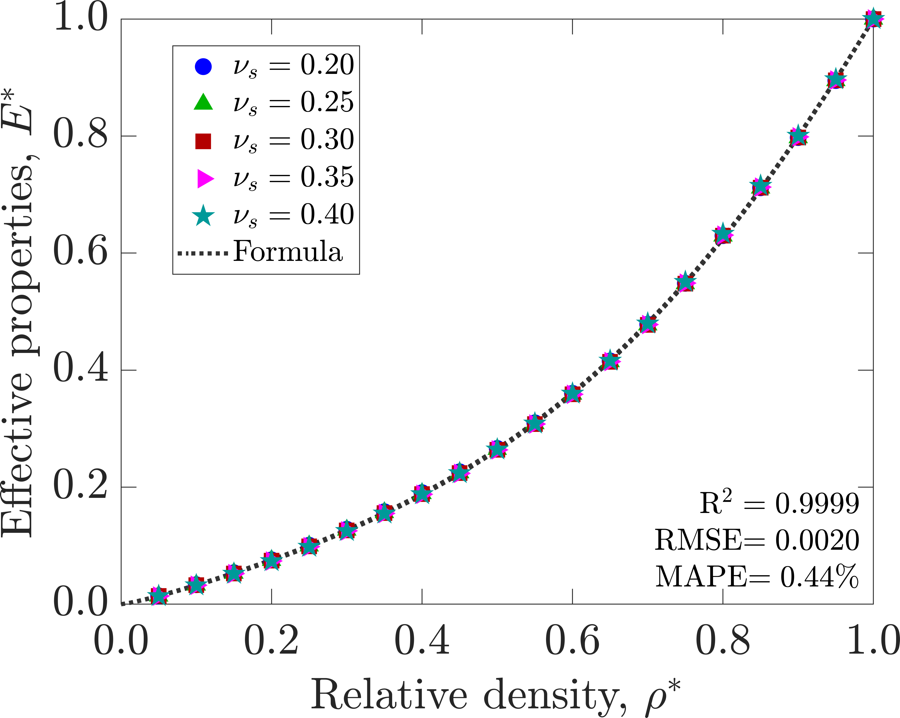}\hfill
        \includegraphics[width=0.196\linewidth]{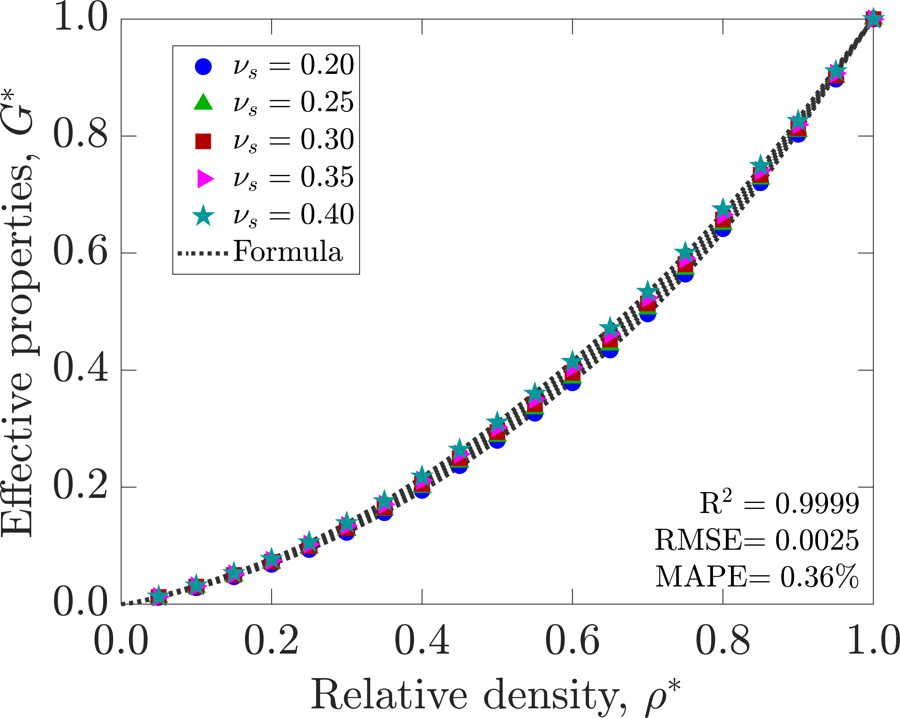}\hfill
        \includegraphics[width=0.196\linewidth]{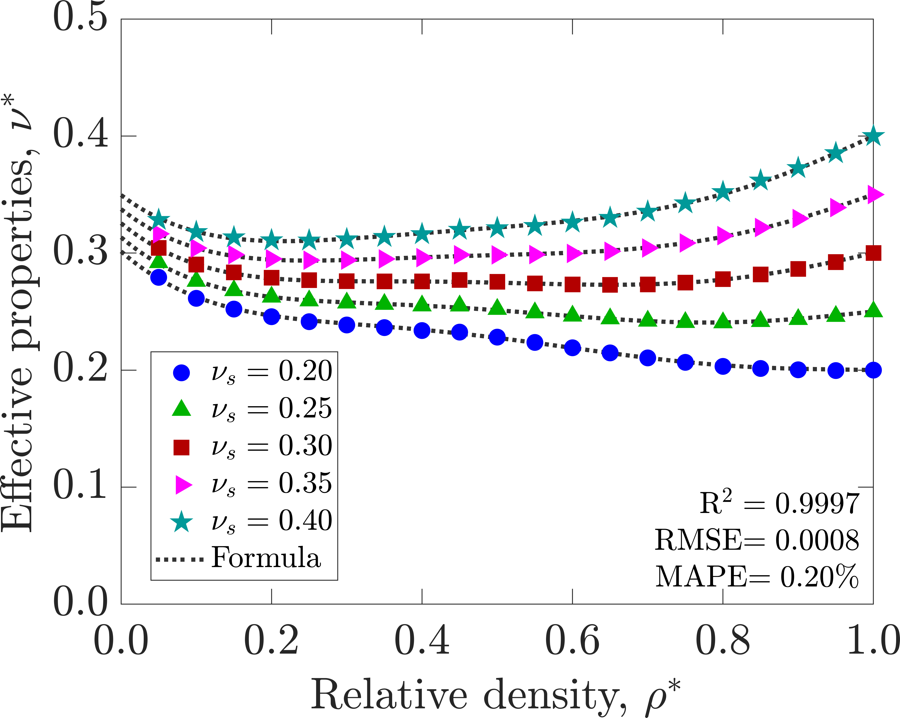}\hfill
        \includegraphics[width=0.196\linewidth]{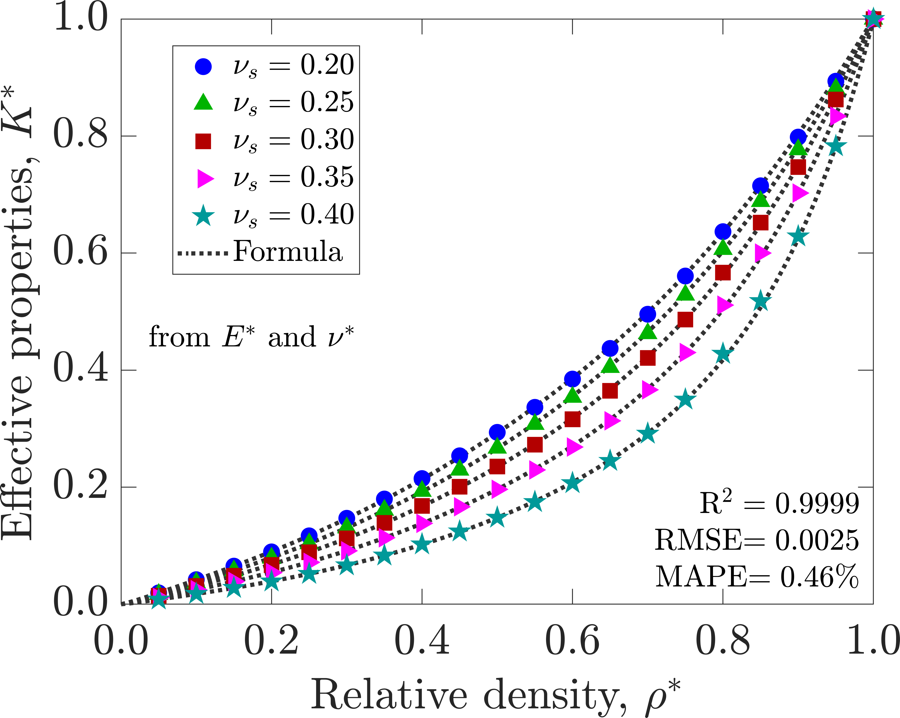}\hfill
        \includegraphics[width=0.196\linewidth]{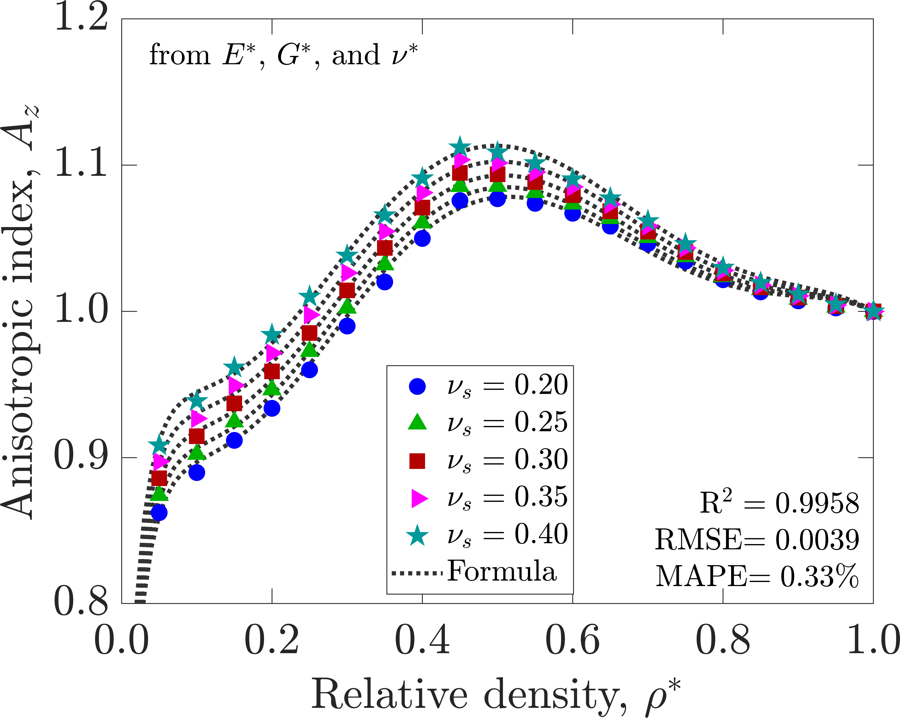}
    \end{minipage}
    \\[1mm]
    \begin{minipage}[c]{0.022\textwidth}\centering\rotatebox{90}{\fontsize{5.5}{6.5}\selectfont C($\pm$Y)}\end{minipage}%
    \begin{minipage}[c]{0.973\textwidth}
        \includegraphics[width=0.196\linewidth]{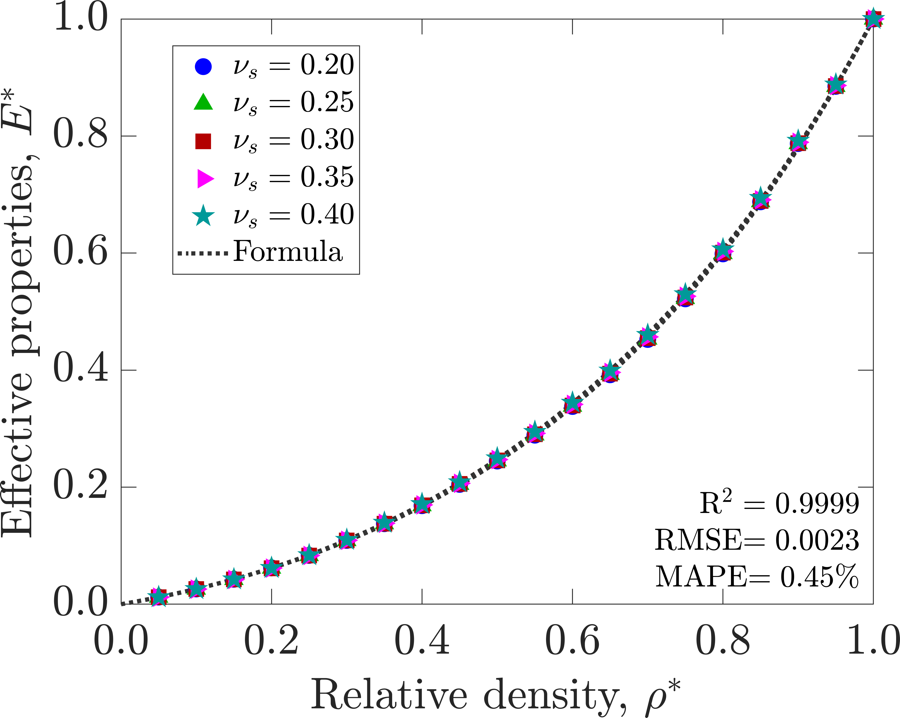}\hfill
        \includegraphics[width=0.196\linewidth]{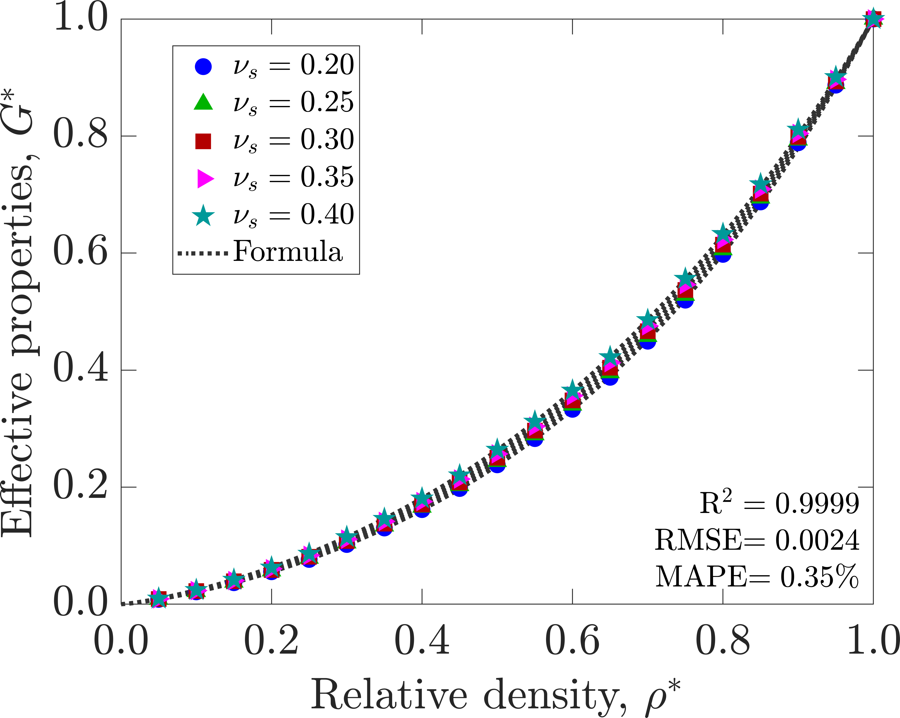}\hfill
        \includegraphics[width=0.196\linewidth]{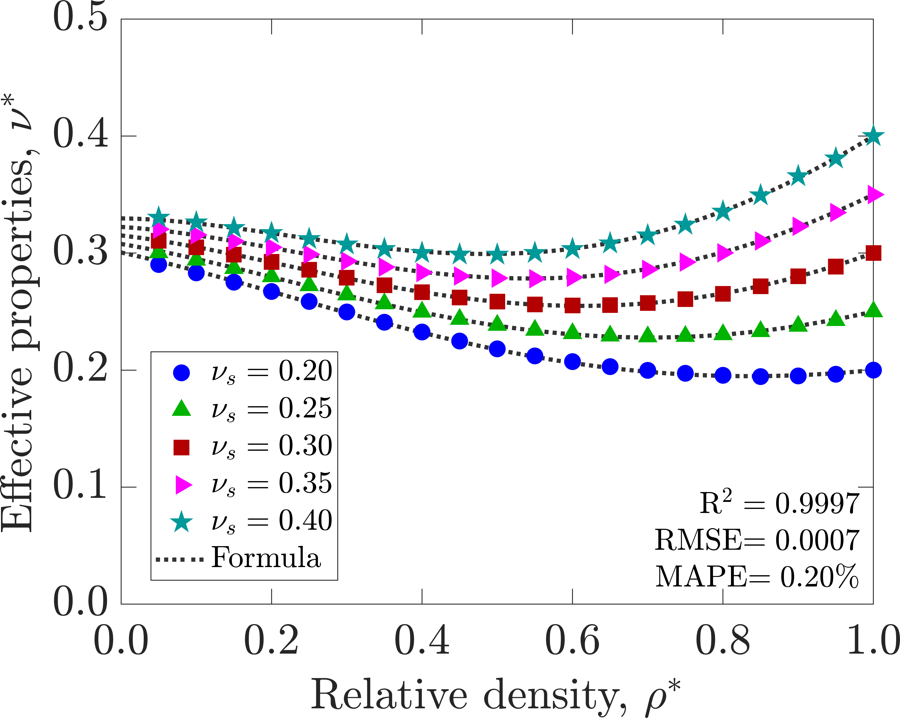}\hfill
        \includegraphics[width=0.196\linewidth]{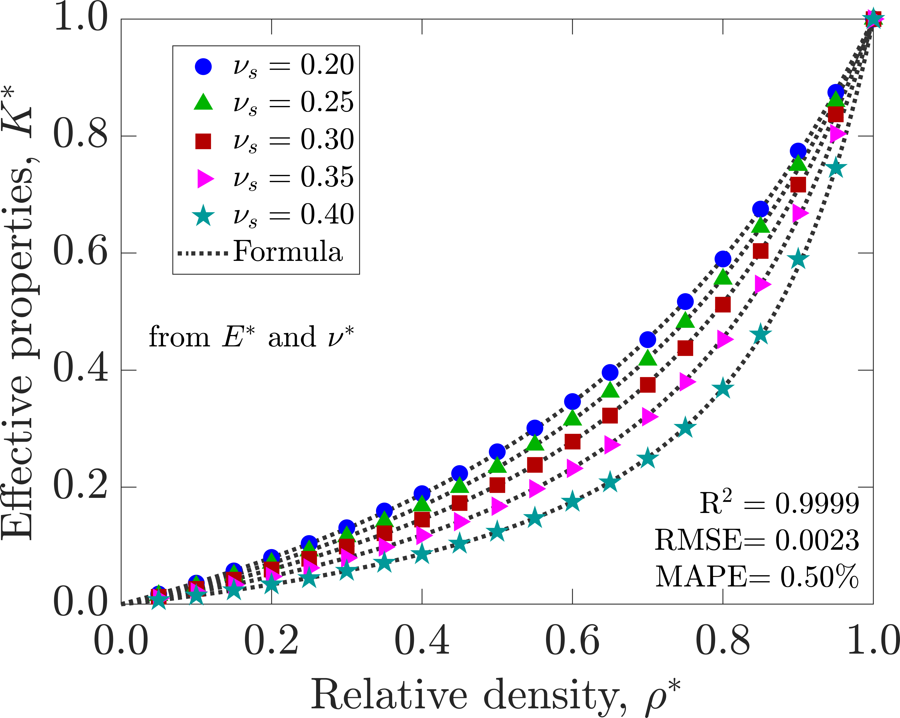}\hfill
        \includegraphics[width=0.196\linewidth]{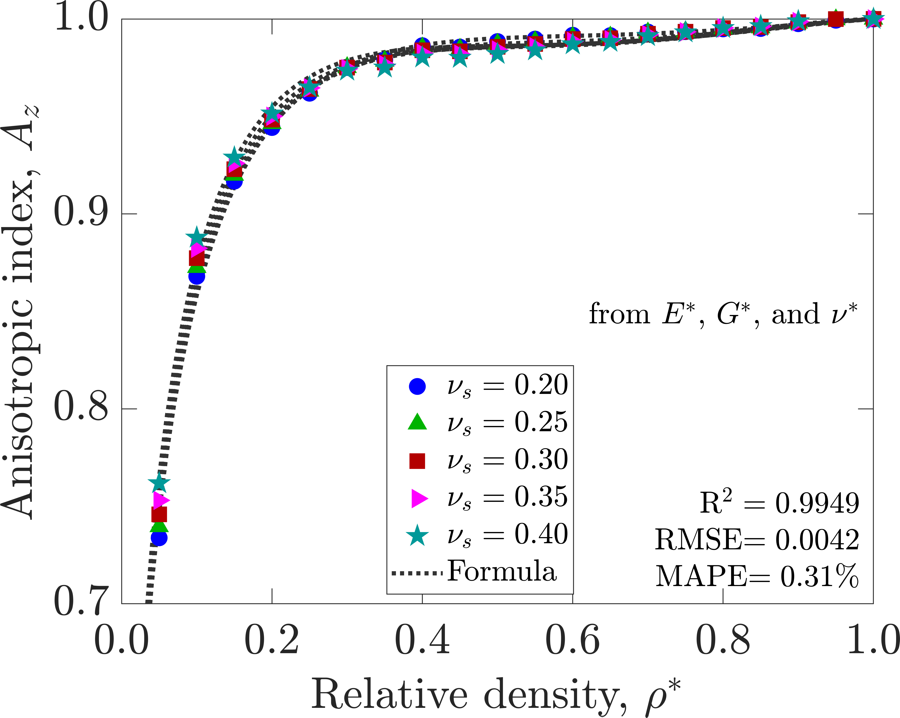}
    \end{minipage}
    \caption{Closed-form formulas (dotted lines) and FEA data (markers) of the types 15 to 21 ($\pm$Y to C($\pm$Y)) for the five parent materials: from left to right, $E^*$, $G^*$, $\nu^*$, the derived $K^*$, and the derived $A_z$.}
    \label{fig: comparison 3}
\end{figure}

\begin{figure}[!p]
    \centering
    \begin{minipage}[c]{0.022\textwidth}\centering\rotatebox{90}{\fontsize{5.5}{6.5}\selectfont G$'$}\end{minipage}%
    \begin{minipage}[c]{0.973\textwidth}
        \includegraphics[width=0.196\linewidth]{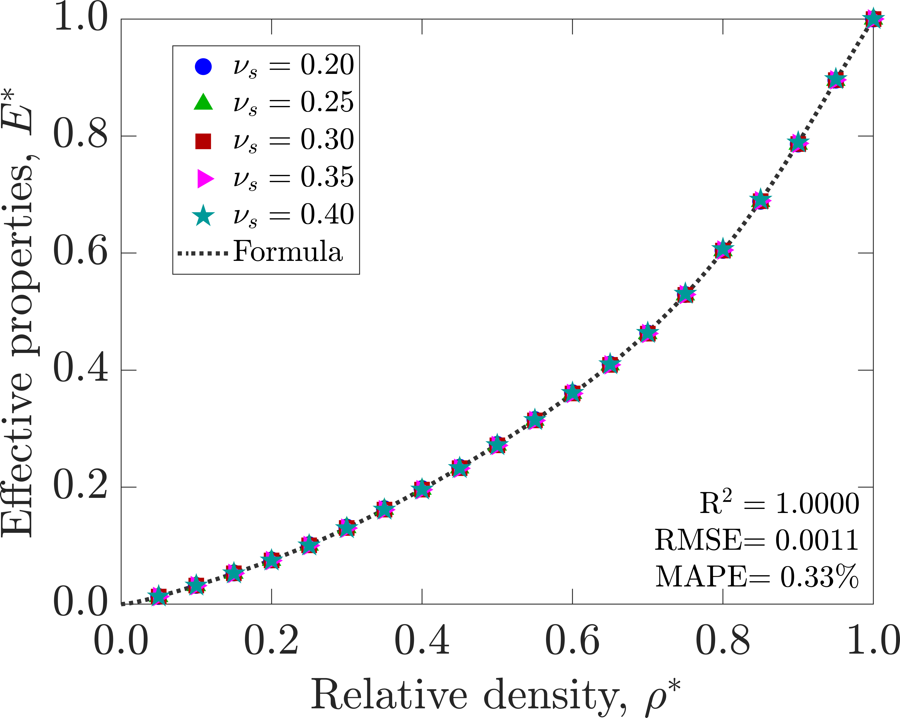}\hfill
        \includegraphics[width=0.196\linewidth]{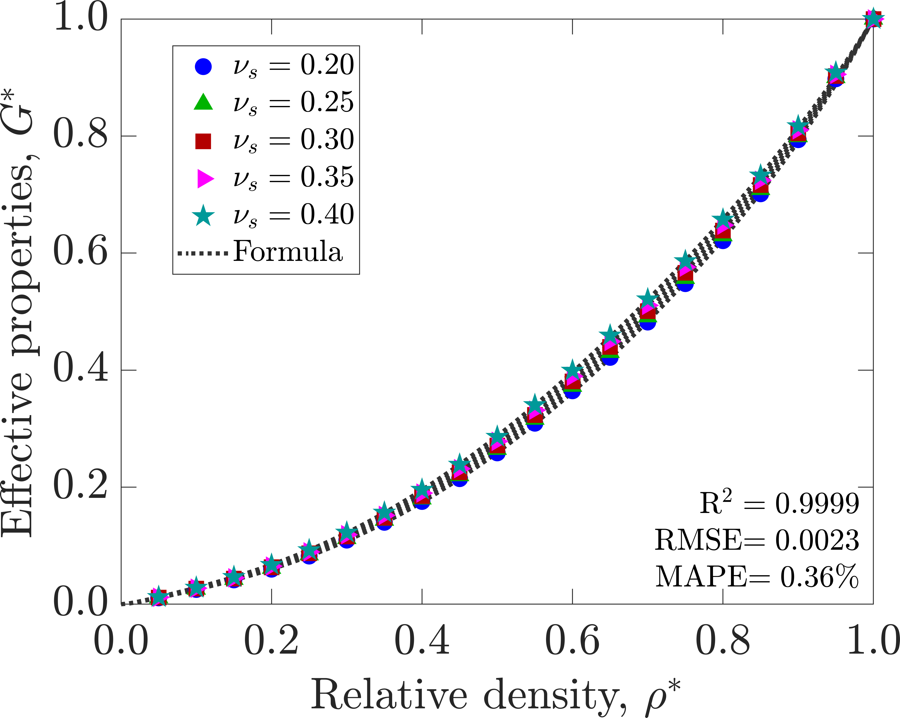}\hfill
        \includegraphics[width=0.196\linewidth]{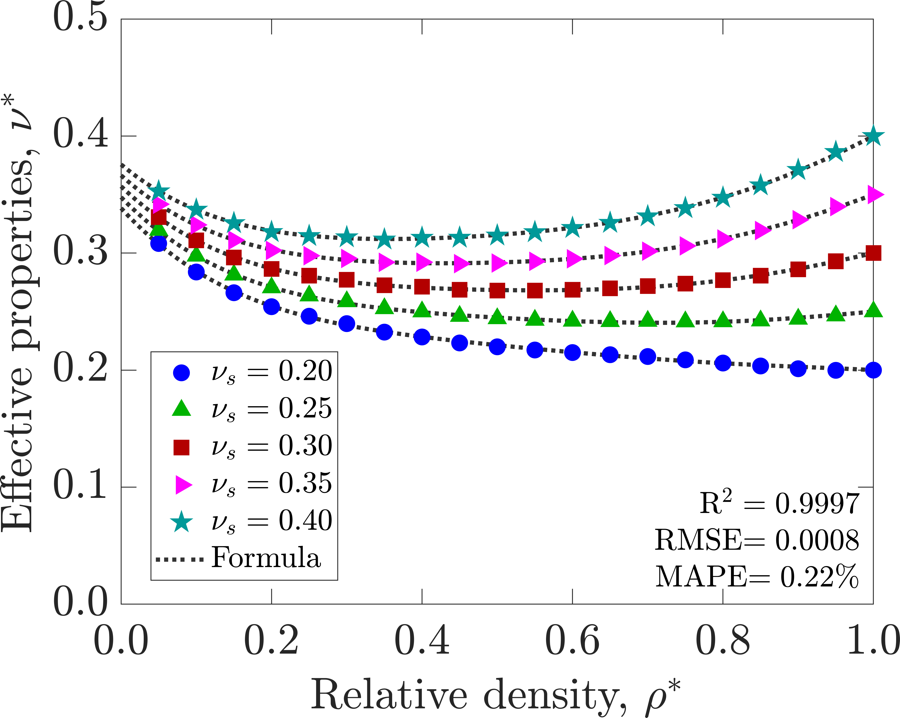}\hfill
        \includegraphics[width=0.196\linewidth]{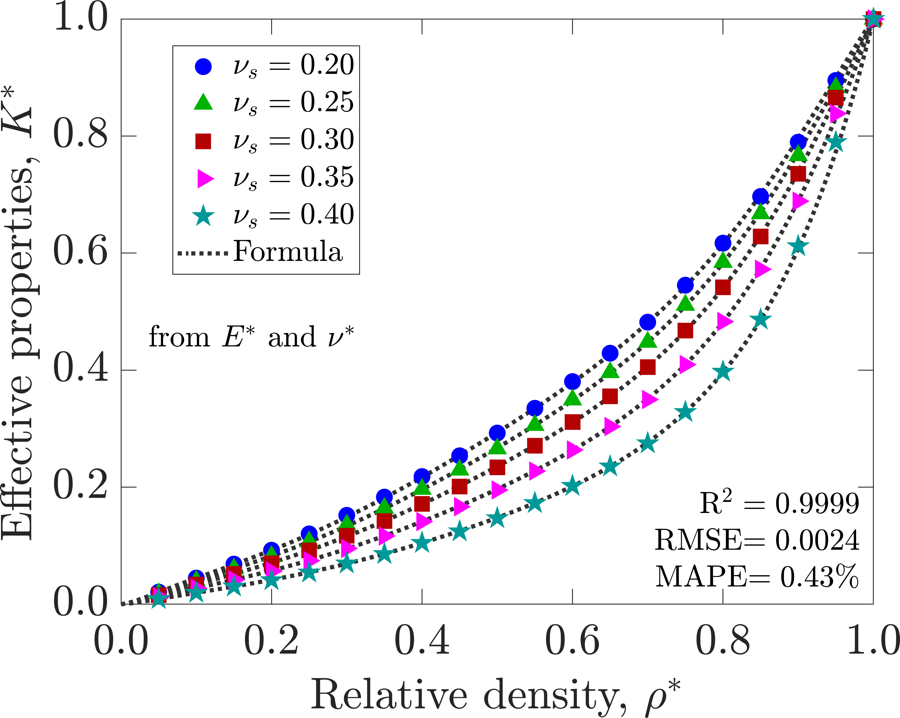}\hfill
        \includegraphics[width=0.196\linewidth]{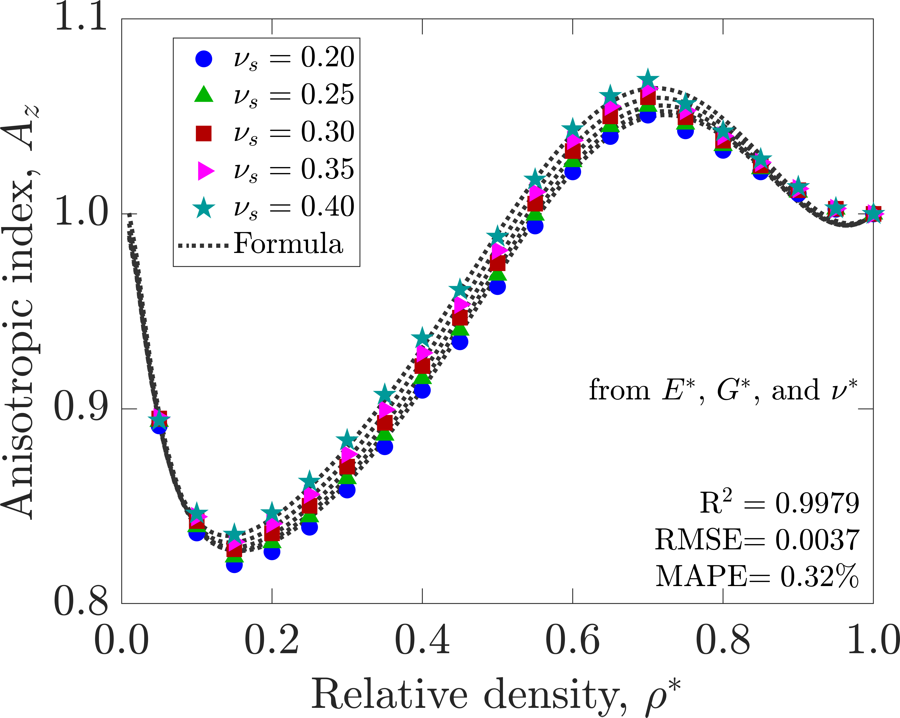}
    \end{minipage}
    \\[1mm]
    \begin{minipage}[c]{0.022\textwidth}\centering\rotatebox{90}{\fontsize{5.5}{6.5}\selectfont G$'_{2}$}\end{minipage}%
    \begin{minipage}[c]{0.973\textwidth}
        \includegraphics[width=0.196\linewidth]{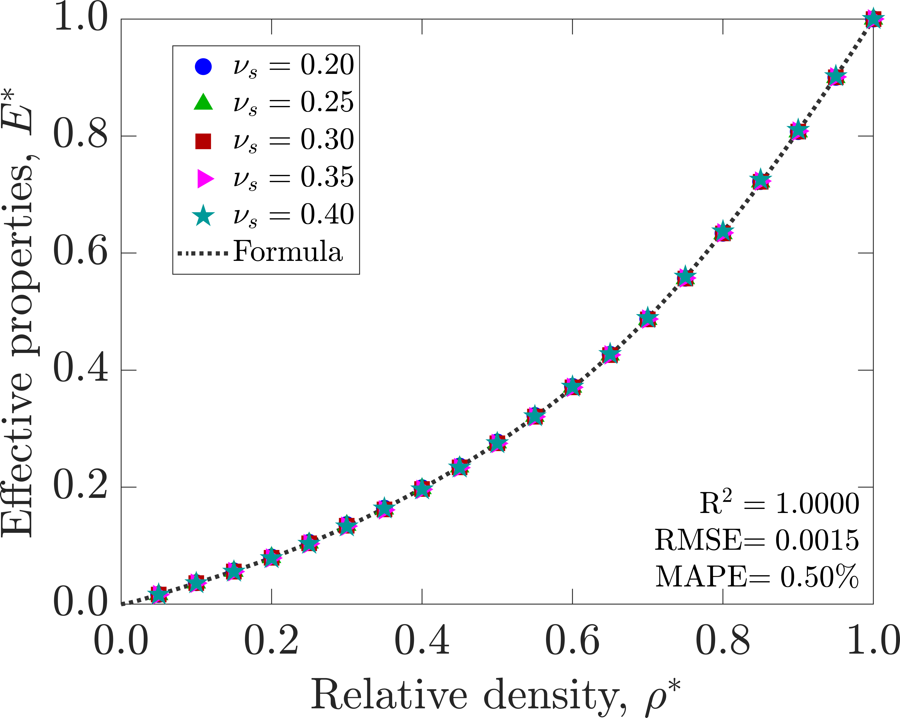}\hfill
        \includegraphics[width=0.196\linewidth]{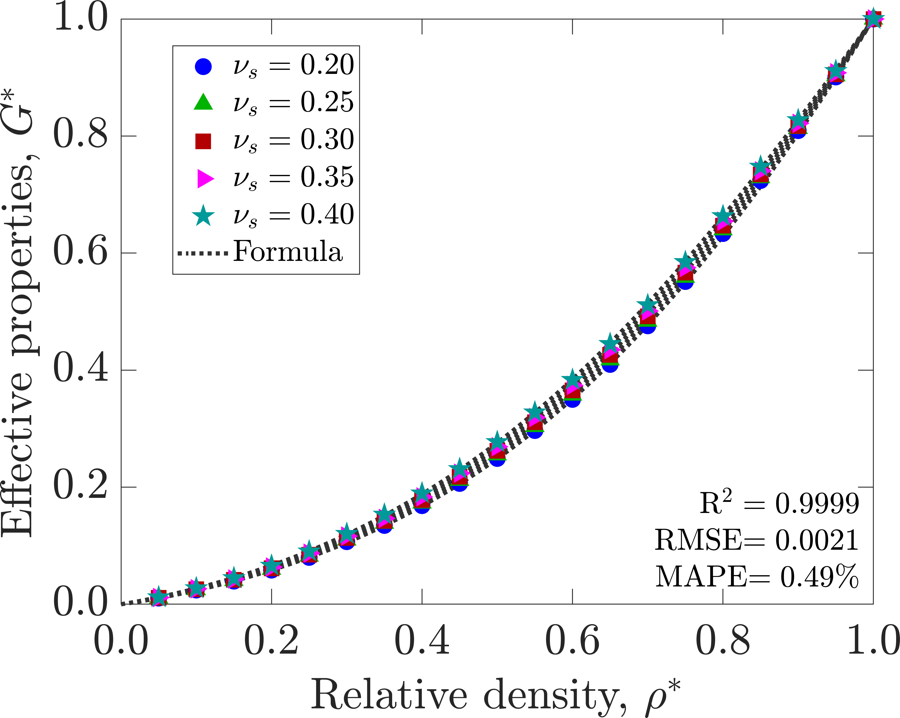}\hfill
        \includegraphics[width=0.196\linewidth]{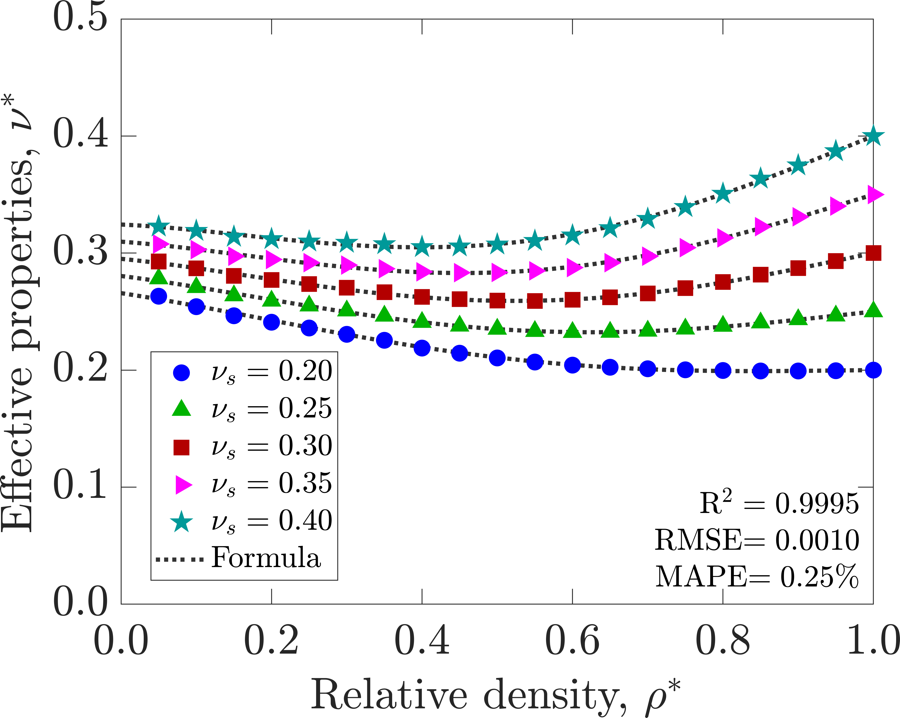}\hfill
        \includegraphics[width=0.196\linewidth]{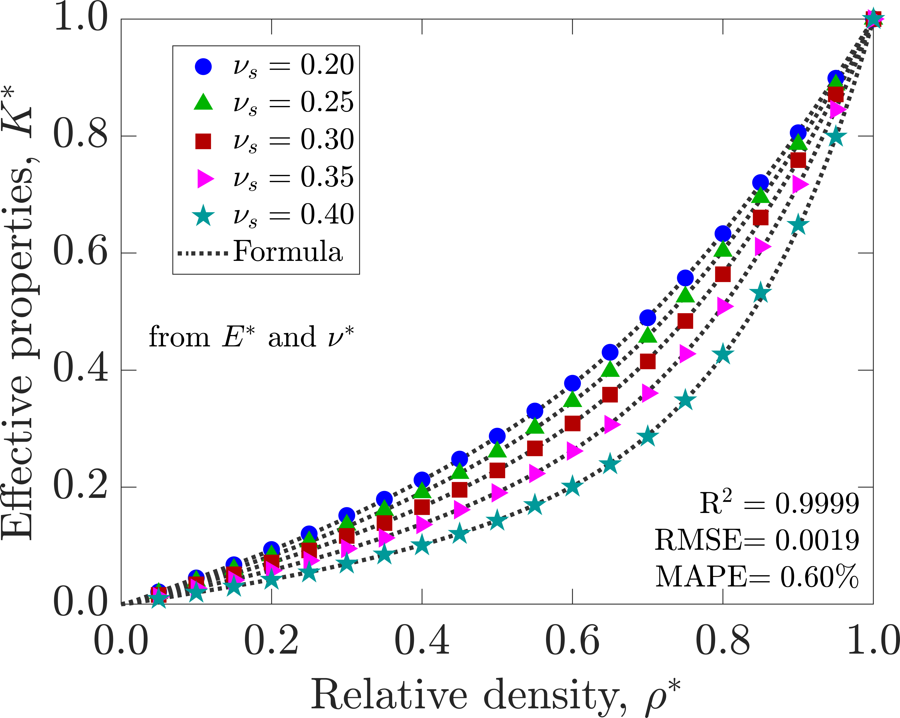}\hfill
        \includegraphics[width=0.196\linewidth]{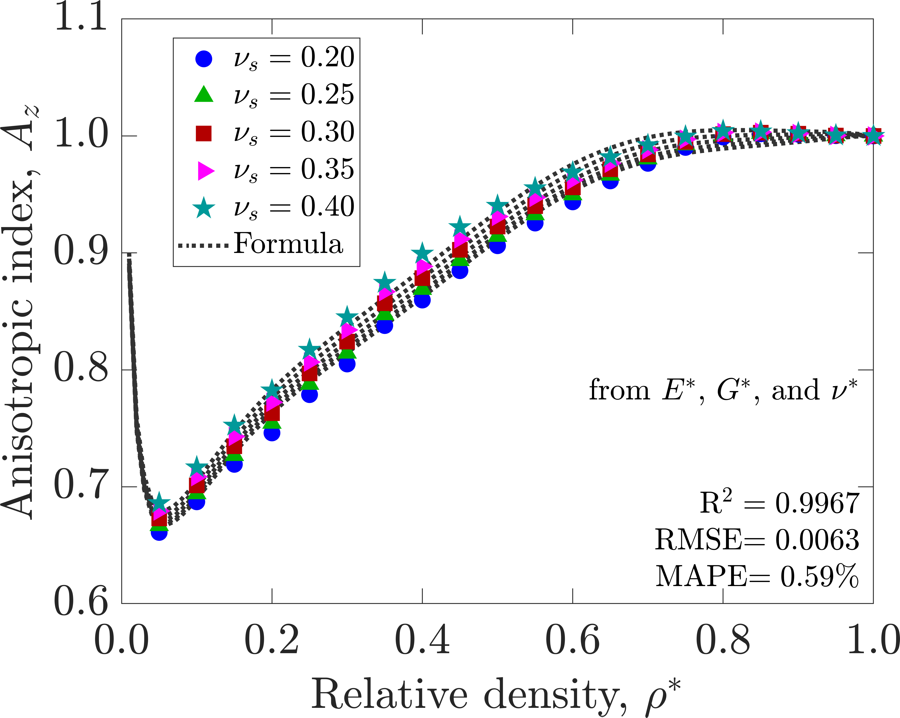}
    \end{minipage}
    \\[1mm]
    \begin{minipage}[c]{0.022\textwidth}\centering\rotatebox{90}{\fontsize{5.5}{6.5}\selectfont D$'$}\end{minipage}%
    \begin{minipage}[c]{0.973\textwidth}
        \includegraphics[width=0.196\linewidth]{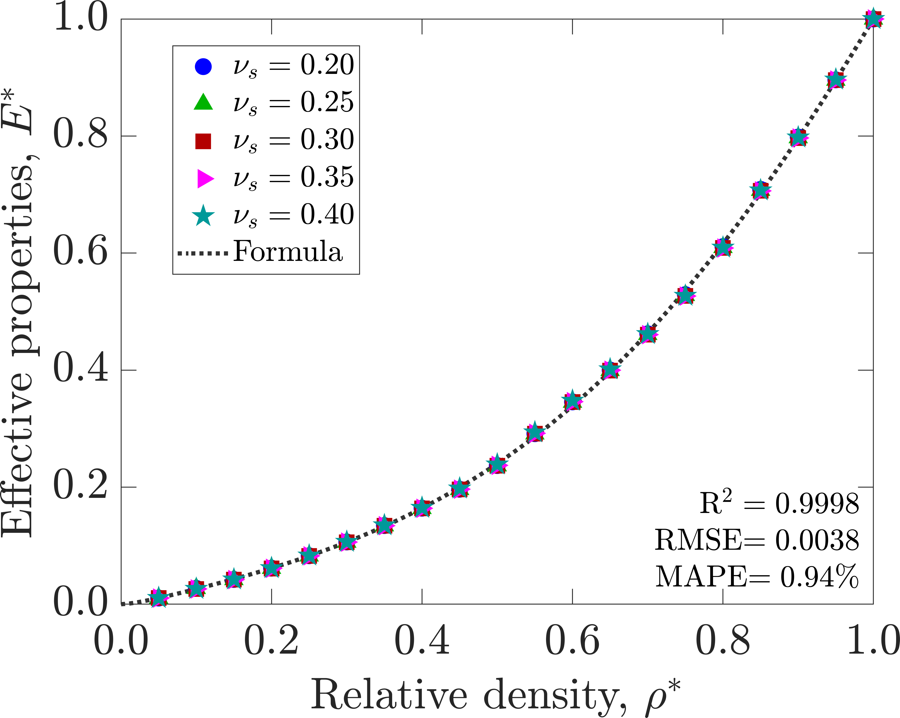}\hfill
        \includegraphics[width=0.196\linewidth]{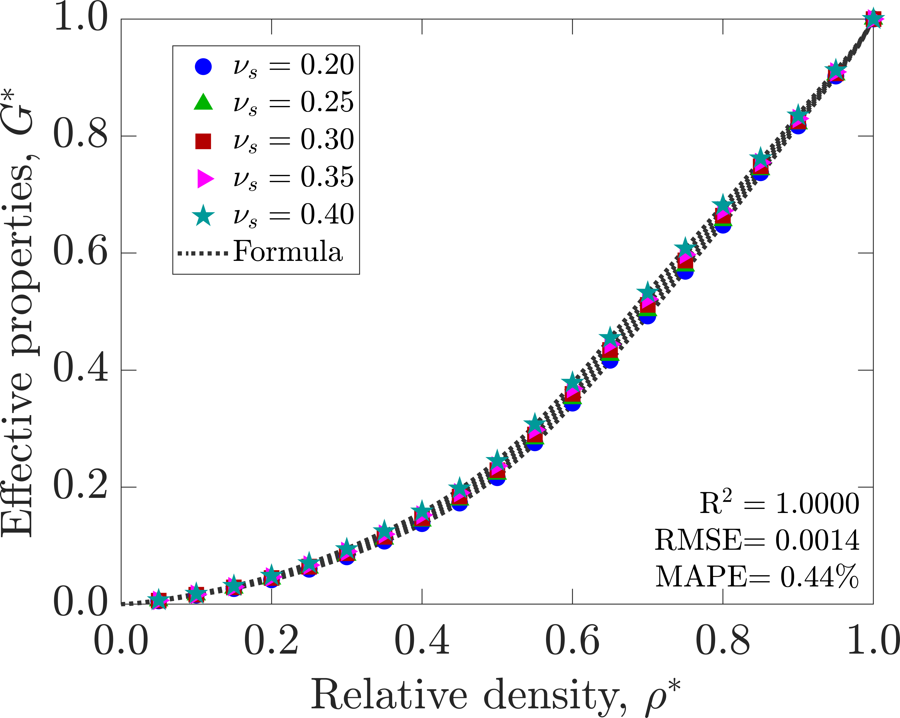}\hfill
        \includegraphics[width=0.196\linewidth]{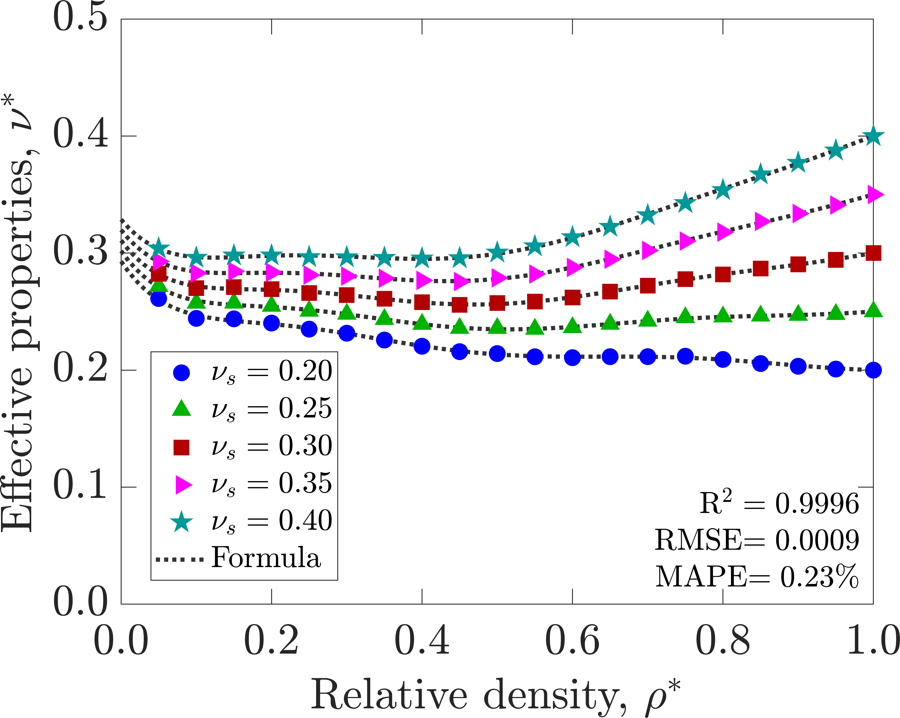}\hfill
        \includegraphics[width=0.196\linewidth]{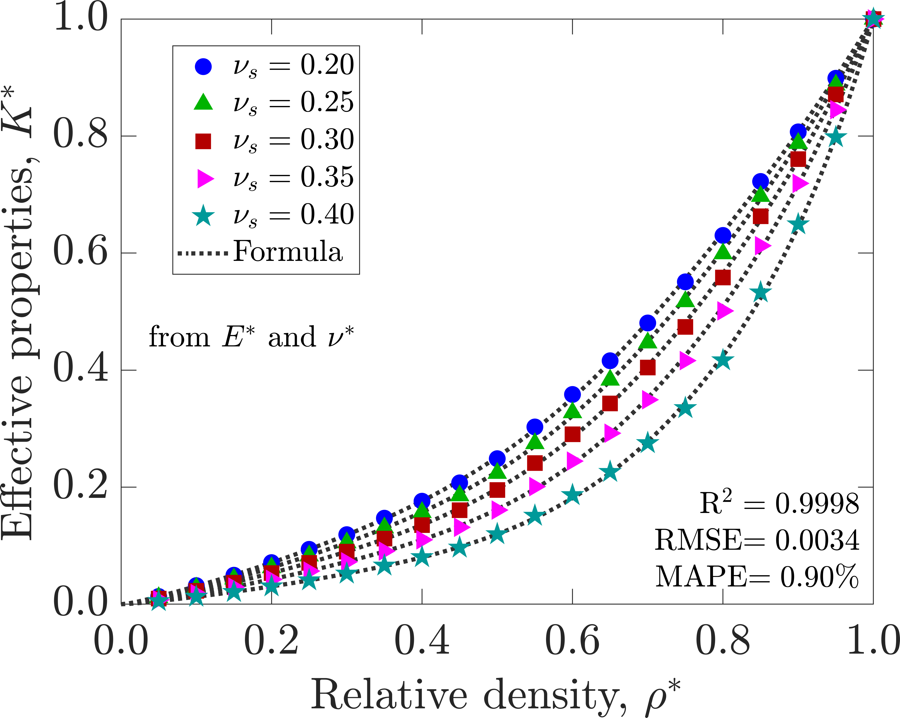}\hfill
        \includegraphics[width=0.196\linewidth]{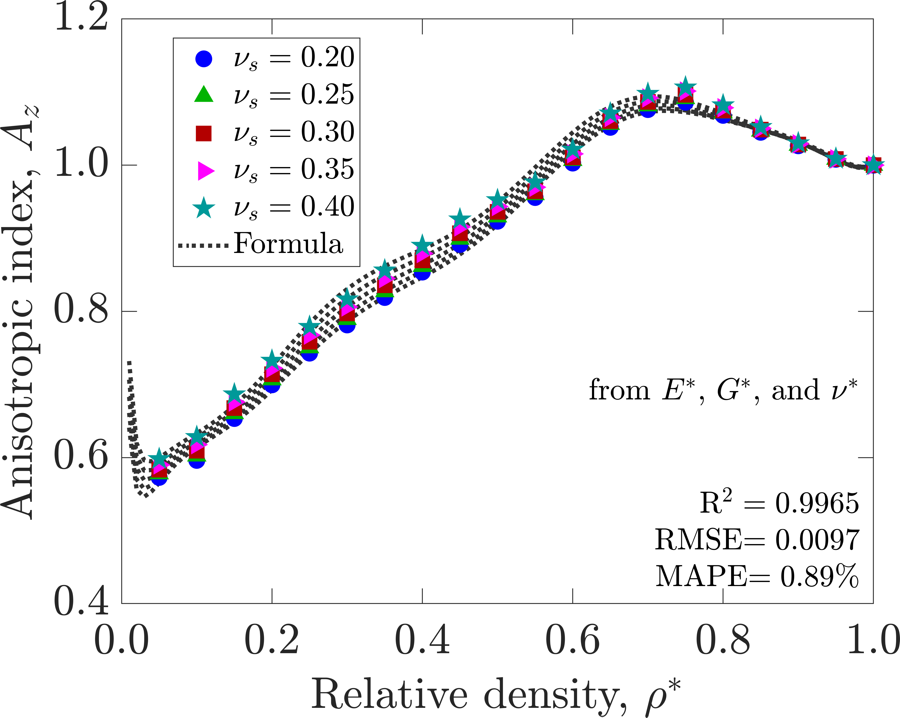}
    \end{minipage}
    \\[1mm]
    \begin{minipage}[c]{0.022\textwidth}\centering\rotatebox{90}{\fontsize{5.5}{6.5}\selectfont P2--DG}\end{minipage}%
    \begin{minipage}[c]{0.973\textwidth}
        \includegraphics[width=0.196\linewidth]{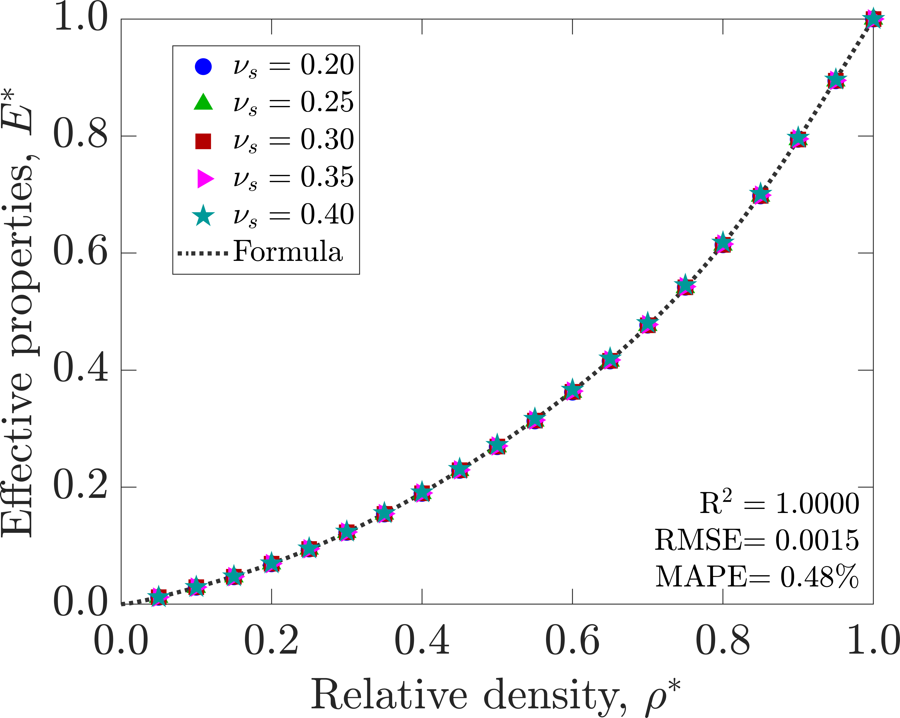}\hfill
        \includegraphics[width=0.196\linewidth]{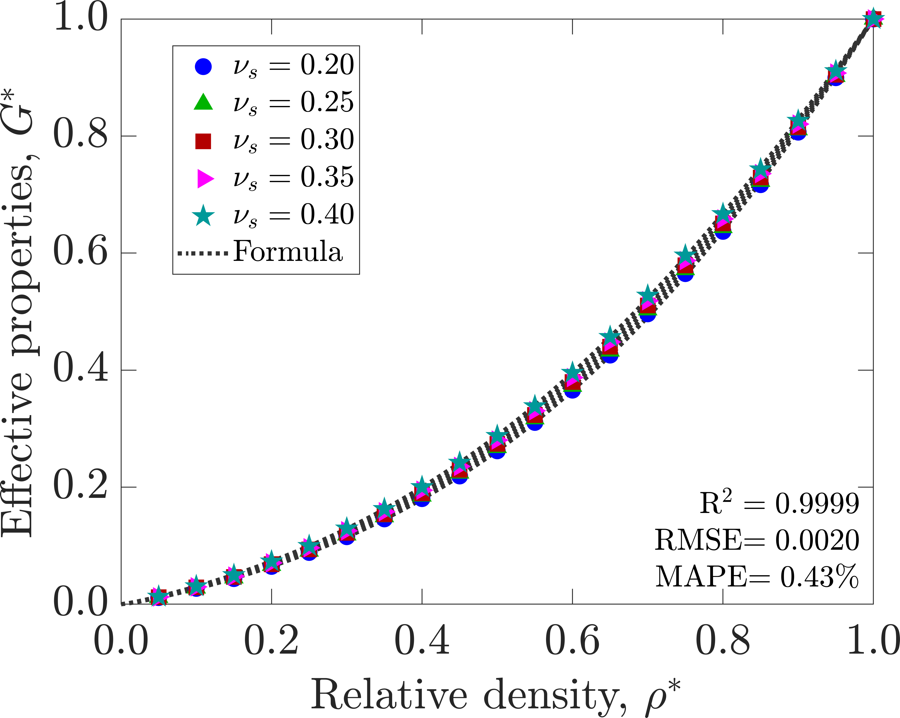}\hfill
        \includegraphics[width=0.196\linewidth]{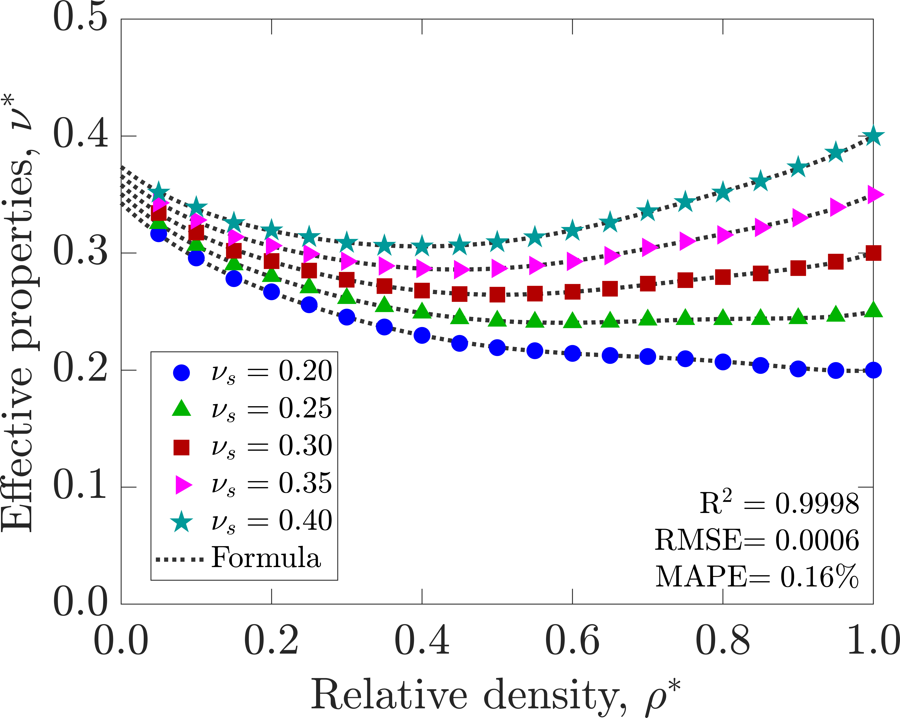}\hfill
        \includegraphics[width=0.196\linewidth]{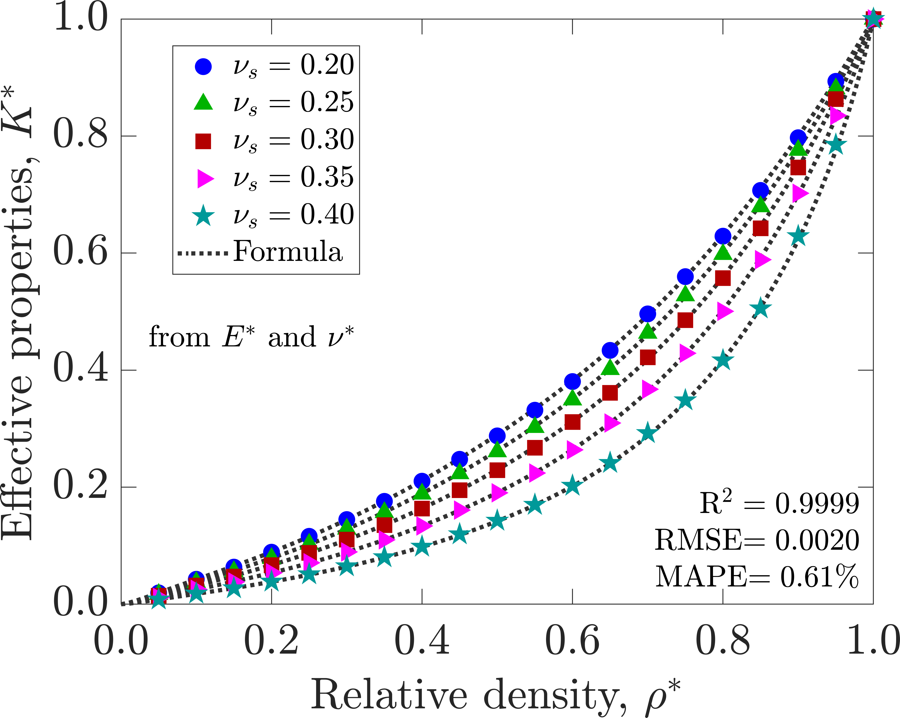}\hfill
        \includegraphics[width=0.196\linewidth]{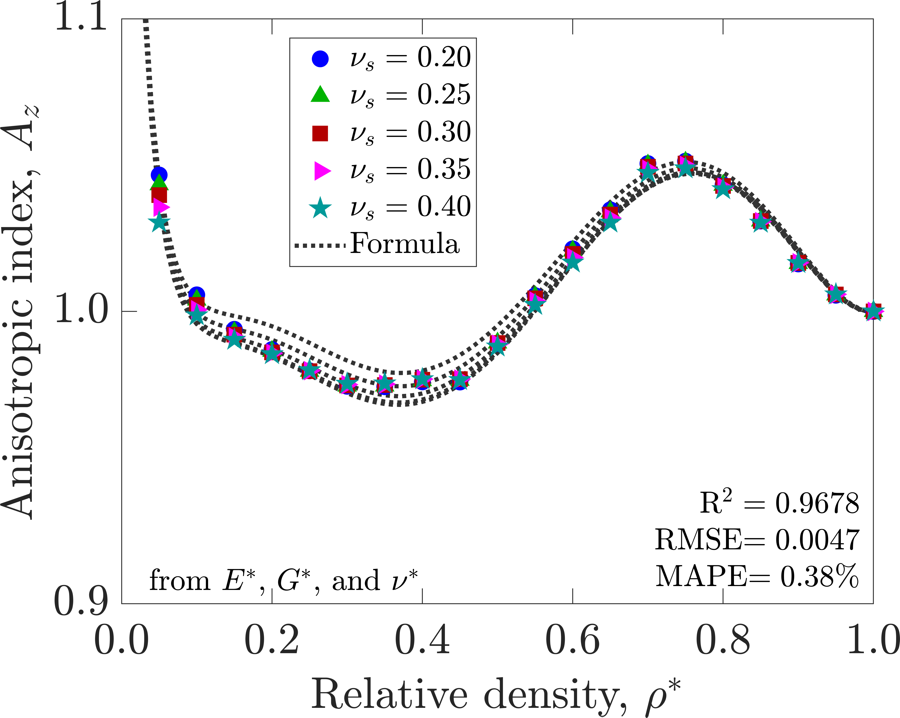}
    \end{minipage}
    \\[1mm]
    \begin{minipage}[c]{0.022\textwidth}\centering\rotatebox{90}{\fontsize{5.5}{6.5}\selectfont W$_{z}$I--W$_{xx}$}\end{minipage}%
    \begin{minipage}[c]{0.973\textwidth}
        \includegraphics[width=0.196\linewidth]{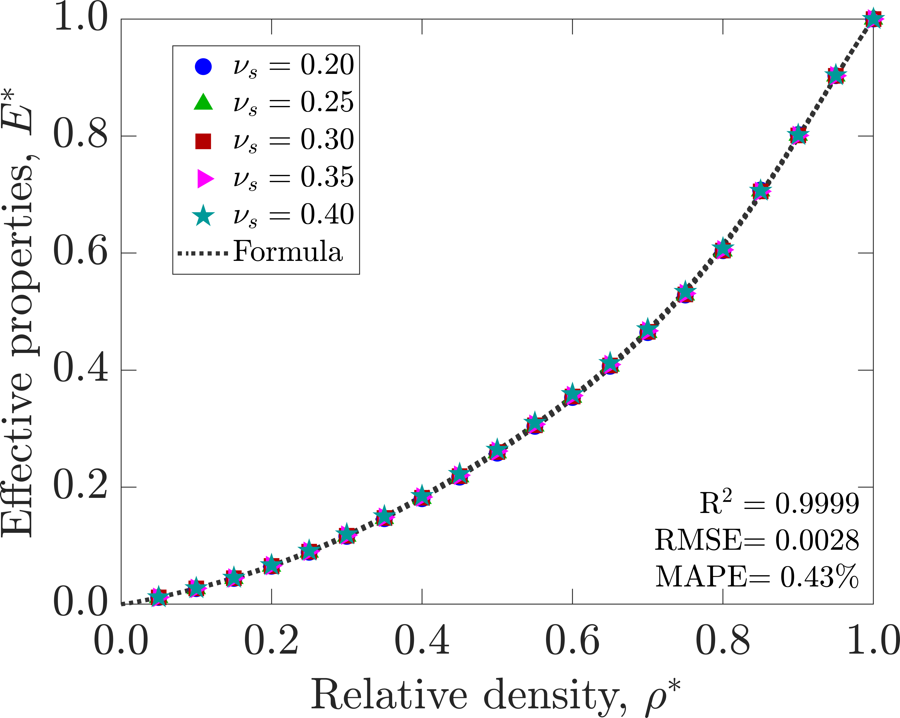}\hfill
        \includegraphics[width=0.196\linewidth]{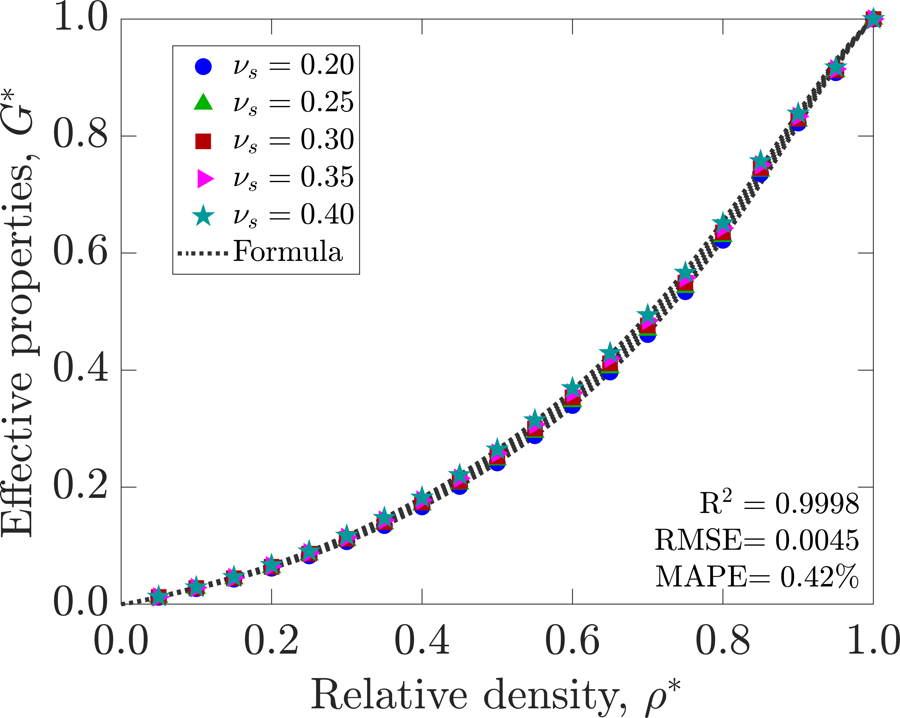}\hfill
        \includegraphics[width=0.196\linewidth]{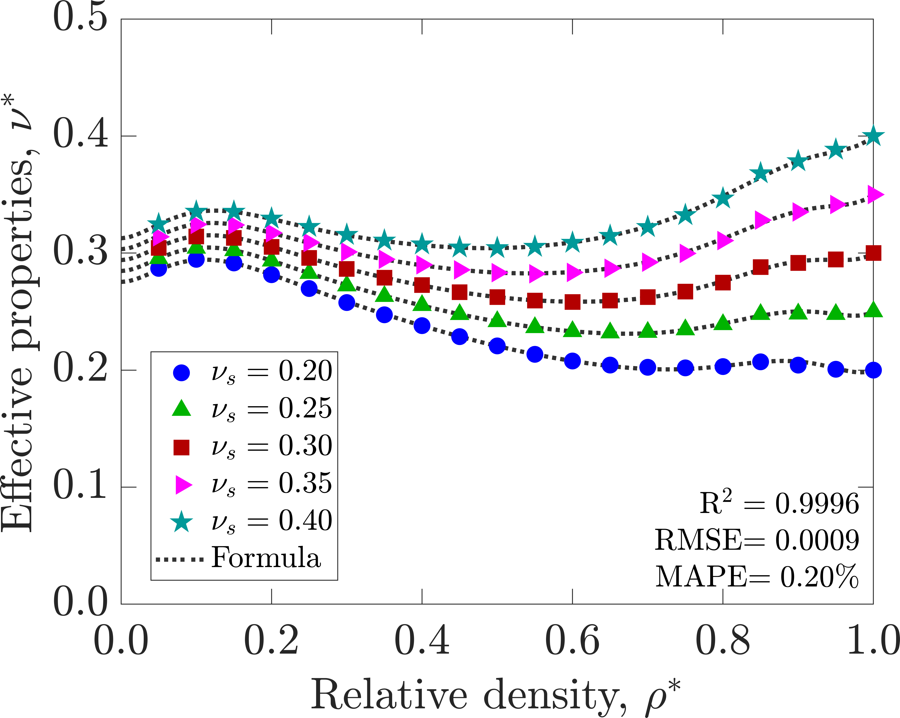}\hfill
        \includegraphics[width=0.196\linewidth]{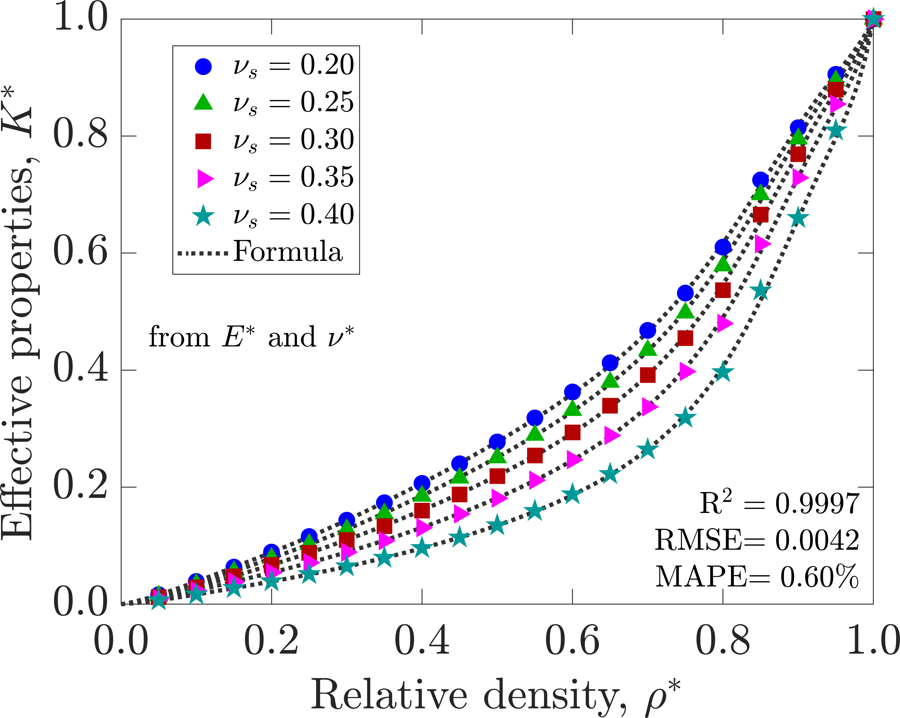}\hfill
        \includegraphics[width=0.196\linewidth]{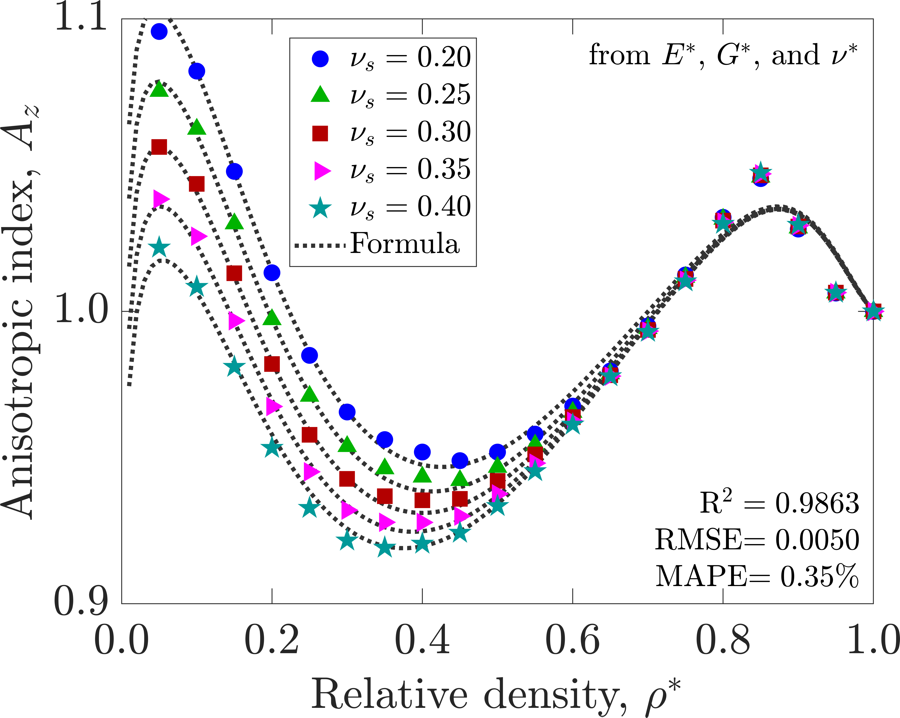}
    \end{minipage}
    \caption{Closed-form formulas (dotted lines) and FEA data (markers) of the types 22 to 26 (G$'$ to W$_{z}$I--W$_{xx}$) for the five parent materials: from left to right, $E^*$, $G^*$, $\nu^*$, the derived $K^*$, and the derived $A_z$.}
    \label{fig: comparison 4}
\end{figure}

\bibliographystyle{supports/mod_elsarticle-num-names}
\bibliography{references}

\end{document}